\documentclass[11pt,letterpaper]{article}
\usepackage[margin=0.85in]{geometry}
\usepackage[T1]{fontenc}
\usepackage[utf8]{inputenc}
\usepackage{lmodern,microtype}
\usepackage{amsmath,amssymb,bm,booktabs,graphicx,tabularx,array}
\usepackage{xcolor}
\usepackage{enumitem}
\usepackage[round,authoryear]{natbib}
\makeatletter
\DeclareRobustCommand{\AuthorConjunction}{\ifNAT@swa\&\else and\fi}
\makeatother
\usepackage{placeins}
\usepackage{caption}
\usepackage[hypertexnames=false,colorlinks=true,linkcolor=blue!40!black,citecolor=blue!40!black,urlcolor=blue!40!black]{hyperref}
\usepackage{bookmark}
\usepackage{fancyhdr}
\usepackage{iftex}
\ifPDFTeX\pdfgentounicode=1\pdfminorversion=7\fi
\ifXeTeX\fi
\hypersetup{pdftitle={Nonlinear energetics of hydrodynamic turbulence in Keplerian disks},pdfauthor={Ignacio Mosqueira},pdfsubject={Nonlinear closure comparisons and Keplerian energy decay},pdfkeywords={Keplerian turbulence, nonlinear energetics, structural closure, decay, Lyapunov}}
\fancypagestyle{record}{\fancyhf{}\fancyfoot[C]{\thepage}}
\newcommand{\dd}{\mathrm d}
\newcommand{\avg}[1]{\langle #1\rangle}

\newread\KeplerFigureInput
\newwrite\KeplerFigureOutput
\begingroup
  \edef\KeplerFigureStart{\detokenize{==Keplerian-Figure-Data==}}
  \edef\KeplerFigureEnd{\detokenize{==End-Keplerian-Figure-Data==}}
  \openin\KeplerFigureInput="\jobname.tex"\relax
  \def\KeplerFigureRead{%
    \ifeof\KeplerFigureInput
      \errmessage{Incomplete embedded figure data in \jobname.tex}%
      \csname @@end\endcsname
    \else
      \readline\KeplerFigureInput to \KeplerLine
    \fi}
  \loop
    \KeplerFigureRead
  \unless\ifx\KeplerLine\KeplerFigureStart\repeat
  \immediate\openout\KeplerFigureOutput="\jobname.kfig"\relax
  \def\KeplerWriteLine#1!!!{\immediate\write\KeplerFigureOutput{#1}}
  \loop
    \KeplerFigureRead
    \unless\ifx\KeplerLine\KeplerFigureEnd
      \expandafter\KeplerWriteLine\KeplerLine
  \repeat
  \immediate\closeout\KeplerFigureOutput
  \closein\KeplerFigureInput
\endgroup
\expandafter\def\csname KeplerPlot1\endcsname{1}
\expandafter\def\csname KeplerPlot2\endcsname{2}
\expandafter\def\csname KeplerPlot3\endcsname{3}
\expandafter\def\csname KeplerPlot7\endcsname{4}
\expandafter\def\csname KeplerPlot8\endcsname{5}

\newcommand{\comparisonfigure}[2]{%
\begin{figure}[htbp]\centering
\includegraphics[page=\csname KeplerPlot#1\endcsname,width=\linewidth]{\jobname.kfig}
\caption{#2}\label{fig:orig#1}\ifnum#1=1\label{fig:kr1995-sensitivity}\fi\ifnum#1=2\label{fig:matched-kepler}\fi
\end{figure}}

\title{\bfseries Nonlinear energetics of hydrodynamic turbulence\\in Keplerian disks}
\author{Ignacio Mosqueira\\[0.4em]
\small San Jos\'e State University\\
\small One Washington Square, San Jos\'e, CA 95192, USA\\
\small \href{mailto:Ignacio.Mosqueira@sjsu.edu}{\texttt{Ignacio.Mosqueira@sjsu.edu}}}
\date{30 November 2026}
\newcommand{\Dij}{\mathcal{D}}
\begin{document}
\maketitle
\begin{abstract}
We investigate whether Keplerian shear can sustain already developed turbulence. None of our nonlinear closure runs at Keplerian shear shows a sustained balance between shear production and modeled dissipation. For the Garaud and Ogilvie (2005) closure with fixed length and nominal coefficients, we prove decay at Keplerian shear for every realizable initial stress. For nonzero initial stress and zero molecular viscosity, the turbulent energy decays as $t^{-2}$.
Our reconstruction of the Kassinos and Reynolds (1995) closure starts isotropically with $Sk_0/\varepsilon_0=2.36$, where $S$ is the shear rate, $k_0$ the initial turbulent kinetic energy per unit mass, and $\varepsilon_0$ its initial dissipation rate. The energy falls to $10^{-4}k_0$ after about 150 shear times with absolute-vorticity reorientation and about 380 with strain-axis-relative reorientation. Both crossings persist when the fourth moment is constrained to be realizable at the same eddy-axis second moment. For every global solution of this reconstruction with bounded positive energy, positive dissipation and nonnegative rotation contraction, long-time mean dissipation and signed shear production vanish.
For the Kassinos (2026) closure, we prove that nonzero shear excludes dissipative equilibria with all spectral wave packets stationary wherever the closure is regular. A sustained dissipative balance would require evolving packets. By 400 shear times, both initially isotropic Keplerian runs retain less than $0.2\%$ of their initial energy. Late in the runs, energy flows back to the mean shear. This closure omits molecular viscosity. A residual with zero shear production could not lead to angular momentum transport in Keplerian disks.
We provide Lean checks for selected algebraic steps.
\end{abstract}


\section{Introduction}
\label{sec:rewrite-introduction}

We assume that turbulence is already present and ask whether Keplerian shear can maintain its energy. The field may have been created by earlier forcing or by another physical process. Once that source stops, continued turbulent motion requires a stress that extracts energy from the mean shear fast enough to offset loss. The origin of the initial disturbance and the subsequent maintenance of its energy are therefore different questions.

Nonlinear interactions are central to maintenance. They redistribute energy, change the pressure response, and alter the correlations that determine shear production. Under the homogeneous boundary conditions considered here, however, nonlinear self-advection supplies no additional net energy to the fluctuations. A maintenance calculation must follow the signed shear work and the loss while the turbulent structure evolves. A temporary increase in energy is one part of that history; the question concerns the continuing balance.

The distinction matters when interpreting transient amplification. \citet{Chagelishvili2003} analyzed nonaxisymmetric vortical perturbations and a proposed bypass route to turbulence, and \citet{Afshordi2005} developed a three-dimensional Lagrangian analysis of transient energy growth. Both recognize that a hydrodynamic bypass mechanism needs nonlinear feedback to replenish the amplifying disturbances. It is nevertheless misleading to treat their transient-growth results as sufficient evidence for self-sustaining Keplerian turbulence. Regeneration must repeatedly rebuild favorable stresses and structures, and its energy supply must cover the accompanying loss. We apply the same standard to amplification predicted by the closures studied here.

Our starting point is the component energetics and epicyclic response discussed by \citet[Section III.C]{Balbus1998}. Their nonlinear component-energy equations identify the roles of stress and pressure redistribution. A positive squared epicyclic frequency gives a restoring linear response, but it does not by itself decide the fate of a finite turbulent field. Coriolis acceleration does no work on total fluctuating energy; it participates in exchanges between velocity components that affect whether a productive stress can persist. The exact budgets below retain this distinction.

The numerical and modeling literature motivates approaching the problem at more than one level. \citet{Hawley1999} found decay in nonlinear Keplerian shearing-box calculations, whereas \citet{Longaretti2002} argued that a subcritical transition could lie beyond the Reynolds numbers accessible to simulation. \citet{Kato1997} identified pressure redistribution as a possible ingredient of a steady state. Later tensor closures made nonlinear maintenance a dynamical question within explicitly specified models \citep{Ogilvie2003,Garaud2005}. Such models complement fluid simulations by retaining selected information about stress, structure, and loss over long evolutions. Their predictions must be assessed against the information retained in their state and the assumptions in their equations.

A fluid simulation must resolve the structures and interactions that could regenerate productive disturbances, as well as represent their loss. \citet{Lesur2005} distinguished inadequate resolution of regeneration scales from inadequate resolution of dissipative scales, and physical transition from artificial loss of turbulence. This makes spatial resolution, viscosity, domain size, and observation time separate concerns. A closure permits controlled, long-duration tests of a proposed structural feedback without resolving the full velocity field. Its corresponding uncertainty is the modeled feedback itself. Agreement across these approaches is therefore more informative when it includes stress, redistribution, and signed shear work than when it concerns an energy curve alone.

\citet{Mosqueira2003} proposed examining Keplerian maintenance with the structure-based framework of Kassinos, Reynolds, and collaborators. The motivation was to connect the distribution of energy among velocity components, the geometry of the energy-containing motions, and the response of dissipation to rotation. This connection is important because a stress tensor alone does not determine a turbulent field's pressure response. Two fields can have the same stresses and dissipation yet evolve differently because their spatial organization differs. We give a simple exact example below before introducing the structural closures.

The present work combines three kinds of evidence. First, numerical trajectories show what specified initial states do over their attained observation intervals. We use a declared energy cutoff to give decay a reproducible finite-amplitude meaning, and a separate late-window diagnostic to describe histories that remain above it. Second, equilibria of normalized turbulence structure provide analytically accessible solution families. A stationary normalized shape need not have stationary physical energy: its amplitude can grow while its shape remains fixed. Third, a global dynamical estimate can constrain every admissible trajectory of a closure, including maintained time-dependent motion that would not appear in a fixed-point search. These three statements answer related but different questions.

The primary calculation uses a fully specified reconstruction of the closure of \citet{Kassinos1995}, which tracks the orientation of eddy axes. We test whether its Keplerian decay classification survives a change in the direction of slow eddy-axis reorientation. The absolute-vorticity baseline and the strain-axis-relative sensitivity share their rapid terms, coefficients, scale equations, and isotropic initial state. The direction change produces temporary recovery and delays depletion substantially, but both histories reach the same cutoff. The reconstruction's source interpretations are declared, and its remaining discrepancies from the historical curves and from Bardina's large-eddy simulations (LES) are retained rather than removed by fitting.

The closure of \citet{Kassinos2026} provides a matched comparison at the same mean flow and initial loss timescale, with its own declared initial spectrum and band projection. It represents the turbulent velocity field by spectral wave packets. Each packet carries a wavevector and a velocity covariance conditional on that wavevector. The late Keplerian histories continue to decline while modeled dissipation becomes strongly suppressed. Their ultimate energy limits remain unresolved. The analytical growing families in the two closures also supply a comparison as shear varies: the reconstructed eddy-axis endpoint and the local paired-packet endpoint occur at \(\chi=2\Omega/S=1\), where \(S\) is the imposed shear rate and \(\Omega\) the frame angular velocity, while the latter lies within the numerical growth-to-decline bracket obtained from full isotropic populations.

The homogeneous closure of \citet{Garaud2005} provides a useful analytical comparison. Excluding its nonzero Keplerian equilibrium does not, by itself, exclude maintenance through oscillations or another time-dependent state. A weighted stress norm supplies the stronger argument: the rapid epicyclic exchange cancels, modeled loss dominates the bounded redistribution contribution, and the norm controls physical energy. Its fixed length scale then permits an explicit decay envelope. Applying these steps to the structural closures identifies which conclusions survive when the rapid response and the scale dynamics are changed. This comparison evaluates the reach of the arguments; agreement on Keplerian decay is not a substitute for checking other rotating-shear responses.

Sections~2 and~3 establish the exact energetic requirements and explain the role of spatial structure. Section~4 introduces the models according to the information they retain, then defines the matched comparison and its decay diagnostics. The subsequent results follow the primary trajectories, the analytical branches and their numerical comparison, and the global decay argument. The technical appendices contain the detailed equations, protocols, numerical checks, historical comparisons, and auxiliary calculations.

\section{Local dynamics and the exact energy budget}
\label{sec:rewrite-budgets}\label{sec:local-model}

\subsection{Physical setting and conventions}

Consider a local Cartesian frame rotating with angular velocity
\(\boldsymbol{\Omega}=\Omega\boldsymbol e_z\), with radial, azimuthal, and vertical coordinates \(x,y,z\), and corresponding unit vectors \(\boldsymbol e_x,\boldsymbol e_y,\boldsymbol e_z\). Let \(r\) denote cylindrical radius in the background rotation law. The imposed background is
\begin{equation}
 \boldsymbol U=-q\Omega x\,\boldsymbol e_y,\qquad
 q=-\frac{d\ln\Omega}{d\ln r},\qquad S=q\Omega>0 .\label{eq:mean}
\end{equation}
Keplerian rotation has \(q=3/2\). The application concerns the centrifugally stable interval \(0<q<2\) with decreasing angular velocity; analytical comparison families and numerical controls also examine other shear ratios. We use \(\chi=2\Omega/S=2/q\), so Keplerian shear corresponds to \(\chi=4/3\).

The fluctuation \(\boldsymbol u\) is incompressible and has zero spatial mean. Density and molecular kinematic viscosity \(\nu\) are constant. The domain is homogeneous, or shearing-periodic radially and periodic in the other directions, so averaged divergence terms vanish. The background shear is maintained, but the fluctuations receive no other forcing. Stratification, thermal gradients, magnetic fields, self-gravity, and global boundaries are outside this local calculation.

We use \(t\) for physical time, a dot for \(d/dt\), and repeated spatial indices for summation. Angular brackets denote the homogeneous spatial or ensemble average, except where a finite time window or packet measure is specified. \(I\) (also \(\mathsf I\)) is the identity matrix, \(\delta_{ij}\) its entries, and a superscript \(\mathsf T\) denotes transpose. For matrices, \(A:B=\operatorname{tr}(A^{\mathsf T}B)\), \(\|A\|_F=(A:A)^{1/2}\), and \([A,B]=AB-BA\). We write \([a]_+=\max(a,0)\). The mean gradient is \(G_{ij}=\partial_j U_i\), and its symmetric part \(\mathsf S=(G+G^{\mathsf T})/2\) is the strain tensor.

With \(\pi\) the fluctuating pressure divided by density and
\(\mathcal L=\partial_t-Sx\partial_y+u_j\partial_j\), the full fluctuation equations are
\begin{align}
 \mathcal L u_x-2\Omega u_y&=-\partial_x\pi+\nu\nabla^2u_x,\label{eq:ux}\\
 \mathcal L u_y+(2-q)\Omega u_x&=-\partial_y\pi+\nu\nabla^2u_y,\label{eq:uy}\\
 \mathcal L u_z&=-\partial_z\pi+\nu\nabla^2u_z,\qquad
 \partial_i u_i=0 .\label{eq:uz}
\end{align}
Define
\begin{align}
 R_{ij}&=\langle u_i u_j\rangle,\qquad k=\tfrac12R_{ii},\label{eq:defs1}\\
 \Pi_{ij}&=\langle\pi(\partial_i u_j+\partial_j u_i)\rangle,\qquad
 D_{ij}=2\nu\langle\partial_\ell u_i\,\partial_\ell u_j\rangle,\label{eq:defs2}\\
 \varepsilon&=\tfrac12D_{ii}
 =\nu\langle\partial_\ell u_i\,\partial_\ell u_i\rangle .\label{eq:eps}
\end{align}
Both \(R\) and \(D\) are positive semidefinite, and incompressibility gives \(\Pi_{ii}=0\). In these physical coordinates, positive \(R_{xy}\) represents outward angular-momentum transport and positive shear production. Here \(D\) is the molecular dissipation tensor; a dimensionality tensor appearing in a closure is a different quantity.

\subsection{Production, redistribution, and loss}

Multiplying the full nonlinear equations by velocity components and averaging gives
\begin{align}
 \dot R_{xx}&=4\Omega R_{xy}+\Pi_{xx}-D_{xx},\label{eq:rxx}\\
 \dot R_{yy}&=-2(2-q)\Omega R_{xy}+\Pi_{yy}-D_{yy},\label{eq:ryy}\\
 \dot R_{zz}&=\Pi_{zz}-D_{zz},\label{eq:rzz}\\
 \dot R_{xy}&=2\Omega R_{yy}-(2-q)\Omega R_{xx}+\Pi_{xy}-D_{xy}.\label{eq:rxy}
\end{align}
Nonlinear self-advection contributes averaged divergences and therefore no separate source to these volume-integrated moments. Its effects remain in the pressure response and in the evolving distribution of velocity gradients. Taking the trace yields the exact total-energy identity
\begin{equation}
 \boxed{\dot k=P-\varepsilon,\qquad P=SR_{xy}.}\label{eq:energy}
\end{equation}
This identity follows from the nonlinear equations. It is not a linear onset criterion.

The component equations explain why a favorable instantaneous stress is insufficient. For positive \(R_{xy}\), the radial component receives energy from the shear--rotation coupling, whereas the corresponding azimuthal contribution is negative for \(q<2\). Continuing azimuthal motion therefore needs replenishment through pressure redistribution. Coriolis acceleration is perpendicular to velocity and supplies no net work; describing it as a sink of total fluctuating energy would conceal this exchange between components.

Pressure redistribution also supplies no net energy because its trace vanishes. Its dynamical role is to maintain the component balance and correlations through which the stress can extract mean-flow energy. A closure can satisfy the exact trace budget while predicting that redistribution incorrectly. This is why we examine stress evolution and the separate signs of production and loss, rather than judge maintenance from an energy curve alone.

\section{Requirements for maintenance and the role of structure}\label{sec:maintenance-conditions}
\label{sec:rewrite-requirements}

\subsection{A maintained state must satisfy the component budgets together}

Let an overbar denote a statistical or long-time average in a bounded stationary state. The total-energy budget requires
\begin{equation}
 S\overline{R}_{xy}=\overline{\varepsilon}>0 .\label{eq:stationary}
\end{equation}
The strict positivity applies to a nonzero, spatially varying state at positive viscosity. Realizability bounds the stress by the available component energies:
\begin{equation}
 |R_{xy}|
 \leq\sqrt{R_{xx}R_{yy}}
 \leq\frac{R_{xx}+R_{yy}}{2}
 \leq k.\label{eq:realizability}
\end{equation}
The same bound applies to the positive-semidefinite averaged stress. Consequently
\begin{equation}
 0<\frac{\overline{\varepsilon}}{S\overline{k}}
 =\frac{\overline{R}_{xy}}{\overline{k}}\leq1,\qquad
 S\tau\geq1,\qquad \tau=\frac{\overline{k}}{\overline{\varepsilon}} .\label{eq:tau}
\end{equation}
These are necessary conditions. A long loss time gives the stress more time to extract energy, but does not create the velocity correlation required to do so.

The component budgets make the required redistribution more explicit. Write
\begin{equation}
 d_i=\frac{\overline{D}_{ii}}{2\overline{\varepsilon}},\qquad
 d_i\geq0,\qquad d_x+d_y+d_z=1 .\label{eq:orig16}
\end{equation}
Here \(d_i\) denotes a dissipation fraction, not a component of the closure dimensionality tensor introduced later. Stationarity in equations~\eqref{eq:rxx}--\eqref{eq:rzz} gives
\begin{equation}
 \frac{1}{\overline{\varepsilon}}
 \begin{pmatrix}
  \overline{\Pi}_{xx}\\ \overline{\Pi}_{yy}\\ \overline{\Pi}_{zz}
 \end{pmatrix}
 =
 \begin{pmatrix}
  2d_x-4/q\\
  2d_y+2(2-q)/q\\
  2d_z
 \end{pmatrix}.\label{eq:requiredpi}
\end{equation}
For Keplerian shear the first two entries are \(2d_x-8/3\) and \(2d_y+2/3\). Whatever the dissipation anisotropy,
\begin{equation}
 -\frac83\leq\frac{\overline{\Pi}_{xx}}{\overline{\varepsilon}}
 \leq-\frac23,\qquad
 \frac23\leq\frac{\overline{\Pi}_{yy}}{\overline{\varepsilon}}
 \leq\frac83 .\label{eq:pibounds}
\end{equation}
Pressure must remove energy from the radial component and replenish the azimuthal component. It must also replenish vertical motion if that component dissipates. Isotropic dissipation supplies a useful example,
\begin{equation}
 (\overline{\Pi}_{xx},\overline{\Pi}_{yy},\overline{\Pi}_{zz})
 =\overline{\varepsilon}\,(-2,4/3,2/3),\label{eq:isodiss}
\end{equation}
but is not needed for the sign restrictions. The cross stress imposes a further condition,
\begin{equation}
 \overline{\Pi}_{xy}-\overline{D}_{xy}
 =(2-q)\Omega\overline{R}_{xx}-2\Omega\overline{R}_{yy}.\label{eq:picy}
\end{equation}
One maintained state must satisfy all these requirements simultaneously. An energy history alone cannot establish that a model has the necessary component dynamics.

\subsection{What epicyclic restoration does and does not prove}\label{sec:epicyclic-construction}

For \(0<q<2\), the epicyclic frequency satisfies
\(\kappa^2=2(2-q)\Omega^2>0\). The positive weighted energy
\begin{equation}
 E_{\rm epi}=\frac12\left(R_{xx}+\frac{2}{2-q}R_{yy}+R_{zz}\right)\label{eq:epienergy}
\end{equation}
removes the shear--rotation exchange from its derivative:
\begin{equation}
 \dot E_{\rm epi}
 =\frac{q}{2(2-q)}\Pi_{yy}
 -\left(\frac12D_{xx}+\frac{1}{2-q}D_{yy}+\frac12D_{zz}\right).\label{eq:epibudget}
\end{equation}
For axisymmetric disturbances, \(\partial_y=0\) and hence \(\Pi_{yy}=0\). The weighted energy then cannot increase, at any disturbance amplitude. At positive viscosity, the Poincar\'e inequality gives decay to zero in a finite periodic domain with zero-mean disturbances. The zero-mean restriction excludes spatially uniform epicyclic motions, which have no viscous loss.

Keplerian rotation gives \(E_{\rm epi}=(R_{xx}+4R_{yy}+R_{zz})/2\). Its remaining pressure term has coefficient \(3/2\). Thus a maintained, dissipative local state requires nonaxisymmetric pressure-mediated transfer. Equation~\eqref{eq:epibudget} does not control the sign of that term for arbitrary nonaxisymmetric fields, so the same weighted energy does not yield a general fluid decay theorem.

There is a useful connection to the global axisymmetric result of \citet{Lee2025}. For Taylor--Couette flow \(U_\theta=Ar+B/r\), with \(A,B>0\), no-slip cylinders, axial periodicity, and positive viscosity, let \(\delta u_{\theta,0}\) denote the initial azimuthal velocity perturbation. The result permits unrestricted radial and axial disturbances while requiring the initial total circulation to satisfy \(r(U_\theta+\delta u_{\theta,0})>B\). The quadratic expansion of its energy--Casimir functional gives the azimuthal weight \(1+B/(Ar^2)=4\Omega^2/\kappa^2\), recovering the local Keplerian factor four. This links the local epicyclic weight to a nonlinear global construction while retaining the axisymmetric restriction.

\subsection{Why component energies do not determine the response}

The pressure term explains why adding structural information can matter. Taking the divergence of the exact fluctuation equations gives
\begin{equation}
 \nabla^2\pi
 =2\Omega\partial_xu_y+2(q-1)\Omega\partial_yu_x
 -\partial_i u_j\,\partial_j u_i .\label{eq:orig111}
\end{equation}
Solving this equation involves the spatial arrangement of the velocity field. That information is absent from an instantaneous velocity covariance.

Let \(\mathcal U\) be a velocity amplitude, \(K>0\) a scalar wavenumber, and \(\phi\) a phase uniformly distributed on \([0,2\pi)\). Consider two homogeneous, phase-averaged fields,
\begin{equation}
 \boldsymbol u^{(A)}=\mathcal U\cos(Kx+\phi)\,\boldsymbol e_y,
 \qquad
 \boldsymbol u^{(B)}=\mathcal U\cos(Kz+\phi)\,\boldsymbol e_y,\label{eq:orig112}
\end{equation}
Both are incompressible, their nonlinear self-advection vanishes, and they have identical initial statistics:
\begin{equation}
 R_{yy}=\frac{\mathcal U^2}{2},\quad R_{ij}=0\ \hbox{otherwise},
 \qquad k=\frac{\mathcal U^2}{4},\qquad
 \varepsilon=\frac{\nu K^2\mathcal U^2}{2}.\label{eq:orig113}
\end{equation}
Their complete initial dissipation tensors also agree,
\(D_{ij}=2\nu K^2R_{ij}\), as do their scalar wavenumbers and total enstrophies.

The fields nevertheless have different pressure responses. In field \(A\), pressure balances the radial Coriolis acceleration and supplies
\(\Pi^{(A)}_{xy}=-2\Omega R_{yy}\). In field \(B\), the initial pressure and this redistribution term vanish. Equation~\eqref{eq:rxy} therefore yields
\begin{equation}
 \dot R^{(A)}_{xy}(0)=0,\qquad
 \dot R^{(B)}_{xy}(0)=2\Omega R_{yy}(0).\label{eq:orig115}
\end{equation}
A deterministic instantaneous model given only \(R_{ij}\), \(k\), \(\varepsilon\), a scalar length, and the common mean flow cannot reproduce both derivatives. The point concerns exact representation of arbitrary admissible fields; a simpler closure can still describe a restricted turbulent ensemble usefully.

The full finite-amplitude solutions make the distinction vivid. Field \(A\) remains pressure-balanced while viscosity damps it. Field \(B\) exchanges radial and azimuthal motion epicyclically; in the inviscid Keplerian case its ordinary energy reaches four times its initial value while \(E_{\rm epi}\) stays constant. This is reversible exchange with the mean flow, not evidence of a maintained turbulent cascade. The exact histories and a directional tensor that distinguishes the fields are retained in Appendix~\ref{app:equal-stress}.

Nonaxisymmetric shearing waves provide a complementary example. A leading wave can amplify strongly as its wavevector swings, then develop a negative stress and return energy to the mean flow. At finite viscosity it eventually decays. The exact example in Appendix~\ref{app:transient}, with the associated transient-growth literature, shows explicitly why a peak amplification and the long-time maintenance question require different diagnostics. A nonlinear closure must describe whether favorable structures are regenerated, and what that regeneration costs in energy.

\section{Closure comparisons and the definition of decay}
\label{sec:models}\label{sec:implementation}

\subsection{The role of each model}

The exact budgets specify where energy enters and leaves; a closure specifies how stress, structure, and loss evolve between those exchanges. The principal comparison is between the closures of Kassinos and Reynolds (1995) and Kassinos (2026). We use the interacting particle representation model (IPRM) of Kassinos and Reynolds (1998) to connect the later model to the 2006 rapid-distortion theory (RDT) and direct numerical simulation (DNS) benchmark. The homogeneous closure of Garaud and Ogilvie (2005) supplies an analytically tractable test of what is required to prove global decay. Table~\ref{tab:model-roles} summarizes their roles and the information they retain.

\begin{center}
\begingroup
\captionof{table}{Roles of the closures in this study. All use their stated source coefficients; the comparisons do not fit a desired Keplerian outcome.}
\label{tab:model-roles}
\small
\begin{tabular}{>{\raggedright\arraybackslash}p{0.18\textwidth}>{\raggedright\arraybackslash}p{0.35\textwidth}>{\raggedright\arraybackslash}p{0.36\textwidth}}
\hline
Closure & Information retained & Role here\\
\hline
Kassinos and Reynolds (1995) & Energy, dissipation, an eddy-axis tensor, and jetal/vortical scalars & Primary Keplerian reconstruction and slow-direction sensitivity\\
Kassinos (2026) & Directional covariances, radial bands, and global/band scale frequencies & Primary updated closure and analytical branch comparison\\
Kassinos and Reynolds (1998) & Directional covariances and an evolved dissipation & Secondary particle-model and 2006-benchmark comparison\\
Garaud and Ogilvie (2005) & Reynolds stress with a prescribed length & Global nonlinear decay argument and its limits of transfer\\
\hline
\end{tabular}
\endgroup
\end{center}

Each model retains its own source equations and coefficients. We distinguish verification of those equations, agreement with historical model curves, and agreement with independent LES or DNS. Passing an algebraic or numerical implementation check does not establish the other two. In particular, the specified Kassinos and Reynolds (1995) reconstruction retains its disclosed historical discrepancies. The present comparison does not fit parameters to erase them or assume that a revised Keplerian outcome would justify another closure modification.

\subsection{The Kassinos and Reynolds (1995) structural closure and the isolated sensitivity}

The eddy-axis model of \citet{Kassinos1995} evolves \(k\), \(\varepsilon\), a normalized tensor \(A\) with \(\operatorname{tr}A=1\), and two structural scalars. The tensor is the energy-weighted second moment of unit eddy-axis directions; \(A_{ij}\), also written \(a_{ij}\) in the source comparisons, are its components. The jetal fraction \(\varphi\) measures energy in motion along the axes, \(1-\varphi\) measures vortical motion normal to them, and \(\gamma\) describes jet--vortex correlation. These variables determine the stress and evolve under mean deformation, randomization, and nonlinear relaxation.

For the model comparison, use \((x_1,x_2,x_3)=(y,-x,z)\), so that \(U_1=Sx_2\), and write \(s=St\). For the planar physical states, away from absolute-vorticity cancellation, \(b=\gamma\operatorname{sign}(\chi-1)\). The normalized stress is
\begin{equation}
 r=\frac{R}{2k}
 =\frac{1-\varphi}{2}(I-A)+\varphi A+\frac b2(LA-AL),
 \qquad
 L=
 \begin{pmatrix}
 0&-1&0\\1&0&0\\0&0&0
 \end{pmatrix}.\label{eq:orig24}
\end{equation}
In this rotated coordinate system, \(P=-SR_{12}\), so positive production corresponds to negative \(R_{12}\). This is the same physical budget as equation~\eqref{eq:energy}. The matrix \(L\) in equation~\eqref{eq:orig24} is a rotation generator; it is unrelated to the fixed length used in the Garaud and Ogilvie (2005) closure.

The sensitivity changes only the direction in the slow eddy-axis reorientation term:
\begin{equation}
 \left.\frac{dA}{ds}\right|_{\rm reor}
 =C_e e h[L,A],\qquad
 e=\frac{\varepsilon}{Sk},\qquad C_e=-0.35 .\label{eq:orig25}
\end{equation}
The absolute-vorticity baseline uses \(h=\operatorname{sign}(2\Omega-S)\). The strain-axis-relative treatment uses the sign of fluid vorticity measured relative to the principal strain axes. Those axes are fixed in the calculation frame, giving \(h=\operatorname{sign}(-S)=-1\). Thus the two Keplerian treatments have \(h=+1\) and \(h=-1\), respectively.

Their rapid terms, scalar relaxation, scale equations, coefficients, and initial conditions are identical. The absolute angular velocity in the rapid and rotation-dependent dissipation terms remains \((2\Omega-S)/2\). The baseline and this sensitivity both use the rapid coefficient \(C_5=3\), inherited from \citet{Kassinos1994}. Appendix~\ref{sec:c5-review} varies that coefficient separately. The sensitivity isolates a slow organizing direction and does not change Coriolis dynamics. The observer-independent interpretation, the declared extension at cancellation, the fourth-moment sign, and the inherited coefficient and normalization choices are preserved in Appendices~\ref{sec:kr1995-method} and~\ref{app:1995-reconstruction}. Those details define the reconstruction; its results are not presented as a reproduction of every historical curve.

\subsection{Why the particle closure was extended}

The interacting particle representation model (IPRM) of \citet{Kassinos1998} retains a population of directional states. Each ray carries a unit orientation \(n\) and a conditional velocity covariance \(C\). With fixed quadrature weights \(w_p\), averaging over rays gives \(R=\langle C\rangle=\sum_p w_p C_p\). The normalized dimensionality is \(d=\langle(\operatorname{tr}C)nn^{\mathsf T}\rangle/(2k)\), and the circulicity tensor is \(f=I-r-d\). These definitions give \(r+d+f=I\). These distinguish geometric arrangements that a Reynolds stress alone cannot identify (Kassinos \& Reynolds, 1998; Kassinos et al., 2001).

The Kassinos and Reynolds (1998) closure already includes nonlinear interactions. Effective gradients change the directional states while preserving the form of the rapid equations; rotational randomization redistributes each ray's conditional covariance without changing its trace. A timescale matched to the modeled dissipation makes the effective-gradient terms supply the assigned energy loss. That implementation obtains the loss rate from a rotation-modified \(\varepsilon\) equation. The shared directional equations and their coefficients are given in Appendix~\ref{sec:particle-structure}, and the Kassinos and Reynolds (1998) scale equation and initialization in Appendix~\ref{app:particle-details}. Removing its nonlinear terms recovers the rapid operator of \citet{Jimenez2006}, which checks the rotation convention without calibration.

The large-scale-enstrophy proposal of \citet{Reynolds2002} addressed the second scale variable. It used the enstrophy of the energy-containing motions alongside their energy and evolved it with the structure tensors. Its high-Reynolds-number coefficients were constrained by asymptotic decay in stationary and rotating frames, with homogeneous shear as another test and with the two- and three-dimensional limits represented. The physical motivation is to evolve a scale associated with the same motions whose geometry the model retains.

\citet{Kassinos2026} calls his extension the Ray--Column (RC) interacting particle representation model. A ray specifies a wavevector direction, and its columns divide radial wavenumber into bands. These current-wavenumber bands preserve scale-dependent structure before the nonlinear response is evaluated, and permit comparison with filtered LES observables. This is a change in retained information, not a prescription for a conservative inertial-range cascade. Each spectral wave packet retains the direction \(n\), the conditional velocity covariance \(C\), and the radial wavenumber \(K\); its fixed quadrature measure contains its initial spectral energy.

The revised global loss map is driven by an evolving large-scale-enstrophy (LSE) frequency \(\omega_L\). Tildes below subtract \(I/3\). The coefficient \(B_\Psi\) sets the strength of the complementarity correction; \(C_T^*\) and \(C_P^*\) set the scale-frequency loss law. Define
\begin{equation}
 X=[3f:d]_+,\qquad
 \varphi_{\rm RC}=[9\operatorname{tr}(rdf)]_+ ,\label{eq:orig37}
\end{equation}
where \([a]_+=\max(a,0)\). The RC structure factor \(\varphi_{\rm RC}\) is distinct from the Kassinos and Reynolds (1995) jetal fraction. A complementarity correction uses
\begin{equation}
 \Psi=\frac34\left(\|\widetilde f\|_F\|\widetilde d\|_F
                 -\widetilde f:\widetilde d\right),\qquad
 X_{\rm eff}=\frac{(1+B_\Psi\Psi)X}{1+B_\Psi\Psi X}.\label{eq:orig38}
\end{equation}
With \(\mathsf S\) the imposed strain tensor,
\begin{equation}
 \dot\omega_L=(f:\mathsf S)\omega_L
 -[C_T^*-C_P^*\varphi_{\rm RC}]_+\omega_L^2,\qquad
 \varepsilon=X_{\rm eff}k\omega_L .\label{eq:orig39}
\end{equation}

The correction addresses a specific loss-model failure: in strain, the raw factor \(3f:d\) could collapse while the LSE variable continued to evolve, artificially weakening the energy loss. The invariant \(\Psi\) detects complementary anisotropies, and the corrected map preserves the isotropic and ideal two-dimensional/two-component limits. Irrotational-strain comparisons motivated the correction and selected \(B_\Psi=30\); that value was then retained in shear and rotation tests. Elliptic cases supplied qualitative instability checks, and Bardina comparisons tested filtered observables. These motivations precede the Keplerian application.

Let \(\beta\) label a current-wavenumber band, \(k_\beta\) its energy, and \(\omega_{L,\beta}\) its scale frequency. A band subscript on a structural factor means evaluation from that band's normalized tensors; the dummy index \(\gamma\) in a band sum is unrelated to the Kassinos and Reynolds (1995) correlation scalar. Band-local equations of the same form determine raw losses and their shares of the global loss:
\begin{equation}
 \widetilde\varepsilon_\beta
 =X_{{\rm eff},\beta}k_\beta\omega_{L,\beta},\qquad
 \varepsilon_\beta^*
 =\varepsilon\,
 \frac{\widetilde\varepsilon_\beta}
 {\sum_\gamma\widetilde\varepsilon_\gamma}.\label{eq:orig40}
\end{equation}
At zero total loss the continuous extension gives zero in every band. A positive total loss with vanishing sum of raw band losses is a distinct singularity with path-dependent shares. Appendix~\ref{sec:rc-allocation-domain} gives an explicit example and the implemented convention. On the regular domain the assigned losses sum to \(\varepsilon\); the sum of raw band losses does not replace the global scale law. Effective-gradient timescales realize these assigned losses, while packet migration changes band populations without a separate global-energy source. The effective-gradient coefficients \(C_n\) and \(C_v\) multiply the structural corrections to orientation and velocity dynamics, respectively. The implementation uses the published \(C_T^*=3/2\), \(C_P^*=4/5\), \(C_v=1\), \(C_n/C_v=2.2\), and randomization coefficient \(8.5\). Complete packet equations and projection details are in Appendices~\ref{sec:particle-structure}, \ref{sec:rciprm} and~\ref{app:rc-initialization}.

These modifications affect three linked questions: what structure is retained, how it controls loss, and how redistribution and loss change the productive stress. They can therefore alter a late-time balance as well as a transient peak. The implemented particle models have no explicit molecular viscosity and no conservative interband flux. They model nonlinear structural maintenance; they do not resolve transport through a viscous spectral tail.

\subsection{Why compare with the Garaud and Ogilvie (2005) closure?}

The homogeneous Garaud and Ogilvie (2005) closure evolves Reynolds stress with nonlinear loss and isotropizing redistribution at a prescribed length \(L>0\). Let \(C_1\) denote its dimensionless turbulent-loss coefficient; the numerical coefficient set is given in Section~\ref{sec:lyapunov}. At zero explicit molecular viscosity its modeled energy loss is proportional to \(k^{3/2}/L\), specifically \(\varepsilon_{\rm GO}=\sqrt{2}\,C_1k^{3/2}/L\). The prescribed length supplies a relation between energy and damping that the evolving-scale models need not retain. This distinction becomes decisive in the global decay proof.

A separate rotating-shear check illustrates why the proof and empirical accuracy must be assessed independently. The homogeneous Garaud and Ogilvie (2005) equations preserve the full stress evolution under \(\chi\mapsto1-\chi\) and exchange of \(x,y\), which interchanges \(R_{xx},R_{yy}\) and \(R_{xz},R_{yz}\). Isotropic initial states consequently have equal energy histories at pure shear (\(\chi=0\)) and absolute-vorticity cancellation (\(\chi=1\)), whereas Bardina's LES shows faster growth in pure shear. Changing a common coefficient set cannot remove that symmetry. The closure explicitly omits rapid pressure--strain modeling \citep[Section 3.3]{Garaud2005}; the structural models retain additional information for this response. Their accuracy still requires its own comparisons. The symmetry check is documented in Appendices~\ref{sec:closure_motivation} and~\ref{app:1995-reconstruction}.

\subsection{Matched initial conditions and their scope}

The primary comparison fixes
\begin{equation}
 \chi=\frac{2\Omega}{S}=\frac43,\qquad
 \Theta=\frac{Sk_0}{\varepsilon_0}=2.36 .\label{eq:orig47}
\end{equation}
Subscript \(0\) denotes the initial value at \(t=0\). Both models begin isotropically, with no preliminary decay. The Kassinos and Reynolds (1995) state has \(A=I/3\), \(\varphi=\gamma=0\). The Kassinos (2026) state has \(r=d=f=I/3\); using \(R_0=I\), \(k_0=3/2\), and \(S=1\) gives \(\varepsilon_0=k_0/2.36\) and \(\omega_{L,0}=1/2.36\). These choices match the mean flow, initial stress, and loss timescale. They do not identify every degree of freedom of the two initial states.

The accepted manuscript of Kassinos (2026) specifies four current-wavenumber bands without their numerical boundaries or a complete initial spectrum. For this application let \(E_0(K)\) be the initial energy spectrum per unit scalar wavenumber, \(K_p>0\) its wavenumber scale, and \(\mathcal N\) the constant fixed by the energy integral. We declare
\begin{equation}
 E_0(K)=\mathcal N K^4\exp[-2(K/K_p)^2],\qquad
 \int_0^\infty E_0(K)\,dK=k_0 ,\label{eq:orig42}
\end{equation}
with band edges \(K/K_p=(0,0.5,1,2,\infty)\). The absolute \(K_p\) sets the spectral coordinate's unit in this high-Reynolds-number implementation. It introduces no molecular dissipation scale. Let \(I_\beta\) be the wavenumber interval of band \(\beta\), and \(Z_\beta\) its energy-weighted second wavenumber moment. The initial band frequencies use the published projection,
\begin{equation}
 Z_\beta(0)=\int_{I_\beta}K^2E_0(K)\,dK,\qquad
 \omega_{L,\beta}(0)
 =\frac{\varepsilon_0}{k_\beta(0)}
  \frac{Z_\beta(0)}{\sum_\gamma Z_\gamma(0)} .\label{eq:orig43}
\end{equation}
The comparison therefore samples one declared isotropic section of state space, not all anisotropic structures or spectra.

\citet{Kassinos1995} state \(\Theta=2.36\) for their Figure 1 but do not separately document the initialization of their bifurcation diagram or Figure 3. Adopting it here does not resolve that historical ambiguity. The secondary comparison of the closures of Kassinos and Reynolds (1998) and Kassinos (2026) uses \(\Theta=22.8\), matching the printed initial stresses and loss timescale of the 2006 benchmark; its unavailable Fourier realization is not reconstructed. The Bardina preparation protocol is also separate from the primary Keplerian initialization. Full declarations are retained in Appendices~\ref{sec:late-method} and~\ref{app:rc-initialization}.

\subsection{Decay, late decline, and numerical verification}
\label{sec:criterion}

The fate of the existing field is measured using physical energy. With \(s=St\), write
\begin{equation}
 p(s)=\frac{P}{Sk},\qquad e(s)=\frac{\varepsilon}{Sk},
 \qquad \frac{d\log k}{ds}=p-e .\label{eq:orig48}
\end{equation}
This form retains both the magnitude and sign of shear work. Decline can result from loss exceeding positive production, from negative production, or from both. Suppressed dissipation alone neither proves nor prevents continued energy decline.

With root-mean-square (rms) speed \(u_{\rm rms}=\langle|\boldsymbol u|^2\rangle^{1/2}=\sqrt{2k}\), the primary operational criterion is
\begin{equation}
 \frac{k(s)}{k_0}\leq\delta_k,\qquad
 \delta_k=10^{-4},\qquad
 \frac{u_{\rm rms}(s)}{u_{{\rm rms},0}}\leq10^{-2}.\label{eq:orig49}
\end{equation}
It corresponds to one percent of the initial rms velocity. The reported decay time is the first crossing after which the recorded trajectory remains below the cutoff through its final observation horizon, with at least 20 further shear times below it. A later recrossing resets the candidate time. Crossings are interpolated in \(\log(k/k_0)\), and each result carries its horizon, \(\Theta\), and resolution.

A trajectory above the cutoff is reported as \emph{not reached by the final horizon}; that status does not identify a maintained state. We stopped our two primary trajectories for the Kassinos (2026) closure at verified states above the cutoff, while the complete Kassinos and Reynolds (1995) baseline and sensitivity histories extend through \(St=300\) and \(600\). The cutoff is a reproducible finite-amplitude definition, not a theorem that \(k\to0\), and it is our reporting convention rather than one specified by Kassinos and Reynolds (1995).

For histories still above the cutoff, let \(T>0\) be a starting time in shear units, so the arguments of \(k(T)\) and \(k(2T)\) are dimensionless times. Use late intervals whose endpoints differ by a factor of two:
\begin{equation}
 \Delta(T)=\log\frac{k(2T)}{k(T)},\qquad
 m(T)=-\frac{\Delta(T)}{\log2},\qquad
 E(T)=\int_T^{2T}e(s)\,ds .\label{eq:orig50}
\end{equation}
If \(k\propto s^{-m}\), then \(m(T)\) approaches a positive constant while the instantaneous logarithmic decay rate approaches zero. A nearly vanishing exponential rate is therefore compatible with continued decay. Likewise, energy above its initial value can be declining at every late time after an earlier amplification.

We call a late trend increasing or declining when two consecutive intervals agree in sign and have \(|\Delta|>0.02\). This diagnostic is distinct from crossing the amplitude cutoff. Horizon extension and angular refinement test it, and disagreement overrides the nominal tie band. Production, modeled loss, the accumulated loss clock \(E\), and structural evolution provide the physical interpretation. In particular, an energy-bearing state whose modeled loss vanishes needs a different interpretation from a maintained turbulent cascade.

The Kassinos and Reynolds (1995) equations are integrated in logarithmic energy and loss variables. Long particle trajectories use exact amplitude symmetry: after each complete Runge--Kutta step, a common covariance rescaling restores a fixed stored amplitude, while its removed factor is accumulated in \(\log(k/k_0)\). The physical energy is reconstructed from that factor. This procedure adds no energy floor or source and is checked against unnormalized evolution.

The primary Kassinos (2026) quadratures use 2,816 and 6,336 angular rays with 17 radial packets per ray. A small energy-budget residual verifies time integration but cannot exclude angular recurrences or concentration into insufficiently resolved directions. We therefore compare remaining energy, cutoff status, and late trend separately. The complete acceptance checks, positivity and solenoidality checks, rapid-limit comparisons, tolerance studies, and band sensitivity are preserved in Appendices~\ref{app:numerical-details} and~\ref{app:1995-reconstruction}. The rapid-distortion reduction and spectrum-independent viscous bound remain in Appendices~\ref{app:model-details} and~\ref{app:secondary-records}.

\paragraph{Numerical precision.} Prescribed coefficients, initial conditions, grid counts, time steps and sampled shear ratios identify the calculations; their printed digits are not observational error bars. Derived algebraic values are marked as approximations unless exact fractions or terminating decimals are given. Curve readings and comparisons with published plots are reported at limited precision and retain the stated graphical uncertainty. More digits in a discrete trajectory diagnostic or an algebraic solution identify that calculation, not angular convergence or physical accuracy. Residuals and refinement tests use unrounded saved values; separately rounded budget entries need not add exactly.

This division of evidence carries into the results. The trajectories determine the attained decay classification and late trend; analytical families explain particular balances and endpoints; a global estimate must additionally control every allowed trajectory. Agreement between these tools is useful reassurance where their domains overlap. Where a scale variable can vanish independently of energy, the missing implication must remain explicit.
\section{Primary Keplerian trajectories: decay, temporary recovery and late decline}\label{sec:late-results}
\label{sec:primary}
The primary comparison holds the mean flow and initial loss timescale fixed at $\chi=4/3$ and $\Theta=2.36$. It asks whether an initially supplied turbulent field continues to obtain enough energy from the shear while all modeled nonlinear interactions remain active. The two Kassinos and Reynolds (1995) treatments differ only in their slow organizing direction. The Kassinos (2026) calculation starts afresh with the same initially isotropic second moments and loss timescale, together with its declared spectrum. Matching these quantities gives a controlled comparison of the maintenance question; it does not make the retained structural states identical.

The three outcomes are easiest to understand through their budgets. The Kassinos and Reynolds (1995) baseline declines through the cutoff. The alternative slow direction prolongs positive production, allowing a temporary recovery before the same cutoff is reached. Shear work accounts for most of the instantaneous decline at both Kassinos and Reynolds (1995) cutoff crossings and in the much longer observed Kassinos (2026) tails. Table~\ref{tab:orig1} separates those physical trends from the operational cutoff status.

\subsection{The Kassinos and Reynolds (1995) baseline and the meaning of qualitative reproduction}
The nonlinear eddy-axis model of \citet[Fig.~2, p.~142]{Kassinos1995} predicts qualitative Keplerian decay of energy and dissipation. Its published diagram plots limiting normalized dissipation, $(\varepsilon/Sk)_\infty$, against $\chi=2\Omega/S$. A positive branch in that diagram represents growing energy with stationary normalized structure. It is not a finite equilibrium turbulence amplitude.

For the specified reconstruction, including the corrected negative fourth-moment coefficient and the rapid equations of \citet{Kassinos1994}, the initially isotropic Keplerian trajectory crosses $k/k_0=10^{-4}$ at $St=152.77$. It remains below the cutoff through $St=300$, where $k/k_0=2.69\times10^{-8}$. The adjacent thresholds $10^{-3}$ and $10^{-5}$ are crossed at $St=112.09$ and $192.40$. These observations reproduce the qualitative decay classification under the stated reporting convention. The baseline is still reorienting at \(St=300\). Appendix~\ref{app:1995-reconstruction} also gives its sensitivity to the inherited \(C_5\). The reported crossings do not resolve the quantitative discrepancies from the published model curves or stress table. The source interpretations, alternative documented initializations and remaining discrepancies are retained in Appendix~\ref{app:1995-reconstruction}.

\subsection{Why changing slow reorientation delays decay}\label{sec:kr1995-sensitivity}
The strain-axis-relative treatment reaches the same cutoff, but its temporary recovery reveals the importance of the nonlinear structural response. The energy first falls to $k/k_0\simeq0.587$ near $St=12.1$, then rises to about $0.765$ near $St=75.2$. This is approximately a 30\% recovery from the local minimum, while remaining below the initial energy. Figure~\ref{fig:orig1} shows the recovery and the eventual depletion on separate scales.

The cause is prolonged positive shear production. In the comparison coordinates, negative $r_{12}$ extracts energy from the mean shear. The altered organizing direction retains that correlation for longer, with production exceeding dissipation during approximately $12.1\lesssim St\lesssim75.2$. Production subsequently falls below dissipation and the recovery ends. It becomes negative near $St=147$, compared with about $18.8$ in the baseline, so the later decline also returns energy to the mean flow. At common saved times after the start, the sensitivity's dissipation is higher than the baseline's. The recovery therefore reflects the changed production history.

The sensitivity crosses $k/k_0=10^{-4}$ at $St=379.55$, remains below it through the confirmation interval ending at $399.55$, and stays below it through $St=600$, where $k/k_0=3.50\times10^{-10}$. At the common time $St=300$, however, it still retains $4.90\times10^{-3}k_0$, compared with $2.69\times10^{-8}k_0$ in the baseline. Agreement in the decay classification coexists with a substantial difference in transient behavior and depletion time. The reconstruction's algebraic fourth moment gives negative values for some squared angular observables on parts of both histories, even though the sampled stresses remain positive definite. A fourth-moment projection at fixed second moment delays the two cutoffs to \(St=156.12\) and \(379.56\), respectively, and preserves both depletion classifications. Relative-case regrowth persists. In the absolute case, the stress normalized to unit trace differs appreciably late in the tail (Appendix~\ref{sec:fourth-moment-check}). Negative shear work accounts for most of the instantaneous decline at both source cutoffs, where dissipation contributes \(1.36\%\) and \(0.20\%\), respectively.

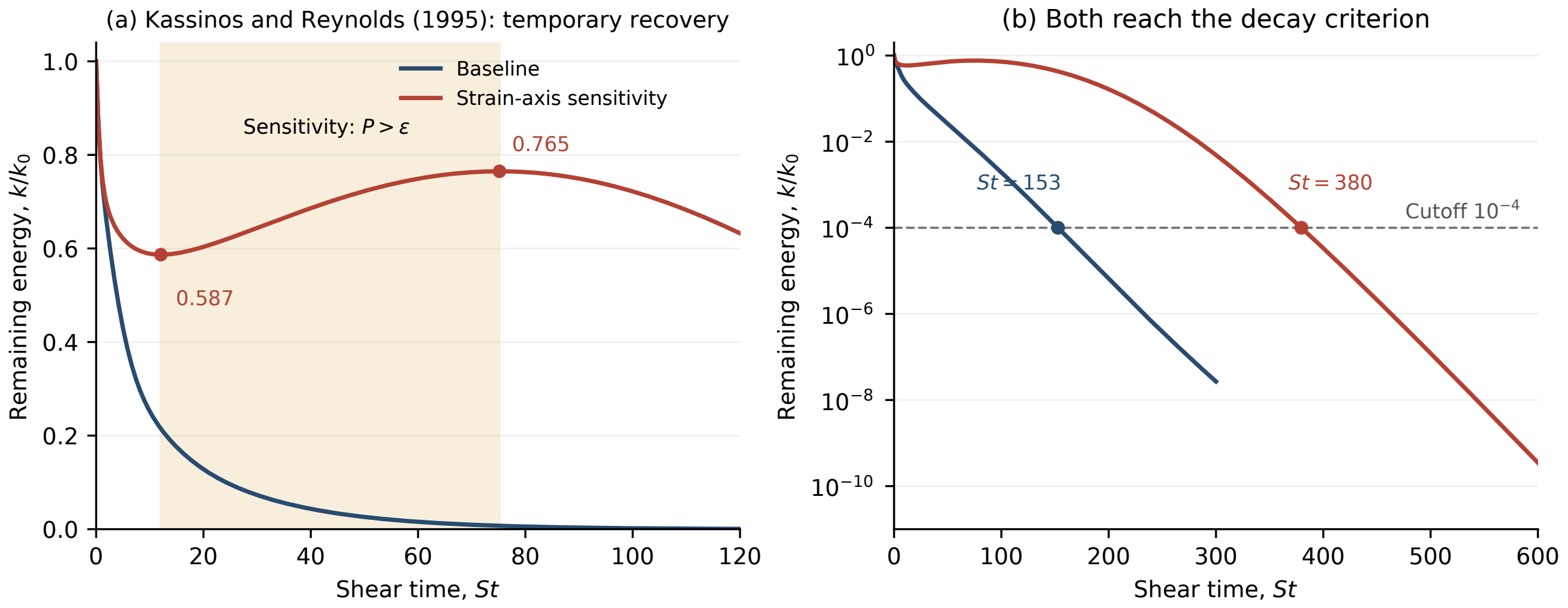
\comparisonfigure{1}{The Kassinos and Reynolds (1995) Keplerian sensitivity at fixed $\chi=4/3$, $\Theta=2.36$ and coefficients. The linear-scale panel identifies temporary recovery and the interval of production exceeding loss. The logarithmic panel shows both treatments crossing the declared cutoff, at approximately $St=153$ and $380$, and remaining below it through their saved endpoints. The curves are the original saved-history plots, with no extrapolation.}

For this initial state, both slow-reorientation conventions meet the depletion criterion with either the source fourth moment or its specified projection. The independent tensor checks, observer-consistency analysis, tolerance refinement and detailed recovery budget are retained in Appendix~\ref{app:1995-reconstruction}. The sensitivity is an additional modeling assumption; the calculation does not identify it as the historical prescription or establish that it is physically preferable.

\subsection{The matched trajectories of the Kassinos (2026) closure}
\label{sec:primary2026}

By \(St=400\), the 2,816-ray and 6,336-ray populations retain \(0.001398\) and \(0.001822\) of their initial energy. In units of \(k_0\), cumulative modeled dissipation is \(1.1041\) and \(1.1023\), and net shear work is \(+0.1036\) and \(+0.1022\), respectively. These are trapezoidal sums over the saved samples and close the budget to within \(0.002\,k_0\); Appendix~\ref{app:late-state-review} gives the physical energy budget.
The closure of Kassinos (2026) retains the full nonlinear evolution and continues to lose energy over its final observation windows. At both saved endpoints, production is negative and its magnitude exceeds the modeled terminal loss. The fluctuations return energy to the mean shear, as they do at the Kassinos and Reynolds (1995) cutoff crossings.

The 2,816-ray calculation reaches $St=1{,}518{,}720$ with $k/k_0=8.27\times10^{-4}$, corresponding to 2.88\% of the initial rms speed. The 6,336-ray calculation reaches $St=669{,}600$ with $k/k_0=1.16\times10^{-3}$, or 3.40\% of the initial rms speed. Both runs were stopped above the common cutoff. These endpoints are measurements at the attained times, not estimates of a residual energy or a zero-energy limit.

The continuing trend is visible in consecutive factor-of-two windows. For 2,816 rays, $\Delta(T)$ is $-0.0293$ and $-0.0276$ at $T=379{,}680$ and $759{,}360$. For 6,336 rays it is $-0.0297$ and $-0.0279$ at $T=167{,}400$ and $334{,}800$. All four changes exceed the declared trend tolerance in magnitude. At the common time $St=669{,}600$, the two energies are $8.55\times10^{-4}k_0$ and $1.16\times10^{-3}k_0$; quantitative angular convergence is therefore unresolved, even though both histories show the same sign of late change.

At the final saved states, the normalized losses are $2.20\times10^{-20}$ and $2.63\times10^{-19}$, whereas the normalized signed productions are $-2.55\times10^{-8}$ and $-5.85\times10^{-8}$. The budget thus identifies the late decline as overwhelmingly negative shear work. Small loss alone is insufficient to classify the remaining motion: its production and evolving structure must also be followed.

\begin{table}[htbp]
\centering
\small
\caption{Primary Keplerian comparison at $\chi=4/3$, $\Theta=2.36$ and initially isotropic second moments. Both Kassinos and Reynolds (1995) treatments satisfy $k/k_0\le10^{-4}$ with at least 20 shear times of confirmation. The Kassinos (2026) runs retain their declared spectral initialization and end above that cutoff. Rms speed is expressed as a percentage of its initial value.}
\label{tab:orig1}\label{tab:matched-kepler}
\begin{tabular}{@{}lrrrrl@{}}
\toprule
Treatment & Rays & Final $St$ & Rms left & Crossing $St$ & Status\\
\midrule
Kassinos and Reynolds (1995) baseline & --- & 300 & 0.0164\% & 152.77 & Confirmed\\
Kassinos and Reynolds (1995) sensitivity & --- & 600 & 0.00187\% & 379.55 & Confirmed\\
Kassinos (2026) & 2,816 & 1,518,720 & 2.88\% & --- & Not reached\\
Kassinos (2026) & 6,336 & 669,600 & 3.40\% & --- & Not reached\\
\bottomrule
\end{tabular}
\end{table}

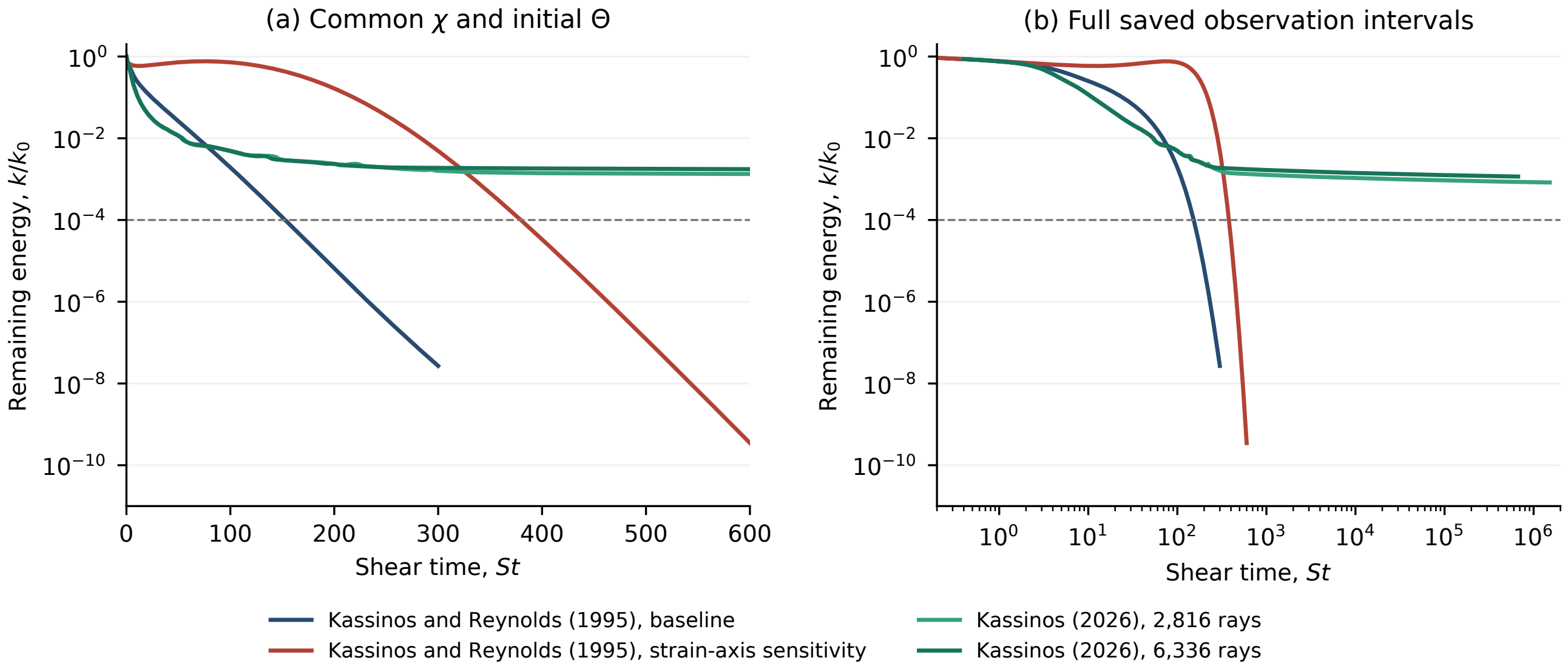
\comparisonfigure{2}{Primary Keplerian energy histories with common $\chi=4/3$ and initial $\Theta=2.36$. The left panel compares the first 600 shear times; the right panel shows the complete saved intervals. The dashed line is the declared energy cutoff, equivalent to 1\% of the initial rms speed. The Kassinos and Reynolds (1995) treatments reach it at different times. Both Kassinos (2026) trajectories remain above it at their verified endpoints. Matching mean flow and loss timescale does not make the structural or spectral states identical.}

Both final Kassinos (2026) states satisfy the numerical acceptance checks; maximum accumulated logarithmic budget residuals are $3.16\times10^{-6}$ and $2.72\times10^{-6}$. These checks verify the numerical evolution of the specified reduced equations. The cutoff status, continuing decline and remaining angular differences are separate observations, all retained in the comparison.

\section{Analytical families and the location of the shear transition}\label{sec:shear-transition-comparison}
\label{sec:branches}
A stationary normalized structure need not have constant physical energy. Its component ratios and orientation statistics can remain fixed while the overall amplitude grows or declines. Such solutions are useful because their balances can be derived exactly and compared with full numerical evolution, without assuming that they attract the initial populations used in the integrations.

Both structural closures admit growing families of this kind. We study the upper boundary in $\chi$ for positive shear and rotation, with $q=S/\Omega=2/\chi$. The specified Kassinos and Reynolds (1995) rank-one family has its endpoint and the Kassinos (2026) paired family has its locally derived endpoint at $\chi=1$, or $S/\Omega=2$, but they approach the endpoint differently. In the Kassinos (2026) closure the endpoint also lies inside the transition bracket obtained from full isotropic populations. The following calculation explains those results before considering their scope.

\subsection{The rank-one endpoint in the Kassinos and Reynolds (1995) closure: a finite-growth limit and a change of direction}
Let $\theta$ be the in-plane eddy-axis angle. On the attained rank-one eddy-axis family, write $A=\boldsymbol n\boldsymbol n^{\mathsf T}$ with $\boldsymbol n=(\cos\theta,\sin\theta,0)$, and define $s=St$, $e=\varepsilon/(Sk)$, $p=P/(Sk)$ and $g=(\log k)'=p-e$, with primes denoting $d/ds$. The subscript $-$ below denotes the limit as $\chi\to1^-$. The absolute-vorticity reconstruction gives the exact direction equation
\begin{equation}
\theta'=-\sin^2\theta-\lambda e\,\operatorname{sign}(\chi-1),
\qquad \lambda=-C_e=0.35.\label{eq:orig54}
\end{equation}
For $\chi<1$, stationarity requires $\sin^2\theta=\lambda e$. The scale balance is
\begin{equation}
(\log e)'=\frac12p-\frac56e-0.005|\chi-1|,
\qquad g=\frac23e+0.01|\chi-1|>0
\quad\hbox{at a positive-$e$ equilibrium}.\label{eq:orig55}
\end{equation}
A positive-loss equilibrium of normalized structure is consequently a growing-energy state.

In the limit $\chi\to1^-$, the stationary equations admit $\varphi=b=0$ and $p=\sin\theta\cos\theta$. Combining $p=5e/3$ with the direction balance yields
\begin{equation}
\tan\theta_- = \frac{3\lambda}{5},\qquad
e_- = \frac{\lambda}{(5/3)^2+\lambda^2}\simeq0.120678,\qquad
g_- = \frac23e_-\simeq0.0804521.\label{eq:orig56}
\end{equation}
Equation~\eqref{eq:orig54} then identifies why the branch ends. At $\chi=1$ the specified slow direction is set to zero, and this finite-angle limiting state ceases to be stationary. At $\chi>1$ the right-hand side is strictly negative for positive $e$, so there is no stationary direction on this family. Multiplying $\lambda$ by a positive factor changes the limiting dissipation and growth but cannot remove that sign obstruction. A separate zero-dissipation normalized branch has negative growth for $\chi>1$.

The limiting solution is connected to an actual local branch. With $(\log e)'$ as the scale residual, the $(\theta,e)$ Jacobian block has determinant $\lambda/2>0$ and the $(\varphi,b)$ block is triangular with strictly negative diagonal entries. The implicit-function theorem supplies the local continuation. Because the endpoint has a zero stress eigenvalue, that existence statement must also be checked against realizability. For $\mu=1-\chi>0$, the full stationary equations give $\varphi>0$ and
\begin{equation}
2\varphi(1-\varphi)-b^2=C_{\rm pos}\mu^2+O(\mu^3),
\qquad C_{\rm pos}\simeq0.213111>0.\label{eq:orig57}
\end{equation}
The Reynolds stress is therefore positive definite sufficiently close to the endpoint on its growing side, while the eddy-axis tensor remains rank one. Appendix~\ref{app:1995-local-realizability} retains the complete expansion, and numerical continuation connects the finite-amplitude comparison states to this local limit.

This endpoint belongs to the specified absolute-vorticity reconstruction. For the strain-axis-relative treatment the tested population grows over the late window at \(\chi=1.18\) and declines at \(1.20\). These sampled signs locate a different transition region. The endpoint reported by Kassinos and Reynolds (1995) at $\chi=1.02$, where the published normalized dissipation vanishes, remains unreproduced; Appendix~\ref{app:shear-transition} keeps that historical discrepancy separate from the comparison between the implemented models.

\subsection{The paired branch of the Kassinos (2026) closure: why its growth vanishes as a square root}
Consider the paired population with directions $\boldsymbol n_\pm=(0,1,\pm1)/\sqrt2$, common normalized covariance shape, and common frequency in each occupied band. One member has transverse covariance
$M=\left(\begin{smallmatrix}a&c\\c&b\end{smallmatrix}\right)$ with $b=1-a$; the other is its reflected counterpart. Appendix~\ref{app:shear-positive-control} gives the complete packet construction. Define
\begin{equation}
\Delta_M=ab-c^2,\qquad H=b^2+c^2=b-\Delta_M.\label{eq:orig58}
\end{equation}
At a stationary positive frequency the scale equation requires $c>0$, and positive-definite transverse covariance requires $0<a<1$ and $0<\Delta_M<ab$. Within this family the structural maps are
\begin{equation}
C_\omega=\frac32-\frac95\Delta_M,\quad
\Psi=\frac{\sqrt{(3a-2)^2+6c^2}-3a+2}{8},\quad
X=\frac{(1+30\Psi)(3a/2)}{1+45a\Psi}.\label{eq:orig59}
\end{equation}
Here $C_\omega$ is the scale-frequency decay coefficient restricted to this family, $X=X_{\rm eff}$ is its terminal-drain factor, and $\omega=\omega_L/S$ is the scale frequency in shear units. Thus this local $X$ denotes the corrected factor, rather than the raw $X$ of Eq.~\eqref{eq:orig37}. Stationarity of frequency gives $\omega=c/(\sqrt2 C_\omega)$. Eliminating $\chi$ from the two independent covariance equations reduces the shape balance to
\begin{equation}
F\equiv\Delta_M[4C_\omega H-X(b-2\Delta_M)]
-\frac{17}{4\sqrt2}aXc(1-4\Delta_M)=0.\label{eq:orig60}
\end{equation}
The rotation ratio and energy growth are then
\begin{equation}
\chi=b+\frac{X}{2C_\omega H}
\left[b\Delta_M+\frac{17}{4\sqrt2}ac(b-a)\right],
\qquad g=(2C_\omega-X)\omega.\label{eq:orig61}
\end{equation}
These are exact equilibrium conditions within the paired family. Substitution makes one diagonal covariance derivative vanish, the off-diagonal derivative becomes $F/(2\sqrt2 C_\omega H)$, and the normalized trace derivative vanishes identically. The shape can therefore be stationary while physical energy and radial scales evolve.

The endpoint can be obtained directly from the balance. As $a\to0^+$, realizability gives $\Delta_M=O(a)$ and $c=O(a^{1/2})$. The maps imply $C_\omega\to3/2$, $H\to1$ and $X/a\to24$. In Eq.~\eqref{eq:orig60}, the coefficient of $\Delta_M$ tends to 6, while the remaining term is $O(a^2c)$. Hence $\Delta_M=O(a^{5/2})$, and the covariance identity gives $c^2=a(1-a)-\Delta_M\sim a$. The leading balance is
\begin{equation}
6\Delta_M\sim51\sqrt2\,a^{5/2}.\label{eq:orig62}
\end{equation}
This balance explains the appropriate change of variables. Setting $a=\xi^2$ and $\Delta_M=\xi^5z$ gives
$c=\xi\sqrt{1-\xi^2-\xi^3z}$ in the positive-$c$ sector and converts the half-integer powers into integer powers of $\xi$. Dividing out $\xi^5$ removes the common vanishing factor. The rescaled equation extends analytically to $\xi=0$, where
\begin{equation}
6z-51\sqrt2=0,\qquad
\frac{\partial(F/\xi^5)}{\partial z}=6.\label{eq:orig63}
\end{equation}
The nonzero derivative supplies a local branch $z(\xi)$ with $z(0)=17/\sqrt2$. No parameter or fitted exponent has been introduced; the scaling follows from the stationary equations.

Substitution yields
\begin{equation}
\Delta_M\sim\frac{17}{\sqrt2}a^{5/2},\qquad c^2\sim a,
\qquad\chi=1-a+17\sqrt2\,a^{5/2}+o(a^{5/2}),\label{eq:orig64}
\end{equation}
\begin{equation}
\omega\sim\frac{\sqrt2}{3}\sqrt{1-\chi},\qquad
g\sim\sqrt{2(1-\chi)}\quad(\chi\to1^-).\label{eq:orig65}
\end{equation}
Realizability survives along this branch. Continuity gives $z(\xi)>0$ near zero, and
\begin{equation}
\frac{\Delta_M}{ab}=\frac{\xi^3z(\xi)}{1-\xi^2}\longrightarrow0.\label{eq:orig66}
\end{equation}
Thus $0<\Delta_M<ab$ and $c>0$ for sufficiently small positive $\xi$. The frequency and growth approach zero continuously as square roots; their endpoint slope is not finite.

The exact equilibrium relations agree with all 29 saved positive-branch states to roundoff: the largest scalar residual is $8.1\times10^{-16}$ and the largest reconstructed-$\chi$ difference is $3.4\times10^{-16}$. Continuation connects the finite-amplitude states to the local branch rather than fitting its endpoint. On the $\chi>1$ side, $c=\omega=0$ instead gives the neutral family $a=(\chi-1)/(2\chi-1)$, $g=0$. This is a zero-frequency boundary family, not a negative-growth continuation of the positive-frequency branch. Its significance for a global decay statement is considered in Section~\ref{sec:lyapunov}.

\subsection{Comparison with full populations and the Keplerian application}
The full Kassinos (2026) calculations impose no paired-direction restriction. They begin from isotropic populations at $\Theta=2.36$, retain the declared spectrum and all four bands, and evolve every nonlinear term. Mean physical energy over $2000\le St\le3000$ is compared with the mean over $3000\le St\le4000$. Each of the 704-, 2,816- and 6,336-ray grids gives growth at $\chi=0.9999$ and decline at $\chi=1.0001$. All six cases satisfy the numerical checks through the common horizon.

\begin{table}[htbp]
\centering
\small
\caption{Analytical endpoints and the full Kassinos (2026) numerical transition bracket. The endpoints concern the specified restricted growing families. The numerical bracket concerns the sign of late mean-energy change for isotropic initial states through $St=4000$, rather than an uncertainty interval for a proved asymptotic threshold.}
\label{tab:orig2}
\begin{tabularx}{\linewidth}{@{}Xll@{}}
\toprule
Result & $\chi=2\Omega/S$ & $S/\Omega$\\
\midrule
Kassinos and Reynolds (1995) reconstructed rank-one endpoint & 1 & 2\\
Kassinos (2026) paired growing-branch endpoint (local) & 1 & 2\\
Kassinos (2026) isotropic samples (growth, decline) & $0.9999,\;1.0001$ & $2.00020,\;1.99980$\\
\bottomrule
\end{tabularx}
\end{table}

The declining and growing samples correspond respectively to \(S/\Omega=20000/10001\) and \(20000/9999\). The analytical endpoint falls between them. The sampled signs alone establish neither a zero of the finite-window diagnostic between the samples nor a unique asymptotic transition. Continuity in the shear parameter would be needed for the first inference, including through any band crossings. At coarse angular resolution the sign separation also survives timestep halving, radial refinement and the tested initial timescales $\Theta=1$ and 10. A coarse continuation at $\chi=1.0001$ retains declining late mean energy through $St=20{,}000$. Appendix~\ref{app:full-shear-threshold} preserves the protocol and all bracket checks.

The sampled sign change and the paired-family endpoint agree at the resolution of this comparison. Energy amplitudes and detailed rates are not quantitatively converged. At exactly $\chi=1$, the populations remain evolving and strongly resolution dependent through $St=10{,}000$. The tested growing-branch states are saddles in full packet space, so the agreement does not establish attraction to them or exclude other basins and maintained time-dependent states. It connects an analytically accessible family to an independently integrated family of initial states within the same model.

Keplerian shear has $S/\Omega=1.5$ and $\chi=4/3$, on the declining side of the sampled isotropic Kassinos (2026) bracket. Sensitivity at the boundary therefore concerns a different parameter regime from the primary application. A second question nevertheless remains: what does a declining Keplerian trajectory approach when modeled loss becomes very weak? The branch endpoint locates the end of that growing family; it does not determine that limiting amplitude. The following section asks what additional dynamical control is needed to prove energy decay for every admissible initial state.
\section{Global decay and the role of the turbulence scales}
\label{sec:lyapunov}\label{sec:go-global-decay}

The branch calculations answer a useful but restricted question: they identify solutions whose normalized structure is stationary and determine where those families end. They do not, by themselves, determine the fate of every turbulent initial state. In particular, the absence of a nonzero physical fixed point does not exclude maintenance through an oscillation or a more complicated time-dependent trajectory. A global decay argument must control that evolution as well.

The homogeneous Reynolds-stress closure of \citet{Garaud2005} provides a case in which this stronger question can be answered. At Keplerian shear, with the nominal closure coefficients and a prescribed constant length scale, every finite realizable initial stress decays to zero. We first construct a weighted stress norm that removes the reversible epicyclic exchange from its derivative. We then bound the contribution of nonlinear redistribution, relate the norm to physical energy, and obtain a decreasing energy envelope. These are distinct steps: a decreasing quantity need not tend to zero, and its decrease would not establish turbulent decay unless it controlled the energy.

This is a question about the persistence of turbulence already present. The initial stress need not be a small perturbation, and the nonlinear modeled terms remain active throughout the argument. Nor is the claim that rotation directly dissipates energy: the Coriolis contribution does no work in the physical energy equation. Rotation changes the exchange among stress components and their response to shear. The weighted norm makes that reversible exchange transparent, so that the remaining question becomes whether the modeled redistribution and loss can permit a nonzero amplitude to persist.

When the turbulence scales evolve independently, the Kassinos and Reynolds (1995) scale equations still force mean loss and mean shear extraction to vanish on bounded global trajectories. For the two initially isotropic Kassinos (2026) populations, the long-time question is whether the observed decline continues to zero as the modeled dissipation weakens.

\subsection{A decreasing stress norm for the Garaud and Ogilvie (2005) closure}

We assume constant imposed shear \(S>0\) and rotation, a prescribed constant length \(L>0\), constant molecular viscosity \(\nu\geq0\), spatially homogeneous stresses, and no additional forcing. We adopt the nominal values \(C_1=0.412\), \(C_2=0.6\), and \(C_\nu=12.48\) from Garaud and Ogilvie (2005). Within this system, global decay means decay from every finite positive-semidefinite initial stress, at arbitrary amplitude and anisotropy.

We express their six stress equations in the radial--azimuthal coordinates used for the physical energy budget, with \(\boldsymbol U=-Sx\,\boldsymbol e_y\). Their convention \(\boldsymbol U=Sy\,\boldsymbol e_x\) is related by a right-angle rotation about the rotation axis. Here \(C_1\) controls turbulent loss, \(C_2\) isotropizing redistribution, and \(C_\nu\) molecular damping. At the Keplerian ratio \(\chi=2\Omega/S=4/3\), define \(Q=\operatorname{tr}R=2k\), \(h=\sqrt Q/L\), and \(\gamma_\nu=C_\nu\nu/L^2\). To distinguish the rapid velocity operator from the eddy-axis tensor used below, denote it by \(\mathsf B_{\rm K}\):
\begin{equation}
 \dot R=\mathsf B_{\rm K}R+R\mathsf B_{\rm K}^{\mathsf T}
 -[(C_1+C_2)h+\gamma_\nu]R+\frac{C_2}{3}hQ I,
 \qquad
 \mathsf B_{\rm K}=
 \begin{pmatrix}
 0&4S/3&0\\
 -S/3&0&0\\
 0&0&0
 \end{pmatrix}.\label{eq:orig67}
\end{equation}
All six independent stress components remain present. Taking the trace gives
\(\dot Q=2SR_{xy}-C_1hQ-\gamma_\nu Q\), consistent with the production sign in the physical budget. Setting \(\nu=0\) removes explicit molecular damping, but leaves the modeled turbulent loss
\(\varepsilon_{\rm GO}=C_1\sqrt{2k}\,k/L\), which is positive whenever \(k>0\). The zero-viscosity theorem therefore concerns the closure with its high-Reynolds-number loss retained.

Physical energy need not decrease monotonically: positive shear production can temporarily exceed that loss. The weighted epicyclic energy suggests a different measure. With the appropriate relative weights for the two in-plane velocity components, the rapid shear--Coriolis operator becomes a rotation. Applying the same rescaling to both indices of the covariance gives a stress norm preserved by the rapid exchange alone.

A convenient normalization is
\begin{equation}
 T=\operatorname{diag}(1/\sqrt2,\sqrt2,1),
 \qquad \widehat R=TRT^{\mathsf T},
 \qquad H=T^{\mathsf T}T=\operatorname{diag}(1/2,2,1).\label{eq:orig68}
\end{equation}
The relative in-plane weights follow from the epicyclic exchange. They satisfy
\(H\mathsf B_{\rm K}+\mathsf B_{\rm K}^{\mathsf T}H=0\), so the rapid velocity system conserves
\(\boldsymbol u^{\mathsf T}H\boldsymbol u=u_x^2/2+2u_y^2+u_z^2\).
More explicitly, \(\mathsf J=T\mathsf B_{\rm K}T^{-1}\) has
\(\mathsf J_{12}=2S/3\), \(\mathsf J_{21}=-2S/3\), and all other entries zero. It is skew-symmetric. The rapid contribution to \(\dot{\widehat R}\) is consequently the commutator
\(\mathsf J\widehat R-\widehat R\mathsf J\), which preserves the sum of squared entries of \(\widehat R\).

The construction is the covariance version of measuring an epicycle in coordinates in which its in-plane motion is circular. In ordinary velocity coordinates, the two components exchange energy with unequal amplitudes. Their weighted sum is constant under the rapid dynamics. Rescaling the covariance makes the corresponding matrix evolution a rotation of its principal directions, without a change in its squared norm. The vertical weight and the overall normalization used here are convenient choices; the relative in-plane weights are the part fixed by the epicyclic exchange.

This motivates
\begin{equation}
 \mathcal V=\operatorname{tr}(\widehat R^2)
 =\frac14R_{xx}^2+4R_{yy}^2+R_{zz}^2
   +2R_{xy}^2+R_{xz}^2+4R_{yz}^2.\label{eq:orig69}
\end{equation}
The rescaling changes how stress amplitude is measured; it changes neither the equations nor the physical energy. Differentiating along the full nonlinear system gives
\begin{equation}
 \dot{\mathcal V}
 =-2[(C_1+C_2)h+\gamma_\nu]\mathcal V
 +\frac{2C_2}{3}h\,
   \operatorname{tr}(H^{-1}\widehat R)
   \operatorname{tr}(H\widehat R).\label{eq:orig70}
\end{equation}
The rapid exchange has canceled, but the sign is not yet settled. The \(C_2\) term conserves physical energy instantaneously while redistributing it among stress components; it can increase the weighted norm. Its largest possible contribution is controlled by the exact identity
\begin{align}
 \frac{33}{8}\mathcal V
 -\operatorname{tr}(H^{-1}\widehat R)
  \operatorname{tr}(H\widehat R)
 &=
 \frac18(2\widehat R_{xx}+2\widehat R_{yy}-5\widehat R_{zz})^2
 \nonumber\\
 &\quad+\frac{21}{8}(\widehat R_{xx}-\widehat R_{yy})^2
 \nonumber\\
 &\quad+\frac{33}{4}
   (\widehat R_{xy}^2+\widehat R_{xz}^2+\widehat R_{yz}^2)
 \equiv D_{\rm G}\geq0.\label{eq:orig71}
\end{align}
This algebraic identity holds for every real symmetric \(\widehat R\). Substitution yields
\begin{equation}
 \dot{\mathcal V}
 =-2[(C_1-3C_2/8)h+\gamma_\nu]\mathcal V
   -\frac{2C_2}{3}hD_{\rm G}.\label{eq:orig72}
\end{equation}
For realizable stresses \(h\geq0\), and therefore
\begin{equation}
 \dot{\mathcal V}\leq
 -2\left[\delta_{\rm G}\frac{\sqrt Q}{L}+\gamma_\nu\right]\mathcal V,
 \qquad
 \delta_{\rm G}=C_1-\frac38C_2=0.187>0.\label{eq:orig73}
\end{equation}
Thus \(\mathcal V\) decreases strictly at every nonzero realizable stress, including when \(\nu=0\). The factor \(3/8\) is sharp for this instantaneous estimate with the chosen norm: the positive-definite stress \(R\propto\operatorname{diag}(20,5,8)\) makes \(D_{\rm G}=0\).

The estimate explains the coefficient comparison. At the nominal values, the \(C_1\) loss exceeds the largest increase in this norm that the \(C_2\) redistribution can produce. Nonlinear redistribution remains fully active. It can reorganize the stresses and permit renewed extraction of shear energy, but it cannot stop the weighted amplitude from decreasing.

The sum-of-squares step is essential to this conclusion. Cancellation of the rapid terms alone would leave the redistribution contribution with an undetermined sign. Conversely, the negative physical energy contribution of the loss term would not alone prevent shear production from exceeding it. Equation~\eqref{eq:orig73} combines the epicyclic metric with a bound valid at every stress orientation. No assumed final alignment or attraction to a normalized branch enters that estimate.

\subsection{From the stress norm to global energy decay}

Two further links are needed. The norm must control physical energy, and its decreasing rate must remain strong enough to force its limit to zero. A strictly decreasing positive quantity could otherwise approach a nonzero limit.

First, \(\widehat R\) is positive semidefinite whenever \(R\) is. Its eigenvalues are nonnegative, so its Frobenius norm cannot exceed its trace. The largest eigenvalue of \(H\) is two. In the other direction, Frobenius Cauchy--Schwarz applied to \(Q=\operatorname{tr}(H^{-1}\widehat R)\), with \(\|H^{-1}\|_F=\sqrt{21}/2\), gives
\[
 \sqrt{\mathcal V}\leq\operatorname{tr}\widehat R\leq2Q,
 \qquad
 Q\leq\frac{\sqrt{21}}2\sqrt{\mathcal V}.
\]
Equivalently,
\begin{equation}
 \frac{16}{21}k^2\leq\mathcal V\leq16k^2,
 \qquad
 \frac14\sqrt{\mathcal V}\leq k
 \leq\frac{\sqrt{21}}4\sqrt{\mathcal V}.\label{eq:orig75}
\end{equation}
The functional is quadratic in stress and therefore bounds \(k^2\); its square root bounds energy. These inequalities apply to arbitrary anisotropy and cross-correlations, without assuming a final stress orientation.

Positive semidefiniteness is the physical input at this step. A covariance tensor must have nonnegative variance in every velocity direction. The sum-of-squares identity itself needed only symmetry, but an indefinite symmetric matrix would not represent a turbulent stress and would not have the trace-to-norm relation used here. Stating the theorem on the realizable cone therefore specifies both its physical state space and the inequalities needed to connect the algebra to energy.

Realizability remains valid along the trajectory. If \(R\succeq0\) and \(Rv=0\), Eq.~\eqref{eq:orig67} gives
\(v^{\mathsf T}\dot Rv=(C_2/3)hQ|v|^2\geq0\). The isotropic source cannot drive a zero covariance eigenvalue negative, including from a singular initial tensor. The decreasing norm bounds every stress component. The vector field is locally Lipschitz on the realizable cone, including at zero: \(\|R\|_F\leq Q\) controls the derivatives of the nonlinear combinations \(\sqrt Q\,R\) and \(Q^{3/2}\). The solution therefore continues for all \(t\geq0\).

The second link is supplied by fixed \(L\). If energy stayed bounded away from zero, the nonlinear rate \(h=\sqrt{2k}/L\) could not vanish. Quantitatively, \(\sqrt{\mathcal V}\leq2Q\) gives
\(\sqrt Q\geq\mathcal V^{1/4}/\sqrt2\), and Eq.~\eqref{eq:orig73} implies
\begin{equation}
 \dot{\mathcal V}
 \leq-\frac{\sqrt2\,\delta_{\rm G}}{L}\mathcal V^{5/4}
      -2\gamma_\nu\mathcal V.\label{eq:orig76}
\end{equation}
It suffices to retain turbulent loss alone; dropping the molecular term gives a valid bound for every \(\nu\geq0\). While \(\mathcal V>0\),
\[
 \frac{d}{dt}\mathcal V^{-1/4}
 =-\frac14\mathcal V^{-5/4}\dot{\mathcal V}
 \geq\frac{\delta_{\rm G}}{2\sqrt2 L}.
\]
Integration and Eq.~\eqref{eq:orig75} then give, for
\(\mathcal V_0=\mathcal V(0)>0\),
\begin{equation}
 k(t)\leq
 \frac{\sqrt{21}}4
 \left[
 \mathcal V_0^{-1/4}+
 \frac{\delta_{\rm G}t}{2\sqrt2 L}
 \right]^{-2}
 \longrightarrow0.\label{eq:orig79}
\end{equation}
Zero initial stress stays zero. If a trajectory reaches zero at finite time, it also stays there, so the result covers those cases.

This proves global asymptotic stability of zero stress on the positive-semidefinite cone. At \(\nu=0\) the redistribution trace product in Eq.~\eqref{eq:orig70} is nonnegative. Using \(Q\le(\sqrt{21}/2)\sqrt{\mathcal V}\) and integrating gives
\[
 k(t)\ge\frac14\left[\mathcal V_0^{-1/4}
 +\frac{21^{1/4}(C_1+C_2)}{2\sqrt2 L}\,t\right]^{-2},
 \qquad \mathcal V_0>0 .
\]
Together with Eq.~\eqref{eq:orig79}, this bounds the inviscid energy above and below by positive multiples of \(t^{-2}\) at late times. The asymptotic coefficient follows by resolving the normalized stress evolution in Appendix~\ref{sec:go-limits-review}.

The same weighted-norm construction proves global decay for \(D=\chi(\chi-1)\ge C_2/(6C_1)\) on both Rayleigh-stable intervals, at fixed \(L>0\), \(C_1,C_2>0\) and \(\nu\ge0\). At equality and zero viscosity, the norm derivative vanishes along one anisotropic stress ray. The isotropic source carries every nonzero point off that ray, leaving only zero stress invariant. With nominal coefficients the positive boundary is \(\chi_{\rm G}\simeq1.201939\) (Appendix~\ref{sec:go-boundary-extension}).

For zero molecular viscosity and every nonzero realizable initial stress, put
\(\delta=C_1-C_2/(6D)\). On either strict branch \(D>C_2/(6C_1)\),
\[
  t^2k(t)\ \longrightarrow\ 2L^2/\delta^2 .
\]
At the equality boundary \(t^{2/3}k(t)\) has a positive finite limit. For Keplerian rotation and the nominal coefficients,
\[
  t^2k(t)\to57.1935\,L^2\ \text{(rounded)},\qquad
  R/\operatorname{tr}R\to\operatorname{diag}(20,5,8)/33,\qquad
  P/\varepsilon\to225/412 .
\]
The fraction measures the shear production that continues to offset modeled loss as the energy decays. Appendix~\ref{sec:go-limits-review} gives the equality prefactor and the extra coefficient condition for the general production limit.

Transient amplification remains compatible with the theorem. Taking half the trace of Eq.~\eqref{eq:orig67} gives
\begin{equation}
 \dot k=SR_{xy}-\frac{C_1}{L}\sqrt{2k}\,k-\gamma_\nu k.\label{eq:orig81}
\end{equation}
The redistribution has zero trace but changes the stress and hence the production. Positive production can temporarily exceed loss while \(\mathcal V\) decreases. For example, at \(\nu=0\) the realizable initial covariance
\(R(0)=k_0(1,1,0)^{\mathsf T}(1,1,0)\) has
\(\dot k(0)=k_0[S-C_1\sqrt{2k_0}/L]>0\) for sufficiently small \(k_0>0\). The same state is covered by the decay envelope.

At Keplerian shear a nonzero periodic stress trajectory would have to return to an earlier value of \(\mathcal V\), contradicting strict decrease. Other time-dependent maintenance is excluded by the energy envelope itself. Decaying oscillations remain possible, and normalized anisotropy may continue to oscillate while dimensional stresses vanish. The theorem controls the physical amplitude throughout the nonlinear trajectory.

This distinction also matters when reading a time history. Oscillations in component ratios, or a temporary rise after an earlier decline, do not invalidate a bound on the absolute amplitude. The theorem allows both, provided that the physical stresses remain below an envelope that tends to zero. It is stronger than observing a cutoff crossing over a finite integration interval: the bound prevents any later recovery to a fixed positive energy level once its envelope has fallen below that level.

\subsection{Why the scale variables matter}

The homogeneous fixed-point analysis of Garaud and Ogilvie (2005) already anticipates Keplerian suppression. Its nonzero high-Reynolds-number equilibria require
\(\chi(\chi-1)<C_2/(6C_1)\). At Keplerian shear the left side is \(4/9\), whereas the nominal coefficients give \(C_2/(6C_1)=25/103\). At Keplerian shear the strict decay margin is exactly \(C_1>3C_2/8\), the condition used above. The Lyapunov argument adds control of time-dependent trajectories under that same condition.

The distinction from the growing branches of the two structural closures follows from the scale prescription. At fixed \(S\) and \(L\), the normalized Garaud and Ogilvie (2005) scale rate
\(\zeta=\sqrt Q/(SL)\) satisfies \(Q=S^2L^2\zeta^2\). Thus a joint equilibrium of normalized shape and positive scale rate requires constant physical energy. For the structural closures, the scale variables evolve independently: a stationary normalized shape and frequency can coexist with growing energy and changing radial scales.

Normalizing the equations of the Garaud and Ogilvie (2005) closure recovers its published physical-energy equilibria. Their zero-viscosity endpoint on the \(\chi>1\) side is
\(\chi_{\rm G}\simeq1.20194\), or \(S/\Omega\simeq1.66398\). This is a different result from the \(\chi=1\) endpoints of the growing families derived above for the two structural closures. Keplerian shear lies beyond the Garaud and Ogilvie (2005) fixed-point endpoint, and the proof above establishes decay up to and including the fixed-point boundary. The full normalized equations and equilibrium stresses are preserved in Appendix~\ref{sec:go-normalized-comparison}.

For this homogeneous fixed-length closure at zero molecular viscosity, the positive-rotation endpoint of the nonzero equilibrium family coincides with the boundary for global decay. The weighted construction at general \(D\) covers all realizable stresses up to and including that boundary (Appendix~\ref{sec:go-boundary-extension}).

For the decay argument, the decisive scale relation is especially simple:
\begin{equation}
 \varepsilon_{\rm GO}=\frac{\sqrt2 C_1}{L}k^{3/2},
 \qquad
 \frac{\varepsilon_{\rm GO}}{k^{3/2}}
 =\frac{\sqrt2 C_1}{L}>0
 \quad(\nu=0).\label{eq:orig106}
\end{equation}
At nonzero energy the loss rate cannot become arbitrarily small. The evolving-scale closures need not retain this property. Their comparison therefore tests two separate requirements of the proof: monotonicity of the weighted stress norm and a lower bound on damping in terms of energy.

\subsection{The Kassinos and Reynolds (1995) reconstruction: a failed norm and a surviving scale identity}
\label{sec:kr1995_partial}

We retain the equations, coefficients, and source interpretations of the specified Kassinos and Reynolds (1995) reconstruction. Both slow-reorientation treatments fail the weighted-norm test. Nevertheless, their unchanged scale equations impose an exact restriction on the full dynamics.

\paragraph{A realizable counterexample to monotonicity.}
For this calculation use the comparison coordinates \(U_1=Sx_2\), related to disk coordinates by
\((x_1,x_2,x_3)=(y,-x,z)\). The same physical functional becomes
\begin{equation}
 \mathcal V=\operatorname{tr}(H_c R H_c R),
 \qquad H_c=\operatorname{diag}(2,1/2,1).\label{eq:orig89}
\end{equation}
The swapped in-plane weights reflect only the coordinate change. The energy bounds in Eq.~\eqref{eq:orig75} are unchanged. Here \(A\) denotes the normalized eddy-axis tensor; \(e=\varepsilon/(Sk)\), \(p=P/(Sk)=-2r_{12}\), \(r=R/(2k)\), and primes denote \(d/ds\), with \(s=St\).

The stress changes because both its normalized structure and its physical amplitude evolve. With \(Q=2k\), differentiating Eq.~\eqref{eq:orig24} gives
\begin{align}
 r'&=\frac{3\varphi-1}{2}A'
       +\frac{3A-I}{2}\varphi'
       +\frac{b'}2[L,A]+\frac b2[L,A'],\nonumber\\
 \frac{R'}{Q}&=r'+(p-e)r,\qquad
 \frac{\dot{\mathcal V}}{S Q^2}
 =2\operatorname{tr}\!\left\{
 H_c r H_c[r'+(p-e)r]\right\}.\label{eq:orig90}
\end{align}
The amplitude term \((p-e)r\) is essential. Omitting it would test a norm of normalized structure rather than the physical stress norm used in the decay argument.

At \(\chi=4/3\), choose units with \(S=k=1\) at the test instant and take
\begin{equation}
 \begin{gathered}
 A=\operatorname{diag}(1,0,0),\qquad
 \varphi=\frac1{20},\qquad b=0,\qquad e=\frac1{100},\\
 R=\operatorname{diag}\left(\frac1{10},\frac{19}{20},\frac{19}{20}\right).
 \end{gathered}\label{eq:orig91}
\end{equation}
The stress is positive definite and dissipation is positive. The eddy-axis tensor is rank one, with its specified exact fourth-moment extension. Since \(R_{12}=0\), production vanishes and \(k'=-1/100\).

The full structural equations give
\begin{equation}
 (R'_{11},R'_{22},R'_{33})=(-0.1562,\,0.0681,\,0.0681).\label{eq:orig92}
\end{equation}
These are physical stress derivatives: differentiating \(R=2kr\) includes the amplitude term \((p-e)r\), as well as the derivative of normalized structure. Their sum is \(-0.02=2k'\), verifying the energy budget. Because the initial stress is diagonal,
\begin{equation}
 \mathcal V=\frac{1869}{1600},\qquad
 \mathcal V'
 =8R_{11}R'_{11}+\frac12R_{22}R'_{22}+2R_{33}R'_{33}
 =\frac{14711}{400000}>0.\label{eq:orig93}
\end{equation}
Thus physical energy decreases while the weighted norm increases. Reversing the slow organizing direction changes \(R'_{12}\), but leaves these diagonal derivatives unchanged; its contribution to \(\mathcal V'\) is multiplied by the initially zero \(R_{12}\). The counterexample therefore applies to both treatments.

\paragraph{The failure also occurs in the structural interior.}
The diagonal example makes the sign reversal easy to see, but its rank-one eddy-axis tensor could suggest that the failure is confined to a boundary extension. A second witness removes that possibility. At the same Keplerian shear, take
\begin{equation}
 A=\begin{pmatrix}
 2/5&-1/10&0\\-1/10&3/10&0\\0&0&3/10
 \end{pmatrix},\qquad
 \varphi=\frac15,\quad b=0,\quad e=\frac1{100}.\label{eq:orig94}
\end{equation}
The constitutive relation gives
\begin{equation}
 r=\begin{pmatrix}
 8/25&1/50&0\\1/50&17/50&0\\0&0&17/50
 \end{pmatrix},\qquad
 \frac{\mathcal V}{Q^2}=\frac{5549}{10000}.\label{eq:orig95}
\end{equation}
Both tensors are strictly positive definite with trace one, and the correlation bound is strict: \(b^2<2\varphi(1-\varphi)\). Dissipation is positive, the fourth-moment closure is evaluated in its regular interior, and the absolute vorticity is nonzero. No rank-one limit or undefined organizing direction is involved. Physical energy decreases, since \(p=-1/25\) and \((\log k)'=p-e=-1/20\). Nevertheless, substitution into the unchanged equations gives
\begin{equation}
 \frac{\dot{\mathcal V}}{S Q^2}\simeq
 \begin{cases}
 0.0215048>0,&\text{absolute-vorticity baseline},\\
 0.0208244>0,&\text{strain-axis-relative sensitivity}.
 \end{cases}\label{eq:orig96}
\end{equation}
Exact algebra verifies both signs; independent reduced and full-tensor implementations agree to roundoff. This is a pointwise test of the vector field, not a new integration or a claim that the isotropic baseline attains this state.

The failure is already present in the rapid structural response. At this state, the rapid structural terms together with the amplitude change due to production contribute \(0.0325389\) to \(\dot{\mathcal V}/(SQ^2)\), so their contribution remains positive as \(e\) tends to zero. That response does not reduce to the epicyclic matrix operator whose contribution cancels in our proof for the Garaud and Ogilvie (2005) closure. Reversing the slow organizing direction changes the derivative but does not restore the cancellation.

The existing relative-sensitivity history also exhibits increases of this norm over sampled intervals from \(St=11\) to \(75\); direct evaluation at its saved state \(St=26.6\) gives \(d\log\mathcal V/ds\simeq0.0135728>0\). The failed norm test is therefore consistent with the observed transient, without contradicting the subsequent decay. It excludes this particular global Lyapunov function, not every possible decay argument, and does not establish a nondecaying trajectory. The corresponding source analysis remains in Appendix~\ref{sec:kr1995-lyapunov}.

\paragraph{A monotone inverse dissipation length.}
The scale equations supply information that survives this failed norm test. For \(k,\varepsilon>0\),
\begin{equation}
 (\log k)'=p-e,\qquad
 (\log\varepsilon)'=\frac32p-\frac{11}{6}e-C_\Omega\widehat\omega,
 \qquad C_\Omega=0.01,\label{eq:orig98}
\end{equation}
where
\(\widehat\omega=|\chi-1|\sqrt{1-A_{33}}/2\geq0\).
The nonnegative rotation contraction is the one declared in the specification. The tensor is normalized: \(A\succeq0\) and \(\operatorname{tr}A=1\) imply \(0\leq A_{33}\leq1\). The factor \(3/2\) multiplying production follows from the dissipation-equation production coefficient \(C_s=3\) and the stress normalization \(r=R/(2k)\).

Production may have either sign, but cancels from the logarithmic derivative
\begin{equation}
 \left(\log\frac{\varepsilon}{k^{3/2}}\right)'
 =-\frac13e-C_\Omega\widehat\omega.\label{eq:orig99}
\end{equation}
The decrease is strict whenever energy and dissipation are positive. Changing only the slow organizing direction changes the structural trajectory, but neither this cancellation nor the sign of the rotation contraction. The identity also holds at other rotation ratios in the specified planar-shear model. Its interpretation must therefore allow both growing and declining regimes.

Define the effective dissipation length
\(\ell_\varepsilon=k^{3/2}/\varepsilon\). It has dimensions of length and is defined from the evolving scales; identifying it with a measured spectral integral scale would require another argument. In physical time Eq.~\eqref{eq:orig99} becomes
\begin{equation}
 \dot\ell_\varepsilon
 =\frac{\sqrt{k}}3+C_\Omega S\widehat\omega\,\ell_\varepsilon>0
 \qquad(k,\varepsilon>0).\label{eq:orig102}
\end{equation}
The monotone quantity is thus an inverse effective length. The scale equations permit that length to grow without a prescribed ceiling.

\paragraph{What this excludes, and what it leaves open.}
A full equilibrium with positive energy and dissipation would require \(p=e\). Equation~\eqref{eq:orig98} would then give
\((\log\varepsilon)'=-e/3-C_\Omega\widehat\omega<0\), contradicting stationarity. An exact periodic orbit of the full state is also impossible while dissipation remains positive: over a period \(T\), Eq.~\eqref{eq:orig99} requires the logarithm of \(\varepsilon/k^{3/2}\) to decrease by
\[
 -\int_s^{s+T}\left[\frac{e(\sigma)}3+
 C_\Omega\widehat\omega(\sigma)\right]d\sigma<0,
\]
whereas periodicity would return that ratio to its initial value.

Here \(T\) is the averaging duration and \(\ell_\varepsilon\) evolves with the flow. In the preceding fixed-length proof \(T\) denotes the linear coordinate transformation, \(H\) its metric, \(D=\chi(\chi-1)\) the rotation parameter, and \(L\) the prescribed length. For a global solution with \(0<k(t)\le M\), \(\varepsilon(t)>0\) and \(\widehat\omega\ge0\), put \(F(T)=\int_0^T\sqrt{k(t)}\,\dd t\) and \(\ell_0=\ell_\varepsilon(0)>0\). Equation~\eqref{eq:orig102} gives \(\ell_\varepsilon(t)\ge\ell_0+F(t)/3\). Thus
\[
 \int_0^T\varepsilon\,\dd t\le
 M\int_0^T\frac{\sqrt{k(t)}}{\ell_0+F(t)/3}\,\dd t
 =3M\log\!\left(1+\frac{F(T)}{3\ell_0}\right)
 \le3M\log\!\left(1+\frac{\sqrt M\,T}{3\ell_0}\right).
\]
Here \(\overline{f}_T=T^{-1}\int_0^T f(t)\,\dd t\) denotes a time average over the observation interval. Division by \(T\) gives \(\overline{\varepsilon}_T\to0\). The energy budget gives \(\overline P_T=\overline{\varepsilon}_T+[k(T)-k(0)]/T\to0\), hence \(\overline{R_{xy}}_T\to0\) at constant \(S>0\) in disk coordinates. A bounded trajectory therefore cannot maintain positive mean dissipation or net outward transport, even if the state never repeats. This argument uses the scale equations of both slow-direction treatments. Appendix~\ref{sec:bounded-1995} gives a pointwise corollary for realizable stress.

The growing normalized branches lie outside the bounded-energy hypothesis. A stationary \(e>0\) requires \(g=p-e=2e/3+2C_\Omega\widehat\omega>0\). Energy and dissipation grow together while \(\varepsilon/k^{3/2}=Se/\sqrt{k}\) decreases.

Nor does decreasing \(\varepsilon/k^{3/2}\) force decreasing energy. At fixed nonzero \(k\), the ratio can become arbitrarily small through decreasing dissipation. To isolate that missing implication, prescribe \(k(t)=k_*>0\), \(P(t)=\varepsilon(t)\), and constant \(\widehat\omega\). The energy equation is satisfied, while the scalar dissipation equation becomes
\begin{equation}
 \dot\varepsilon=-\frac{\varepsilon^2}{3k_*}-c\varepsilon,
 \qquad c=C_\Omega S\widehat\omega\geq0.\label{eq:orig104}
\end{equation}
Its positive solutions tend to zero while the prescribed energy stays fixed. For example, when \(c=0\),
\(\varepsilon(t)=\varepsilon_0/[1+\varepsilon_0t/(3k_*)]\).
The general solution is retained in Appendix~\ref{sec:kr1995-lyapunov}. This illustration tests the scale equations only: it does not construct a trajectory of the full closure. The structural dynamics must determine whether the required production history is possible.

The missing damping bound is now explicit. In the reconstruction,
\(\varepsilon/k=\sqrt{k}/\ell_\varepsilon\) can become small without small energy, whereas Eq.~\eqref{eq:orig106} prevents that possibility in the fixed-\(L\) comparison. An energy signal could retain motion while dissipation drifts toward zero, without forming an exact periodic orbit of the full state. The identity leaves that possibility open; it does not demonstrate that it occurs.

\subsection{The Kassinos (2026) closure: norm failure and a nonzero-energy boundary}
\label{sec:rc2026_limit}

The Kassinos (2026) closure presents two separate obstructions. Its structural rapid response can increase the same stress norm, and its independent scale frequencies allow nonzero energy with zero modeled loss. The first defeats a particular proof; the second excludes an all-states decay theorem on the closed state space.

For the norm test, use the paired family introduced in the branch calculation. In radial--azimuthal coordinates, at an instant with trace \(Q_0\), its stress is
\begin{equation}
 R=Q_0
 \begin{pmatrix}
 b/2&c/\sqrt2&0\\
 c/\sqrt2&a&0\\
 0&0&b/2
 \end{pmatrix},
 \qquad b=1-a.\label{eq:orig86}
\end{equation}
At \(\chi=4/3\), differentiation of the physical stress, including its changing amplitude, gives at \(\omega=0\)
\begin{equation}
 \frac{1}{SQ_0^2}\frac{d\mathcal V}{dt}
 =\frac{c}{\sqrt2}\left(1-\frac{11a}{3}\right).\label{eq:orig87}
\end{equation}
For \(a=1/5\) and \(c=1/10\), this is positive. The failure also occurs at positive frequency: keeping the same shape and setting \(\omega=1/100\), the full equations give
\(\dot{\mathcal V}/(SQ_0^2)\simeq0.0148262>0\).
The transverse covariance is positive definite, with \(ab-c^2=3/20\). This is an instantaneous test state with the rapid and nonlinear terms retained, not a new equilibrium or trajectory. It disproves global monotonicity of this norm while leaving open decay after transient growth and the possibility of another Lyapunov function.

The second obstruction follows from the exact neutral family. At Keplerian shear,
\begin{equation}
 a=\frac15,\qquad b=\frac45,\qquad c=\omega=0,
 \qquad
 R=Q_0\operatorname{diag}(2/5,1/5,2/5),\qquad Q_0>0.\label{eq:orig88}
\end{equation}
Assign this paired shape to every occupied band and set each scale frequency to zero. The zero-total-loss allocation uses the continuous extension specified in Appendix~\ref{sec:rc-allocation-domain}, assigning zero loss to every band when the global loss vanishes. The orientations, covariances, frequencies, and radial scales are stationary, with \(P=\varepsilon=0\). Any positive amplitude \(Q_0\) is allowed. These are zero-loss boundary states, without positive shear production balancing dissipation. A different, aligned solution is unphysical as a model of turbulence driving Keplerian accretion because it extracts no shear energy and dissipates none (\(P=\varepsilon=0\)), leaving \(k(t)=k_0\) while the model frequency remains positive at every finite time and tends to zero (Appendix~\ref{sec:rc-aligned-example}).

Positive loss imposes a different restriction. At an ordinary fixed point every physical wavevector, covariance and active scale must be stationary. In a band receiving positive loss, stationarity of both direction and radial wavenumber forces \((G^n)^{\mathsf T}d=0\). At nonzero shear this contradicts the positive matching denominator required in that band (Appendix~\ref{app:radial-exclusion}). Hence ordinary dissipative packet equilibria are excluded everywhere the allocation and matching are regular. For moving packets, stationarity of \(k\) and positive \(\omega_L\) requires \(d_{12}\le-\omega_L/(5S)\) in the model coordinates (Appendix~\ref{sec:moving-review}). The existence of such stationary statistics remains open.

The unresolved Keplerian question concerns populations with \(X_{\rm eff}(0)\omega(0)>0\), in particular the matched isotropic initial states. Their recorded energy declines while the loss weakens. Neither that observation nor the equilibrium exclusion determines whether their limiting energy vanishes.

The assumptions of our decay theorem for the Garaud and Ogilvie (2005) closure exclude spatially varying stresses, evolving imposed profiles, and wall-bounded flows. The selected Lean certificates support the exact algebra described in Appendix~\ref{app:lean-algebra}; the trajectory arguments remain the conventional proofs given here. The supporting calculations and checks for this entire comparison are preserved in Appendix~\ref{app:analytical-details}.

\section{Verification and secondary comparisons}\label{sec:secondary}
\label{sec:verification}

The analytical and numerical results above answer different parts of the maintenance question. We now examine the checks that support their interpretation. Agreement with an independently calculated rapid response tests the treatment of shear and rotation. Numerical refinement and energy accounting test the solution of the specified nonlinear equations. Comparison with a fluid calculation tests their physical predictions. These checks are complementary: an accurate integration can still expose a limitation of the closure, while agreement in total energy can conceal different exchanges between turbulence and the mean flow.

The comparisons in this section use the closures of Kassinos and Reynolds (1998) and Kassinos (2026) at the initial timescale ratio $\Theta=Sk_0/\varepsilon_0=22.8$. This value is inferred from the Keplerian benchmark of \citet{Jimenez2006}. It differs from the primary $\Theta=2.36$ comparison in Section~\ref{sec:primary}. The older particle calculation is useful here because it shares the effective-gradient approach with the later model while using a different scale equation and retaining less spectral information. It is not the Kassinos and Reynolds (1995) reconstruction used for the primary decay and sensitivity results.

\subsection{A benchmark that separates initial amplification from later decay}

The small-box Keplerian calculation of \citet{Jimenez2006} begins with nominally isotropic turbulence, removes the earlier forcing, and imposes shear and rotation. Its reported one-component velocity and dissipation give $\Theta=22.8$ without adjustment. The reported Taylor Reynolds number is about 46. We recover the plotted energy histories and independently integrate the report's inviscid rapid-distortion equations. That calculation identifies the upper Keplerian curve as rapid distortion and the lower curve as DNS; the printed line-style assignment is inconsistent with this identification. The recovery procedure, normalization checks, and resolution of that attribution are documented in Appendix~\ref{sec:benchmark}.

The independently calculated inviscid rapid-distortion history agrees with the recovered curve to within a maximum relative difference of $0.21\%$ over $0.6\le St\le20$. Its peak energy is approximately $1.254k_0$. Both nonlinear particle closures give a smaller peak, about $1.139k_0$, close to the reconstructed DNS peak of $1.143k_0$. The agreement near this first amplification is therefore useful, but it concerns a short part of the subsequent evolution.

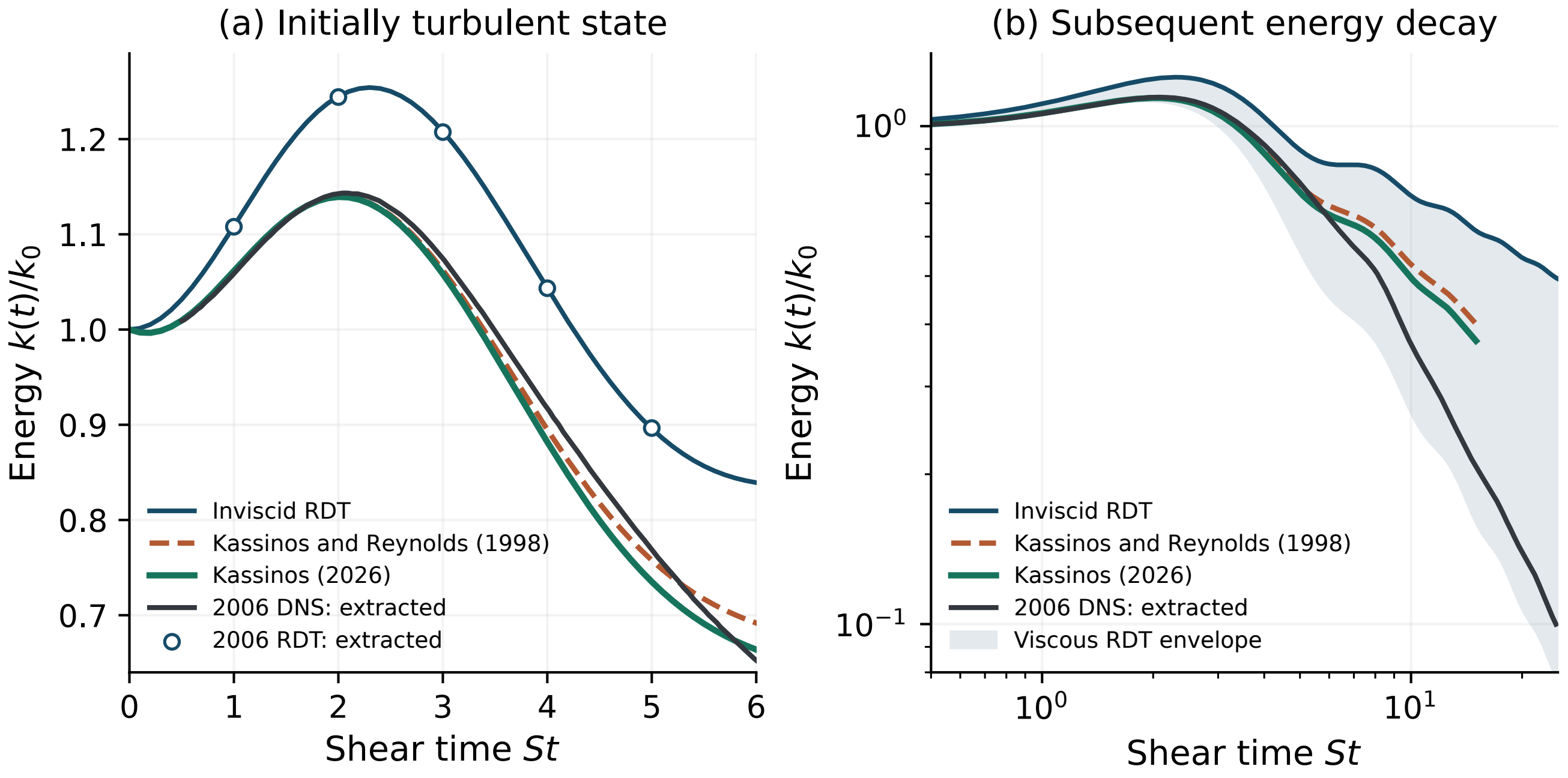
\comparisonfigure{3}{Energy after removal of the initial forcing in the $\Theta=22.8$ Keplerian benchmark. The Kassinos and Reynolds (1998) closure is orange and dashed; the Kassinos (2026) closure is green. Both reproduce the initial amplification closely, while their later energy remains above the reconstructed finite-Reynolds-number DNS. The shaded range is the pointwise viscous rapid-distortion envelope. The nonlinear comparison is numerically checked through $St=15$; source recovery and numerical details are retained in the technical appendices.}

By $St=15$, the remaining energies are approximately $0.401k_0$ for the Kassinos and Reynolds (1998) closure, $0.371k_0$ for the Kassinos (2026) closure, and $0.207k_0$ for DNS. The Kassinos (2026) closure reduces the discrepancy, but its energy still exceeds the reconstructed DNS value by about $79\%$, compared with about $94\%$ for the older model. Initial amplification and subsequent maintenance consequently require separate assessments. Recovering the first peak does not establish that the stress, dissipation, or late energy history is correct.

The reported comparisons retain the published closure coefficients. The Kassinos (2026) calculation also requires the declared spectrum and radial-band projection described in Section~\ref{sec:models}. Refinement of the angular and radial quadratures, timestep reduction, and a local change of band boundaries produce changes much smaller than the late difference from DNS. The accompanying energy budgets close to the reported numerical accuracy. These checks make the discrepancy meaningful as a comparison of the specified calculations; they do not determine which constitutive assumption is responsible for it. The numerical records are retained in Appendix~\ref{app:benchmark-refinement}.

\subsection{What the energy budget reveals}

The scalar budget gives a more informative comparison than energy alone. At the exactly isotropic start, the shear production is zero and $\dot k=-\varepsilon_0$. Positive shear work then develops and exceeds the loss during the amplification phase. By $St=5$, cumulative shear work is negative in both nonlinear closures: the later decline includes a net transfer of fluctuation energy back to the maintained mean shear.

At $St=15$, the Kassinos (2026) calculation has returned approximately $0.142k_0$ to the mean flow and lost approximately $0.487k_0$ through its modeled terminal drain, leaving about $0.371k_0$. Let $W$ denote cumulative shear work and $\mathcal L$ cumulative modeled loss, both normalized by the initial energy $k_0$. Then
\begin{equation}
\frac{k}{k_0}=1+W-\mathcal L
\simeq 1-0.142-0.487=0.371.\label{eq:orig108}
\end{equation}
The corresponding Kassinos and Reynolds (1998) fractions are about $0.223$, $0.376$, and $0.401$. The Kassinos (2026) closure removes more energy through its loss model but returns less to the mean shear. These contributions partly compensate. Its lower final energy is therefore not the result of applying stronger scalar damping to an otherwise unchanged stress history. The full budgets and instantaneous production curves are retained in Appendix~\ref{app:benchmark-budgets} and Figure~\ref{fig:budget}.

The finite viscosity of the DNS introduces another distinction. The spectrum-independent viscous rapid-distortion bounds place the recovered DNS energy between their upper and lower envelopes over the comparison interval, apart from an early deviation comparable to the curve-recovery accuracy. This does not identify one initial spectrum that reproduces the complete DNS history. It shows that the difference between DNS and inviscid rapid distortion cannot, from total energy alone, be assigned entirely to nonlinear damping. The nonlinear closures calculate their stress and loss explicitly, but the published DNS energy curve does not separately verify those two contributions. The reported second moments determine neither the complete initial DNS spectrum nor its higher-order statistics, so matching those moments does not fully match the initial turbulent state. The bound and its numerical values are given in Appendices~\ref{app:viscous-bound} and~\ref{app:benchmark-envelope}.

The DNS shell histories make the distinction between transient amplification and maintenance particularly clear. The lowest-wavenumber shells amplify strongly relative to their own initial energies and remain appreciable long after the initial peak in total energy. Their normalized curves do not give their initial shares of the total energy, however. A long-lived component, a large transient gain, and a maintained total turbulent-energy budget are different observables. This is one reason to retain scale information in a structural model, while recognizing that a quantitative shell comparison requires matched spectra and projections. The recovered shell histories are preserved in Appendix~\ref{app:benchmark-shells} and Figure~\ref{fig:shells}.

\subsection{Later particle evolution and the signed-shear survey}

The secondary particle calculations extend the same initial-timescale comparison to $St=240$. Both models decline over the late comparison window, and neither reaches the declared $k/k_0=10^{-4}$ cutoff. On the finer angular ensembles, the remaining energies are approximately $0.0345k_0$ for the Kassinos and Reynolds (1998) closure and $0.0507k_0$ for the Kassinos (2026) closure. Over $120\le St\le240$, their energies decrease by about $44\%$ and $11\%$, respectively. Thus the relative model prediction changes with observation time: the Kassinos (2026) energy is lower in the early benchmark but higher in this later comparison.

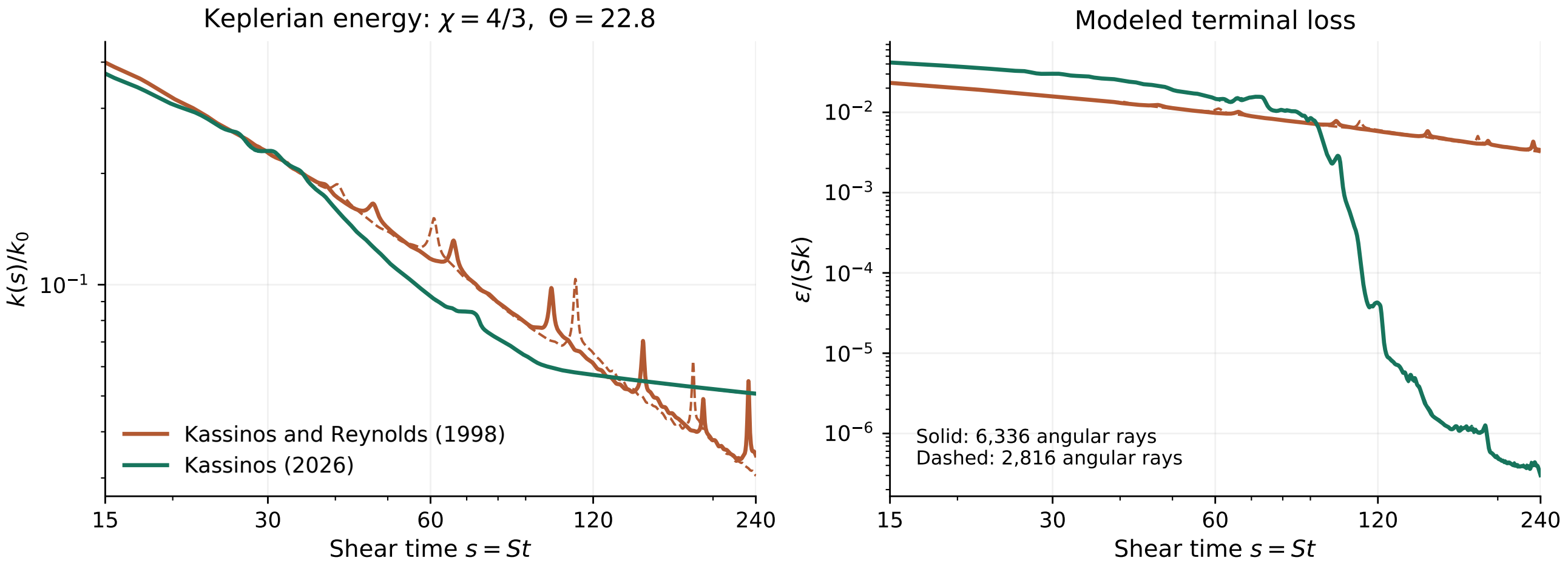
\comparisonfigure{8}{Late energy and modeled loss in the secondary $\Theta=22.8$ Keplerian particle calculations. Orange denotes the Kassinos and Reynolds (1998) closure and green the Kassinos (2026) closure. Both energies decline over the reported late interval. Modeled loss remains substantial along the orange curves and becomes strongly suppressed along the green curves. Solid and dashed curves compare angular resolutions; their differences qualify the amplitudes and rates, while the negative late-window energy changes persist.}

The budgets reveal the more substantial difference. Modeled loss dominates the late energy decline in the Kassinos and Reynolds (1998) closure. In the Kassinos (2026) calculation, more than $99\%$ of the logarithmic energy decrease over the same window is accounted for by negative production, while the terminal loss is nearly suppressed. Small loss alone does not establish that every nonlinear structural term is small, because the effective-gradient rate also depends on structural contractions. Direct evaluation confirms weak effective-gradient corrections for the energy-carrying packets at the reported endpoint. The detailed band populations, rates, and numerical qualifications are retained in Appendix~\ref{app:secondary-losses}. These secondary results do not set the decay rate or cutoff time of the primary $\Theta=2.36$ trajectories.

The signed-shear survey provides a complementary view of the finite-time response. It plots the rms amplitude $\sqrt{k/k_0}$ at $|S|t=120$ and 240 while holding $\Theta=|S|k_0/\varepsilon_0=22.8$ and the initially isotropic structure fixed. The horizontal coordinate is $q=S/\Omega=2/\chi$. Negative $q$ samples the cyclonic branch; $q=1.5$ is Keplerian. All displayed points remain above the one-percent rms cutoff. Some cyclonic samples regrow between the two observations, so the curve should be read as two snapshots of the computed trajectories.

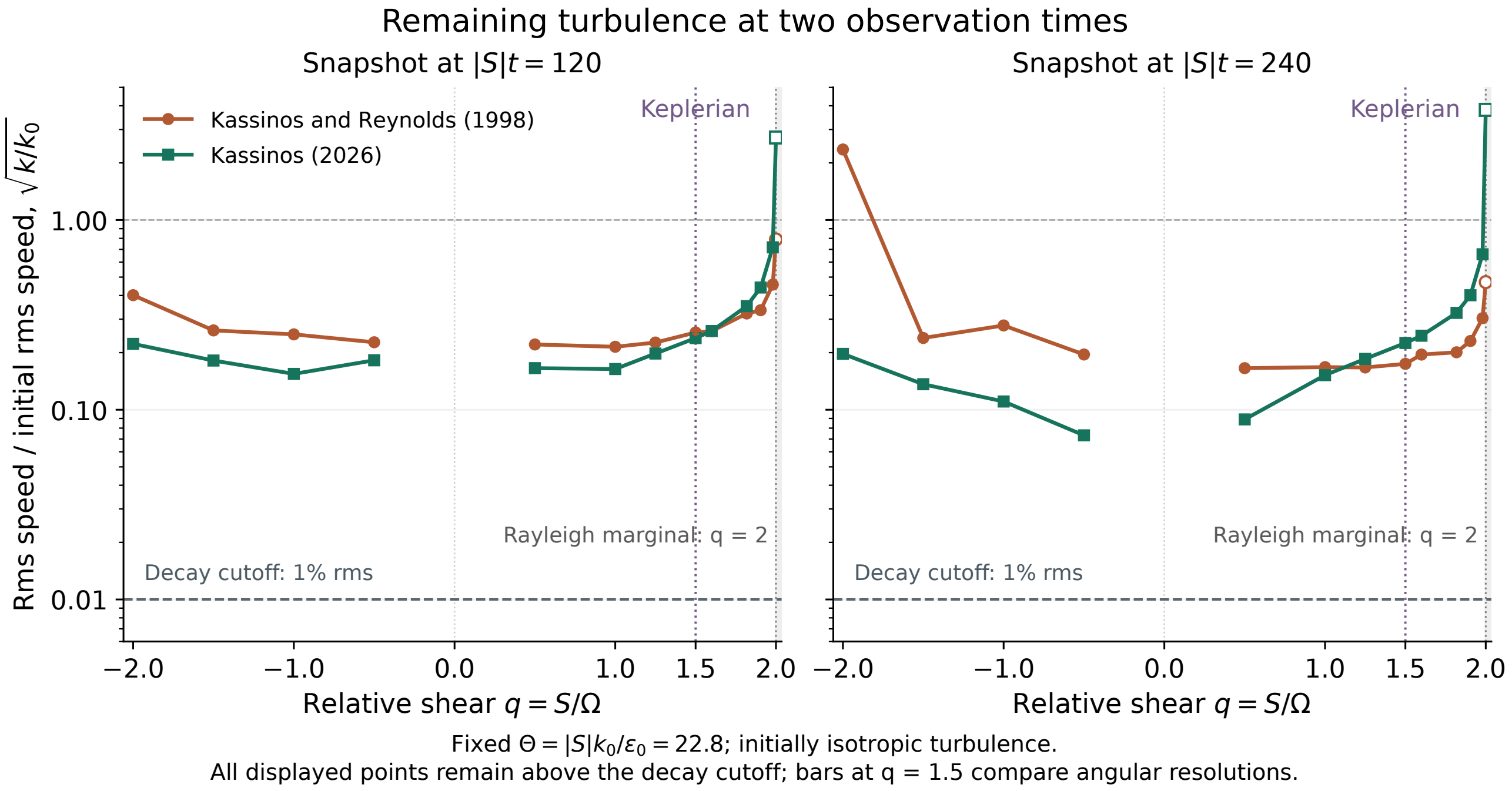
\comparisonfigure{7}{Remaining rms amplitude at two observation times in the secondary signed-shear survey. Orange circles denote the Kassinos and Reynolds (1998) closure and green squares the Kassinos (2026) closure, at fixed $\Theta=22.8$. They are finite-time snapshots, not equilibrium branches. The Keplerian point is separated from $q=2$, and the short bars there compare angular resolutions. The other shear samples have no matched angular refinement.}

The near-marginal calculations are more sensitive to closure, sampling, and observation horizon than the sampled Keplerian case. That sensitivity does not locate a converged boundary on this secondary slice. The separate comparison in Section~\ref{sec:branches} uses $\Theta=2.36$, three angular grids, and a declared late-window diagnostic to bracket a change in energy trend near $\chi=1$. Keeping the two comparisons distinct preserves the useful conclusion: the tested Keplerian trajectories are on the declining side, while a finite-time amplitude curve alone does not identify an asymptotic phase boundary. The additional controls are retained in Appendices~\ref{app:secondary-limits} and~\ref{app:boundary}.

\section{Physical interpretation and scope}\label{sec:discussion}

\subsection{The maintenance question and the reach of the results}

The common question is whether an already present turbulent field continues to extract enough energy from Keplerian shear to maintain itself. The calculations give several kinds of answer. The two specified Kassinos and Reynolds (1995) treatments reach the declared depletion criterion despite their different transients. The matched trajectories of the Kassinos (2026) closure continue to decline over their computed late intervals but remain above that criterion. The analytical branch calculations locate the endpoints of particular growing normalized states, and their agreement with the Kassinos (2026) numerical bracket connects those states to a broader initial-value calculation. Our estimate for the Garaud and Ogilvie (2005) closure supplies a stronger result within its own homogeneous closure: every finite realizable initial stress decays to zero under the stated coefficient and fixed-length assumptions.

These results should be compared through the question each answers. A cutoff crossing classifies a computed trajectory over its declared horizon. A branch endpoint describes a family of solutions. A global Lyapunov estimate constrains every admissible trajectory of the specified system. Agreement between the branch endpoint and numerical bracket is substantive, but it neither proves attraction to the constructed branch nor turns the numerical bracket into a global stability theorem. Conversely, the global theorem for one closure does not establish the physical fidelity of that closure's stress redistribution. The historical and fluid-data comparisons remain an independent part of the assessment.

The Keplerian point \(\chi=4/3\) lies above the sampled Kassinos (2026) transition bracket near \(\chi=1\). For the Kassinos and Reynolds (1995) strain-axis-relative treatment the observed change of late sign lies closer to Keplerian rotation, between the sampled ratios \(1.18\) and \(1.20\). These comparisons use the stated initial conditions and observation windows.

\subsection{Nonlinear redistribution can prolong extraction without maintaining it}

A transient increase in energy demonstrates that the evolving stress can draw power from the shear for a time. Maintenance requires that this process continue as the structure changes and the initial turbulent field is depleted. Nonlinear interactions matter because they redistribute energy among components and alter the correlations that determine production. In the homogeneous energy budget they do not supply an independent source of total fluctuation energy. Their role is to organize continued extraction from the mean flow while loss remains active.

The Kassinos and Reynolds (1995) sensitivity illustrates this distinction directly. Changing the slow organizing direction retains a larger eddy-axis tilt and prolongs the stress contribution that produces positive shear work. During the temporary recovery, production exceeds dissipation. Both dissipation and energy are greater than in the baseline at the common saved positive times, so the delayed decay is associated with increased extraction, partly offset by increased loss. Production subsequently falls below dissipation and later changes sign. The altered reorientation delays the loss of energy supply but does not prevent it on the computed trajectory. The differentiated stress budget gives the mechanism behind the shared cutoff classification; its detailed decomposition is retained in Appendix~\ref{app:regrowth-mechanism}.

Negative shear work supplies most of the instantaneous decline at both Kassinos and Reynolds (1995) cutoff crossings and in both Kassinos (2026) late windows. In those runs the modeled terminal loss has by then become very weak. Negative production then means that fluctuations return energy to the maintained mean shear. Coriolis acceleration remains an exchange mechanism among velocity components rather than a separate sink of total energy. Following the signed production is therefore essential. A small dissipation rate, a slowly changing amplitude, or a late oscillation cannot identify a maintained turbulent budget on its own.

The unambiguous scalar quantities are production and total modeled loss. A structural closure's remaining stress evolution need not admit a unique decomposition into the physical pressure--strain and viscous dissipation tensors of a DNS. The particle-model effective-gradient remainder is therefore retained as a modeled contribution rather than partitioned arbitrarily into those physical tensors. A resolved fluid calculation can test the individual component transfers directly; a published total-energy history cannot provide that test. The Kassinos and Reynolds (1998) implementation reports its rapid pressure contribution and its unsplit nonlinear remainder separately.

\subsection{Why the scale equation matters to the late-time limit}\label{sec:late-physical-interpretation}

The Lyapunov comparison identifies a structural difference between the models. In the Garaud and Ogilvie (2005) closure, a prescribed finite length makes the nonlinear loss proportional to $k^{3/2}/L$. Energy bounded away from zero therefore retains a positive nonlinear damping rate. The weighted norm and its energy bounds use that relationship to force decay, including when the explicit molecular-viscosity term is set to zero. The modeled turbulent loss remains active in that limit. At Keplerian shear with the nominal closure coefficients the asymptotic energy is \(57.1935\,L^2/t^2\) to the precision shown, with \(P/\varepsilon\to225/412\). At the equilibrium boundary the slower order is \(t^{-2/3}\).

In the Kassinos and Reynolds (1995) reconstruction, production cancels from the logarithmic derivative of \(\varepsilon/k^{3/2}\). On a bounded global trajectory with positive energy and dissipation, the integrated loss can grow at most logarithmically in time. Both the mean loss and the signed mean stress consequently vanish.

In the Kassinos (2026) closure the structural factor and the independently evolving frequency together determine the loss. The two isotropic runs reach very weak modeled dissipation while shear continues to remove fluctuation energy. Their later evolution depends on the signed stress as well as the loss rate.

By \(St=400\), modeled dissipation totals \(1.1041\,k_0\) and \(1.1023\,k_0\), with net shear work of \(+0.1036\,k_0\) and \(+0.1022\,k_0\) in the 2,816-ray and 6,336-ray runs (trapezoidal sums that close the budget to within \(0.002\,k_0\)). In the exact four-band equations continued from the reconstructed final saved state of the 2,816-ray run, energy falls by a further \(24.45\%\) by the time a third pair of low-wavenumber packets has crossed outward into the next wavenumber band, near \(St=2.5\times10^{10}\) (Appendix~\ref{app:late-state-review}).

A positive residual energy in either isotropic run, if established, would be a result for the high-Reynolds-number closure of Kassinos (2026) alone. That closure omits molecular viscosity. A residual with zero shear production and zero modeled loss would carry no radial angular-momentum flux through the Reynolds stress and would extract no power from Keplerian shear. In disk gas, molecular viscosity converts the kinetic energy of velocity gradients into heat. Even weak viscosity can therefore change the energy budget over times much longer than the shear time.

The distinction is explicit for the vertical velocity field \(\boldsymbol u'=(0,0,A\cos Kx_2)\) in the comparison coordinates. It has no shear production, Coriolis coupling or nonlinear self-advection. Its inviscid energy stays constant. At fixed wavenumber \(K>0\) and molecular viscosity \(\nu>0\), its energy is \(k_0\exp(-2\nu K^2t)\), with a viscous energy-decay time \((2\nu K^2)^{-1}\). For this field the limits of infinite time and vanishing viscosity do not commute.

In the two isotropic runs, the measured late decline comes predominantly from energy returned to the mean shear. The packets have also reached large wavenumbers, where a given viscosity damps energy more rapidly. Appendix~\ref{app:viscous-scope} evaluates that additional loss on the saved modes for a specified viscosity. Determining the subsequent evolution of a disk flow would require including the viscous term in the dynamics.

\subsection{Complementarity with nonlinear fluid simulations}

Direct numerical simulation evolves the nonlinear velocity field and its pressure response. At a specified viscosity, domain, and resolution, it can measure the production, pressure redistribution, dissipation, and spatial organization required for maintenance. A closure evolves a reduced statistical description and makes constitutive assumptions about some of those exchanges. Their relationship is most useful when both approaches test the same physical mechanism and compare more than the total energy.

The difficulty for simulations of subcritical turbulence is that resolving a transient is not enough. The calculation must also retain the structures and interactions that could regenerate disturbances extracting energy from the shear. \citet[Sections 3.4 and 4.4]{Lesur2005} distinguished physical loss of turbulence from loss caused by inadequate resolution, and distinguished resolution of the regeneration scales from resolution of the dissipative scales. These are separate requirements. A computation that captures an early energy increase can still fail to retain a possible feedback process over the longer time needed to test maintenance. This motivates separate Reynolds-number and resolution checks; it does not establish that every decaying Keplerian calculation is underresolved.

Later work illustrates the cost. In the axially periodic quasi-Keplerian calculations of \citet{Shi2017}, the largest listed mesh was $2048\times768\times512$ at a shear Reynolds number of $101\,576$, with a restricted azimuthal extent. The authors refined the spatial resolution, examined spectra, and reduced that extent to limit computation time. The represented physical domain and smallest resolved scales were therefore both part of the numerical design. Searches for nonlinear coherent states face related limitations. \citet{Rincon2007} documented resolution and memory limits in nonlinear continuation, a method different from time-stepping DNS, and distinguished failure to locate a state from proof that no such state exists.

A structure-based closure makes controlled calculations of the maintenance budget practical at a different level of description. The state retains selected information about orientation and, in the Ray--Column formulation, radial scale. The equations evolve that information together with the stress and modeled loss. Computational cost is set by the representation of this statistical population rather than by resolving every dissipative Fourier mode of a velocity field. This permits long integrations and explicit analysis of how the retained structure changes shear work and loss. The exact energy requirements established in Section~\ref{sec:maintenance-conditions} continue to apply even though the constitutive model used to evaluate the transfers is approximate.

The reduction makes assumptions visible. The earlier particle model conditions its structural response on orientation; the later model retains scale-dependent populations and changes the evolution that supplies their energy loss. Their comparison therefore tests the consequences of both structural conditioning and scale dynamics. It does not isolate a radial-resolution effect, and their shared effective-gradient machinery means that they are not independent descriptions of nonlinear turbulence. These features are part of the interpretation of the comparison, not defects that can be removed by increasing the quadrature alone.

Numerical refinement of a closure and spatial refinement of DNS address different uncertainties. Angular, radial, and timestep checks test whether a specified reduced system has been solved consistently. They cannot establish that its modeled nonlinear transfers represent the fluid. DNS resolves those transfers within its physical and numerical setup, but a finite-domain calculation cannot establish behavior at every Reynolds number or for every admissible disturbance. Agreement between the two approaches in signed shear work, component redistribution, and decay would therefore be more informative than agreement in energy alone. Disagreement can identify whether the relevant issue lies in the stress response, the loss prescription, the retained structure, or the physical regime of the comparison.

The present work uses this complementarity in a limited but concrete way. The 2006 benchmark checks the rapid response and initial amplification; the nonlinear budgets distinguish extraction from loss; the later model comparison shows how independent scale evolution changes the tail. The analytical constructions explain which dynamical conclusions follow from the specified equations. Together they turn the maintenance question into a set of transfers and assumptions that a sufficiently resolved fluid calculation can examine directly.

\subsection{Relation to numerical and laboratory evidence}

The literature addresses several different stages of the maintenance problem. Linear transient-growth calculations establish how disturbances can extract shear energy temporarily. A proposed nonlinear regeneration mechanism must additionally replenish suitable disturbances. Calculations beginning with an already turbulent field test whether that field survives, while laboratory measurements test the transport generated under their particular boundary conditions. Keeping those questions separate is necessary when comparing them with the present homogeneous closures.

\citet{Lesur2005} found increasingly severe numerical requirements in the stable anticyclonic regime and inferred inefficient transport even from optimistic extrapolations toward Keplerian rotation. \citet{Shen2006} resolved transient wave growth but found that three-dimensional vortices decay in unstratified disk calculations. \citet{Rincon2007} examined nonlinear regeneration and showed why the familiar self-sustaining process of nonrotating shear cannot simply be continued into the quasi-Keplerian regime. These results concern the feedback needed after the initial amplification, beyond the restoring linear epicyclic response.

Large linear amplification remains compatible with that difficulty. \citet{Maretzke2014} found optimal energy amplification scaling as the two-thirds power of the shear Reynolds number at high Reynolds number in linearly stable Taylor--Couette flow. Their optimal disturbances became increasingly axially invariant in the corotating Rayleigh-stable regime. The result establishes a source of finite-time gain, while maintenance requires continued nonlinear regeneration and a sustained energy budget. The same distinction applies to transient growth in the closures considered here.

Starting with fully developed turbulence offers a direct test of survival. \citet{Ostilla2014} switched an axially periodic Taylor--Couette flow into the stable regime and observed damped oscillations and decay for initial shear Reynolds numbers up to about $10^5$. \citet{Shi2017} considered the complementary possibility that initially turbulent fields might excite the relevant disturbances poorly. Their three-dimensional, axially periodic simulations began with optimal linear perturbations and small random disturbances. At the tested quasi-Keplerian rotation number $R_\Omega=-1.2$ in their Taylor--Couette convention, finite perturbations produced transient turbulence that subsequently decayed at shear Reynolds numbers of order $10^5$. These preparations probe different routes into the same late-time maintenance question.

\citet{Zhuravlev2018} proposed a regeneration route connecting transiently amplified shearing structures to three-dimensional cross-rolls. Their nonlinear calculations demonstrated transition in cyclonic flow representing an accretion-disk boundary layer, with substantial dependence on the box height. Their estimated Keplerian transition Reynolds number, $R_T\lesssim10^8$, assumes that the cross-roll feedback also operates there. It is an extrapolation rather than a demonstrated Keplerian turbulent state. The energetic requirement remains the same: the proposed feedback must maintain the stress and redistribution needed to replace losses after the initial fluctuation energy has been depleted.

Laboratory experiments add a different constraint. Controlled quasi-Keplerian measurements found small or statistically insignificant bulk transport at Reynolds numbers of order $10^6$ \citep{Ji2006,Schartman2012}. \citet{Edlund2014} tested finite disturbances while controlling the axial boundaries. \citet{Lopez2017} showed numerically that turbulence generated by those boundaries becomes increasingly confined to boundary layers as the bulk relaminarizes. \citet{JiGoodman2023} emphasize the need to distinguish boundary-generated fluctuations from turbulence maintained by the interior radial shear. These experiments retain radial walls and curvature, so their evidence constrains maintenance without reproducing a homogeneous shearing box.

Recent work sharpens that boundary distinction. \citet{Mishra2026} studied split-endcap flows up to Reynolds number $\mathrm{Re}=2\times10^5$ and found boundary fluctuations together with an appreciably modified rotation profile, while the bulk remained nearly independent of axial position and Rayleigh stable overall. Their main survey was axisymmetric, with additional three-dimensional checks at lower Reynolds numbers finding axisymmetric dominance. The nonlinear axisymmetric stability result of \citet{Lee2025}, discussed earlier, supplies a different kind of information: kinetic energy can grow transiently within a decreasing energy--Casimir functional. Neither result is an unrestricted statement for three-dimensional nonaxisymmetric disturbances. They reinforce the usefulness of specifying both the maintained energy budget and the class of states to which a conclusion applies.

\subsection{Fluctuation amplitude and transport}

To express the incompressible result in disk units, introduce a reference sound speed $c_s$ and define $\alpha_R=R_{xy}/c_s^2$ and $\mathcal M_{\rm 3D}^2=2k/c_s^2$, using the physical disk coordinates of Section~\ref{sec:local-model}. Then
\begin{equation}
\alpha_R=\frac{\mathcal M_{\rm 3D}^2}{2}\frac{R_{xy}}{k}.\label{eq:alpha}
\end{equation}
The stress-to-energy ratio, including its sign, is therefore as important as the fluctuation amplitude. For a statistically stationary balance with positive mean loss and constant \(S,c_s\), averaging gives
\[
 \overline{\alpha_R}=\frac{\overline{\varepsilon}}{S c_s^2}
 =\frac{\overline{\mathcal M_{\rm 3D}^2}}{2S\tau_{\rm av}},
 \qquad \tau_{\rm av}=\frac{\bar k}{\overline{\varepsilon}} .
\]
The unaveraged specialization holds when production balances dissipation pointwise. With $\nu_{\rm eff}=R_{xy}/S$, the corresponding viscosity convention is $\alpha_\nu=\nu_{\rm eff}\Omega/c_s^2=\alpha_R/q$.

The sign changes in the computed production demonstrate why an appreciable remaining velocity amplitude does not by itself identify outward transport or turbulent maintenance. The present calculation leaves homogeneous shear as the only energy source after the initial forcing is removed. Stratification, thermal processes, magnetic fields, self-gravity, or continuing external stirring introduce other possibilities. Applying the result to a disk requires identifying which process maintains its stress and how that process enters the energy budget.

\section{Conclusions}
\label{sec:conclusions}

None of the computed Keplerian trajectories shows a sustained balance between energy supplied by the mean shear and energy lost to modeled dissipation. Nonlinear redistribution can temporarily renew energy extraction from the shear by changing the Reynolds stress. For the homogeneous closure of Garaud and Ogilvie (2005), we prove decay at Keplerian shear with the nominal closure coefficients for every finite realizable initial stress.

In our reconstruction of the closure of Kassinos and Reynolds (1995) at \(\chi=4/3\) and \(\Theta=2.36\), both treatments of slow eddy-axis reorientation reach the energy cutoff \(k/k_0=10^{-4}\). The absolute-vorticity treatment crosses after about 150 shear times. Strain-axis-relative reorientation prolongs positive shear production, permits temporary energy recovery and delays the crossing to about 380 shear times. On both histories the modeled eddy-axis fourth moment predicts negative averages for some squared functions of axis orientation, even though the saved Reynolds stresses stay positive definite. Projecting onto realizable fourth moments at the same eddy-axis second moment delays the absolute-vorticity crossing by about three shear times and the strain-axis-relative crossing by less than one hundredth of a shear time. Both depletion classifications survive, although the normalized stress in the late baseline remains sensitive to the repair. The baseline also depends on the inherited rapid coefficient \(C_5\). Beyond these two histories, every global solution of the reconstruction with bounded positive energy, positive dissipation and nonnegative rotation contraction has vanishing long-time mean dissipation and signed shear production. Under these modeling choices, Keplerian shear cannot sustain a balance with positive mean dissipation along any such solution. In both numerical runs the energy falls below the cutoff and stays below it through the end of the integration. An analytical proof that \(k(t)\to0\) as \(t\to\infty\) for these trajectories remains open.

We prove that the Kassinos (2026) closure admits no dissipative equilibrium with all spectral wave packets stationary when shear is nonzero and loss allocation and matching are regular. Whether evolving packets can sustain a balance between positive mean shear production and positive mean dissipation remains open.

By 400 shear times, both initially isotropic Keplerian runs with this closure retain less than \(0.2\%\) of their initial energy. By then, modeled dissipation has removed about $1.1k_0$ in each run, more than the initial energy, because the shear has supplied about $0.1k_0$ in net work. After about 670,000 shear times, the coarse run retains about \(0.09\%\) of its initial energy and the fine run about \(0.12\%\). Over their final observation windows, negative shear production dominates the decline as the fluctuations return energy to the mean flow and modeled dissipation becomes weak. Both runs stop above the \(10^{-4}\) cutoff. Their ultimate energy limits remain open within this closure. A residual with zero shear production could not lead to angular momentum transport in Keplerian disks. In a physical disk, molecular viscosity would gradually dissipate the kinetic energy of residual shearing motions in the gas, a loss this closure omits (Section~\ref{sec:late-physical-interpretation}).

The analytical endpoints at \(\chi=1\), or \(S/\Omega=2\), describe particular families of solutions. In our reconstruction of the Kassinos and Reynolds (1995) closure, the rank-one family approaches that endpoint with finite normalized dissipation and growth before the prescribed slow direction changes. In the closure of Kassinos (2026), the local positive-frequency paired branch approaches zero frequency and growth continuously, with \(g\sim\sqrt{2(1-\chi)}\) as \(\chi\to1^-\). For initially isotropic populations, all three angular grids show late growth at \(\chi=0.9999\) and late decline at \(\chi=1.0001\) over the sampled windows. These two rotation ratios bracket the local paired-family endpoint. Establishing a critical rotation ratio for the full closure would require an argument beyond these sampled signs.

For the homogeneous closure of Garaud and Ogilvie (2005), every finite realizable initial stress decays to zero when \(D=\chi(\chi-1)\ge C_2/(6C_1)\). The weighted stress norm cancels the rapid exchange and controls the competition between redistribution and loss. The prescribed length \(L\) keeps modeled loss proportional to \(k^{3/2}/L\), even at zero molecular viscosity. The closures of Kassinos and Reynolds (1995) and Kassinos (2026) evolve their loss scales independently, so this fixed-length estimate does not settle their energy limits. For nonzero realizable initial stress at zero molecular viscosity, the strict range \(D>C_2/(6C_1)\) gives \(t^2k\to2L^2/\delta^2\), with \(\delta=C_1-C_2/(6D)\). Under the same initial-stress and viscosity assumptions, \(k\) has order \(t^{-2/3}\) at \(D=C_2/(6C_1)\). At Keplerian shear with the nominal closure coefficients and nonzero realizable initial stress, the inviscid limit of \(t^2k\) is about \(57L^2\), with \(R/\operatorname{tr}R\to\operatorname{diag}(20,5,8)/33\) and \(P/\varepsilon\to225/412\).

These closure results give fluid simulations quantitative tests of how much energy shear supplies, how much the fluctuations return, and how much dissipation removes. The Lean certificates in Appendix~\ref{app:lean-algebra} check selected algebraic steps in the analysis.

\section*{Acknowledgments}
The author guided this research, which was carried out with AI systems. The analysis was carried out by Astra 6.2 and ChatGPT Pro. Opus 5.5 provided editorial assistance. Fable 5.2 audited the manuscript, independently reviewed our fourth-moment repair for the Kassinos and Reynolds (1995) reconstruction, and checked the finite-time energy enclosure of Appendix~\ref{app:late-state-review} by a separate covariance calculation.

\section*{Reproducibility}
The technical appendices give the model definitions, fixed coefficients,
source interpretations, initial conditions, spectral choices, integration
protocols, diagnostic definitions and numerical checks used for the results.
The guide that follows identifies where each calculation is documented.
The editable sources include the manuscript equations and tables. Appendix~\ref{app:late-state-review} identifies the companion proof and checkpoint checks for the finite-time continuation.

The Kassinos and Reynolds (1995) specification and historical discrepancies are stated in
Appendix~\ref{app:1995-reconstruction}; packet constructions and the full
shear-transition protocol are in Appendices~\ref{app:local-fixed-point}--\ref{app:full-shear-threshold}.
Appendices~\ref{app:model-details} and~\ref{app:closure-definitions} give the
implementation-level mathematical definitions and numerical choices.
The saved-state molecular-damping diagnostic is in Appendix~\ref{app:viscous-scope}.
Appendix~\ref{app:lean-algebra} states the versions, assumptions
and scope of the certificates. It reproduces the Lean source of the first 20 declarations. The ancillary material includes the three Lean files, their unified checker and the replay records for all 31 declarations.

Published curves are distinguished from the calculated trajectories.
Digitized ordinates are readings of printed figures, not original simulation
time series. Missing historical inputs and deleted source histories are
identified where they limit reproduction. The cutoff is applied to physical
energy and introduces no energy floor. The unresolved Kassinos (2026) limit and the
historical-reproduction discrepancies remain part of the reported result.

\clearpage
\section*{Guide to the technical appendices}
\phantomsection\addcontentsline{toc}{section}{Guide to the technical appendices}
The main text develops the physical argument and its results. The appendices
make the supporting calculations explicit: the model conventions, input
choices, numerical protocols, source comparisons, analytical constructions,
and limits of the verification are given here in editable form. The checkpoint proof and its interval checks accompany Appendix~\ref{app:late-state-review}.

\begin{center}\small
\begin{tabularx}{\linewidth}{@{}>{\raggedright\arraybackslash}p{0.13\linewidth}>{\raggedright\arraybackslash}X@{}}
\toprule
Appendix & Contents and purpose\\
\midrule
\ref{app:equal-stress}--\ref{app:transient} & Exact flow examples: equal stresses with different structural responses, and transient amplification with its signed stress.\\
\ref{app:1995-reconstruction} & Specified Kassinos and Reynolds (1995) reconstruction, fixed coefficients, historical input ambiguities, observer checks, coefficient sensitivity, and source and repaired fourth-moment histories with their cutoff and stress comparisons.\\
\ref{app:boundary} & Controls on initial timescale, angular resolution and the apparent near-marginal transition.\\
\ref{app:local-fixed-point}--\ref{app:full-shear-threshold} & Fixed-point exclusions, growing packet families, unstable-mode continuations and the full Kassinos (2026) shear-transition protocol.\\
\ref{app:2026-zero-vorticity} & Structure-dependent reorientation at zero absolute vorticity.\\
\ref{app:viscous-scope} & Molecular-damping diagnostic applied to saved states, with its scope distinguished from a new trajectory.\\
\ref{app:lean-algebra} & Checked algebra, version details, assumptions, the Lean source of the first 20 declarations and the 31 declarations in the ancillary archive.\\
\ref{app:model-details} & Rapid limit, secondary scale equation, declared spectrum, numerical integration and acceptance checks.\\
\ref{app:secondary-records} & Benchmark normalization, recovered curves, tables, budgets and secondary particle comparisons.\\
\ref{app:closure-definitions} & Model definitions and the matched primary initialization, coordinates, normalization and cutoff.\\
\ref{app:analytical-details} & Strict and boundary energy limits, normalized Garaud and Ogilvie (2005) equilibria, both Kassinos and Reynolds (1995) counterexamples and all scale-identity consequences.\\
\ref{app:branch-details} & Compact guide to the checks supporting the main-text analytical branch derivations.\\
\ref{app:late-state-review} & Physical budgets of the isotropic Kassinos (2026) runs, the continuum rapid comparison, and the finite-time energy enclosure from the reconstructed coarse checkpoint.\\
\bottomrule
\end{tabularx}
\end{center}

Equations, figures and tables in the main text are numbered in order of
appearance. Appendix identifiers include their letter. Some equations are
restated so that the detailed calculations can be read independently; their
coefficients, signs and assumptions are unchanged. The Kassinos and Reynolds (1995) jetal fraction
written as $\varphi$ in the main narrative is written as $\phi$ in the
supporting derivations. The two forms $\epsilon$ and $\varepsilon$ denote the same dissipation rate. In the particle-model appendices, $\mathcal X$ and $\mathcal X_{\rm eff}$ are the raw and corrected factors called $X$ and $X_{\rm eff}$ in Section~\ref{sec:models}; the branch calculations use the local abbreviation $X=\mathcal X_{\rm eff}$. The RC scalar $\phi$ is $\varphi_{\rm RC}$, not the Kassinos and Reynolds (1995) jetal fraction. The loss clock $\mathcal E(T)$ is the $E(T)$ of Section~\ref{sec:criterion}. Scalars, tensors and coefficients reused in different reductions are identified locally; they do not share values merely because their letters coincide. Coordinate changes, physical energy and
normalized shape are distinguished at each calculation.

Our bounded-energy result for the Kassinos and Reynolds (1995) reconstruction controls mean shear work and loss. The regular-domain proof excludes ordinary dissipative packet equilibria in the Kassinos (2026) closure. For the fixed-length Garaud and Ogilvie (2005) closure we also obtain the inviscid strict limit \(t^2k\to2L^2/\delta^2\) and the \(t^{-2/3}\) equality-boundary rate. The appendix on the Kassinos and Reynolds (1995) reconstruction records depletion under the specified moment repair in both cases.
\space%
\clearpage
\appendix
\numberwithin{equation}{section}
\numberwithin{figure}{section}
\numberwithin{table}{section}

\section{Why identical Reynolds stresses can evolve differently}
\label{app:equal-stress}
The pressure field retains information that is absent from the velocity covariance. Taking the divergence of the fluctuation equations gives
\begin{equation}
\nabla^2\pi
=2\Omega\partial_xu_y+2(q-1)\Omega\partial_yu_x
-\partial_i u_j\,\partial_j u_i.
\label{eq:poisson}
\end{equation}
The inverse Laplacian makes the pressure response depend on the spatial arrangement of the velocity field. This is one reason that turbulence structure is useful in a one-point model \citep{Kassinos2001}.

An exact example makes the issue explicit. Let $A$ be a scalar velocity amplitude, $K>0$ a scalar wavenumber, and $\phi$ a phase uniformly distributed on $[0,2\pi)$. These local scalar symbols are unrelated to the Kassinos and Reynolds (1995) structure variables. Consider two phase-averaged initial fields,
\begin{equation}
\bm u^{(A)}=A\cos(Kx+\phi)\bm e_y,
\qquad
\bm u^{(B)}=A\cos(Kz+\phi)\bm e_y.
\label{eq:pair}
\end{equation}
Both are divergence-free and statistically homogeneous. They have identical initial velocity statistics,
\begin{equation}
R_{yy}=A^2/2,\quad R_{ij}=0\text{ otherwise},\quad
k=A^2/4,\quad \varepsilon=\nu K^2A^2/2,
\label{eq:pairstats}
\end{equation}
and the same full initial dissipation tensor, written here as $\Dij_{ij}=D_{ij}=2\nu K^2R_{ij}$. Their scalar wavenumbers and total enstrophies are equal, and the nonlinear advection term vanishes for each field.

For field A, pressure balances the radial Coriolis acceleration:
\begin{equation}
\pi^{(A)}=\frac{2\Omega A}{K}\sin(Kx+\phi),
\qquad \Pi_{xy}^{(A)}=-2\Omega R_{yy}.
\end{equation}
For field B, $\pi^{(B)}=0$ initially and $\Pi_{xy}^{(B)}=0$. Equation~\eqref{eq:rxy} then gives
\begin{equation}
\boxed{\dot R_{xy}^{(A)}(0)=0,\qquad
\dot R_{xy}^{(B)}(0)=2\Omega R_{yy}(0).}
\label{eq:pairresult}
\end{equation}
A deterministic instantaneous closure supplied with only $R_{ij}$, $k$, $\varepsilon$, a scalar length scale, and the common mean flow cannot reproduce both derivatives. The statement concerns exact representation of arbitrary admissible fields; a simpler closure can still be useful for a restricted family of turbulent states.

\begin{figure}[t]
\centering
\includegraphics[page=6,width=\linewidth]{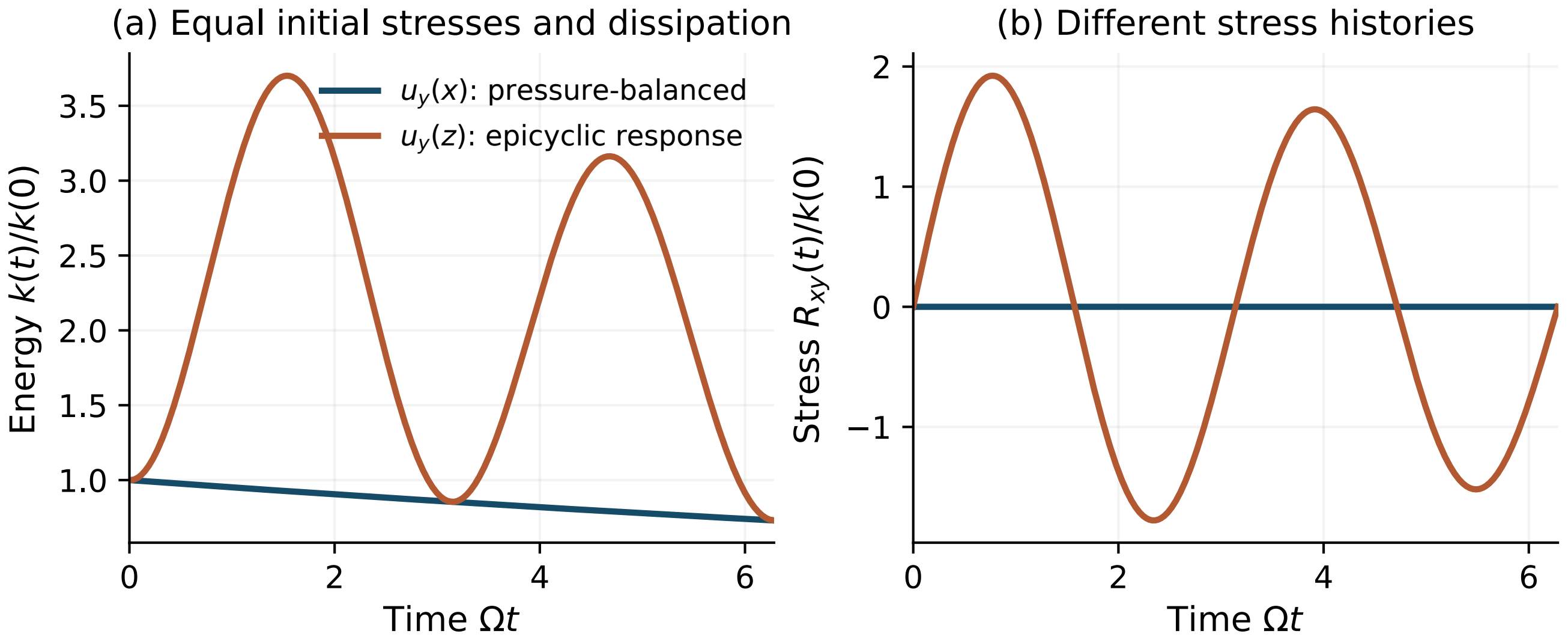}
\caption{Exact solutions for the two initially azimuthal fields in equation~\eqref{eq:pair}, with $q=3/2$ and $\nu K^2/\Omega=0.025$. Both start with the same Reynolds stresses and dissipation. The $x$-varying field remains pressure-balanced; the $z$-varying field develops epicyclic radial motion and a signed stress. The plotted curves are analytical mode solutions, not simulations of turbulence.}
\label{fig:pair}
\end{figure}

The two solutions can also be followed exactly at finite amplitude. Field A remains azimuthal and decays as $e^{-\nu K^2t}$. In field B,
\begin{align}
u_x^{(B)}&=\frac{2\Omega}{\kappa}A e^{-\nu K^2t}\sin(\kappa t)\cos(Kz+\phi),\\
u_y^{(B)}&=A e^{-\nu K^2t}\cos(\kappa t)\cos(Kz+\phi),\qquad u_z^{(B)}=0.
\end{align}
Hence
\begin{align}
\frac{k^{(A)}(t)}{k(0)}&=e^{-2\nu K^2t},\\
\frac{k^{(B)}(t)}{k(0)}&=e^{-2\nu K^2t}
\left[\cos^2(\kappa t)+\frac{2}{2-q}\sin^2(\kappa t)\right].
\label{eq:pairenergies}
\end{align}
Inviscid Keplerian field B reaches four times its initial ordinary kinetic energy, while its weighted epicyclic energy remains constant. This is reversible exchange with the background shear, not sustained turbulent production. Figure~\ref{fig:pair} displays the exact viscous solutions.

To describe the missing information, let $\bm k$ denote the Fourier wavevector, with components $k_a$, and let $\Phi_{ij}(\bm k)$ be a spectral covariance normalized so that $R_{ij}=\int\Phi_{ij}\,\dd^3k$. A simple directional measure is
\begin{equation}
\mathcal A_{ab}=\frac{1}{2k}\int
\frac{k_a k_b}{|\bm k|^2}\Phi_{ii}(\bm k)\,\dd^3k,
\qquad \mathcal A_{aa}=1.
\label{eq:direction}
\end{equation}
For field A, $\mathcal A=\bm e_x\bm e_x$; for B, $\mathcal A=\bm e_z\bm e_z$. This illustrative tensor distinguishes the two states immediately. The full structure-tensor and particle-representation approaches retain richer information. The example gives a concrete reason to keep that information before reducing the dynamics to one-point stresses.

\section{Transient amplification and the stress that accompanies it}\label{app:transient}
Nonaxisymmetry permits a different class of transient response, as emphasized in the Keplerian bypass literature \citep{Chagelishvili2003,Afshordi2005}. Consider a two-dimensional incompressible shearing wave with wavevector components $k_x,k_y,k_z$, $k_y\ne0$, and $k_z=0$. Define the positive initial tilt parameter $a=-k_x(0)/k_y$ and the instantaneous tilt $\eta(t)$ by
\begin{equation}
\frac{k_x(t)}{k_y}=-a+St\equiv\eta(t),\qquad a>0.
\end{equation}
Its initially leading wavevector swings through $k_x=0$ and becomes trailing. Let $\zeta=\partial_xu_y-\partial_yu_x$ be the perturbation vertical vorticity and $\widehat\zeta$ its Fourier amplitude. It obeys
\begin{equation}
\dot{\widehat\zeta}=-\nu(k_x^2+k_y^2)\widehat\zeta.
\end{equation}
Rotation drops out of the two-dimensional perturbation-vorticity equation because the background absolute vorticity is uniform. For a single incompressible mode the self-advection vanishes, so the solution is exact as well as a useful rapid-distortion benchmark. Related shearing-wave and nonlinear calculations are discussed by \citet{Umurhan2004} and \citet{Shen2006}.

Writing $s=St$ and $\mathrm{Re}_y=S/(\nu k_y^2)$, integration gives
\begin{equation}
G(s)\equiv\frac{k(s)}{k(0)}
=\frac{1+a^2}{1+(s-a)^2}
\exp\left\{-\frac{2}{\mathrm{Re}_y}
\left[(1+a^2)s-as^2+\frac{s^3}{3}\right]\right\}.
\label{eq:gain}
\end{equation}
The accompanying normalized stress is
\begin{equation}
\frac{R_{xy}}{k}=-\frac{2(s-a)}{1+(s-a)^2}.
\label{eq:wavecorr}
\end{equation}
It is positive before the swing, zero at the swing, and negative afterwards. Its inviscid peak magnitude saturates the realizability bound when $|s-a|=1$. The energy budget is satisfied identically, including the dissipation $\varepsilon=2\nu(k_x^2+k_y^2)k$.

\begin{figure}[t]
\centering
\includegraphics[page=7,width=\linewidth]{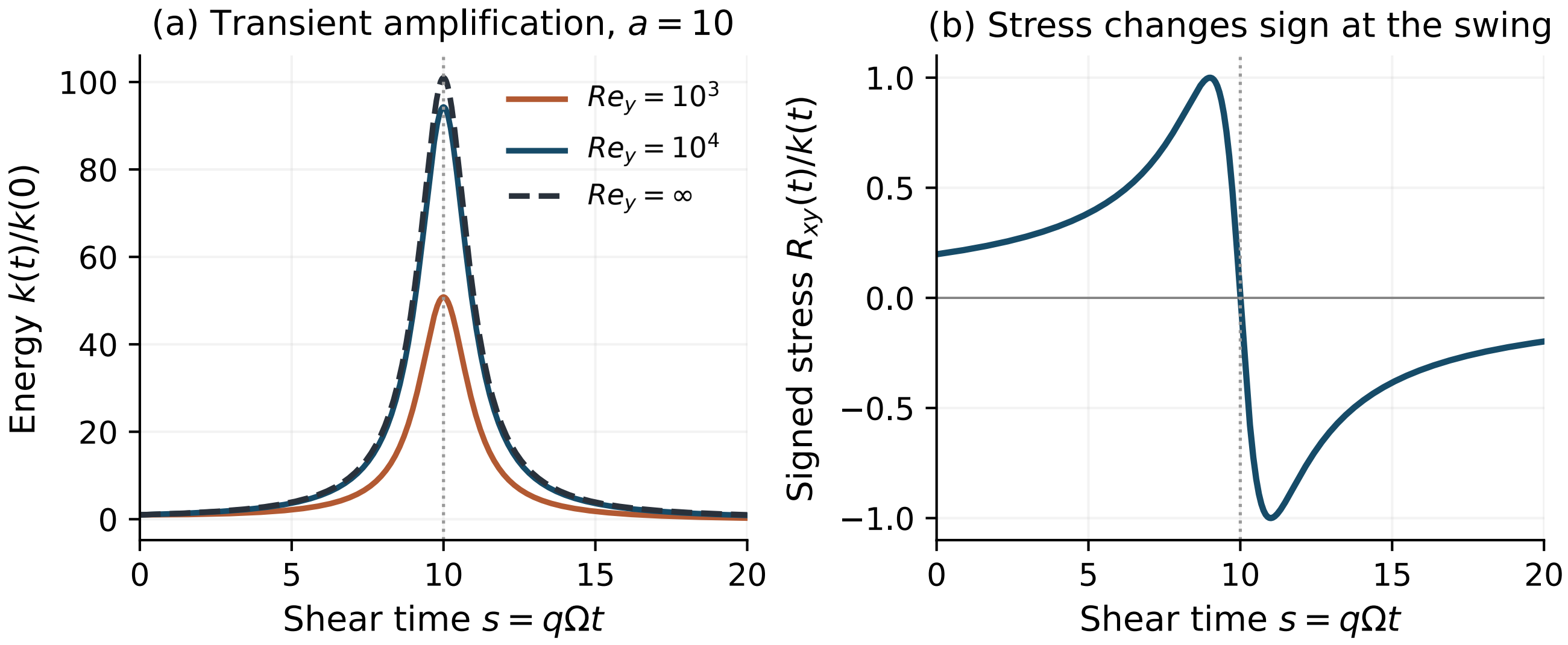}
\caption{Exact two-dimensional shearing-wave solution with initial tilt $a=10$. Left: energy amplification for the stated shear-based Reynolds numbers $\mathrm{Re}_y=S/(\nu k_y^2)$. Right: the normalized signed stress, common to all three curves. The dotted line marks $k_x=0$. Large transient amplification can coexist with a later reversal of transport; the calculation contains no nonlinear regeneration of fresh leading waves.}
\label{fig:transient}
\end{figure}

At the swing,
\begin{equation}
G(a)=(1+a^2)\exp\left[-\frac{2}{\mathrm{Re}_y}\left(a+\frac{a^3}{3}\right)\right].
\label{eq:swinggain}
\end{equation}
For $a=10$, this gives $G(a)=101$ in the inviscid limit, about $94.3$ at $\mathrm{Re}_y=10^4$, and about $50.8$ at $\mathrm{Re}_y=10^3$. These are calculated benchmark values, not measured disk parameters. For the two finite Reynolds numbers illustrated, the maximum occurs slightly before the swing. More generally, putting \(u=a-s>0\) in Eq.~\eqref{eq:gain} shows that growth requires \(\mathrm{Re}_y>(1+u^2)^2/u\). The right-hand side has minimum \(16\sqrt3/9\) at \(u=1/\sqrt3\). At or below that Reynolds number the largest energy is the initial energy. Figure~\ref{fig:transient} shows both the gain and the sign of the stress.

In the inviscid example $G(2a)=G(0)=1$, so integrating equation~\eqref{eq:energy} shows that the stress integrated over this symmetric leading-to-trailing passage is zero. At positive viscosity the same wave eventually decays. A higher Reynolds number permits larger or longer-lived amplification, but a sustained turbulent state requires continuing nonlinear regeneration of favorable structures.

The strictly two-dimensional, unforced problem with a constant-vorticity background has a stronger restriction. Its perturbation enstrophy satisfies
\begin{equation}
\frac{\dd}{\dd t}\frac{\avg{\zeta^2}}{2}
=-\nu\avg{|\nabla\zeta|^2}.
\label{eq:2denstrophy}
\end{equation}
Under the adopted periodic or shearing-periodic conditions, a nonzero, spatially varying stationary state therefore cannot be maintained at positive viscosity. A sustained regeneration mechanism must escape both the axisymmetric and the strictly horizontal two-dimensional restrictions considered here. Prolonged two-dimensional transients are not excluded.

\setlength{\bibsep}{2pt plus 0.5pt minus 0.5pt}
\section{The reconstructed Kassinos and Reynolds (1995) nonlinear baseline}
\label{app:1995-reconstruction}
Before the preserved specification, we fix its source notation:
$\mathsf A=(a_{ij})$ is the normalized eddy-axis tensor, $\phi$ is the
jetal fraction denoted $\varphi$ in the main text, and $\mathsf\Omega$ is
the antisymmetric tensor of absolute mean angular velocity (half the
absolute vorticity). The source symbol $q^2=2k$ denotes mean-square
fluctuation speed, not the disk shear parameter $q=S/\Omega$.
TF-61 denotes the Stanford report of \citet{Kassinos1994}.
The coefficients $\alpha,C_e,C_\phi,C_\gamma$ govern slow structural
randomization, reorientation and scalar relaxation; $C_s,C_0,C_\Omega$
govern the production, nonlinear-loss and rotation terms of the dissipation
equation. $C_1,\ldots,C_5$ label the source's rapid scalar terms, and
$C_d$ the dilatation term. They are coefficients of the Kassinos and Reynolds (1995) closure,
not the identically named coefficients of other closures.
Here and in the following historical comparisons, $a$ is a reference
rate, $g=S/a$ and $f=2\Omega/a$ are forcing ratios, and $e=\varepsilon/(ak)$.
The local scalars $f,g$ are distinct from the circulicity tensor and
energy-growth rate used elsewhere. RMS denotes root-mean-square difference;
ODE denotes ordinary differential equation and DOP853 its eighth-order
explicit Runge--Kutta integrator. The specification below is preserved
byte-for-byte.

\subsection{Frozen specification and comparison policy}
\label{app:1995-specification}
We adopt version~1 of the \emph{specified reconstruction of the 1995 closure}, frozen on 28~November~2026. The specification fixes the equations, constants, source interpretations and comparison protocols before further analysis. It identifies the model studied here; it does not claim recovery of the unpublished historical implementation. The source package records the specification and SHA256 identities of its source PDFs, implementations and validation evidence. Future scientific changes require a separately justified revision. No coefficient, initial ratio or convention is selected to improve a plotted match.

The model is the one-point eddy-axis closure of \citet{Kassinos1995}, with rapid scalar equations and the singular fourth-moment model from \citet{Kassinos1994}. The fourth-moment coefficient retains the negative sign in TF-61 Eqs.~(5.7.32) and (G.3.40). The fixed constants are
\begin{center}
\begin{tabular}{lrrrrrr}
\toprule
Slow and scale terms & $\alpha$ & $C_e$ & $C_\phi$ & $C_\gamma$ & $C_s$ & $C_0$ \\
Values & $1.8$ & $-0.35$ & $1.3$ & $2.8$ & $3$ & $11/6$ \\
\midrule
Rapid and rotation terms & $C_1$ & $C_2$ & $C_3$ & $C_4$ & $C_5$ & $C_\Omega$ \\
Values & $5.9$ & $2$ & $7$ & $2.5$ & $3$ & $0.01$ \\
\bottomrule
\end{tabular}
\end{center}
The dilatation coefficient $C_d=4/3$ has zero contribution in these incompressible flows. The $C_4$ contraction also vanishes in the planar shear specialization. These zeros follow from the stated flow, not from omitting terms to improve agreement. The required rapid coefficient $C_5$ is absent from the 1995 list and is inherited as $3$ from TF-61. The printed dissipation radical is non-real for a nonzero antisymmetric rotation tensor and positive-definite eddy-axis tensor; the retained interpretation is the nonnegative contraction $\sqrt{-\operatorname{tr}(\mathsf\Omega^2\mathsf A)}$. Both choices remain disclosed source interpretations.

In benchmark coordinates $U_1=Sx_2$, we use $q^2=2k$, $r_{ij}=R_{ij}/(2k)$, $P=-SR_{12}$ and $\tau_{\rm slow}=k/\varepsilon$. For a fixed reference rate $a>0$, define $g=S/a$, $f=2\Omega/a$ and $e=\varepsilon/(ak)$. Rapid terms and the rotation-dependent dissipation use the absolute angular rate $(f-g)/2$, retaining the relative-gradient kinematics in rotating coordinates. The primary slow reorientation is
\begin{equation}
\left.\frac{d\mathsf A}{d(at)}\right|_{\rm reorientation}
=C_e e h_{\rm abs}[L,\mathsf A],\qquad
h_{\rm abs}=\operatorname{sign}(f-g),\qquad
L=\begin{pmatrix}0&-1&0\\1&0&0\\0&0&0\end{pmatrix}.
\end{equation}
Carrying the inertial-frame organizing vector into rotating coordinates motivates this primary choice. Extending the rapid absolute-vorticity convention to the nonlinear slow term is nevertheless an explicit constitutive interpretation, not an independently recovered historical input. At $f=g$ we retain $h_{\rm abs}=0$ as a declared extension of the undefined unit vector. The two one-sided directions $h=\pm1$ are reported below; no smoothing parameter is introduced and no unique limiting prediction is claimed there.

Relative-vorticity reorientation is retained solely as a sensitivity comparison. It replaces $h_{\rm abs}$ by $h_{\rm rel}=-\operatorname{sign}(g)$ in this slow term, with $\operatorname{sign}(0)=0$, consistently across all four benchmark cases. The only added derivative is $C_e e(h_{\rm rel}-h_{\rm abs})[L,\mathsf A]$. Rapid dynamics, scalar relaxation, scale equations, constants, forcing and prepared physical state remain identical. Improved agreement in one case does not promote this sensitivity to the primary model or identify the historical convention. The four-case comparison does not establish that the primary Keplerian result is insensitive to this change.

Two initialization protocols remain distinct. The primary Keplerian comparison has $\chi=4/3$, $Sk_0/\varepsilon_0=2.36$, $\mathsf A=I/3$ and $\phi=\gamma=0$ at $St=0$, without preliminary decay. The 2026 closure retains its own equations, constants, spectrum and band initialization while matching the specified mean flow, normalized energy and loss timescale. For the Bardina comparison, the fixed dimensional bulk inputs are evolved without shear or rotation from $at=-2.2$ to $0$, as detailed below, then carried continuously into $(g,f)=(1,0),(1,0.5),(1,1),(0,-1)$. All four use $at$ and energy normalized at forcing onset. The zero-shear interpretation of the fourth historical model line remains conditional. Neither the factor-of-two archival conflict nor curve agreement changes either protocol.

We distinguish verification of these equations, reproduction of historical model curves, and validation against LES/DNS. The first is assessed through independent tensor contractions, realizability and budget identities, rapid limits, and numerical checks. The latter two retain their measured discrepancies and source limitations. The ODE uses DOP853 with logarithmic energy and loss variables; existing tolerance checks and both slow terms remain unchanged. Continued study of the specified reconstruction does not require exact historical reproduction, and does not imply that reproduction has been achieved.

\subsection{Historical and fluid-data comparisons}

\subsubsection{Historical reconstruction and source curves}
Independent tensor contractions for the specified reconstruction agree to $4.44\times10^{-16}$. Tighter integration tolerances leave the reported trajectory unchanged at the precision used here. \citet{Kassinos1995} specify the primary initial ratio $Sk_0/\varepsilon_0=2.36$ for the nonrotating time history in their Figure~1. They do not separately document it as the initialization of their bifurcation diagram or of their Figure~3.

The reconstruction uses the four rapid constants in \citet[Eq.~(38)]{Kassinos1995} and inherits \(C_5=3\) from TF-61. Table~\ref{tab:rotation-coefficient-comparison} compares the two lists and the rotation terms in the Kassinos (2026) closure. For the TF-61 sensitivity we adopt the reading \(C_2=4.0/\sqrt{2}\).\footnote{TF-61 Eq.~(5.9.13), p.~108, prints \(C_2=40/\sqrt{2}\) \citep{Kassinos1994}. We interpret the numerator as \(4.0\), with a likely omitted decimal point. This reading gives \(C_2\approx2.83\), compared with \(2.0\) in the paper by Kassinos and Reynolds (1995). Using the TF-61 coefficient list with this correction gives cutoff times \(St=151.20\) and \(335.14\) for the absolute and strain-axis-relative cases, respectively. Using the list as printed gives \(74.10\) and \(71.49\). Both readings preserve the depletion classification.} Relative to the Kassinos and Reynolds (1995) values, the proposed reading changes \(C_2\) by a factor of \(\sqrt{2}\), the printed \(C_4\) changes by a factor of two, and \(C_1\) changes from \(5.9\) to \(5.98\). The \(C_4\) contraction vanishes in this planar shear.

\begin{center}\small
\captionof{table}{Rapid coefficients, Kassinos (2026) rotation terms and Keplerian energy cutoffs. The first three rows use the same Kassinos and Reynolds (1995) equations and source fourth moment. Each cutoff satisfies the 20-shear-time confirmation criterion.}\label{tab:rotation-coefficient-comparison}
\begin{tabularx}{\linewidth}{@{}l >{\raggedright\arraybackslash}X rr@{}}
\toprule
 & & \multicolumn{2}{c@{}}{Cutoff \(St\) by slow direction}\\
Source & Coefficients & Absolute & Strain-axis-relative\\\midrule
Kassinos and Reynolds (1995) & \((C_1,C_2,C_3,C_4,C_5)=(5.9,2,7,2.5,3)\) & 152.77 & 379.55\\
TF-61, proposed reading & \((5.98,4.0/\sqrt{2},7,5,3)\) & 151.20 & 335.14\\
TF-61, printed & \((5.98,40/\sqrt{2},7,5,3)\) & 74.10 & 71.49\\
Kassinos (2026) & \(C_{\rm SRR}=8.5\) for slow rotational randomization & \multicolumn{2}{c@{}}{Cutoff not reached}\\\bottomrule
\end{tabularx}
\end{center}
The Kassinos (2026) rapid rotation operator has no fitted \(C_2\). Its slow randomization redistributes energy among velocity components at fixed packet energy. The large-scale enstrophy frequency uses \(C_T^*=3/2\) and \(C_P^*=4/5\) \citep[Eqs.~(58)--(59), (80)--(81) and Table~II]{Kassinos2026}. Both Kassinos (2026) angular resolutions stopped above the cutoff (Section~\ref{sec:primary2026}).

\paragraph{Sensitivity to the inherited rapid coefficient.}\label{sec:c5-review}
Separate replays of the specified absolute-vorticity right-hand side change only \(C_5\). At zero the energy bottoms at \(k/k_0=0.00227331\) near \(St=311.68\) and subsequently grows through the tested horizon \(St=1500\). At \(C_5=0.1\) it crosses \(10^{-4}\) downward, upward and downward near \(St=558,675,771\). The tested values \(0.5,1,2,3,4,6\) all give depletion. This coefficient sensitivity and the projection in Appendix~\ref{sec:fourth-moment-check} are separate experiments.

The reconstruction reproduces growing nonrotating shear and strongly decaying Keplerian shear, but it does not match every published number. The nonrotating normal stresses are approximately $(0.487,0.208,0.305)$, compared with $(0.53,0.18,0.29)$ in the source, and the shear stress is $-0.16045$, compared with $-0.16$. At $\chi=0.5$, the normalized dissipation tends to $0.24833$, compared with the printed $0.24$. The corresponding nonrotating ratios are \(Sk/\varepsilon=5.36\) and \(P/\varepsilon=1.72\), compared with \(5.30\) and \(1.70\) in the published table. No coefficients were fitted. These differences mark the limits of quantitative recovery of the historical model; they do not change the qualitative Keplerian decay baseline used here.

Their Figure~3 provides an additional, incomplete quantitative check. We extracted its model curves directly from the PDF vector paths, separately from the LES symbols. All four curves share their first six plotted vertices, but the paper does not specify their initial $\Theta$. The Bardina-comparison value printed by the cited source, $\varepsilon_0/(Sk_0)=0.296$ \citep[][Section~3, p.~6]{Speziale1989} is consistent with the early decline. We retain it only as an initialization candidate, not as a recovered Kassinos and Reynolds (1995) input. The published curves do not independently fix the initial timescale or the slow-reorientation convention. At $\chi=1$ the absolute-vorticity organizing direction vanishes, and our declared convention sets that direction to zero. No isolated convention change or coefficient adjustment is adopted to force agreement. We have checked the nonrotating and $\chi=0.5$ branch values above against the corrected equations; this check does not recover the full published nonlinear specification.

\subsubsection{Initial timescale and its factor-of-two ambiguity}
A further source-based initialization test uses $\Theta=2.018$. The sheared cases in \citet[][Section~9.2 and Table~9.1]{Bardina1983} have $Sq_0^2/\varepsilon_0=4.036$, which gives $Sk_0/\varepsilon_0=2.018$ when $q^2=2k$. The separate comparison of \citet[][Figure~2 and the rotating-shear comparisons]{Speziale1988} uses the rounded reciprocal $\varepsilon_0/(Sk_0)=0.496$. The LES underwent preliminary evolution before shear was imposed. These values therefore do not identify the structural state and timescale used at switch-on in the Kassinos and Reynolds (1995) closure calculation. We test $2.018$ as a documented candidate, holding every equation, coefficient, rotation convention and initial structural variable fixed.

The archival descriptions conflict by a factor of two. \citet[][Section~6.2.7, p.~128]{Kassinos1994} instead label the Bardina initial condition as $(Sk/\varepsilon)_0=4.036$, and their notation also distinguishes $q^2$ from $k=q^2/2$. This discrepancy shows inconsistent reporting; it does not show which number the Kassinos and Reynolds (1995) nonlinear calculation used. It does not justify retuning the initialization or repeating either already tested value.

For the three sheared Figure~3 cases, $\Theta=2.018$ gives larger discrepancies from the printed model curves than $\Theta=2.36$. Table~\ref{tab:kr95-figure3-rms} lists the RMS differences in the dimensionless energy $k/k_0$, sampled uniformly over each visible model curve.
\begin{table}[htbp]
\centering\small
\caption{RMS differences in $k/k_0$ between the reconstruction and the printed Figure~3 model curves for the three sheared cases, at the two initial ratios $\Theta$. Differences are sampled uniformly over each visible model curve. The Figure~3 energy and curve-error comparisons are rounded to three significant digits; differences and percentages are calculated before rounding.}
\label{tab:kr95-figure3-rms}
\begin{tabular}{ccc}
\toprule
$\chi$ & $\Theta=2.36$ & $\Theta=2.018$ \\
\midrule
$0$ & $0.666$ & $0.857$ \\
$0.5$ & $1.3$ & $1.52$ \\
$1$ & $0.852$ & $0.917$ \\
\bottomrule
\end{tabular}
\end{table}

The initialization change alone therefore does not resolve the Figure~3 mismatch. The discrepancy does not by itself establish an error in the reconstructed equations or in the published calculation. The visible intervals end at $St=15$ for $\chi=0,1$ and at $St\simeq12.6$ for the clipped $\chi=0.5$ model curve. Each RMS uses 1001 points and linear interpolation of the native PDF centerline; the LES symbols are evaluated separately. At each of the three rotation ratios ($\chi=0,\,0.5,\,1$), we tested the initial ratios $\Theta=2.36$, $1/0.296$ and $4.036$. Reintegrating these nine controls reproduced all seven saved state variables to within $5.1\times10^{-10}$. Tightening the integration tolerances from $(10^{-10},10^{-12})$ to $(10^{-12},10^{-14})$ changes the new energy histories by less than $4.7\times10^{-11}$ in relative terms.

The lower errors at $\Theta=2.36$ do not identify the published initialization. No further adjustment of $\Theta$ is made to fit these curves.

\subsubsection{The zero-shear interpretation of the fourth case}
The fourth Figure~3 model curve is assessed separately, as a test of its forcing convention. The LES convention itself is explicit. \citet[][Figure~9.1a,b, p.~138]{Bardina1983} plot the zero-shear case against a reference time $at$, with reference rate $a=12.9\,\mathrm{s}^{-1}$ and rotation $\Omega=-a/2$, so the frame vorticity is $2\Omega=-a$. Here $a$ denotes that scalar reference rate. The question is whether the model curve in Kassinos and Reynolds (1995) also used zero applied shear, with the caption's $S$ serving only as the reference rate, or instead used nonzero applied shear. The LES plotting convention does not establish which forcing was used for the model line.

We test zero applied shear with $2\Omega=-a$, using $\tau=at$ and retaining the two already declared initial ratios $T_0=ak_0/\varepsilon_0=2.36,2.018$. This is a change of forcing at fixed initial loss rate, not a choice of $Sk_0/\varepsilon_0$, which vanishes when $S=0$. All coefficients and source interpretations remain unchanged. A tensor implementation with shear and frame rotation specified independently recovers the current unit-shear equations and their time rescalings to within $6.7\times10^{-16}$ in the tested states. At zero shear, the declared initial state remains on the invariant branch $a_{ij}=r_{ij}=\delta_{ij}/3$ and $P=0$, while $\phi$ and the signed correlation parameter continue to evolve. The rotation term in the dissipation equation remains active. Writing $e=\varepsilon/(ak)$, the energy equations on this branch reduce exactly to
\begin{equation}
\frac{de}{d\tau}=-\beta e^2-ce,\qquad
\frac{d\log(k/k_0)}{d\tau}=-e,\qquad
\beta=C_0-1=\frac56,\quad c=\frac{C_\Omega}{2}\sqrt{\frac23},
\end{equation}
and hence
\begin{equation}
\frac{k(\tau)}{k_0}=\left[1+\frac{\beta}{cT_0}\left(1-e^{-c\tau}\right)\right]^{-1/\beta}.
\end{equation}
The tensor integrations agree with this exact energy solution to within $4.9\times10^{-14}$ in relative terms through $\tau=15$. Tighter integration tolerances give the same bound on the energy change.

The zero-shear model decays faster than the published fourth line for both fixed initial ratios. Its RMS differences from that line over $0\leq\tau\leq15$ are $0.147$ for $T_0=2.36$ and $0.175$ for $T_0=2.018$. The respective finite-shear controls with $S=a$, $2\Omega=-a$ give $0.0489$ and $0.0522$. At $\tau=15$, the zero-shear energies are $0.113$ and $0.0967$, whereas the printed model line gives approximately $0.212$. These comparisons interpret the printed horizontal coordinate as $at$ for the zero-shear hypothesis. They use 1001 uniform samples of the native model centerline and evaluate the LES symbols separately. No parameter is fitted and no time shift is applied. Zero applied shear with these declared initial conditions thus does not reproduce the published line. The smaller errors of the finite-shear controls do not identify the historical forcing or initialization.

\subsubsection{Documented pre-evolution before forcing}
We also test the documented preparation interval directly. We start at $\tau=at=-2.2$ with the dimensional bulk values $q_i^2=0.1539\,\mathrm{m^2\,s^{-2}}$ and $\varepsilon_i=0.4919\,\mathrm{m^2\,s^{-3}}$ from \citet[][Section~9.2, pp.~88--89]{Bardina1983}. We set $k_i=q_i^2/2$ and retain $a_{ij}=\delta_{ij}/3$, $\phi=\gamma=0$. Both applied shear and rotation vanish until $\tau=0$. This evolves the one-point closure from the LES bulk inputs; it does not recreate the LES spectrum, subgrid model or structural field. On this unforced isotropic branch, the scale equations give
\begin{equation}
T(\tau)\equiv\frac{ak}{\varepsilon}
=T_i+(C_0-1)(\tau+2.2),\qquad
T_i=\frac{a(q_i^2/2)}{\varepsilon_i}\simeq2.01800.
\end{equation}
Treating the quoted source decimals as fixed calculation inputs, the switch-on ratio is $T(0)\simeq3.85133$, determined by the fixed preparation duration rather than fitted to a curve. At switch-on, $k\simeq0.03543\,\mathrm{m^2\,s^{-2}}$ and $\varepsilon\simeq0.1187\,\mathrm{m^2\,s^{-3}}$, and the energy is approximately $0.4604$ of its preparation-start value. These are outputs of the specified preparation calculation, not measurements of the LES switch-on state at that precision. The entire unrounded evolved state is carried continuously into each of the four forcings. For comparison with Figure~3, the plotted energy is $k(t)/k(0)$. This is a normalization at forcing onset, with no reset of the physical energy or dissipation.

Table~\ref{tab:kr95-preparation-rms} shows that this preparation improves the model-centerline RMS difference in all four cases, relative to applying the forcing immediately to the same LES bulk inputs.
\begin{table}[htbp]
\centering\small
\caption{Model-centerline RMS differences from the four Figure~3 model curves, with the forcing applied immediately to the LES bulk inputs (no preparation) or after the unforced preparation interval (with preparation).}
\label{tab:kr95-preparation-rms}
\begin{tabular}{cccc}
\toprule
$S/a$ & $2\Omega/a$ & No preparation & With preparation \\
\midrule
$1$ & $0$ & $0.857$ & $0.164$ \\
$1$ & $0.5$ & $1.52$ & $0.407$ \\
$1$ & $1$ & $0.917$ & $0.61$ \\
$0$ & $-1$ & $0.175$ & $0.0479$ \\
\bottomrule
\end{tabular}
\end{table}

Accounting for the preparation interval therefore improves agreement materially, but it does not reproduce all four published model curves. The metric uses the same visible curve intervals and 1001 uniform samples as above; the LES symbols remain separate comparisons. At $\tau=15$, the nonrotating shear case gives $k/k(0)=4.11$ versus the printed $4.03$, and the pure-rotation case gives $0.181$ versus $0.212$. The largest remaining model-line discrepancy is the sheared $2\Omega/a=1$ case: its computed energy is $0.835$, whereas the published line reaches $2.22$. The fourth model line's forcing remains unverified. Numerical preparation agrees with the exact unforced solution to within $3.3\times10^{-12}$ in relative terms. Tightening the subsequent integration tolerances changes the four energy histories by less than $3.1\times10^{-10}$ in relative terms. No coefficients, structural conventions, or forcing durations are adjusted.

\subsubsection{Slow reorientation at vorticity cancellation}
The remaining $2\Omega/a=1$ discrepancy is strongly affected by the treatment of the slow organizing direction at zero absolute vorticity. Here the rapid equations must be distinguished from the slow term. TF-61 Section~5.10 states that initially isotropic irrotational deformation retains $\phi=\gamma=0$. Its Appendix~J transforms the rapid equations using total vorticity, $\boldsymbol{\omega}_{\rm abs}=\boldsymbol{\omega}_{\rm rel}+2\boldsymbol{\Omega}_{\rm frame}$ [Eqs.~(J.1.12), (J.4.48)--(J.4.49)]. The relative-gradient kinematics remain present in rotating coordinates. On the prepared state at $S=a=2\Omega$, we independently verify the invariant branch $\phi=\gamma=0$, $r_{ij}=(\delta_{ij}-a_{ij})/2$. On this branch, the singular directional factors in the rapid scalar terms do not create a finite contribution.

In contrast, the slow term in \citet[][Eq.~(32), pp.~139--140]{Kassinos1995} contains a unit mean-vorticity direction with a coefficient independent of the vorticity magnitude. The paper does not define that direction when its organizing vorticity vanishes, and the 1994 RDT transformation predates this slow term. For the adopted absolute-vorticity interpretation, write $\mathsf A=(a_{ij})$, $L_{12}=-1$, $L_{21}=1$ with other entries zero, and $e=\varepsilon/(ak)$. The slow reorientation contribution is
\begin{equation}
\left.\frac{d\mathsf A}{d(at)}\right|_{\rm reorientation}
=C_e e h\,(L\mathsf A-\mathsf A L),\qquad C_e=-0.35.
\end{equation}
Here $h=-1$ and $+1$ are the limiting unit directions as $2\Omega/a$ approaches one from below and above. The implemented $h=\operatorname{sign}(0)=0$ removes this term at the isolated cancellation point. For an anisotropic state, it equals neither one-sided limit. The rapid coefficient \(\zeta\) also uses a point convention. At zero absolute vorticity both directional ratios in its definition are set to zero, giving \(\zeta=C_1\). For anisotropic states the one-sided values can differ from this value. The modeled rotation radical \(\omega_*^2\) was nonnegative on both saved trajectories. Realizability of the second moment alone does not guarantee its sign for the source fourth moment.

The distinction between absolute and relative vorticity has a published theoretical basis independent of these diagnostics. Recasting the fluctuating momentum equation in an arbitrary non-inertial frame, \citet[][Section~2, Eqs.~(13)--(15)]{Speziale1988Frames} obtains the intrinsic, or absolute, mean vorticity $\boldsymbol{\omega}_{\rm rel}+2\boldsymbol{\Omega}_{\rm frame}$. His closure constraints support using this combination when mean vorticity supplies the organizing direction. Substituting bare observer-relative vorticity in an otherwise fixed model is therefore an additional constitutive change, not the coordinate transformation of the same model. This does not exclude a different organizing quantity defined relative to physically specified axes, such as the strain axes discussed below. The frame argument does not define the normalized direction when absolute vorticity vanishes. Nor does it select between the zero extension and either one-sided limit of Eq.~(32).

Published work also supports nonlinear effective rotation without mean rotation. \citet[][Section~3.4, p.~147 and Eq.~(45)]{Kassinos1995} argue that eddy interactions can misalign the stress and eddy axes under irrotational strain. They identify a deficiency of the algebraic stress relation, Eq.~(2), and propose replacing its mean-vorticity vector with an effective eddy rotation. This proposal does not prescribe the organizing direction in Eq.~(32). Their subsequent particle model constructs slow rotational randomization from turbulence structure. Equation~(37) of \citet{Kassinos1996} uses a vector formed from the stress and dimensionality tensors, together with a circulicity projection, without dividing by the mean-vorticity magnitude. Such a mechanism can operate without mean vorticity, although its structure-dependent rate can itself vanish. These results motivate nonlinear structural reorientation at zero mean vorticity; they do not establish relative mean vorticity as its driver. We retain the relative-direction calculation as a sensitivity of the specified reconstruction. It is not a literature-validated correction or a recovery of the historical Figure~3 implementation. Neither proposed replacement is introduced into the equations studied here.

Table~\ref{tab:kr95-cancellation-direction} lists the three exact-cancellation diagnostics. They use the same prepared state, $ak/\varepsilon\simeq3.85133$, and all the same coefficients.
\begin{table}[htbp]
\centering\small
\caption{Exact-cancellation diagnostics for the sheared case $2\Omega/a=1$, from the same prepared state and coefficients. The slow direction $h$ is set to the zero extension or to either one-sided limiting direction.}
\label{tab:kr95-cancellation-direction}
\begin{tabular}{cccc}
\toprule
Slow direction $h$ & Model-line RMS & $k(15)/k(0)$ & $P/\varepsilon$ at $at=15$ \\
\midrule
$0$ (current extension) & $0.61$ & $0.835$ & $0.985$ \\
$-1$ (lower-side direction) & $0.05$ & $2.11$ & $1.48$ \\
$+1$ (upper-side direction) & $0.839$ & $0.485$ & $0.784$ \\
\bottomrule
\end{tabular}
\end{table}

Keeping the negative unit direction removes most of the discrepancy: its endpoint energy, $2.11$, lies about $5.1\%$ below the published model line's $2.22$. The mechanism is reorientation: the commutator preserves the instantaneous eigenvalues of $\mathsf A$, while its contribution $C_e e h(a_{11}-a_{22})$ changes $a_{12}$. On this branch $P/(ak)=a_{12}$ and $d\log k/d(at)=a_{12}-e$. The rapid coefficients $C_1$--$C_5$, scalar relaxation coefficients, and rotation-dependent dissipation coefficient do not affect this exact branch, because their corresponding terms vanish. The fourth-moment model and the other slow and scale terms remain active.

Full-equation runs at $2\Omega/a=1\pm\delta$, for $\delta=10^{-4},10^{-6},10^{-8}$, converge to the respective unit-direction solutions. This confirms a discontinuity in this extension rather than a timestep artifact. An independent five-variable reduction agrees with the tensor integrations to within $7.2\times10^{-11}$ in the state variables. Tighter tolerances change energy by less than $5.1\times10^{-11}$ in relative terms. In this single case, the negative limiting direction also coincides with relative mean vorticity. However, transforming a given physical organizing vector $\Gamma$ gives $\Gamma_{\rm rot}=B\Gamma_{\rm fixed}$, where $B(t)$ is the orthogonal change-of-basis matrix taking fixed-frame components to rotating-frame components. Redefining that vector from relative rather than absolute vorticity is an additional constitutive convention. The improved agreement cannot distinguish that convention from retaining the lower-side direction at the singular point. No direction is selected by fitting or adopted as a unique correction. The zero-vorticity prescription used for the published nonlinear calculation remains unverified.

As a sensitivity comparison to the specified baseline, we apply relative vorticity consistently to the slow reorientation term in all four prepared cases. With $g=S/a$ and $f=2\Omega/a$, its direction becomes $h_{\rm rel}=-\operatorname{sign}(g)$ instead of $h_{\rm abs}=\operatorname{sign}(f-g)$. Only the tensor reorientation increment $C_e e(h_{\rm rel}-h_{\rm abs})(L\mathsf A-\mathsf A L)$ is added. All rapid terms and the rotation-dependent dissipation retain absolute vorticity. All coefficients, physical initial values, preparation and forcing durations remain fixed. The already verified preparation state is reused without resetting energy or dissipation. Table~\ref{tab:kr95-relative-rms} compares the resulting model-centerline RMS differences with those of the absolute-direction baseline.
\begin{table}[htbp]
\centering\small
\caption{Model-centerline RMS differences from the four Figure~3 model curves after the preparation interval. The slow reorientation direction is taken from absolute vorticity (baseline) or relative vorticity (sensitivity); all other terms, coefficients and initial values are identical.}
\label{tab:kr95-relative-rms}
\begin{tabular}{cccc}
\toprule
$S/a$ & $2\Omega/a$ & Absolute (baseline) & Relative (sensitivity) \\
\midrule
$1$ & $0$ & $0.164$ & $0.164$ \\
$1$ & $0.5$ & $0.407$ & $0.407$ \\
$1$ & $1$ & $0.61$ & $0.05$ \\
$0$ & $-1$ & $0.0479$ & $0.0479$ \\
\bottomrule
\end{tabular}
\end{table}

The first two cases already have the same negative organizing direction under both prescriptions. In pure rotation the relative direction is set to zero, but $[L,\mathsf A]=0$ on the isotropic trajectory, so this choice has no effect there. The full tensor code stores nine entries of \(A\) and the four scalar coordinates \(\phi,b,\log\varepsilon,\log k\) in its nondimensional units. These 13 entries agree with the absolute-direction controls in all three cases. Symmetry, planarity and unit trace reduce the independent axis coordinates to three. The reduced code advances seven coordinates and reconstructs the stress algebraically. Only the cancellation case changes, and it reproduces the previous negative-direction diagnostic. Tighter tolerances change its energy by less than $4.0\times10^{-11}$ in relative terms. Independent Levi-Civita contractions verify the specified slow-term increment to within $5.6\times10^{-17}$ over 72 test states, with no change to the scalar or scale derivatives at a fixed state. This four-case test therefore does not distinguish a global relative-vorticity convention from retaining the negative limiting direction only at cancellation. The largest remaining RMS is now $0.407$ at $2\Omega/a=0.5$. Full reproduction is still not established, and this diagnostic is not adopted as a correction to the baseline model.

\subsubsection{Interpretation relative to the strain axes}
The tested direction has a published kinematic interpretation that is more specific than vorticity measured by an arbitrary rotating observer. \citet[][Section~II.B]{Lapeyre1999} analyze two-dimensional tracer-gradient orientation using fluid rotation relative to the principal strain axes. \citet[][Section~II, p.~299]{SpalartShur1997} likewise use the rotation of those axes in motivating turbulence-model rotation and curvature corrections. For a homogeneous deformation that is steady in a rotating calculation frame, the inertial angular rate of those axes equals the frame rate. These works concern tracer-gradient kinematics and other turbulence closures, respectively, rather than the nonlinear term in Eq.~(32) of Kassinos and Reynolds (1995).

Let $\alpha_s$ be the counterclockwise angle of a principal strain axis relative to inertial axes and $\omega_{\rm abs}$ the signed absolute vorticity normal to the flow plane. Define the vorticity measured relative to the strain axes by
\begin{equation}
\varpi_s=\omega_{\rm abs}-2\frac{D\alpha_s}{Dt}.
\label{eq:strain-axis-vorticity}
\end{equation}
The factor two converts the angular speed of the axes to vorticity units. For a planar observer rotating at an arbitrary rate $\nu(t)$ (here an angular speed, not molecular viscosity), the measured quantities become $\omega^{(\nu)}=\omega_{\rm abs}-2\nu$ and $D\alpha_s^{(\nu)}/Dt=D\alpha_s/Dt-\nu$. Their combination $\omega^{(\nu)}-2D\alpha_s^{(\nu)}/Dt$ therefore remains $\varpi_s$. Denote the angle of \citet{Lapeyre1999} here by $\phi_{\rm L}$. Then $\alpha_s=-\pi/4-\phi_{\rm L}$, and $\varpi_s$ is their combination $\omega+2D\phi_{\rm L}/Dt$; the apparent sign difference is purely notational.

For the steady sheared Figure~3 cases, $U_1=Sx_2$ and the strain axes are fixed in the calculation frame. Consequently $D\alpha_s/Dt=\Omega$ in inertial coordinates, and
\begin{equation}
\varpi_s=(2\Omega-S)-2\Omega=-S.
\end{equation}
For $S>0$ its direction remains negative at and above absolute-vorticity cancellation, including the Keplerian case. It is identical to the relative-vorticity direction used in our sensitivity calculations, because this particular calculation frame follows the strain axes. This identification does not make bare relative vorticity observer-independent in general.

This interpretation supplies a kinematic motivation for the existing sensitivity. Neither reference, however, derives its insertion into Eq.~(32) of Kassinos and Reynolds (1995), its coefficient or nonlinear time scale, or the convention of the historical Kassinos and Reynolds (1995) implementation. The absolute-vorticity reconstruction remains the specified baseline. During unforced preparation and in the zero-shear pure-rotation case the strain axes are undefined, so this interpretation does not determine an organizing direction there. The previously declared zero relative-direction extension is retained. It has no effect on these isotropic trajectories, because the reorientation commutator vanishes. This interpretation changes no equation, parameter, rapid term or saved trajectory.

\subsubsection{Observer consistency of the sensitivity}
\paragraph{Rotating-observer verification of the sensitivity.}
We verify that this interpretation gives the same predictions for the same
physical flow when viewed in different rotating frames. Changing $\chi$ while
keeping $G_{12}=S$ as the sole velocity-gradient component would instead change
the physical problem. Let $Q(t)$ map components in a new observer's frame into
the original calculation frame, with $\dot Q=\nu LQ$. Here $Q$ is an orthogonal rotation matrix, not the stress trace; primes on tensors denote the new observer's components rather than time derivatives, and $\nu$ is the observer angular speed. For planar rotations about
the shear normal, the required transformations are
\begin{equation}
G'=Q^{\mathsf T}GQ-\nu L,\qquad
\Omega'=\Omega+\nu,\qquad
\mathsf A'=Q^{\mathsf T}\mathsf A Q,\qquad
R'=Q^{\mathsf T}RQ.
\label{eq:1995-observer-transform}
\end{equation}
These use the rotating-frame tensor construction of
\citet[][Appendix~J]{Kassinos1994}. With
$D=\tfrac12(G+G^{\mathsf T})$, the new strain is
$D'=Q^{\mathsf T}DQ$, and its axes rotate at $-\nu$ relative to the new observer.
The new observer measures vorticity $-S-2\nu$, so
$\varpi_s=(-S-2\nu)-2(-\nu)=-S$. The slow term therefore transforms as a tensor.
The $G\mathsf A+\mathsf A G^{\mathsf T}$ term supplies exactly the observer
connection $-\nu[L,\mathsf A']$. The remaining tensor contractions transform
covariantly, and $k$, $\varepsilon$, $\phi$ and signed $b$ remain scalars.
Production is evaluated as $P=-R':G'=-R':D'$. Individual stress components
are compared only after rotation back into the original frame.

A separate diagnostic makes the general gradient, absolute spin and slow
direction explicit inputs to the existing tensor evaluator, whose evolution
expressions and coefficients are unchanged. The strain-axis rate is computed
from $D'$ and $\dot D'$, rather than assumed from the desired direction.
Absolute spin is carried as a physical input, which preserves its exact zero at
cancellation. Subtracting separately rounded vorticities could instead select a
spurious nonzero-spin branch. Across 300 state--observer combinations, including
time-dependent observer rates and a negative-shear check, the largest tensor
derivative covariance residual is $7.5\times10^{-16}$. Scalar derivatives,
stress and production agree to within $2.3\times10^{-16}$. Substituting bare
observer-relative vorticity fails this test, with a maximum tensor derivative
discrepancy of $0.0698$. That substitution serves only as a diagnostic; it is
neither integrated nor adopted.

We also integrate the full tensor equations independently in each frame.
The three sheared Figure~3 cases reuse the documented pre-evolved state and
run through $at=15$. The Keplerian case retains $\Theta=2.36$ and runs through
$St=300$, spanning its temporary recovery and subsequent decay. Each case
uses relative observer rates $\nu/a=-1,-1/2,+1/2$, together with the inertial
observer $\nu/a=-\chi/2$ when distinct, and an initial coordinate rotation of
$0.37$ radians. The first two rates make bare observer-relative vorticity
positive and zero, respectively, while the strain-relative direction remains
negative. The 15 frame integrations use DOP853 tolerances
$(10^{-10},10^{-12})$; the original-frame controls use
$(10^{-12},10^{-14})$. Table~\ref{tab:kr95-rotating-errors} gives the maximum
relative errors over saved samples.

\begin{table}[htbp]
\centering\small
\caption{Maximum relative errors over saved samples of the rotating-observer
integrations, compared with the original-frame controls, for the three sheared
Figure~3 cases and the Keplerian case.}
\label{tab:kr95-rotating-errors}
\begin{tabular}{lrrr}
\toprule
Case & $k$ & $\varepsilon$ & $R$ (Frobenius norm) \\
\midrule
$\chi=0$ & $6.1\times10^{-11}$ & $9.2\times10^{-11}$ & $1.5\times10^{-10}$ \\
$\chi=0.5$ & $6.3\times10^{-11}$ & $8.4\times10^{-11}$ & $1.1\times10^{-10}$ \\
$\chi=1$ & $8.4\times10^{-11}$ & $1.2\times10^{-10}$ & $1.2\times10^{-10}$ \\
Keplerian & $4.5\times10^{-7}$ & $6.3\times10^{-7}$ & $4.5\times10^{-7}$ \\
\bottomrule
\end{tabular}
\end{table}

The largest absolute production error is $8.2\times10^{-9}$ in units of
$ak_0$. Refining the most demanding Keplerian observer ($\nu/a=-1$) reduces
its largest relative physical error from $6.3\times10^{-7}$ to
$2.9\times10^{-8}$ at $(10^{-12},10^{-14})$, and to $7.0\times10^{-9}$ at
$(10^{-13},10^{-15})$. At the last refinement, relative energy and stress
errors are below $4.9\times10^{-9}$, and the absolute production error is
$5.2\times10^{-11}ak_0$. These checks establish observer consistency of the
declared planar sensitivity within the measured numerical errors. All tested frames
reproduce the transient regrowth and later decay. The checks do not validate
the nonlinear prescription or recover the historical implementation. No
strain-axis direction is inferred for the zero-shear case, where those axes
are undefined.
\paragraph{Extension to observers rotating about arbitrary axes.}
We extend the preceding check to general proper observer rotations
$Q(t)\in SO(3)$ of the same physical sheared flows. Write
$H=Q^{\mathsf T}\dot Q=[\boldsymbol\nu]_\times$, where
$[\boldsymbol\nu]_\times v=\boldsymbol\nu\times v$ and $\boldsymbol\nu$ is
the new observer's angular velocity relative to the original calculation
frame, expressed in new components. Let $\boldsymbol\Omega_f$ be the original calculation frame's angular-velocity vector and $\boldsymbol e_3$ its oriented shear normal. Here $H$ is the skew observer-connection matrix, not the Lyapunov metric. The transformations become
\begin{equation}
G'=Q^{\mathsf T}GQ-H,\qquad
\boldsymbol\Omega_f'=Q^{\mathsf T}\boldsymbol\Omega_f+\boldsymbol\nu,
\qquad D'=Q^{\mathsf T}DQ.
\end{equation}
Since the original strain is steady, $\dot D'=D'H-HD'$. The strain has three
distinct eigenvalues, $-|S|/2,0,|S|/2$. With eigenvector matrix $V$ and
eigenvalues $\lambda_i$, the strain-axis angular-velocity tensor can be
recovered without choosing eigenvector signs:
\begin{equation}
(V^{\mathsf T}B_s'V)_{ij}
=\frac{(V^{\mathsf T}\dot D'V)_{ij}}{\lambda_j-\lambda_i}\quad(i\ne j),
\qquad (V^{\mathsf T}B_s'V)_{ii}=0.
\end{equation}
Here $B_s'=-H$. With $\operatorname{ax}$ defined as the inverse of the
cross-product matrix map, the strain-relative vorticity is therefore
\begin{equation}
\boldsymbol\varpi_s'
=\nabla'\times U'-2\operatorname{ax}(B_s')
=Q^{\mathsf T}(-S e_3).
\label{eq:1995-arbitrary-strain-spin}
\end{equation}
This supplies the same physical slow direction in every tested observer.
Absolute spin and the oriented shear normal in the existing signed-$b$
representation are also rotated as vectors. In particular, the reference
normal used by the declared rapid extension at exact cancellation is
transported as $Q^{\mathsf T}e_3$. Retaining a coordinate-fixed $e_3$ would
change that extension. No rapid term or zero-vorticity prescription is
redefined. The derivative transformation is
$\dot{\mathsf A}'=Q^{\mathsf T}\dot{\mathsf A}Q-H\mathsf A'+\mathsf A'H$.
The direct checks retain all nine tensor components.

The diagnostic evaluates the unchanged tensor evolution expressions with
these full vector and tensor inputs. It tests rotations about the original
calculation-frame $x$ and $y$ axes, $(1,1,1)/\sqrt3$, and
$(2,-1,3)/\sqrt{14}$, at relative rates $0.5,-0.5,1,-0.7$ in reference-rate
units. Let $R_x,R_y,R_z$ denote right-handed rotation matrices about the indicated axes, and $Q_0$ the fixed initial change-of-basis matrix. A fifth observer uses the noncommuting product
$Q=R_x(0.8\sin0.7t)R_y[0.6\sin(0.43t+0.2)]R_z(0.4\cos0.37t)Q_0$,
with dimensionless time and the same fixed initial orientation factor $Q_0$
as the constant-axis observers. Its instantaneous rotation axis changes with
time. The pointwise tests also include random proper orientations and angular
velocities. The 360 state--observer combinations use 60 original tensor
states, half of which have nonzero physical cross-plane entries. Across them, the
largest derivative covariance residual is $7.5\times10^{-16}$, the
fourth-moment residual is $1.0\times10^{-15}$, and the strain-relative-vector
identity holds within $7.0\times10^{-15}$. Finite-difference checks of the
observer and strain derivatives agree within $1.4\times10^{-10}$. Three
deliberate alterations each fail the covariance test: using bare
observer-relative vorticity, leaving the rapid reference normal unrotated, and
omitting the observer connection. None of these altered systems is integrated.

Independent direct integrations in all five observers agree with the
original-frame control in the three prepared Figure~3 shear cases through
$at=15$. Their largest relative energy, dissipation or physical-stress error
is $4.1\times10^{-10}$. For Keplerian shear through $St=100$, the largest
such error is $2.3\times10^{-8}$ at solver tolerances
$(10^{-10},10^{-12})$. Refining the most demanding observer, the diagonal
axis, to $(10^{-12},10^{-14})$ reduces it to $9.0\times10^{-11}$.

\emph{The unrestricted Cartesian long integrations expose a numerical
limitation and are not reported as passing.} In the $x$-axis observer, the
existing negative-rotation-variance guard triggers near $St=159.09$ at
relative tolerance $10^{-10}$. Tolerances $10^{-12}$, $10^{-13}$ and
$2.3\times10^{-14}$ delay the guard to $177.53$, $206.43$ and $235.58$,
respectively. In each case the absolute tolerance is one hundredth of the
relative tolerance. The computed axis tensor has lost realizability at these
trial states. The strain-axis-relative trajectory approaches rank one: at $St=150$, its
two small eigenvalues are approximately $9.3\times10^{-12}$ and
$1.05\times10^{-10}$. Unrestricted Cartesian integration near this boundary
does not provide a reliable long-trajectory comparison. The failed segments
are excluded from that comparison. Separate covariance evaluations on saved late states through
$St=300$ still agree within $4.5\times10^{-16}$.

For a separate long comparison we use the exact invariant coordinate
representation of this planar physical initial-value problem. The independent
axis variables are $A_{11},A_{22},A_{12}$ in the original physical frame,
with $A_{33}=1-A_{11}-A_{22}$ and original-frame $A_{13}=A_{23}=0$.
At every evaluation the diagnostic constructs the complete observer tensor,
evaluates its full rotating-frame right-hand side, and uses the derivative
chain rule to advance those coordinates. It neither integrates a
precomputed original-frame right-hand side nor clips eigenvalues or projects
integrated tensors. Observer-frame $A_{13}$ and $A_{23}$ remain nonzero,
reaching magnitudes close to $0.5$.
All five observers reach $St=300$ in this representation, preserving the
temporary recovery and later decay. The largest relative physical error is
$9.1\times10^{-10}$. One additional tolerance refinement of the changing-axis
observer reduces its maximum physical error to $1.5\times10^{-12}$ and its
largest invariant-manifold derivative residual to $1.4\times10^{-12}$.

These results verify arbitrary-axis observer covariance of the specified
sensitivity. They also identify a limitation of its unrestricted Cartesian
numerical realization near rank one. They do not test stability to general
three-dimensional physical perturbations, validate a new three-dimensional
flow, or supply a strain-axis prescription at repeated strain eigenvalues.

\subsubsection{Keplerian sensitivity and temporary recovery}
We subsequently test the same relative-vorticity prescription at the primary Keplerian initial condition, $\chi=4/3$, $\Theta=2.36$, $\mathsf A=I/3$, $\phi=\gamma=0$, with no Bardina pre-evolution. This test is a sensitivity supplement to the specification. Only the slow organizing direction changes, from $h_{\rm abs}=+1$ to $h_{\rm rel}=-1$. Writing $W=(2\Omega-S)/2$ for the scalar absolute angular velocity, $W/S$ remains $1/6$ in all rapid and rotation-dependent scale terms. The saved baseline trajectory is used without modification or reintegration. At the common horizon $St=300$, the relative treatment has $k/k_0=4.89944\times10^{-3}$ and $d\log k/d(St)=-0.04411$, compared with baseline energy $2.69250\times10^{-8}$. Because the sensitivity calculation is still decaying but has not reached the cutoff, only it is extended, to $St=600$. Table~\ref{tab:kr95-kepler-sensitivity} compares the two calculations.
\begin{table}[htbp]
\centering\small
\caption{Keplerian decay at $\chi=4/3$ and $\Theta=2.36$ for the absolute-vorticity baseline and the relative-vorticity sensitivity. Only the slow organizing direction differs between the two calculations.}
\label{tab:kr95-kepler-sensitivity}
\begin{tabular}{lrr}
\toprule
Quantity & Absolute baseline & Relative sensitivity \\
\midrule
Persistent $k/k_0=10^{-4}$ crossing, $St$ & $152.7656$ & $379.5544$ \\
Completion of 20-$St$ confirmation & $172.7656$ & $399.5544$ \\
Saved endpoint, $St$ & $300$ & $600$ \\
$k/k_0$ at its saved endpoint & $2.69250\times10^{-8}$ & $3.49837\times10^{-10}$ \\
\bottomrule
\end{tabular}
\end{table}

Both histories remain below the cutoff through their respective saved endpoints. The original absolute-vorticity eddy-axis tensor is still reorienting at \(St=300\). A separate continuation approaches the vertical-axis coordinate singularity as the rate of energy decline changes. Near \(St=351\), \(b^2\) crosses \(2\phi(1-\phi)\) outside the planar rank-one family for which that inequality was derived. The continuation establishes neither a general domain exit nor an asymptotic power law. The operational decay classification therefore survives this change for the specified initial condition, while its timing changes substantially. The relative history is not monotone: it falls to approximately $k/k_0=0.58669$ near $St=12.06$, recovers to $0.76491$ near $75.17$, then declines. These turning points are interpolated from the saved samples. The recovery remains below the initial energy and is not an observed maintained or periodic state. At $St=600$, $P/(Sk)=-0.05917859$ and $\varepsilon/(Sk)=1.36684\times10^{-7}$; the energy decline of the relative case at this endpoint is dominated by work returned to the mean shear. No universal initial-condition result or infinite-time energy limit follows from this finite-horizon sensitivity.

The main sensitivity run uses the same DOP853 tolerances as the baseline. Tightening relative and absolute tolerances from $(10^{-9},10^{-11})$ to $(10^{-11},10^{-13})$ changes its energy by at most $2.6\times10^{-9}$ in relative terms through $St=600$. An independent full-tensor integration agrees with the tighter reduced calculation to $2.3\times10^{-11}$ in relative energy. Independent contractions verify the slow increment at roundoff, with no direct change to scalar or scale derivatives at a fixed state. Stress covariance remains positive, and the axis covariance remains nonnegative within $10^{-12}$ numerical tolerance without projection. The maximum cumulative energy-budget residual is $1.6\times10^{-9}k_0$. The dense-solution threshold event differs from saved-sample logarithmic interpolation by $4.9\times10^{-6}$ in $St$.

\phantomsection\label{app:regrowth-mechanism}
\paragraph{Mechanism of the temporary Keplerian recovery.}
Postprocessing the two saved histories isolates how slow reorientation changes the stress, without further dynamical integration. Let $s=St$, $r_{12}=R_{12}/(2k)$, $p=P/(Sk)=-2r_{12}$, $e=\varepsilon/(Sk)$, $c=(3\phi-1)/2$ and $\delta=a_{11}-a_{22}$. The constitutive relation and its slow-reorientation contribution are
\begin{equation}
r_{12}=c\,a_{12}+\frac b2\delta,\qquad
\left.\frac{dr_{12}}{ds}\right|_{\mathrm{reor}}
=C_e e h\left(c\delta-2b a_{12}\right).
\label{eq:kepler1995-reorientation-budget}
\end{equation}
Here $b$ retains its absolute-vorticity definition in both calculations; only $h$ changes. The generating term $C_e e h[L,\mathsf A]$ rotates the axis covariance without directly changing its eigenvalues. Except where the two in-plane eigenvalues coincide, the slow contribution to the in-plane major-axis angle is $d\theta/ds=C_e e h$. The angle is undefined when $a_{11}=a_{22}$ and $a_{12}=0$, even if the full three-dimensional tensor is anisotropic. Thus $C_e=-0.35$ gives opposite slow rotation senses for $h_{\rm abs}=+1$ and $h_{\rm rel}=-1$. Switching from $h_{\rm abs}=+1$ to $h_{\rm rel}=-1$ at the same state changes the stress derivative by $-2C_e e(c\delta-2b a_{12})$. The scalar and scale derivatives do not change directly.

Along these trajectories, relative reorientation retains a larger axis tilt and a more negative axis contribution $c a_{12}$, sustaining positive shear production. At $s=30$, the in-plane angles are $3.40^\circ$ and $9.78^\circ$ for the baseline and sensitivity, respectively. Their axis and correlation contributions to $r_{12}$ are $(-0.02319,+0.03128)$ and $(-0.08027,+0.03893)$. Table~\ref{tab:kr95-kepler-budget} gives the resulting budget.

\begin{table}[htbp]
\centering\small
\caption{Normalized stress $r_{12}=R_{12}/(2k)$, production $p=P/(Sk)$ and dissipation $e=\varepsilon/(Sk)$ at $s=St=30$ for the absolute-vorticity baseline and the strain-axis-relative sensitivity in Keplerian shear.}
\label{tab:kr95-kepler-budget}
\begin{tabular}{lrrr}
\toprule
Treatment at $s=30$ & $r_{12}$ & $p$ & $e$ \\
\midrule
Absolute baseline & $+0.008085$ & $-0.016170$ & $0.036949$ \\
Relative sensitivity & $-0.041344$ & $+0.082687$ & $0.075968$ \\
\bottomrule
\end{tabular}
\end{table}

On the common initial-energy scale, the corresponding $(P,\varepsilon)/(Sk_0)$ pairs are $(-0.001180,0.002697)$ and $(0.053229,0.048903)$. Both $e$ and $\varepsilon/(Sk_0)$ are larger in the relative case at every positive-time saved sample through $s=300$. The higher energy of the relative case is therefore associated with greater shear extraction, part of which is offset by greater dissipation.

The relative recovery occurs only between $s\simeq12.06$ and $75.17$, when $p>e$. Over this interval the integrated shear work is $2.91545k_0$ and the integrated loss is $2.73723k_0$. The net gain, $0.17822k_0$, is approximately $30.38\%$ of the local minimum energy. The maximum sampled $P/\varepsilon$ is only $1.09570$. After $s\simeq75.17$, production remains positive but falls below dissipation. Its sign reverses only at $s\simeq147.27$, compared with $18.83$ for the baseline. At the recovery maximum, $dp/ds\simeq-6.6313\times10^{-4}$ and $de/ds\simeq-4.7841\times10^{-4}$. Production is declining faster than the normalized loss, so growth ends while both decline. The modeled dimensional dissipation also decreases at every saved relative-case sample through $600$. As $e$ falls, the slow rotation weakens. The negative axis contribution then diminishes until the positive correlation contribution dominates. The relative direction delays the stress reversal rather than preventing it.

For $K=k/k_0$, the exact trajectory identity
\begin{equation}
\log\frac{K_{\rm rel}(s)}{K_{\rm abs}(s)}
=\int_0^s(p_{\rm rel}-p_{\rm abs})\,d\sigma
-\int_0^s(e_{\rm rel}-e_{\rm abs})\,d\sigma
\end{equation}
gives $12.11158\simeq16.90510-4.79352$ at $s=300$. These are normalized-rate integrals, not work divided by $k_0$. They account for the delayed decay along the actual coupled trajectories. They are not independent causal fractions obtained by removing terms. The differentiated stress budget and same-state direction change agree with the unchanged right-hand sides to $5.6\times10^{-17}$ or better. Hermite quadrature of the saved $0.2$-$s$ mesh closes the individual logarithmic energy budgets within $2.8\times10^{-6}$ and the physical budgets within $2.6\times10^{-6}k_0$. Coarsening the mesh to $0.4$ changes the quoted production-rate integrals by at most $3.7\times10^{-5}$. These postprocessing errors are separate from the integration checks above. The diagnosis establishes a transient stress-orientation mechanism in this reconstruction. It involves no parameter adjustment and does not infer a maintained oscillation.

\subsubsection{Fourth-moment realizability on the two Keplerian histories}
\label{sec:fourth-moment-check}
For a distribution of unit eddy axes with positive energy weights, \(A_{ij}=\langle n_i n_j\rangle_E\) and \(Z_{ijkl}=\langle n_i n_j n_k n_l\rangle_E\). For every symmetric \(B\), the contraction \(B_{ij}Z_{ijkl}B_{kl}=\langle(n^{\mathsf T}Bn)^2\rangle_E\) must be nonnegative. In particular \(Z_{2222}\ge A_{22}^2\) by Jensen's inequality. These tests supplement the contraction \(Z_{ijkk}=A_{ij}\) and the Reynolds-stress eigenvalue checks.

We evaluated the two transcriptions of the fourth-moment formula on every saved state. In a Frobenius-orthonormal basis of symmetric matrices its Gram matrix has trace one. The table counts saved samples at which its lowest eigenvalue was below \(-10^{-9}\). The time interval runs from the first to the last flagged sample.
\begin{center}\small
\begin{tabular}{@{}lrrrr@{}}\toprule
Slow direction & Flagged / saved & Range in \(St\) & Lowest eigenvalue & \(St\) at minimum\\\midrule
Absolute & 1,122 / 1,501 & 75.8--300 & \(-7.48\times10^{-4}\) & 134\\
Strain-axis-relative & 387 / 3,001 & 21.0--98.2 & \(-1.33\times10^{-5}\) & 26\\\bottomrule
\end{tabular}
\end{center}

At \(St=134\) the baseline gives \(A_{22}=0.00587119\) and \(Z_{2222}=-0.0006627494\), although \(A_{22}^2=0.00003447\). At \(St=26\) in the sensitivity history, let \(u\) be a unit eigenvector of \(A\) for its least eigenvalue. The reconstructed mean of \([(n\cdot u)^2-n_3^2/6]^2\) is \(-1.3574\times10^{-5}\). The two transcriptions agree within \(1.8\times10^{-15}\) on both histories. The least saved eigenvalues of \(R/(2k)\) are \(0.0470\) and \(0.00948\), respectively.

The diagonal input \(A=\operatorname{diag}(1,9,90)/100\) gives an exact check. A mixture on the three coordinate axes realizes this \(A\). With \(a=A_{11}\) and the fourth-moment coefficients \(C_i\) of Kassinos \& Reynolds (1994, TF-61, Eqs.~5.7.11 and 5.7.32), the diagonal contraction is
\[
 Z_{1111}=3C_1+6C_2a+(3C_3+6C_4)a^2+3C_6a^4
         =-\frac{32168587}{55786718750}.
\]
The supplemental Lean certificate checks this rational evaluation. The magnitudes of the most negative Gram eigenvalues on the saved histories are about \(0.075\%\) and \(0.0013\%\) of unit trace. Those fractions measure a moment defect at saved states. To measure trajectory sensitivity we replace the source fourth moment by the nearest fully symmetric tensor \(Z\) in Frobenius norm with \(Z_{ijkk}=A_{ij}\) and a positive-semidefinite Gram matrix on symmetric quadratic forms. In three dimensions the exact projection yields the fourth moment of a probability distribution of unit axes with the prescribed second moment \(A\). Hilbert's theorem on ternary quartics and cone duality give a positive combination of unit-axis fourth powers. Double contraction gives mass \(\operatorname{tr}A=1\), and single contraction recovers \(A\) \citep[Sec.~2.3]{Bauer2023}. This is one choice of repair at fixed \(A\).

In principal axes, put \(m_{ij}=Z_{iijj}\) for \(i<j\), \(M_{ij}=m_{ij}\), and \(M_{ii}=\lambda_i-\sum_{j\ne i}m_{ij}\), using \(m_{ji}=m_{ij}\). Reflection invariance of the unique projection leaves three free entries. The objective is \(\sum_i(M_{ii}-M^0_{ii})^2+6\sum_{i<j}(m_{ij}-m^0_{ij})^2\), subject to \(M\succeq0\) and \(m_{ij}\ge0\). Superscript \(0\) denotes the source formula at the same state. In the stored repaired histories the minimum Gram eigenvalue exceeds \(-1.4\times10^{-17}\), and the largest contraction residual is below \(9\times10^{-16}\).

\begin{center}\small
\begin{tabular}{@{}lrrr@{}}\toprule
Slow reorientation & Source cutoff \(St\) & Repaired cutoff \(St\) & Delay\\\midrule
Absolute vorticity & 152.7656 & 156.1181 & \(2.19\%\)\\
Strain-axis-relative & 379.5544 & 379.5628 & \(0.00222\%\)\\\bottomrule
\end{tabular}
\end{center}
Both repaired histories stay below \(k/k_0=10^{-4}\) through their saved endpoints, more than 20 shear times after crossing. Regrowth persists in the relative case. The largest absolute energy differences are \(5.12\times10^{-5}k_0\) and \(1.68\times10^{-4}k_0\), respectively. At \(St=221.4\) the absolute-vorticity energies are \(1.8933\times10^{-6}k_0\) and \(2.6348\times10^{-6}k_0\), a \(39.17\%\) difference deep in the tail. By \(St=300\) that difference is \(6.58\%\), while the Frobenius distance between the unit-trace stresses is \(0.2221\).

The baseline was independently replayed end to end; the sensitivity case was independently checked along the saved trajectory, and its end-to-end replay is the principal-axis calculation. Applying the same \(-10^{-9}\) threshold to the smallest eigenvalue of the \emph{unprojected} Gram matrix along the relative histories flags 387 source samples and 388 repaired samples out of 3,001. Their respective intervals are \(St=21.0\)--\(98.2\) and \(21.0\)--\(98.4\).

On 1,580 relative-case repaired samples from \(St=284.2\), the implementation's near-rank-one switch would return \(A\otimes A\). Its distance from the stable source evaluation at the same \(A\) is below \(9.08\times10^{-15}\). The two trajectories already have different \(A\) at that time. The equal-energy time offset decreases from \(0.04387\) shear times at the source energy at \(St=103.4\) to \(0.0084430\) at the cutoff. The latter uses log-energy interpolation of saved samples. Continuous event location gives \(0.0084423\) and the two unrepaired continuous controls agree within \(2\times10^{-11}\) shear times. The depletion classification survives this specified repair. The physical fourth moment along the flow is unknown.

Near rank one the sign defect depends on the relative sizes of the two small axis eigenvalues. For \(\operatorname{eig} A=(u,tu,1-(1+t)u)\), \(t\ge1\) fixed and \(u\downarrow0\), the source formula gives \(Z_{1111}=-3ut(t-4)/[10(t+1)^2]+O(u^2)\) in these axes. Thus it has a negative leading term for \(t>4\) and a positive one for \(1\le t<4\).

At a regular rank-two boundary of the eddy-axis tensor, take a unit null vector \(v\) of \(A\succeq0\). In the source formula \(\det A=0\) removes the determinant terms, and every surviving contraction with \(v_iv_j\) contains \(Av\). Thus \(Z_{ijkl}v_iv_j=0\). The axis equation gives
\[
 v^{\mathsf T}A'v=\frac{\alpha e}{3}(1-\phi)(1-\operatorname{tr}A^2)\ge0
\]
for \(\alpha,e\ge0\), \(0\le\phi\le1\), and \(\operatorname{tr}A=1\). This is the tangent condition for preservation of positive semidefiniteness on the regular rank-two boundary. Exact rank one uses the separate formula above. For any antisymmetric matrix \(W\), \(-\operatorname{tr}(W^2A)=\operatorname{tr}(WAW^{\mathsf T})\ge0\) whenever \(A\succeq0\). The effective rotation variance involving the modeled fourth moment requires the separate check reported above.

\paragraph{Domain of the signed structural coordinate.}
The frozen seven-variable right-hand side for the signed correlation \(b\) contains \(1-A_{33}\) in a denominator. At \(A=e_3e_3^{\mathsf T}\) this reduced coordinate is singular. Although the orientation distribution is realizable, evaluating the regular scalar equation there requires a separate limiting prescription. The accompanying source package supplies the frozen specification and the implementation in \texttt{kr1995\_homogeneous.py}, where \texttt{rhs} gives all seven derivatives and explicitly divides by \(1-A_{33}\).

\subsubsection{External closure and DNS comparisons}
\citet[][Section~3.1, Eqs.~(3.3)--(3.7)]{Garaud2005} supply an external cross-check. Their homogeneous stress equations contain no inverse vorticity and remain regular at $\chi=1$, with shear and Coriolis couplings still present. Writing the squared epicyclic frequency as $\Phi=2\Omega(2\Omega-S)=S^2\chi(\chi-1)$, $\chi=1$ is the inviscid Rayleigh-neutral boundary, not a general nonlinear stability threshold. Direct substitution in their Eq.~(3.3), on the invariant $R_{xz}=R_{yz}=0$ subspace, gives the symmetry
\begin{equation}
(\chi,R_{xx},R_{yy},R_{xy},R_{zz})
\longmapsto(1-\chi,R_{yy},R_{xx},R_{xy},R_{zz}).
\label{eq:go-shear-symmetry}
\end{equation}
Thus identical isotropic starts at fixed shear $S$, length scale $L$, viscosity $\nu$ and coefficients give identical energy histories at $\chi=0$ and $1$. This symmetry belongs to their closure; it is not shared by the LES of \citet[][Section~9.2, p.~89]{Bardina1983}, who report faster growth in pure shear. Garaud and Ogilvie also omit rapid pressure--strain modeling (their Section~3.3). This comparison locates our sharp sensitivity in the normalized-direction extension, not in the explicit shear--Coriolis couplings. It cannot select the Kassinos and Reynolds (1995) organizing direction or recover its initialization and dissipation specification. No numerical evolution of this alternative closure is performed.

For completeness, \citet[][Section~3.1, Eqs.~(3.10)--(3.14)]{Garaud2005}
already derive the homogeneous fixed points and analyze their stability.
Their nonzero high-Reynolds-number equilibria require
$\chi(\chi-1)<C_2/(6C_1)$, where $C_1,C_2$ here denote their closure
coefficients. Their nominal values $C_1=0.412$ and $C_2=0.6$ give
$C_2/(6C_1)\simeq0.243<4/9$, excluding a nonzero high-Reynolds-number
homogeneous Keplerian equilibrium. These are equilibria of physical energy at a prescribed
constant length scale $L$. They differ from the growing equilibria of
normalized structure studied in Section~\ref{sec:shear-transition-comparison}.
Section~\ref{sec:go-normalized-comparison} makes this distinction explicit
by normalizing the Garaud and Ogilvie (2005) equations. The global decay bound in
Section~\ref{sec:go-global-decay} also excludes persistent nonzero
time-dependent motion under its stated homogeneous, fixed-$L$ assumptions.

Independent DNS provide a complementary physical check. \citet[][Sections~II.C and III.A, and Fig.~2]{Salhi2014} use an initial shear number $Sk/\varepsilon=2$ and define $R_\Omega=-2\Omega/S=-\chi$. Their cancellation case, $R_\Omega=-1$, grows after an initial energy dip and has a different history from pure shear, $R_\Omega=0$. Growth at cancellation is therefore physically plausible independently of the slow-direction diagnostic. The numerical closeness of their initial shear number to $2.018$ does not make their prepared DNS state identical to Bardina's. Nor does it recover the input or organizing direction of the Kassinos and Reynolds (1995) closure.

\subsubsection{Shear-stress, production and dissipation comparisons}
We further compare the two slow-direction prescriptions with the original shear-stress, production and dissipation plots of \citet[][Figs.~9.2, 9.6 and 9.7]{Bardina1983}, rather than using energy alone. Both LES subgrid-model variants, labeled a and b in that report, are scored separately. The plotted stress definition is $b_{12}=R_{12}/(2k)$ [their Eq.~(8-1)]; the other comparisons use $P/\varepsilon(0)$ and $\varepsilon(t)/\varepsilon(0)$, with $P=-SR_{12}$. These LES statistics were not defiltered (their Section~9.2), so agreement with a full-turbulence closure has a further resolution-dependent limitation. The same prepared model histories are used without reintegration or adjustment. Their instantaneous energy budget agrees with $dk/dt=P-\varepsilon$ to roundoff.

Guides traced by hand from the source plots, without using model predictions, identify the curves; local dark-pixel readings then extract approximately eleven points per curve from the scans. The RMS metric uses 481 uniform interpolation samples over $0\leq at\leq4.8$, within every extracted curve; these are not independent LES observations. A graphical sensitivity allowance of six rendered pixels vertically and $0.03$ in $at$ is propagated through the comparison. It is not a statistical confidence interval. Table~\ref{tab:kr95-bardina-rms} lists the point estimates for the cancellation case.
\begin{table}[htbp]
\centering\small
\caption{Point estimates of the RMS differences from the Bardina LES histories in the cancellation case. Each LES subgrid-model variant (a, b) is scored separately against the absolute and relative slow directions. Three significant digits identify the graphical point estimates, not statistical precision; the reading allowance described above controls the interpretation.}
\label{tab:kr95-bardina-rms}
\begin{tabular}{llcc}
\toprule
Quantity & LES variant & Absolute direction & Relative direction \\
\midrule
$b_{12}$ & a & $0.0112$ & $0.0128$ \\
$b_{12}$ & b & $0.0162$ & $0.00791$ \\
$P/\varepsilon(0)$, literal plot & a & $1.41$ & $1.22$ \\
$P/\varepsilon(0)$, literal plot & b & $0.759$ & $0.562$ \\
$\varepsilon/\varepsilon(0)$ & a & $0.226$ & $0.180$ \\
$\varepsilon/\varepsilon(0)$ & b & $0.296$ & $0.241$ \\
\bottomrule
\end{tabular}
\end{table}

Relative vorticity improves the dissipation agreement in both variants, including under the graphical reading allowance. The shear-stress point estimates favor different conventions in the two variants, and neither preference is resolved under that allowance. Dissipation still falls below both LES curves, so the improvement is not complete agreement.

Production has an additional source ambiguity. The late pure-shear and cancellation ordinates in Fig.~9.6a are approximately $4.2$ and $2.1$, while the accompanying prose on p.~90 gives approximately $2.1$ and $1$. In their notation, $P_{ij}$ is the Reynolds-stress production tensor and $P_{ii}$ its trace. Their Eq.~(8-11) prints $P=2P_{ii}$, whereas tracing their Eq.~(8-9) and using the energy equation (8-6) requires $P=P_{ii}/2$. We therefore retain the literal plot comparison and separately test the interpretation that its ordinate is $2P/\varepsilon(0)$. This fixed factor is motivated by the source inconsistency, not chosen by fitting; the calculation's production is unchanged. For cancellation, changing from the absolute to the relative direction moves the half-ordinate RMS values from $0.381$ to $0.196$ for variant a and from $0.0913$ to $0.152$ for variant b. The latter ranking is unresolved under the reading allowance. The printed material does not uniquely locate the normalization error, so production cannot independently select a convention here.

The other three cases are identical under the two slow prescriptions, but their budget discrepancies remain. Across the two LES variants, the nonrotating-shear stress RMS is $0.0213$--$0.0221$ and dissipation RMS is $0.393$--$0.448$. At $2\Omega/a=0.5$ these become $0.0915$--$0.0928$ and $0.729$--$0.765$. There, at $at=4.8$, the model gives $b_{12}=-0.180$ versus approximately $-0.349$ in both LES variants, and $\varepsilon/\varepsilon(0)=1.07$ versus approximately $2.80$--$2.82$. Production is also substantially underpredicted there under either plotted normalization. Pure rotation gives zero model shear stress, compared with small nonzero LES values (stress RMS $0.0183$--$0.0187$), and dissipation RMS $0.0771$--$0.117$. Its zero production follows exactly from $S=0$ and is not an independent validation datum. The relative-direction reconstruction is thus partly consistent with Bardina, especially through its improved cancellation-case dissipation. Neither prescription, however, reproduces all four stress and budget histories. These comparisons do not establish the historical Kassinos and Reynolds (1995) convention or motivate changing the rapid terms.

\subsubsection{The remaining \texorpdfstring{$\chi=0.5$}{chi = 0.5} discrepancy and source normalizations}
The $\chi=0.5$ deficit requires separating disagreement with the LES from disagreement with the historical model line. \citet[][p.~143, discussion of Fig.~3]{Kassinos1995} explicitly acknowledge underpredicted energy growth, particularly in this case. The rapid structure model in \citet[][p.~128]{Kassinos1994} likewise underpredicts the maximum shear stress there, although that earlier model is not the nonlinear Kassinos and Reynolds (1995) calculation. An LES deficit is thus already a documented model limitation. The remaining model-centerline RMS of $0.407$ is a separate reconstruction discrepancy. Neither observation establishes complete recovery of the historical implementation.

At $S=a$, $2\Omega/a=0.5$, both slow directions are $-1$, while the absolute angular rate entering the rapid scalar equations is $(2\Omega-S)/(2a)=-1/4$. There is no cancellation singularity at this point. TF-61 Eq.~(5.9.5) explicitly uses half the vorticity, and the Kassinos and Reynolds (1995) slow time scale is $\tau_{\rm slow}=q^2/(2\varepsilon)=k/\varepsilon$ (p.~138). With $p=P/(ak)=-2r_{12}$, $e=\varepsilon/(ak)$, $K=k/k(0)$ and $D=\varepsilon/\varepsilon(0)$, the implemented scale equations are
\begin{equation}
\frac{d\log K}{d(at)}=p-e,\qquad
\frac{d\log D}{d(at)}=\frac32p-\frac{11}{6}e-0.01\widehat\omega,
\qquad \widehat\omega=\frac14\sqrt{1-a_{33}}.
\end{equation}
In particular, the printed $C_s=3$ multiplies $-S_{ij}r_{ij}$, where $S_{ij}$ are components of the imposed strain tensor, giving $3/2$, not $3$, as the coefficient of $P/k$. The positive-radicand interpretation and the inherited $C_5=3$ remain source interpretations declared in the specification. Independent tensor and reduced right-hand sides agree to $5.0\times10^{-16}$ on the 1404 saved states. Explicit index checks of Eq.~(32) of Kassinos and Reynolds (1995) agree to $2.0\times10^{-16}$. These are algebraic checks on the existing trajectory, with no new integration or coefficient change.

The constitutive relation gives
\begin{equation}
r_{12}=\frac{3\phi-1}{2}a_{12}+\frac{b}{2}(a_{11}-a_{22}),
\qquad b=\gamma\operatorname{sign}(2\Omega-S).
\end{equation}
Differentiating this relation decomposes the stress evolution without modifying any term. Table~\ref{tab:kr95-stress-budget} lists the resulting contributions to $dr_{12}/d(at)$ at $at=4.8$.
\begin{table}[htbp]
\centering\small
\caption{Contributions to $dr_{12}/d(at)$ at $at=4.8$ on the saved trajectory for $S=a$, $2\Omega/a=0.5$, obtained by differentiating the constitutive relation for $r_{12}$.}
\label{tab:kr95-stress-budget}
\begin{tabular}{lr}
\toprule
Contribution on the saved trajectory & Value \\
\midrule
Rapid terms, including rotational randomization & $-0.04879$ \\
Slow axis isotropization & $+0.01427$ \\
Slow reorientation & $-0.01102$ \\
Slow scalar relaxation, combined & $+0.04240$ \\
Total & $-0.003143$ \\
\bottomrule
\end{tabular}
\end{table}

The slow scalar contribution contains $+0.04959$ from correlation relaxation and $-0.007194$ from jetal-fraction relaxation. Thus the prescribed relaxation nearly offsets further growth of the negative shear stress, while slow reorientation makes $r_{12}$ more negative. This budget identifies the mechanism within the reconstruction; it does not identify a coefficient or physical term as erroneous. Independently of the ambiguous production ordinate, the LES stress implies $P/(ak)\simeq0.697$, compared with $0.35984$ in the reconstruction, a deficit of approximately $48\%$. The model still grows, since $e=0.20934$ and $d\log k/d(at)=0.15049$.

The low dissipation history is coupled to this weak production through the same scale equations. Their exact integrated identity is
\begin{equation}
\log D=\frac32\log K-\frac13\int_0^{at} e\,d\sigma
-0.01\int_0^{at}\widehat\omega\,d\sigma.
\end{equation}
At $at=4.8$ the three instantaneous contributions to $d\log\varepsilon/d(at)$ are approximately $+0.53975$, $-0.38379$ and $-0.002375$. A low absolute dissipation curve alone therefore does not diagnose excessive dissipation as the cause of the energy deficit. Quadrature on the saved nonuniform mesh checks the integrated scale identities to $1.4\times10^{-6}$ or better, separately from the roundoff-level algebraic checks. A source-only consistency check of Bardina's energy, stress and budget plots also fails to establish one common production rescaling across both subgrid variants, and no rescaling is adopted. These results support reporting a substantial LES growth deficit, which is already documented, and a remaining discrepancy from the historical model. They do not indicate any correction to the implementation.

For the Keplerian baseline trajectory, the saved samples bracket the persistent $k/k_0=10^{-4}$ crossing between $St=152.6$ and $152.8$; logarithmic interpolation gives $152.7656$. The required 20-shear-time confirmation is completed at $St=172.7656$. The calculation continues to $St=300$ and remains below the threshold, so the adopted operational decay criterion is satisfied. The source does not state a numerical decay cutoff or stopping time. Equation~\eqref{eq:decay-threshold} is the explicit convention adopted in this work.
\section{Parameter sensitivity controls}
\label{app:boundary}
\subsection{Near-marginal rotation}
\begin{figure}[htbp]
\centering
\includegraphics[page=8,width=\linewidth]{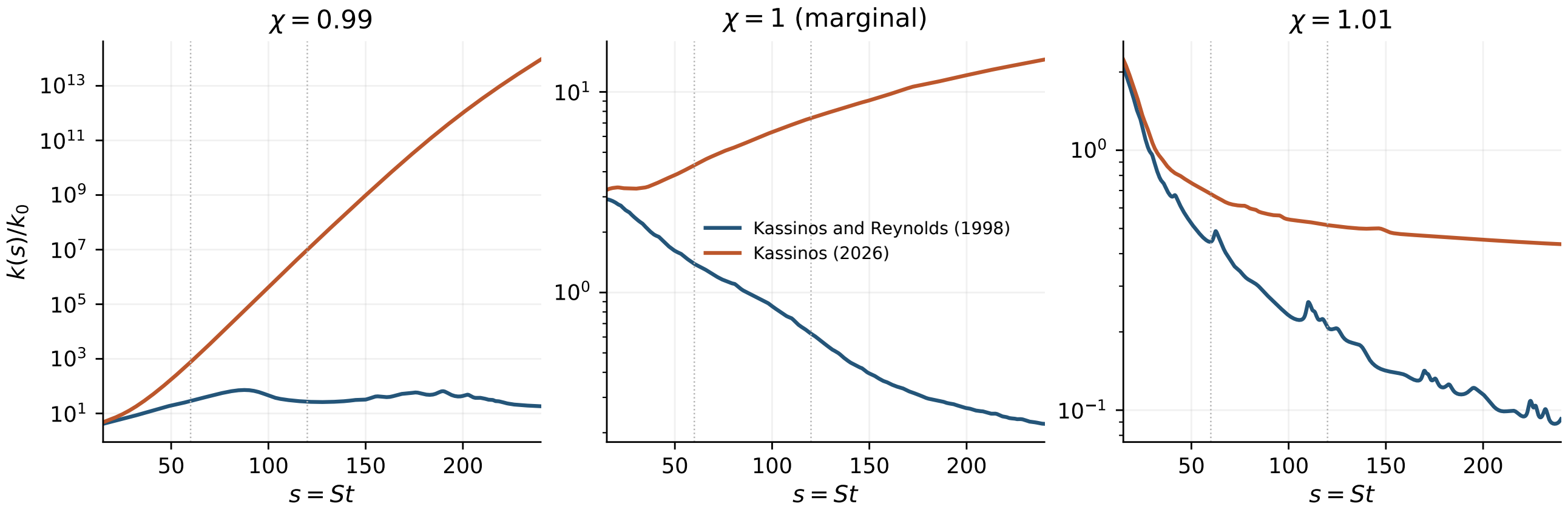}
\caption{Matched 2,816-ray samples near $\chi=1$, at $\Theta=22.8$. The vertical guides mark the starts of the two reported late windows. These histories show closure sensitivity, but they do not define a converged asymptotic phase boundary. In particular, the Kassinos and Reynolds (1998) $\chi=0.99$ classification fails the longer-horizon and angular tests in Figure~\ref{fig:classification-limits}.}
\label{fig:boundary-samples}
\end{figure}

The tables use the loss clock $\mathcal E(T)=E(T)=\int_T^{2T}\varepsilon/(Sk)\,ds$ and the logarithmic energy change $\Delta(T)$ defined in Section~\ref{sec:criterion}.
Paired calculations at $\chi=0.99$, $1$, and $1.01$, with $\Theta=Sk_0/\varepsilon_0=22.8$ (the secondary 2006-benchmark initialization; the primary comparison uses $2.36$), reveal substantial closure sensitivity (Figure~\ref{fig:boundary-samples} and Table~\ref{tab:boundary-samples}). The Kassinos (2026) closure grows strongly at $\chi=0.99$, grows with weakening loss at the marginal point $\chi=1$, and declines at $\chi=1.01$. The Kassinos and Reynolds (1998) closure has negative changes in both displayed windows at all three points. Taken alone, this finite record could suggest that the Kassinos (2026) closure shifts a growth--decay boundary toward larger $\chi$.

\begin{table}[htbp]
\centering\small
\caption{Matched samples near $\chi=1$, at $\Theta=22.8$ and 2,816 angular rays. These finite-window signs do not define an asymptotic boundary; the long Kassinos and Reynolds (1998) $\chi=0.99$ test exposes their sensitivity to the observation horizon and to angular sampling.}
\label{tab:boundary-samples}
\begin{tabular}{llrrr}
\toprule
$\chi$ & Closure & $\Delta(60)$ & $\Delta(120)$ & $\mathcal E(120)$\\
\midrule
0.99 & Kassinos and Reynolds (1998) & -0.0592 & -0.3825 & 2.4328\\
0.99 & Kassinos (2026) & +9.4732 & +16.0386 & 0.9298\\
1.00 & Kassinos and Reynolds (1998) & -0.8003 & -1.0358 & 0.8997\\
1.00 & Kassinos (2026) & +0.5387 & +0.6714 & 0.0166\\
1.01 & Kassinos and Reynolds (1998) & -0.7566 & -0.8149 & 0.7447\\
1.01 & Kassinos (2026) & -0.2753 & -0.1688 & 0.0306\\
\bottomrule
\end{tabular}
\end{table}

That inference fails a direct reliability check. Extending the Kassinos and Reynolds (1998) $\chi=0.99$ calculation to $St=960$ produces intermittent large bursts. On 2,816 rays, its changes over $240$--$480$ and $480$--$960$ are $+0.97866$ and $-1.42388$. On 6,336 rays they are $-0.10810$ and $+7.65612$. The two grids give opposite signs in each interval, and their final energies differ by more than three orders of magnitude. The fine-grid (6,336-ray) endpoint energy is carried almost entirely by one explicitly represented reflection pair of initial angular rays. The medium-grid (2,816-ray) endpoint energy is similarly concentrated. Log-budget residuals below $10^{-9}$ verify the energy accounting of the discrete integrations, but they do not resolve this late ensemble dependence. This point must therefore remain unresolved; it cannot serve as a confirmed decay-side endpoint of a boundary bracket.

The additional initial-timescale samples give another test of the observation horizon. At $\chi=1$, $\Theta=5$, the coarse (704-ray) Kassinos (2026) calculation decreases slightly over $60$--$120$, with $\Delta=-0.04310$. It then increases over $120$--$240$ and $240$--$480$, with $\Delta=+0.37883$ and $+0.36250$. At $\Theta=60$, the corresponding changes are all positive. Both late marginal trajectories have strongly reduced terminal loss. These observations concern the Rayleigh-marginal line. They do not demonstrate a finite-loss turbulent state in the strictly stable Keplerian regime.

\begin{figure}[htbp]
\centering
\includegraphics[page=9,width=\linewidth]{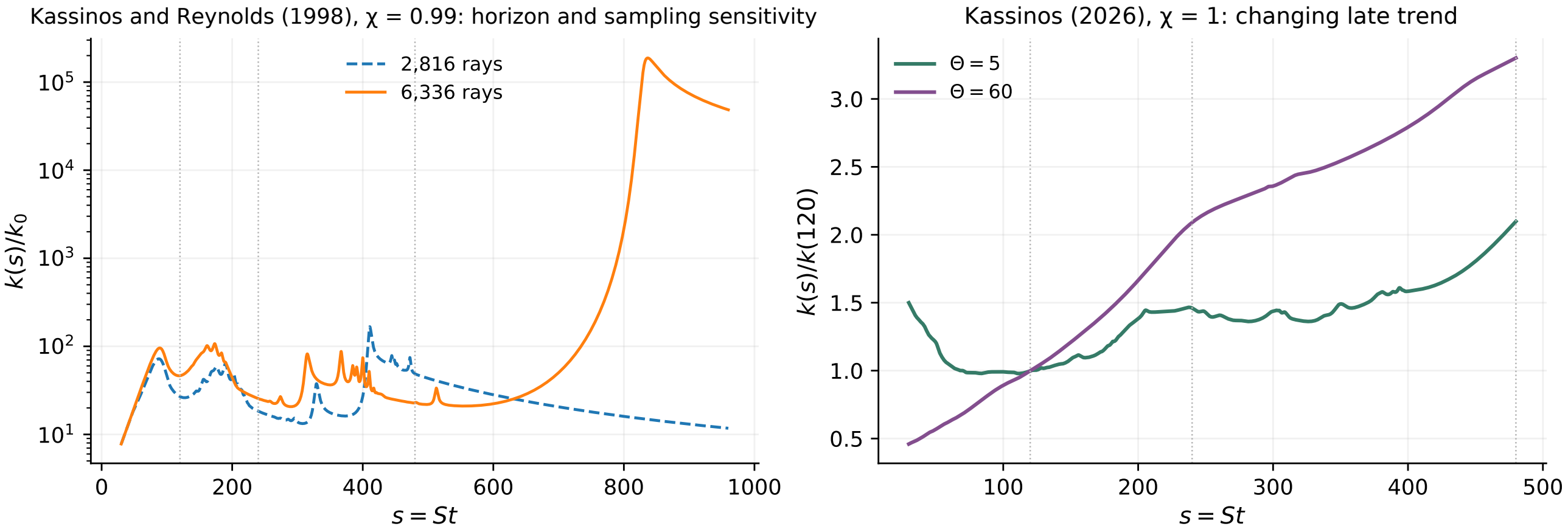}
\caption{Two failures of classification from a short late window. Left: the Kassinos and Reynolds (1998) $\chi=0.99$, $\Theta=22.8$ history develops bursts whose timing and amplitude depend strongly on angular sampling. Right: coarse 704-ray Kassinos (2026) calculations at $\chi=1$ show why the initial loss timescale and a later observation horizon can change the apparent trend; energies are normalized at $St=120$ for comparison. Neither panel is an asymptotic phase diagram.}
\label{fig:classification-limits}
\end{figure}

These controls show why the displacement of the boundary near $\chi=1$ cannot yet be measured precisely. They do not alter the measured negative late-window changes at the application point $\chi=4/3$, $\Theta=22.8$. Those changes provide evidence for decline. Table~\ref{tab:decay-threshold} reports the separate cutoff status together with the final energy and observation horizon.

\subsection{Initial turbulence timescale at Keplerian rotation}
Table~\ref{tab:kepler-timescales} supplements the plotted fixed-$\Theta$ slice with matched medium-resolution runs at $\Theta=5$ and $60$. The $\Theta=60$ cases decline in both late windows in both closures. At $\Theta=5$, the Kassinos (2026) solution also declines, whereas the Kassinos and Reynolds (1998) closure decreases over $60$--$120$ and rebounds over $120$--$240$. Its energy at $St=240$ remains approximately $2.9\%$ of the initial energy, but that small value alone cannot classify the late trend. The Kassinos and Reynolds (1998) rebound has not had its own angular or horizon check, so it is not established as a maintained state. These controls limit how far the results generalize across initial states. The angularly checked Keplerian comparison and the amplitude--shear plot refer specifically to $\Theta=22.8$.

\begin{table}[htbp]
\centering\small
\caption{Additional initial-timescale controls at Keplerian rotation, using 2,816 angular rays. Only the $\Theta=22.8$ case has the reported matched angular check through $St=240$. All listed amplitudes remain above the operational $0.01$ rms cutoff at $St=240$.}
\label{tab:kepler-timescales}
\begin{tabular}{llrrrr}
\toprule
$\Theta$ & Closure & $u_{\rm rms}(240)/u_{{\rm rms},0}$ & $\Delta(60)$ & $\Delta(120)$ & $\mathcal E(120)$\\
\midrule
5 & Kassinos and Reynolds (1998) & 0.1704 & -0.4283 & +0.2403 & 0.9267\\
5 & Kassinos (2026) & 0.0676 & -0.6775 & -0.7433 & 1.3260\\
22.8 & Kassinos and Reynolds (1998) & 0.1745 & -0.7638 & -0.7622 & 0.5171\\
22.8 & Kassinos (2026) & 0.2248 & -0.4870 & -0.1181 & 0.0003\\
60 & Kassinos and Reynolds (1998) & 0.2573 & -0.5498 & -0.5680 & 0.3649\\
60 & Kassinos (2026) & 0.2578 & -0.6887 & -0.1843 & 0.0391\\
\bottomrule
\end{tabular}
\end{table}
\section{Exclusion of ordinary dissipative packet equilibria}
\label{app:local-fixed-point}

At an ordinary fixed point of the implemented Kassinos (2026) closure, every spectral wave packet has stationary orientation, velocity covariance and physical wavenumber. The active scale variables must also be stationary. We first derive a necessary condition and evaluate it near an aligned family. We then exclude such a state at positive loss on the entire regular domain and give a positive-frequency trajectory on the zero-drain boundary.

We use the closure coordinates with mean gradient $G_{12}=1$, set $S=1$,
and take $2\Omega/S=4/3$. The energy is denoted by $k$ and the global LSE
frequency by $\omega$. The terminal-drain factor is denoted by
$X=\mathcal X_{\rm eff}=X_{\rm eff}$, to distinguish it from the rotation ratio.
The normalized structure tensors obey $r+d+f=I$. Here $\omega=\omega_L/S$, $\phi=[9\operatorname{tr}(rdf)]_+$ is the RC structure factor, and $C_\omega=[3/2-(4/5)\phi]_+$ is its scale-frequency decay coefficient.
The argument uses the orientation and effective-gradient equations
together with the global energy and LSE balances of
\citet{Kassinos2026}, Eqs.~(58)--(63) and (74)--(78).

\subsection{A necessary condition for a dissipative fixed point}
In any occupied band, suppressing the band superscript, the effective
orientation gradient is $G^n=G+\alpha r d$, with a finite scalar
$\alpha=C^n/\tau_{\mathrm{nl}}$, where $C^n=C_n=2.2$ and $\tau_{\mathrm{nl}}$ is the matched band timescale $\tau_m$ of Eq.~\eqref{eq:effectivegradients}. This local $\alpha$ is unrelated to the Kassinos and Reynolds (1995) coefficient. A stationary unit orientation, with eigenvalue $\lambda$, satisfies
$(G^n)^T n=\lambda n$. Taking the positive, energy-weighted sum of
$(G^n)^T n n^T$ therefore makes $(G^n)^T d$ symmetric. Since $r$ and $d$
are symmetric, the nonlinear contributions cancel:
\begin{equation}
  0=(G^n)^T d-dG^n=G^T d-dG
   =\begin{pmatrix}
       0 & -d_{11} & 0\\
       d_{11} & 0 & d_{13}\\
       0 & -d_{13} & 0
     \end{pmatrix}.
  \label{eq:app-orientation-constraint}
\end{equation}
Thus $d_{11}=0$, and positive semidefiniteness of $d$ implies $d_{12}=0$.
This holds in every occupied band and consequently for the global tensor.
The reconstruction identity then gives $f_{12}=-r_{12}$, so
\begin{equation}
  \frac{P}{k}=-2r_{12}=2f_{12},\qquad
  \frac{\epsilon}{k}=X\omega,\qquad
  \dot\omega=\omega(f_{12}-C_\omega\omega).
  \label{eq:app-fixed-point-balances}
\end{equation}
For $k>0$ and $\omega>0$, simultaneous stationarity of energy and scale
requires
\begin{equation}
  f_{12}=C_\omega\omega,\qquad X=2C_\omega.
  \label{eq:app-fixed-point-necessary}
\end{equation}
These conditions are only necessary; satisfying them alone would not
establish a fixed point of the complete packet system.

\subsection{The local incompatibility}
In the aligned family, all energy-carrying packets have $n=e_2$, and each
covariance is positive semidefinite and transverse to $e_2$. Then
$d=e_2e_2^T$, $r e_2=0$, and $f:d=0$. Under the implemented zero-drain
convention, the packet derivatives vanish and $P=\epsilon=0$.
The scale equations reduce to $\dot\omega=-\tfrac32\omega^2$, with the
same form in each occupied band. A full fixed point therefore requires
all active frequencies to vanish. This is a boundary state in physical
variables, not a finite point in logarithmic frequency coordinates.

At this boundary, $X=0$ and $C_\omega=3/2$, giving
\begin{equation}
  X-2C_\omega=-3.
  \label{eq:app-boundary-gap}
\end{equation}
Continuity of these structural coefficients excludes a nearby branch
satisfying Eq.~\eqref{eq:app-fixed-point-necessary}. The reference coefficients give an
explicit neighborhood in which this exclusion holds. Write
$\mathcal X=[3f:d]_+$, $\phi=[9\operatorname{tr}(rdf)]_+$, and let $\Psi$ be
the complementarity invariant of Eq.~\eqref{eq:orig38}. For realizable, trace-one $f$ and $d$,
\(0\le\Psi\le3/4\): each traceless tensor has Frobenius norm at most \(\sqrt{2/3}\) and \(f:d\ge0\). Orthogonal rank-one \(f,d\) attain the upper bound. The following conservative neighborhood also follows from the weaker bound of one. Appendix~\ref{app:radial-exclusion} gives the global exclusion on the regular domain. Thus
\begin{equation}
  \mathcal X\leq0.01,\quad \phi\leq0.1
  \quad\Longrightarrow\quad
  X=\frac{(1+30\Psi)\mathcal X}{1+30\Psi\mathcal X}\leq0.31,
  \qquad 2C_\omega\geq2.84.
  \label{eq:app-excluded-neighborhood}
\end{equation}
The necessary-condition gap is therefore at most $-2.53$ throughout this
neighborhood. Making the positive frequency arbitrarily small does not
remove the mismatch. The argument assumes finite, defined effective
gradients; it does not treat a singular coefficient as an ordinary fixed
point.

\subsection{Exclusion throughout the regular domain}
\label{app:radial-exclusion}
Suppose the global loss is positive and the band allocation and effective gradients are defined and finite. At least one occupied band must receive positive loss. In that band write \(G^n=G+\alpha rd\), with \(\alpha>0\). The imposed shear is nonzero and is scaled to \(G_{12}=1\). At an ordinary fixed point each physical wavevector \(Kn\), \(K>0\), is stationary. The orientation equation requires \((G^n)^{\mathsf T}n=\lambda n\), and the radial equation gives \(0=(\log K)'=-\lambda\). Energy-weighted summation therefore gives \((G^n)^{\mathsf T}d=0\). Equation~\eqref{eq:app-orientation-constraint} gives \(d_{11}=0\). Since \(d\succeq0\), its first row and column vanish, so \(G^{\mathsf T}d=0\) as well. Subtraction leaves \(\alpha drd=0\). But \(drd=(r^{1/2}d)^{\mathsf T}(r^{1/2}d)\), so \(r^{1/2}d=0\) and \(rd=dr=0\). This contradicts the positive \(\operatorname{tr}(rdr)\) required to match a positive band loss in Eq.~\eqref{eq:rc_tau}. The argument applies at any rotation ratio. Evolving packets can still have stationary ensemble statistics.

A second exclusion follows from a sharp inequality for the global structural tensors with the nominal coefficients. For realizable, unit-trace \(r,d,f\) with \(r+d+f=I\),
\begin{equation}
                 2C_\omega-X_{\rm eff}\ge 2/5 .
 \label{eq:rc-structural-margin}
\end{equation}
To see this without assuming the tensors commute, set \(M=I-r=d+f\), \(N=d-f\), \(t_f=\operatorname{tr}(fd)\) and \(z=\operatorname{tr}(rdf)\). Cyclicity and symmetry give \(4t_f=\operatorname{tr}(M^2-N^2)\) and \(4z=\operatorname{tr}[r(M^2-N^2)]\). Since \(0\preceq M\preceq I\) and \(\operatorname{tr}M=2\), \(t_f\le1/2\). Dropping the nonnegative \(\operatorname{tr}(rN^2)\) also gives \(z\le1/9\), using \(x(1-x)^2\le4/27\) for each of the three eigenvalues \(x\in[0,1]\) of \(r\). Thus \(C_\omega\ge7/10\).

Put \(y=3t_f\). Equation~\eqref{eq:rc_structure} gives \(X_{\rm eff}\le1\) for \(y\le1\), and \(X_{\rm eff}\le y\le3/2\) for \(y\ge1\). If \(z\le0\), then \(C_\omega=3/2\). For the remaining case \(y\ge1,\ z>0\), the same trace identities imply
\[
 3t_f+\frac{72}{5}z
 \le \frac14\sum_{x\in\operatorname{spec}(r)}(3+72x/5)(1-x)^2
 \le \frac{13}{5}.
\]
Indeed \(52/15-4(x-1/3)-(3+72x/5)(1-x)^2=(x-1/3)^2(81-72x)/5\ge0\), and \(\sum x=1\). Substitution into \(2C_\omega=3-72z/5\) proves Eq.~\eqref{eq:rc-structural-margin}. Equality holds at \(r=d=f=I/3\). The bound excludes the necessary condition \(X=2C_\omega\) in Eq.~\eqref{eq:app-fixed-point-necessary}. With stationary orientations and stationary positive global frequency, the same balances give \((\log k)'\ge 2\omega/5\), consistent with growing normalized structures.

\subsection{Positive frequency on the aligned zero-drain family}\label{sec:rc-aligned-example}
At Keplerian rotation, choose every orientation \(n=e_2\), and every covariance proportional to \(\operatorname{diag}(1/2,0,1/2)\). In each band and globally,
\(d=e_2e_2^{\mathsf T}\), \(r=f=\operatorname{diag}(1/2,0,1/2)\), so \(X_{\rm eff}=f_{12}=r_{12}=\phi=0\) and \(C_\omega=3/2\). The target loss and \(\operatorname{tr}(rdr)\) both vanish. The implemented zero-target convention sets the inverse matched rate to zero (Appendix~\ref{sec:rc-allocation-domain}). The rapid orientation and radial terms vanish because \(G^{\mathsf T}e_2=0\). In the rapid velocity equation the transverse projection removes the in-plane acceleration along \(e_2\), and \(G\mathsf C=0\). Thus all covariance derivatives also vanish. With \(s=St\), each global or band frequency solves \(\omega'=-(3/2)\omega^2\), so for every finite \(s\ge0\),
\[
 \omega(s)=\frac{\omega(0)}{1+(3/2)\omega(0)s}>0
 \quad\bigl(\omega(0)>0\bigr),\qquad
 k(s)=k_0>0,\qquad P=\varepsilon=0 .
\]
This aligned geometry differs from the zero-frequency paired family in Eq.~\eqref{eq:orig88} of the main text. At \(\omega(0)=1/4\) the instantaneous packet check gives zero work, loss and packet derivatives, no safeguard activations, and \((\log\omega)'=-3/8\) at every active scale. For the question of turbulent maintenance, this solution is a technical qualification. Its energy stays at its initial value because there is neither shear work nor dissipation, even though the model frequency approaches zero through positive values. The packet covariances satisfy the closure's realizability constraints, but any positive molecular viscosity would dissipate energy in these finite-wavenumber motions. The solution is unphysical as a model of turbulence driving accretion in a Keplerian disk, where turbulent stresses transport angular momentum outward and the extracted orbital energy must ultimately be dissipated.

\subsubsection{Necessary condition for stationary energy and frequency}\label{sec:moving-review}
For \(k,\omega_L>0\) on the regular domain, use the model coordinates \(U_1=Sx_2\). Subtract twice the logarithmic frequency equation from the logarithmic energy equation and use \(r_{12}+f_{12}+d_{12}=0\). The result is
\[
 \frac{\dd}{\dd t}\log(k/\omega_L^2)=2S d_{12}+(2C_\omega-\mathcal X_{\rm eff})\omega_L .
\]
The global structural margin \(2C_\omega-\mathcal X_{\rm eff}\ge2/5\) therefore requires \(d_{12}\le-\omega_L/(5S)\) when energy and positive frequency are stationary at \(S>0\), even if individual packets move. The sign of \(d_{12}\) permits this condition, so this argument alone does not exclude stationary statistics.
\section{Comparison with shear-supported growing solutions}
\label{app:shear-positive-control}

Here we construct positive-production, positive-dissipation comparisons
within the unchanged Kassinos (2026) closure. They are needed because the exclusion
in Appendix~\ref{app:local-fixed-point} concerns ordinary finite-energy
packet fixed points, and its necessary condition, $X=2C_\omega$, contains
no explicit rotation parameter. Consequently the regular-domain exclusion
applies to nonrotating homogeneous shear. By itself, it cannot serve as
a criterion for suppression of turbulence by Keplerian rotation.
Nonrotating homogeneous shear is also a reference validation case in
\citet{Kassinos2026}.

\subsection{An invariant reduction with growing energy}
In the same $S=1$ convention, write $\chi=2\Omega/S$. Let $\delta$ be the fixed tilt of the pair. In this reduction only, $s=\sin\delta$ and $h=\cos\delta$ are angular factors; time is written explicitly as $St$. Consider paired
directions and transverse vectors
\begin{equation}
 n_\pm=(0,h,\pm s),\qquad v_\pm=(0,\mp s,h),\qquad
 u=e_1,\qquad s=\sin\delta,\quad h=\cos\delta.
\end{equation}
Assign equal weights to the pair at each occupied radial wavenumber,
with covariances proportional to
\begin{equation}
 C_\pm= a\,u u^T+b\,v_\pm v_\pm^T
       \mathbin{\pm}c(u v_\pm^T+v_\pm u^T),\qquad b=1-a.
\end{equation}
The amplitude multiplying these covariances is separate from their
normalized shape. Positive definiteness on the transverse plane requires \(0<a<1\) and \(c^2<ab\). Realizability includes the semidefinite boundary \(0\le a\le1,\ c^2\le ab\), with \(b=1-a\).
The reconstructed tensors are
\begin{equation}
 r=\begin{pmatrix}a&-cs&0\\-cs&bs^2&0\\0&0&bh^2\end{pmatrix},
 \qquad d=\operatorname{diag}(0,h^2,s^2),\qquad f=I-r-d.
\end{equation}
For this paired population the orientation derivatives vanish exactly.
When the occupied bands carry the same normalized pair and frequency,
they share the same effective-gradient coefficients. The common radial
drift preserves synchronization at a band crossing provided the receiving band also carries the common frequency (Appendix~\ref{sec:rc-allocation-domain}).

For $A=s^2h^2>0$, let $M=\left(\begin{smallmatrix}a&c\\c&b\end{smallmatrix}\right)$
and evaluate $X$ and $C_\omega$ from the structural maps. This scalar $A$ is a geometric factor, not an eddy-axis tensor. The degenerate
angular endpoints $A=0$ are outside this reduction. The following $\eta$, $\gamma$ and $B$ are respectively an effective-gradient factor, a randomization rate and the reduced covariance operator; $I_2$ is the two-dimensional identity. Define
\begin{equation}
 \eta=\frac{X\omega}{2A(c^2+b^2)},\qquad
 \gamma=17a|cs|h^2A\eta,\qquad
 B=\begin{pmatrix}0&(1-\chi)s-\eta cA\\\chi s&-\eta bA\end{pmatrix}.
\end{equation}
The absolute value follows from the magnitude of the structural rotation,
$|\bm\omega_*|=|cs|h^2$, and keeps the randomization rate nonnegative.
The exact normalized covariance and frequency equations within this
family reduce to
\begin{align}
 \frac{dM}{d(St)}&=BM+MB^T+\gamma(I_2-2M)-gM,\\
 \frac{d\omega}{d(St)}&=\omega(cs-C_\omega\omega),\\
 g&=\frac{P-\varepsilon}{Sk}=2cs-X\omega,\qquad
 \frac{d\log K}{d(St)}=-2.2\eta bA\equiv v_K.
\end{align}
Here $K$ denotes radial wavenumber. No closure coefficient has been
adjusted. The subtraction of $gM$ expresses normalization by the evolving
energy; it does not add or remove physical energy.

Numerical evaluation of the analytical equilibrium conditions in
Section~\ref{sec:shear-transition-comparison} at $\delta=\pi/4$ gives the positive-dissipation solutions in
Table~\ref{tab:app-shear-similarity}.
\begin{table}[htbp]
\centering\small
\caption{Positive-dissipation solutions of the three equilibrium
equations for $(a,c,\omega)$ in the paired family of the Kassinos (2026) closure at
$\delta=\pi/4$. Extra digits identify the algebraic solutions at the specified coefficients; residuals quoted in the text use the unrounded saved states.}
\label{tab:app-shear-similarity}
\begin{tabular}{lrr}
\toprule
 & Nonrotating shear & Rotating shear\\
\midrule
$\chi$ & $0$ & $0.5$\\
$a$ & $0.6893181260$ & $0.5366451693$\\
$c$ & $0.1939272601$ & $0.3199836973$\\
$\omega$ & $0.1159924728$ & $0.1829540543$\\
$P/(Sk)$ & $0.2742545613$ & $0.4525252844$\\
$\varepsilon/(Sk)$ & $0.1175099582$ & $0.1755515433$\\
$g$ & $0.1567446031$ & $0.2769737411$\\
$v_K$ & $-0.2994015755$ & $-0.2821838997$\\
\bottomrule
\end{tabular}
\end{table}
At fixed nonzero $\Omega$, the rotating comparison corresponds to
$S=4\Omega$, whereas the Keplerian case has $S=3\Omega/2$.
The comparison at $\chi=0.5$ lies in the centrifugally unstable range.
It is a positive control rather than a test of subcritical maintenance
in a centrifugally stable flow.

These are fixed points of the normalized, radially translating description:
\begin{equation}
 k(t)=k(0)e^{gSt},\qquad K^{(p)}(t)=K^{(p)}(0)e^{v_KSt}.
\end{equation}
They continuously extract enough shear energy to exceed a nonzero drain.
They are not ordinary finite-energy equilibria with $P=\varepsilon$.
Direct evaluation of the full packet equations leaves residuals below
$2\times10^{-16}$ in the stated normalization. Integration through
$St=20$, including radial band crossings, reproduces the analytic log
energy to better than $5\times10^{-11}$ at timestep $0.02$. Halving that
timestep improves the agreement.

\subsection{Stability and comparison with the ordinary fixed-point test}
The solutions are stable within the $(a,c,\omega)$ reduction but are
saddles in the tested packet space. The three eigenvalues within the
reduction are negative: approximately $(-2.0981,-1.2976,-0.1730)$ for
$\chi=0$, and $(-1.9321,-0.6393,-0.3708)$ for $\chi=0.5$.
A constraint-preserving linearization allowing orientation and covariance
perturbations gives positive eigenvalues. For eight packets formed by
duplicating the paired population, the leading values are approximately
$0.299402$ and $0.282184$, respectively. These tests place the population
in the lowest band, where its negative radial drift prevents further
band crossings. The positive eigenvalues persist under finite-difference
refinement, and direct small-perturbation integrations reproduce their
predicted growth. The solutions are therefore not shown to be attracting
turbulent states.

At scale equilibrium, the reduction satisfies
\begin{equation}
 g=(2C_\omega-X)\omega.
\end{equation}
The earlier condition $X=2C_\omega$ follows only when energy is also
stationary. A nonzero gap is therefore consistent with the growing
solutions above. The point of the comparison is that the model admits sustained
shear-powered growth without an ordinary finite-energy packet fixed point.
Neither this construction nor the fixed-point exclusion establishes the
long-time attractor reached from isotropic initial conditions. Nor does
either rule out statistical stationarity with evolving packets.

\subsection{Finite-time controls from isotropic initial conditions}
As a separate check, we integrated isotropic initial states through
$St=240$ at timestep $0.02$. These states have $Sk_0/\varepsilon_0=2.36$,
the original four bands and radial spectrum, and all nonlinear terms
active. Both angular resolutions used in the Keplerian study were tested
at each comparison rotation ratio.
Table~\ref{tab:app-shear-isotropic-controls} gives the means of the
instantaneous normalized rates over $220\leq St\leq240$.
\begin{table}[htbp]
\centering\small
\caption{Finite-time controls of the Kassinos (2026) closure from isotropic initial
states with $Sk_0/\varepsilon_0=2.36$. Entries are means of the
instantaneous normalized rates over $220\leq St\leq240$, at both angular
resolutions of the Keplerian study.}
\label{tab:app-shear-isotropic-controls}
\begin{tabular}{rrrrr}
\toprule
$\chi$ & Rays & $\langle P/(Sk)\rangle$ &
$\langle\varepsilon/(Sk)\rangle$ & $\langle d\log k/d(St)\rangle$\\
\midrule
$0$ & $2816$ & $0.199526$ & $0.039121$ & $0.160406$\\
$0$ & $6336$ & $0.049973$ & $0.025936$ & $0.024037$\\
$0.5$ & $2816$ & $0.010456$ & $0.000100$ & $0.010356$\\
$0.5$ & $6336$ & $0.252170$ & $0.057232$ & $0.194938$\\
\bottomrule
\end{tabular}
\end{table}
All seven numerical checks of Appendix~\ref{app:numerical-details} passed.
These controls establish positive net production over the inspected late
windows at both tested resolutions. They do not establish angular
convergence, indefinite growth from these initial conditions, or
convergence to either of the constructed similarity solutions. The
strong dependence on resolution, and the continuing evolution of scale
and structure, prevent a quantitative claim about an attractor. In
particular, a ratio of the tabulated normalized means should not be read
as the production--dissipation balance averaged over physical time.

\subsection{Varying shear: branch endpoints versus a decay threshold}
\label{app:shear-transition}
The analytical endpoint derivations are given in
Section~\ref{sec:shear-transition-comparison}. Here we retain the supporting
scale identities and document the comparison with the historical diagram.
At fixed positive frame angular velocity $\Omega$, define $q=S/\Omega$,
so that $\chi=2/q$. Figure~2 of \citet[][p.~142]{Kassinos1995} reports
the upper boundary in $\chi$ of the growing regime at $\chi=1.02$, or
$q\simeq1.96$. Its full reported growing interval is
$-0.18<\chi<1.02$. These are published values, not boundaries that the
specified reconstruction has successfully reproduced.

For the reconstructed Kassinos and Reynolds (1995) equations, write $e=\varepsilon/(Sk)$,
$p=P/(Sk)$, and $\mathcal R=|\chi-1|\sqrt{1-a_{33}}/2\geq0$.
The adopted scale equation gives
\begin{equation}
 \frac{d\log e}{d(St)}=\frac12p-\frac56e-0.01\mathcal R.
\end{equation}
Every normalized equilibrium with $e>0$ consequently satisfies
\begin{equation}
 g=p-e=\frac23e+0.02\mathcal R>0.
\end{equation}
Such an equilibrium cannot turn into a negative-growth equilibrium
while retaining positive $e$. Within the attained rank-one eddy-axis
family, $a=\mathsf A=nn^T$ with $n=(\cos\theta,\sin\theta,0)$, the stationary
direction condition for $\chi<1$ is $\sin^2\theta=0.35e$.
The analytical one-sided solution in Section~\ref{sec:shear-transition-comparison}
has $\phi=b=0$ and
\begin{equation}
 e_- = \frac{0.35}{(5/3)^2+0.35^2}\simeq0.120678096,\qquad
 g_- = \frac23e_-\simeq0.080452064.
\end{equation}
The adopted slow direction is zero at $\chi=1$ and reverses for
$\chi>1$, where this positive-$e$ rank-one stationary direction is
impossible. A separate aligned $e=0$ normalized branch has $g<0$ for
$\chi>1$. That branch does not reproduce the published normalized-dissipation
branch reaching zero at $\chi=1.02$. The source ambiguity concerning slow
reorientation remains material, and no convention or coefficient is
changed to remove it. The calculation also does not establish transverse
attraction or exclude other branches.

An exploratory factor-of-two check does not recover the published
endpoint. Multiplying only the slow-reorientation coefficient magnitude
$\lambda=-C_e$ by $1/2$ or $2$ changes the one-sided dissipation limit in
Eq.~\eqref{eq:orig56} to $0.0623130$ or $0.214213$, respectively.
Separate stationary solves at $\chi=0.999999$ agree with these limits to
within $4.0\times10^{-7}$, with stationary residuals below
$2.8\times10^{-17}$. For every positive multiplier,
Eq.~\eqref{eq:orig54} still precludes a positive-$e$ stationary
direction at $\chi>1$; the change cannot extend this family to $1.02$.
These trial coefficients are not adopted. The documented $2.018$ versus
$4.036$ initialization conflict also leaves the stationary equations
unchanged, although initial conditions can affect which states are
approached. Neither check identifies the historical implementation or
establishes a global boundary for other solution families.

For the Kassinos (2026) paired family at $\delta=\pi/4$, realizability gives
\begin{equation}
 0\leq X\leq1.5,\qquad
 C_\omega=1.5-1.8[a(1-a)-c^2]\geq1.05.
\end{equation}
At a positive-frequency normalized equilibrium,
\begin{equation}
 g=(2C_\omega-X)\omega\geq0.6\omega>0.
\end{equation}
The analytical endpoint laws derived in Section~\ref{sec:shear-transition-comparison} are
\begin{equation}
 a\sim1-\chi,\qquad c^2\sim a,\qquad
 \omega\sim\frac{\sqrt2}{3}\sqrt{1-\chi},\qquad
 g\sim\sqrt{2(1-\chi)}
 \quad(\chi\to1^-).
\end{equation}
Its endpoint is therefore $\chi=1$, or $S=2\Omega$, with continuously
vanishing growth and frequency. The continued states satisfy the original
native packet right-hand side to within $3.1\times10^{-16}$, and the
numerical continuation reaches $1-\chi\simeq10^{-6}$. On the $\chi>1$
side, the same geometry admits $\omega=c=0$, $a=(\chi-1)/(2\chi-1)$, with
$g=0$. There is no continuation into negative-growth, positive-frequency
equilibria within this family.

The endpoint $S=2\Omega$ of these particular similarity saddles is not
a demonstrated growth-to-decay threshold for the full Kassinos (2026) closure.
Their full-space instability, possible other branches, and evolving
packet distributions prevent that identification. The historical
$S/\Omega=2/1.02\simeq1.96$ and the calculated $S=2\Omega$ therefore have
different scopes. A universal nonlinear threshold for the Kassinos (2026) closure
remains undetermined.
Appendix~\ref{app:full-shear-threshold} tests the full nonlinear
initial-value problem and gives an empirical bracket for a specified
isotropic family, with its numerical and basin limitations stated.

\subsection{Local realizability of the analytical Kassinos and Reynolds (1995) branch}
\label{app:1995-local-realizability}
The endpoint construction in Section~\ref{sec:shear-transition-comparison}
uses the one-sided equations for $\chi<1$. Here we check the remaining
requirement for the local solution: its Reynolds stress must be a
realizable covariance. Existence of a root of the stationary equations
alone would not guarantee that property at a covariance boundary.

On the rank-one eddy-axis family, let
$\bm n=(\cos\theta,\sin\theta,0)$ and
$\bm m=(-\sin\theta,\cos\theta,0)$. In the orthonormal basis
$(\bm n,\bm m,\bm e_3)$, the constitutive relation gives the normalized
Reynolds stress
\begin{equation}
 r_{(n,m,3)}=
 \begin{pmatrix}
  \phi & b/2 & 0\\
  b/2 & (1-\phi)/2 & 0\\
  0 & 0 & (1-\phi)/2
 \end{pmatrix}.
 \label{eq:app-1995-covariance-basis}
\end{equation}
Its plane-block determinant is $[2\phi(1-\phi)-b^2]/4$.
Thus nonnegative variances in every direction require exactly
$0\leq\phi\leq1$ and $b^2\leq2\phi(1-\phi)$. At the limiting state
$\phi=b=0$, the stress eigenvalues are $(0,1/2,1/2)$, so the sign
of the first nonzero determinant correction matters.

Set $\mu=1-\chi>0$ and define the endpoint scalars
\begin{equation}
 u_-=\sin\theta_-\cos\theta_-=\frac53e_-=
       \frac{2100}{10441},\qquad
 d_-=\cos2\theta_-=1-2\lambda e_-=
       \frac{9559}{10441}.
\end{equation}
For the specified coefficients, the one-sided limit of the rapid
scalar coefficient is
\begin{equation}
 \zeta_-=\frac{59}{10}\exp(-4u_-)
            +\frac{7d_-^2}{(1+d_-)^2}.
\end{equation}
The two positive scalar damping coefficients at this state are
\begin{align}
 \mathcal D_\phi&=3u_-+\frac{13}{10}e_-+\frac32d_-
                    \simeq2.1335600038,\\
 \mathcal D_b&=\frac32u_-+\frac12\zeta_-d_-+\frac{14}{5}e_-
                    \simeq2.5796547807.
 \label{eq:app-1995-scalar-damping}
\end{align}
These values follow from the specified terms, without fitting to the
continued branch. Ordering the stationary residuals as
$(\phi',b',\theta',(\log e)')$, with primes denoting $d/d(St)$,
makes their Jacobian at the endpoint block triangular. Its diagonal
blocks, with respect to $(\phi,b)$ and $(\theta,e)$, are
\begin{equation}
 J_{\phi b}=\begin{pmatrix}-\mathcal D_\phi&0\\-d_-&-\mathcal D_b\end{pmatrix},
 \qquad
 J_{\theta e}=\begin{pmatrix}-2u_-&\lambda\\d_-/2&-5/6\end{pmatrix}.
\end{equation}
The second determinant is $\lambda/2$; hence the complete stationary
Jacobian has determinant
$\lambda\mathcal D_\phi\mathcal D_b/2\simeq0.9631734462>0$.
This verifies the local existence step using the logarithmic scale
residual, rather than the dynamical equation for $e$ itself.

To determine which side of the covariance boundary the branch enters,
expand the complete scalar equations along this local branch. Since
$(\chi-1)/2=-\mu/2$, the first-order forcing of the $b$ equation
is $-\mu$. There is no first-order forcing of the $\phi$ equation.
The first-order balances therefore give $\phi=O(\mu^2)$ and
$0=-\mu-\mathcal D_b b+O(\mu^2)$. At the next order the
$\phi$ equation becomes
$0=-\mathcal D_\phi\phi-\mu b+O(\mu^3)$. Consequently,
\begin{equation}
 b=-\frac{\mu}{\mathcal D_b}+O(\mu^2),\qquad
 \phi=\frac{\mu^2}{\mathcal D_\phi\mathcal D_b}+O(\mu^3).
 \label{eq:app-1995-local-expansion}
\end{equation}
In particular, $\phi$ is positive and smaller than one for sufficiently
small positive $\mu$. The remaining covariance condition follows from
\begin{equation}
 2\phi(1-\phi)-b^2=C_{\rm pos}\mu^2+O(\mu^3),\qquad
 C_{\rm pos}=\frac{2\mathcal D_b-\mathcal D_\phi}
                   {\mathcal D_\phi\mathcal D_b^2}
                   \simeq0.2131105428.
 \label{eq:app-1995-positive-margin}
\end{equation}
The coefficient is strictly positive, independently of rounding. Indeed,
\begin{align}
 2\mathcal D_b-\mathcal D_\phi
 &=d_-(\zeta_--3/2)+\frac{43}{10}e_-\\
 &>d_-\left[\frac{7d_-^2}{(1+d_-)^2}-\frac32\right]
                  +\frac{43}{10}e_-
   =\frac{2545940647153}{4176400000000}>0.
\end{align}
The strict inequality drops only the positive exponential term in
$\zeta_-$. Thus the local Reynolds stress is positive definite even
though the eddy-axis tensor remains rank one. This completes the local
realizability check; it does not assert attraction to this branch or
extend its endpoint to other solution families.
\section{Nonlinear continuation of unstable shear modes}
\label{app:unstable-shear-continuation}

We test whether departures from the growing similarity saddles of
Appendix~\ref{app:shear-positive-control} approach a statistically stationary
state with positive mean production balancing positive mean dissipation.
The comparison cases are $\chi=2\Omega/S=0$ and $0.5$; the latter has
$S=4\Omega$ and lies in the centrifugally unstable range. All nonlinear
terms and coefficients of the Kassinos (2026) closure are retained.

\subsection{Initial perturbations and balance diagnostics}
For eight packets, the constraint-preserving linearization has one
collective unstable mode and six degenerate split modes. Their rates are
$(0.128126,0.299402)$ at $\chi=0$ and $(0.121233,0.282184)$ at $\chi=0.5$.
We perturb both signs of a basis spanning this unstable space and both
signs of two mixed vectors in it, giving eighteen paths per case. The
initial perturbation norm is $10^{-5}$ in the local chart. Unit directions,
transverse positive covariances, and $k_0=1.5$ are imposed. All packets
initially occupy the lowest band at radial wavenumber $K=0.25$; subsequent
band crossings are permitted. These sparse populations test departures
from the constructed saddles and are not isotropic initial conditions.

Write $\tau=St$, $p=P/(Sk)$, and $e=\epsilon/(Sk)$. The physical budget is
\begin{equation}
 \frac{d\log k}{d\tau}=p-e.
\end{equation}
Here angle brackets denote time averages over the stated window. Let $\ell=\log(k/k_0)$ and let $L=\max_{\rm window}\ell$ be an overflow-control offset, unrelated to a physical length. Physical mean-rate balance is tested using
\begin{equation}
 \frac{\langle P\rangle}{\langle\epsilon\rangle}
 =\frac{\int e^{\ell(\tau)-L}p(\tau)\,d\tau}
        {\int e^{\ell(\tau)-L}e(\tau)\,d\tau},
 \qquad \ell=\log(k/k_0),\quad L=\max_{\rm window}\ell.
\end{equation}
The common reference prevents overflow while retaining correlations
between energy and normalized rates. We do not substitute a ratio of separately
averaged $p$ and $e$ for this physical ratio. We also inspect energy,
global frequency, structural tensors, and radial spectral drift.

\subsection{Finite-time outcomes}
No completed path exhibits positive mean-rate balance in its final
window. The primary timestep is $0.02$, diagnostic sampling is $0.2$, and the
horizon is $\tau=10^4$. All eighteen nonrotating paths and ten rotating
paths reach this horizon while passing the seven numerical
checks of Appendix~\ref{app:numerical-details}. The other eight rotating paths
trigger the unchanged denominator guard of the effective gradient, and
their failed segments are excluded.
Table~\ref{tab:app-unstable-completed} gives the physical mean-rate
ratio over the last $500$ units of $\tau$ for the completed paths.
\begin{table}[htbp]
\centering\small
\caption{Physical mean-rate ratio over the last $500$ units of $\tau$
for the completed continuations from the unstable modes of the growing
similarity saddles.}
\label{tab:app-unstable-completed}
\begin{tabular}{lrr}
\toprule
$\chi$ & Completed paths & Range of $\langle P\rangle/\langle\epsilon\rangle$\\
\midrule
$0$ & $18/18$ & $141.45$--$5.49\times10^3$\\
$0.5$ & $10/18$ & $1.09\times10^3$--$1.11\times10^9$\\
\bottomrule
\end{tabular}
\end{table}

One representative path from each case is extended independently at
timesteps $0.02$ and $0.01$ through $\tau=10^5$.
Table~\ref{tab:app-unstable-representatives} gives the results at
timestep $0.02$ over $99{,}000\leq\tau\leq100{,}000$.
\begin{table}[htbp]
\centering\small
\caption{Late-window diagnostics over $99{,}000\leq\tau\leq100{,}000$
for one representative path from each case, at timestep $0.02$. Here $\Delta$ denotes the end value minus the start value.}
\label{tab:app-unstable-representatives}
\begin{tabular}{lrr}
\toprule
 & $\chi=0$ & $\chi=0.5$\\
\midrule
$\Delta\log k$ & $3.341\times10^{-6}$ & $0.03225$\\
$\langle p\rangle$ & $3.341\times10^{-9}$ & $3.225\times10^{-5}$\\
$\langle e\rangle$ & $6.841\times10^{-14}$ & $2.121\times10^{-16}$\\
$\langle P\rangle/\langle\epsilon\rangle$ & $4.883\times10^4$ & $1.521\times10^{11}$\\
$\Delta\log k/\Delta\log\tau$ & $0.0003324$ & $3.209$\\
\bottomrule
\end{tabular}
\end{table}
The nonrotating path is consistent with energy approaching a residual
value as physical production and dissipation both vanish, at unequal rates.
Late fitted exponents of $p$, $e$, and global frequency are approximately
$-2.0125$, $-3.0068$, and $-1.0068$. Its nearly flat energy is therefore
not evidence for a positive-dissipation turbulent steady state. The
rotating path continues approximately as $k\propto\tau^{3.2093}$, with
$p\propto\tau^{-1.0001}$ and $e\propto\tau^{-3.9664}$ over the inspected
late interval. In both paths the frequency decreases and the
energy-weighted mean $\log K$ increases by about $0.01$ in the final
window. These observations indicate continuing scale evolution, not
stationarity of the full distribution.

Halving the timestep changes the final energy of these two representatives
by relative amounts $2.20\times10^{-7}$ and $-8.09\times10^{-8}$.
Other refinement tests show that the nonrotating collective paths are
sensitive at long times, so we do not claim that their detailed
trajectories are converged. Reducing initial amplitude to $10^{-6}$ for the
two representatives gives the same qualitative behavior through $10^4$.
Four mixed signed seeds with sixteen packets give no balanced state on
their valid intervals, but population duplication does not establish
angular convergence.

\subsection{Limits of the conclusion}
The rotating paths stopped by the denominator guard develop nearly
degenerate structures with positive assigned drain and
$h=\operatorname{tr}(rdr)$ at or below the guard's existing $10^{-14}$ threshold. Selected
timestep-halving checks reach the same failing $20$-unit intervals. We
neither alter that threshold nor use the failed segments to infer subsequent
dynamics. Those paths remain unresolved beyond their last accepted
endpoints.

No statistically stationary positive-production, positive-dissipation
state is found in this survey. This finite set of continuations does not
exclude another basin, direction, longer transient, periodic attractor,
or statistically balanced evolving ensemble. It is not a global
nonexistence result and does not establish a converged turbulent
attractor.
\section{An empirical shear-transition bracket for the full Kassinos (2026) closure}
\label{app:full-shear-threshold}

The branch endpoint in Appendix~\ref{app:shear-transition} does not locate
the growth-to-decay boundary of the full nonlinear initial-value problem.
We therefore integrate the full packet system from isotropic initial
conditions, with all four bands and all nonlinear terms active. Packet
directions, covariances, scale frequencies, and radial band memberships
evolve without the paired-direction restriction. No source equation,
coefficient, or numerical-guard threshold is changed.

\subsection{Protocol and observed bracket}
The primary initial conditions have $k_0=1.5$ and
$\Theta=Sk_0/\epsilon_0=2.36$, the declared spectrum
$K^4\exp(-2K^2)$, and band boundaries $0.5$, $1$, and $2$.
We use $704$, $2816$, and $6336$ angular rays, each with $17$ radial
packets, giving $11{,}968$, $47{,}872$, and $107{,}712$ packets.
The timestep is $0.02$ through $St=240$ and $0.1$ thereafter, with
diagnostics sampled every $0.2$. Refinement tests halve both timesteps.
Each accepted segment must pass the seven numerical checks of
Appendix~\ref{app:numerical-details}; failed segments are excluded in full.

Let $\tau=St$. To separate an energy trend from instantaneous oscillations,
define the finite-window diagnostic
\begin{equation}
 D=\log\!\left(
 \frac{\langle k\rangle_{3000\leq\tau\leq4000}}
      {\langle k\rangle_{2000\leq\tau\leq3000}}
 \right).
\end{equation}
The averages use physical energy recovered from the accumulated log
amplitude, with a common exponential reference within each window.
They do not use the amplitude-normalized covariance as physical energy.
All six primary bracket cases reach $\tau=4000$ with every check passing
(Table~\ref{tab:app-full-shear-bracket}).
\begin{table}[htbp]
\centering\small
\caption{Finite-window energy-trend diagnostic $D$ for the six primary
bracket cases of the full Kassinos (2026) closure, integrated from isotropic initial
conditions on either side of $\chi=1$.}
\label{tab:app-full-shear-bracket}
\begin{tabular}{rrr}
\toprule
Angular rays & $D$ at $\chi=0.9999$ & $D$ at $\chi=1.0001$\\
\midrule
$704$  & $6.881$  & $-0.1657$\\
$2816$ & $14.91$ & $-0.1329$\\
$6336$ & $19.94$ & $-0.09161$\\
\bottomrule
\end{tabular}
\end{table}
At these sampled ratios, all tested angular grids therefore give growing
mean energy below $\chi=1$ and declining late mean energy above it.
Let \(\chi_g,\chi_d\) be the sampled growing and declining ratios and \(S_g,S_d\) their corresponding shears at common \(\Omega\). Their reciprocals give
\begin{equation}
 \chi_g=0.9999,\quad\chi_d=1.0001,\qquad
 \frac{S_g}{\Omega}=\frac{20000}{9999},\quad
 \frac{S_d}{\Omega}=\frac{20000}{10001}.
\end{equation}
The two signs were measured through the declared horizon. Inferring an intervening zero requires continuous dependence of the window diagnostic on \(\chi\), including across changes in band membership. Even an intervening zero would leave uniqueness and the infinite-time limit open.

\subsection{Sensitivity and longer-time checks}
At $704$ rays, the signs of $D$ at both bracket points persist under
three changes: timestep halving, radial refinement from $17$ to $33$
packets per ray, and additional initial scale ratios $\Theta=1$ and $10$.
The band edges, spectrum, and coefficients are retained. These tests
support the growth/decline classification, but the energy amplitudes
and detailed rates are not quantitatively converged. For example, the
growing case has $\log(k/k_0)=36.1323$ at $4000$ on the coarse (704-ray) grid,
$36.4839$ with halved timesteps, and $59.9745$ on the medium (2,816-ray) grid.

The coarse-grid $\chi=1.0001$ case is extended to $\tau=20{,}000$.
Its late diagnostic is temporarily positive at horizon $1000$, but
negative at the inspected later horizons $2000$, $3000$, $4000$,
$10{,}000$, and $20{,}000$. Comparing mean energy in
$10{,}000$--$15{,}000$ and $15{,}000$--$20{,}000$ gives
$D=-0.0608441$. The endpoint energy change over the full late half is
$\Delta\log k=-0.0946903$. This supports continuing decline on that
trajectory, without proving decay to zero. The runs at exactly $\chi=1$
are still evolving through $10{,}000$ and depend strongly on resolution,
so we do not label that point an ordinary neutral fixed point.

\subsection{Numerical stops and scope}
Of $27$ initial-value cases in the sweep and its checks, four lie farther
into the growing regime and stop at an existing numerical guard. They
are the coarse $\chi=0.98$ case at $1340$, and the coarse, medium, and
fine $\chi=0.999$ cases at $2840$, $1340$, and $1340$, respectively.
Replays show weak-band traces $q_\beta=\operatorname{tr}R^\beta$ reaching
the existing $q_\beta\leq10^{-30}$ test while the dominant band retains a finite
$h=\operatorname{tr}(rdr)$. These are numerical stops, not evidence of
a physical transition to decay. Their rejected segments do not enter
the bracket; all cases at the two bracketing ratios pass through $4000$.

The result is obtained from the full nonlinear equations for a specified
initial-state family. It does not exhaust anisotropic initial conditions,
other spectra, or other basins, and it does not exclude an isolated
subcritical periodic or statistically stationary attractor. It also
does not prove an exact identity $\chi_c=1$. The remaining limitations are
sensitivity to initial conditions, finite quadrature, finite time, and
the lack of quantitative convergence of the amplitudes.
\section{Structure-dependent reorientation at zero absolute vorticity in the Kassinos (2026) closure}
\label{app:2026-zero-vorticity}
The Kassinos (2026) closure already contains a structural reorientation mechanism of the particle-model family discussed above. Its effective gradients depend on $r^\beta d^\beta$ and modify packet orientations, covariances and radial drift. Its separate slow rotational randomization (SRR) term redistributes covariance within the plane normal to a packet orientation. Here $\beta$ labels a band, $p$ labels a packet, $\epsilon_{ipq}$ is the Levi-Civita alternating tensor, and $\tau_\beta$ is the matched band timescale. The quantities $\boldsymbol\Omega^{*,\beta}$ and $\omega_*^\beta$ below are the structural rotation vector and its magnitude, and $C_r^{(p)}$ is the packet randomization rate. In \citet[][Eqs.~(80)--(81)]{Kassinos2026},
\begin{equation}
\Omega_i^{*,\beta}=\epsilon_{ipq}r^\beta_{qz}d^\beta_{zp},\qquad
\omega_*^\beta=|\boldsymbol\Omega^{*,\beta}|,\qquad
C_r^{(p)}=\frac{8.5}{\tau_\beta}\omega_*^\beta
\left[n_i^{(p)}f^\beta_{ij}n_j^{(p)}\right]_+.
\label{eq:rc2026-structural-rotation}
\end{equation}
The implemented covariance contribution is
\begin{equation}
\left.\dot{\mathsf C}^{(p)}\right|_{\rm SRR}
=C_r^{(p)}\left[\operatorname{tr}(\mathsf C^{(p)})
(\mathsf I-\bm n^{(p)}\bm n^{(p)\mathsf T})-2\mathsf C^{(p)}\right].
\label{eq:rc2026-srr-check}
\end{equation}
It has zero trace and preserves transversality. It changes the covariance distribution rather than directly supplying energy. The effective-gradient contribution realizes the separately prescribed terminal drain.

For symmetric $r^\beta,d^\beta$, $\omega_*^\beta=0$ if and only if they commute. There is no division by mean-vorticity magnitude or structural-rotation magnitude in Eq.~\eqref{eq:rc2026-structural-rotation}. For active bands with finite inverse time scales, SRR may therefore remain nonzero at $\chi=1$, where absolute mean vorticity vanishes. It does so when the structural tensors are misaligned, the matched inverse time scale is positive, and the circulicity projection is nonzero. The SRR rate instead tends continuously to zero as the stress and dimensionality tensors become coaxial, provided the matched inverse time scale remains bounded; exactly isotropic or coaxial states have zero rate. Even a positive rate produces no covariance change if that packet is already isotropic within its transverse plane. Vanishing SRR does not remove the effective-gradient response: a symmetric anisotropic product $r^\beta d^\beta$ can still alter packet directions. Unlike the Kassinos and Reynolds (1995) reorientation prescription, this structure-dependent SRR term does not normalize a mean-vorticity vector. Numerical guards for degenerate bands, associated with Eq.~(77) of \citet{Kassinos2026}, remain a separate issue. Zero absolute vorticity itself introduces no denominator or branch.

We evaluate the unchanged compiled right-hand side used in the Keplerian runs at $\chi=1$ and $1\pm\delta$, with $\delta=10^{-4},10^{-6},10^{-8}$. These are evaluations at fixed states, with no dynamical integrations. Tests use the isotropic initial construction, a realizable coaxial anisotropic population, a reproducibly constructed misaligned population, and the two retained checkpoints from each of the earlier $\chi=1$ shear calculations. At fixed state all nonlinear coefficients are independent of $\chi$; only the rapid velocity operator changes, and it changes affinely. The two-sided midpoint residual is below $1.4\times10^{-13}$. In this residual, writing $x$ for the complete vector of packet state variables, packet-entry errors are divided by $\max(1,\max|\dot x|)$ for the full packet right-hand side at cancellation. The independent source-equation reference agrees with the compiled right-hand side within $5.1\times10^{-14}$. Splitting the nonlinear increment into effective-gradient and SRR contributions closes within $3.8\times10^{-15}$. No numerical guard is triggered.

The isotropic and coaxial probes give SRR rates below $5.3\times10^{-17}S$, consistent with roundoff. The coaxial anisotropic probe nevertheless has a nonzero effective-gradient orientation rate, up to $0.5984S$. The misaligned probe gives $\max_p C_r^{(p)}/S=0.004584$ and nonzero SRR covariance evolution at exact cancellation. These constructed states establish the algebraic distinction; they are not new trajectories or fitted physical initial conditions.

The saved cancellation checkpoints at $St=9900$ and $10000$ instead probe the late state. At $St=10000$, the two angular resolutions have maximum SRR rates $3.74\times10^{-18}S$ and $5.11\times10^{-19}S$, despite nonzero band structural misalignment. Their inverse time scales and packet circulicity projections strongly suppress the term. These are formula evaluations on the saved numerical states, not evidence that such tiny accumulated contributions are dynamically resolved. The marginal histories are not resolution-converged, and these checks establish neither their asymptotic behavior nor the absence of earlier randomization. The checks do establish that the implemented Kassinos (2026) closure includes the published structural mechanism. They also establish that it has no analogue of the Kassinos and Reynolds (1995) unit-mean-vorticity discontinuity at cancellation.

\section{Saved-state test of the omitted molecular damping}
\label{app:viscous-scope}
This appendix is a diagnostic of the final accepted checkpoints, not a
new simulation. Let $K_p$ be the dimensional wavenumber unit used in
Eq.~\eqref{eq:rc_spectrum}, let $\widehat K=K/K_p$, and define
$\nu_*=\nu K_p^2/S$. For a Fourier covariance, molecular viscosity gives
$\dot{\mathsf C}|_\nu=-2\nu K^2\mathsf C$. In the sums below, $p$ is a packet index, $w_p$ its fixed quadrature weight, and $\widehat K_p$ its dimensionless wavenumber; that packet subscript is distinct from the fixed scale $K_p$ above. The subscript $E$ denotes energy weighting, and $\varepsilon_\nu$ denotes the molecular energy loss of the retained modes. Consequently
\begin{equation}
 \left.\frac{\varepsilon_\nu}{Sk}\right|_{\rm retained}
 =2\nu_*\langle\widehat K^2\rangle_E,\qquad
 \langle\widehat K^2\rangle_E=
 \frac{\sum_p w_p\operatorname{tr}(\mathsf C_p)\widehat K_p^2}
      {\sum_p w_p\operatorname{tr}(\mathsf C_p)}.
 \label{eq:viscous-diagnostic}
\end{equation}
The factor two follows from decay of covariance rather than velocity;
the viscous velocity operator is given explicitly by
\citet[][Eq.~(2.4)]{Jimenez2006}.
Amplitude normalization cancels in this weighted average.
Table~\ref{tab:app-viscous-equality} gives this average at the two
angular resolutions, together with the values of $\nu_*$ at which
retained molecular damping would equal the terminal drain or $|P|$.

\begin{table}[htbp]
\centering\small
\caption{Saved-state viscous diagnostic at the final accepted
checkpoints: the energy-weighted $\langle\widehat K^2\rangle_E$ of
Eq.~\eqref{eq:viscous-diagnostic} and the values of $\nu_*$ for
equality with the terminal drain or $|P|$.}
\label{tab:app-viscous-equality}
\begin{tabular}{lrr}\toprule
 & $2816$ rays & $6336$ rays\\\midrule
$\langle\widehat K^2\rangle_E$ & $2.3314\times10^{10}$ & $4.7868\times10^{9}$\\
$\nu_*$ for equality with terminal drain & $4.7180\times10^{-31}$ & $2.7498\times10^{-29}$\\
$\nu_*$ for equality with $|P|$ & $5.4772\times10^{-19}$ & $6.1115\times10^{-18}$\\\bottomrule
\end{tabular}
\end{table}
These equality values are obtained by dividing the respective normalized
rate by $2\langle\widehat K^2\rangle_E$. They are not inferred physical
viscosities or transition Reynolds numbers. Nearly all retained energy
occupies the last band at each endpoint, but its radial coordinate remains
resolved within that unbounded band.

For any specified $\nu_*$ above the corresponding equality value,
resolved molecular damping on that saved state would exceed the stated
rate. A genuinely viscous trajectory would generally differ before
reaching that state. Without a specified $\nu_*$, the diagnostic cannot
locate a physical crossover time or predict a corrected trajectory.
It also does not estimate dissipation in an unresolved spectral reservoir.
The result identifies precisely why the high-Reynolds-number tail alone
cannot determine the finite-viscosity long-time limit.
\section{Exact algebraic verification with Lean}
\label{app:lean-algebra}

The first three groups of certificates check selected algebraic steps in
Section~\ref{sec:go-global-decay}. Their inputs are the stated closure
equations and normalizations. They verify exact identities and signs,
not the physical validity of those inputs. The trajectory arguments,
energy envelopes, invariance and fixed-point arguments, and branch analysis are proved in the text and appendices.

The checks used \href{https://github.com/leanprover/lean4/releases/tag/v4.19.0}{Lean 4.19.0}
(release commit \texttt{6caaee842e94}).
The \href{https://github.com/leanprover-community/mathlib4/commit/c44e0c8ee63ca166450922a373c7409c5d26b00b}{Mathlib} revision was
\begin{center}
\texttt{c44e0c8ee63ca166450922a373c7409c5d26b00b}.
\end{center}
The 20-declaration source of \texttt{Certificates.lean} is reproduced in Appendix~\ref{app:lean-complete-source};
its definitions and proofs can be read without a separate technical companion.
The dependency versions and successful check reported here identify that source exactly.
The command \texttt{lean -t0 -j1 -DwarningAsError=true Certificates.lean}
completed successfully on 29 November 2026. All 20 declarations were
checked at trust level zero. Their axiom reports contain only
\texttt{propext}, \texttt{Classical.choice} and \texttt{Quot.sound};
there are no admitted proofs, additional axioms or native-evaluation
shortcuts. All coefficients below are exact rationals in \texttt{Real}.
The excerpts are copied from the checked source.

\subsection{Garaud and Ogilvie (2005) stress derivative and the 3/8 coefficient}

Set $(x,y,z,u,v,w)=(R_{xx},R_{yy},R_{zz},R_{xy},R_{xz},R_{yz})$.
In the code, \texttt{V} is the physical weighted norm in
Eq.~\eqref{eq:go-lyapunov}, and \texttt{DV} is its product-rule
expression
\[
 x\dot x/2+8y\dot y+2z\dot z+4u\dot u+2v\dot v+8w\dot w.
\]
The auxiliary certificate \texttt{go\_variation} verifies that this
is the coefficient linear in the increment in the exact quadratic
expansion of \texttt{V}. Substituting all six right-hand sides of
Eq.~\eqref{eq:go-matrix-system} then gives
Eq.~\eqref{eq:go-vdot}. Here \texttt{nu} denotes the rate
$\gamma_\nu$, not molecular viscosity itself; $h=\sqrt{2k}/L$.
The algebraic identity holds for arbitrary real inputs, before
positivity or realizability is imposed.

\noindent\begin{minipage}{\linewidth}
\small
\begin{verbatim}
theorem go_derivative (x y z u v w S h C1 C2 nu : Real) :
    let q := x+y+z
    let a := (C1+C2)*h+nu
    let b := C2*h/3
    DV x y z u v w
      (8*S*u/3-a*x+b*q) (-2*S*u/3-a*y+b*q)
      (-a*z+b*q) (4*S*y/3-S*x/3-a*u)
      (4*S*w/3-a*v) (-S*v/3-a*w) =
    -2*a*V x y z u v w + 2*C2*h/3*q*(x/4+4*y+z) := by
  dsimp [DV, V]
  ring
\end{verbatim}
\end{minipage}

For the symmetric transformed stress, write
$(a,b,c,d,e,f)=(\widehat R_{xx},\widehat R_{yy},\widehat R_{zz},
\widehat R_{xy},\widehat R_{xz},\widehat R_{yz})$.
Then \texttt{W} is $a^2+b^2+c^2+2(d^2+e^2+f^2)$ and
\texttt{D} is the sum of squares on the right of
Eq.~\eqref{eq:go-squares}. The certificate verifies its exact
coefficients, including $33/8$:

\noindent\begin{minipage}{\linewidth}
\small
\begin{verbatim}
theorem go_squares (a b c d e f : Real) :
    (33/8)*W a b c d e f
      - (2*a+b/2+c)*(a/2+2*b+c) = D a b c d e f := by
  dsimp [W, D]
  ring
\end{verbatim}
\end{minipage}

A separate positivity proof checks \texttt{D}$\geq0$. Combining
this identity with the stress derivative produces the coefficient
$C_1-3C_2/8$ in Eq.~\eqref{eq:go-exact-negative-remainder}:

\noindent\begin{minipage}{\linewidth}
\small
\begin{verbatim}
theorem go_coefficient (C1 C2 h nu v d : Real) :
    -2*((C1+C2)*h+nu)*v + 2*C2*h/3*((33/8)*v-d) =
    -2*((C1-3*C2/8)*h+nu)*v - 2*C2*h*d/3 := by
  ring
\end{verbatim}
\end{minipage}

The coefficient check also gives
$0.412-3(0.6)/8=187/1000>0$. These certificates establish the
algebra used by the subsequent energy-envelope argument, rather
than a formal proof of that trajectory argument.

\subsection{The Kassinos and Reynolds (1995) scale cancellation}

For $k,\varepsilon>0$, the supplied scale equations
\eqref{eq:kr1995-physical-scale-equations} give the logarithmic
rates of $k$ and $\varepsilon$ with respect to $s=St$.
The logarithm chain rule identifies the logarithmic rate of
$\varepsilon/k^{3/2}$ as their difference with weights $1$ and $3/2$.
The certificate verifies precisely that subtraction,
Eq.~\eqref{eq:kr1995-explicit-production-cancellation}:

\noindent\begin{minipage}{\linewidth}
\small
\begin{verbatim}
theorem scale_cancellation (p e omega : Real) :
    ((3/2)*p-(11/6)*e-omega/100) - (3/2)*(p-e) =
    -e/3-omega/100 := by
  ring
\end{verbatim}
\end{minipage}

Here \texttt{omega} denotes $\widehat\omega$; $0.01$ is represented
by $1/100$. The equality places no sign condition on production $p$.
The companion certificate \texttt{scale\_strict}, proved by
\texttt{linarith}, verifies strict negativity for $e>0$ and
$\widehat\omega\geq0$. Differentiability and the logarithm chain
rule are the mathematical inputs to this algebraic certificate;
the exclusion of full-state periodic orbits and the limitation of
this scale result are explained in Section~\ref{sec:kr1995-lyapunov}.

\subsection{The diagonal Kassinos and Reynolds (1995) counterexample}

The certified point is Eq.~\eqref{eq:kr1995-diagonal-witness}, with
$S=k=1$, $\chi=4/3$, $\mathsf A=\operatorname{diag}(1,0,0)$,
$\phi=1/20$, $b=0$ and $e=1/100$. It uses the specified rank-one
fourth-moment extension. The structural right-hand sides at this
point specialize to
\[
 \eta=\frac{513}{4000},\qquad
 \omega_\ast=\frac23,\qquad
 \phi'=-\eta\omega_\ast(1-2\phi)-\frac{13}{10}e\phi
       =-\frac{97}{1250},\qquad b'=\frac14.
\]
The diagonal entries of $\mathsf A'$ vanish, while
$A'_{12}=-(7/20)e\sigma$ for slow direction $\sigma=\pm1$.
These specialized expressions and the constitutive relation
\eqref{eq:kr1995-main-stress} are explicit inputs to the point
certificate. The complete fourth-moment map and its domain are
not formalized.

The source defines \texttt{r1}, \texttt{r2}, \texttt{r3} as the
\emph{physical} diagonal stresses $(1/10,19/20,19/20)$, and
\texttt{dr1}, \texttt{dr2}, \texttt{dr3} as their derivatives,
including the amplitude contribution $k'/k=-e$.
Exact evaluation yields Eq.~\eqref{eq:kr1995-diagonal-stress-rates}.
The definitions \texttt{kp} and \texttt{vp} are
$(R'_{11}+R'_{22}+R'_{33})/2$ and the weighted-norm derivative in
Eq.~\eqref{eq:kr1995-diagonal-norm-rate}. Their checked values are
$-1/100$ and $14711/400000$. The sign certificate uses those two
already checked equalities:

\noindent\begin{minipage}{\linewidth}
\small
\begin{verbatim}
theorem witness_signs (sigma : Real) : And (kp < 0) (0 < vp sigma) := by
  rw [witness_energy, witness_weighted]
  norm_num
\end{verbatim}
\end{minipage}

The result holds for either direction: its only differing stress
rate is multiplied by $R_{12}=0$ in the norm derivative.
Realizability is also checked. In particular, positive definiteness
of $R$ is expressed by its quadratic form for a nonzero vector:

\noindent\begin{minipage}{\linewidth}
\small
\begin{verbatim}
theorem witness_positive (u v w : Real) (hn : 0 < u^2+v^2+w^2) :
    0 < r1*u^2+r2*v^2+r3*w^2 := by
  norm_num [r1, r2, r3, phi0]
  nlinarith [sq_nonneg u, sq_nonneg v, sq_nonneg w]
\end{verbatim}
\end{minipage}

The other checks give $\mathsf A\succeq0$, unit trace,
$0<\phi<1$ and the strict correlation bound
$b^2<2\phi(1-\phi)$. Thus the certificate verifies the pointwise
failure of this stress norm. It does not establish a nondecaying
trajectory. The interior counterexample remains alongside the
simpler one in Section~\ref{sec:kr1995-lyapunov}; its radical-valued
rates are not included in this Lean appendix.

\subsection{Complete checked certificate source}
\label{app:lean-complete-source}
The following is the complete, unchanged checked file, including its helper
definitions and all 20 axiom-audit commands. It contains no model integrations.
The successful check reported above applies to this exact source; typesetting
it here does not enlarge the scope of the formal verification.
\begingroup\small
\begin{verbatim}
import Mathlib.Tactic.Ring
import Mathlib.Tactic.NormNum
import Mathlib.Tactic.Linarith
import Mathlib.Tactic.Positivity
import Mathlib.Data.Real.Basic

/- Exact algebra only. The right-hand sides and the product/logarithm
   chain rules are the explicit inputs, not conclusions of these checks.
   All constants below have type Real; divisions are exact. -/
namespace Turbulence
noncomputable section

-- 1. Garaud--Ogilvie: six stress components in disk coordinates.
-- x=Rxx, y=Ryy, z=Rzz, u=Rxy, v=Rxz, w=Ryz.
def V (x y z u v w : Real) : Real :=
  x^2/4 + 4*y^2 + z^2 + 2*u^2 + v^2 + 4*w^2

-- Product-rule derivative of V, with all six components present.
def DV (x y z u v w dx dy dz du dv dw : Real) : Real :=
  x*dx/2 + 8*y*dy + 2*z*dz + 4*u*du + 2*v*dv + 8*w*dw

-- Verifies the product-rule expression as the linear coefficient of
-- the exact quadratic expansion. No differential equation is assumed.
theorem go_variation (x y z u v w dx dy dz du dv dw t : Real) :
    V (x+t*dx) (y+t*dy) (z+t*dz) (u+t*du) (v+t*dv) (w+t*dw) =
    V x y z u v w + t*DV x y z u v w dx dy dz du dv dw
      + t^2*V dx dy dz du dv dw := by
  dsimp [V, DV]
  ring

theorem go_derivative (x y z u v w S h C1 C2 nu : Real) :
    let q := x+y+z
    let a := (C1+C2)*h+nu
    let b := C2*h/3
    DV x y z u v w
      (8*S*u/3-a*x+b*q) (-2*S*u/3-a*y+b*q)
      (-a*z+b*q) (4*S*y/3-S*x/3-a*u)
      (4*S*w/3-a*v) (-S*v/3-a*w) =
    -2*a*V x y z u v w + 2*C2*h/3*q*(x/4+4*y+z) := by
  dsimp [DV, V]
  ring

-- Components of the transformed symmetric matrix R-hat.
def W (a b c d e f : Real) : Real :=
  a^2+b^2+c^2+2*(d^2+e^2+f^2)

def D (a b c d e f : Real) : Real :=
  (2*a+2*b-5*c)^2/8 + 21*(a-b)^2/8
    + 33*(d^2+e^2+f^2)/4

theorem go_squares (a b c d e f : Real) :
    (33/8)*W a b c d e f
      - (2*a+b/2+c)*(a/2+2*b+c) = D a b c d e f := by
  dsimp [W, D]
  ring

theorem go_squares_nonnegative (a b c d e f : Real) :
    0 <= D a b c d e f := by
  unfold D
  positivity

theorem go_coefficient (C1 C2 h nu v d : Real) :
    -2*((C1+C2)*h+nu)*v + 2*C2*h/3*((33/8)*v-d) =
    -2*((C1-3*C2/8)*h+nu)*v - 2*C2*h*d/3 := by
  ring

theorem go_margin : (412/1000 : Real)-3*(6/10)/8 = 187/1000 := by
  norm_num

-- 2. The supplied logarithmic scale derivatives; no sign of p assumed.
theorem scale_cancellation (p e omega : Real) :
    ((3/2)*p-(11/6)*e-omega/100) - (3/2)*(p-e) =
    -e/3-omega/100 := by
  ring

theorem scale_strict (e omega : Real) (he : 0 < e)
    (hw : 0 <= omega) : -e/3-omega/100 < 0 := by
  linarith

-- 3. The diagonal 1995 witness, S=k=1, A=diag(1,0,0),
-- phi=1/20, b=0, e=1/100. Its fourth moment is the specified A tensor A.
-- Wabs=(chi-1)/2=1/6; effective omega_star=2/3, eta=513/4000.
def phi0 : Real := 1/20
def loss0 : Real := 1/100
def eta0 : Real := 3*(1/4)/((1/4)+(1/6)^2)*phi0*(1-phi0)
def dphi0 : Real := -eta0*(2/3)*(1-2*phi0)-(13/10)*loss0*phi0
def db0 : Real := 2*((1-2*phi0)/6-phi0/2)
def r1 : Real := 2*phi0
def r2 : Real := 1-phi0
def r3 : Real := 1-phi0

-- At this rank-one state all diagonal entries of A' vanish.
-- The off-diagonal entry is Ce*e*sigma, sigma=+1 or -1.
def dA12 (sigma : Real) : Real := -(7/20)*loss0*sigma

-- Differentiate physical R=2*k*r, including k'/k=-e.
def dr1 : Real := 2*dphi0-loss0*r1
def dr2 : Real := -dphi0-loss0*r2
def dr3 : Real := -dphi0-loss0*r3
def dr12 (sigma : Real) : Real := (3*phi0-1)*dA12 sigma+db0
def kp : Real := (dr1+dr2+dr3)/2
def vp (sigma : Real) : Real :=
  8*r1*dr1+r2*dr2/2+2*r3*dr3+4*0*dr12 sigma

theorem witness_rotation :
    (2/3 : Real)^2 = (1/6)^2+1/4+1/6 := by norm_num

theorem witness_parameters :
    And (eta0 = 513/4000) (And (dphi0 = -97/1250) (db0 = 1/4)) := by
  norm_num [eta0, dphi0, db0, phi0, loss0]

theorem witness_stress :
    And (r1=1/10) (And (r2=19/20) (r3=19/20)) := by
  norm_num [r1, r2, r3, phi0]

theorem witness_rates :
    And (dr1 = -781/5000)
      (And (dr2 = 681/10000) (dr3 = 681/10000)) := by
  norm_num [dr1, dr2, dr3, r1, r2, r3, dphi0, eta0, phi0, loss0]

theorem witness_slow_rates :
    And (dr12 1 = 10119/40000) (dr12 (-1) = 9881/40000) := by
  norm_num [dr12, dA12, db0, phi0, loss0]

theorem witness_norm :
    4*r1^2+r2^2/4+r3^2 = (1869/1600 : Real) := by
  norm_num [r1, r2, r3, phi0]

theorem witness_energy : kp = (-1/100 : Real) := by
  norm_num [kp, dr1, dr2, dr3, r1, r2, r3, dphi0, eta0, phi0, loss0]

theorem witness_weighted (sigma : Real) : vp sigma = (14711/400000 : Real) := by
  norm_num [vp, dr1, dr2, dr3, r1, r2, r3, dphi0, eta0, phi0, loss0]

theorem witness_signs (sigma : Real) : And (kp < 0) (0 < vp sigma) := by
  rw [witness_energy, witness_weighted]
  norm_num

-- Positive definiteness expressed by the quadratic form, using
-- the standard nonzero-vector condition 0 < u^2+v^2+w^2.
theorem witness_positive (u v w : Real) (hn : 0 < u^2+v^2+w^2) :
    0 < r1*u^2+r2*v^2+r3*w^2 := by
  norm_num [r1, r2, r3, phi0]
  nlinarith [sq_nonneg u, sq_nonneg v, sq_nonneg w]

theorem witness_axis_nonnegative (u v w : Real) :
    0 <= 1*u^2+0*v^2+0*w^2 := by positivity

theorem witness_realizability :
    And ((1+0+0 : Real)=1)
      (And (0 < phi0) (And (phi0 < 1) ((0 : Real)^2 < 2*phi0*(1-phi0)))) := by
  norm_num [phi0]

#print axioms go_variation
#print axioms go_derivative
#print axioms go_squares
#print axioms go_squares_nonnegative
#print axioms go_coefficient
#print axioms go_margin
#print axioms scale_cancellation
#print axioms scale_strict
#print axioms witness_rotation
#print axioms witness_parameters
#print axioms witness_stress
#print axioms witness_rates
#print axioms witness_slow_rates
#print axioms witness_norm
#print axioms witness_energy
#print axioms witness_weighted
#print axioms witness_signs
#print axioms witness_positive
#print axioms witness_axis_nonnegative
#print axioms witness_realizability

end
end Turbulence
\end{verbatim}
\endgroup

\subsection{Supplemental scalar certificates}
\label{sec:supplemental-lean}
Six additional declarations in \texttt{AuditExtensions.lean} check the rational fourth-moment witness (Appendix~\ref{sec:fourth-moment-check}), two polynomial identities and their scalar inequalities in the structural bound (Appendix~\ref{app:radial-exclusion}), and the value \(57/61\) in the band-allocation example (Appendix~\ref{sec:rc-allocation-domain}). They use the same pinned toolchain, flags and dependency revisions. The ancillary archive \nolinkurl{Keplerian_Lean_certificates.zip} contains all three source files, the unified replay command and the axiom reports. The matrix reductions, invariant-set argument, trajectory bounds and numerical history diagnostics are established separately in the text.

Its checker replays \textbf{31 declarations} at trust level zero in Lean 4.19.0. Each declaration uses only the standard axioms listed above.
\begin{center}\small
\begin{tabularx}{\linewidth}{@{}l r X@{}}\toprule
Source & Count & Checked statements\\\midrule
\texttt{Certificates.lean} & 20 & The Keplerian and scale-identity algebra reproduced in this appendix.\\
\texttt{AuditExtensions.lean} & 6 & Fourth-moment witness, structural bounds and band-allocation example.\\
\texttt{RevisionExtensions.lean} & 5 & General-\(\chi\) derivative, square identity and sign, weight relation, and the paired norm derivative.\\\bottomrule
\end{tabularx}
\end{center}
The first four declarations in \texttt{RevisionExtensions.lean} give the weighted derivative, its sum-of-squares bound, and \((m^2+1)^2D=m^2(4D+1)\). The fifth substitutes the three supplied rapid component rates in Eq.~\eqref{eq:orig87}, restated in Eq.~\eqref{eq:rc-go-test-rapid}. The stress convergence and boundary rate in Appendix~\ref{sec:go-limits-review} and the interval in Appendix~\ref{app:late-state-review} have separate analytical proofs.
\clearpage
\section{Supporting model and numerical details}
\label{app:model-details}
This appendix retains the secondary formulations and numerical procedures
underlying Sections~\ref{sec:implementation} and~\ref{sec:secondary}.
The primary equations, matched initialization and decay criterion are
specified in the main text.

\subsection{Reproducing the rapid-distortion limit}
In the comparison coordinates $U_1=Sx_2$, let $\bm k_0=(k_{10},k_{20},k_{30})$ be the initial wavevector and $\widehat{\bm u}$ its complex velocity amplitude. For a shearing Fourier wave, the wavevector evolves as
\begin{equation}
\bm k(s)=(k_{10},k_{20}-s k_{10},k_{30}),\qquad s=St.
\end{equation}
The inviscid velocity-amplitude equation of \citet{Jimenez2006} is
\begin{equation}
\frac{\dd\widehat{\bm u}}{\dd s}=\mathsf M(\bm n)\widehat{\bm u},\quad
\mathsf M=
\begin{pmatrix}
\chi n_1n_2&\chi-1+(2-\chi)n_1^2&0\\
\chi(n_2^2-1)&(2-\chi)n_1n_2&0\\
\chi n_2n_3&(2-\chi)n_1n_3&0
\end{pmatrix},\quad \bm n=\bm k/|\bm k|.
\label{eq:rdtmatrix}
\end{equation}
We average initially solenoidal, isotropic covariances over orientation. For efficiency, the calculation reduces to two amplitudes. Let $Q=|\bm k|^2$, $D=k_{10}^2+k_{30}^2$, and normalize $|\bm k_0|=1$. The variables $X,Y$ below are local Fourier amplitudes, not closure loss factors; a star denotes complex conjugation and $\mathrm{Re}$ the real part. The reduction requires \(D>0\). At \(D=0\), solenoidality gives \(\widehat u_2=0\) and Eq.~\eqref{eq:rdtmatrix} leaves the other two inviscid amplitudes constant. This direction has zero measure in an isotropic angular average. For \(D>0\), the variables $X=Q\widehat u_2/\sqrt D$ and $Y=(k_{30}\widehat u_1-k_{10}\widehat u_3)/\sqrt D$ have an identity initial covariance. Their three covariance entries $A=\avg{|X|^2}$, $B=\mathrm{Re}\avg{XY^*}$, and $C=\avg{|Y|^2}$ obey
\begin{align}
A'&=-2\chi k_{30}B,\\
B'&=(\chi-1)k_{30}A/Q-\chi k_{30}C,\\
C'&=2(\chi-1)k_{30}B/Q.
\label{eq:reducedrdt}
\end{align}
Here primes denote $d/ds$. The local normalized energy contribution of a ray, distinct from the branch growth rate, is $g=(A/Q+C)/2$, and its cross stress is $k_{30}B/Q-k_{10}(k_{20}-s k_{10})A/Q^2$. Averaging over orientation gives the continuum RDT energy and stress. For isotropic initial conditions the short-time check is $G(s)=1+2s^2/15+O(s^4)$, independent of $\chi$.

\subsection{The secondary Kassinos and Reynolds (1998) scale equation and initialization}
\label{app:particle-details}
For a secondary particle-model comparison, we use the conditional interacting particle representation model (IPRM) of \citet{Kassinos1998} with its original coefficients. It is distinct from the Kassinos and Reynolds (1995) eddy-axis closure of the primary comparison. The IPRM adds nonlinear terms to the rapid dynamics of the particle representation model (PRM) used in the 2006 study. Its scale equation is the published rotation-modified dissipation equation. The Kassinos (2026) closure in Section~\ref{sec:rciprm} replaces this dissipation equation with an active large-scale-enstrophy formulation.

In this subsection $T=\operatorname{tr}R=2k$, not a time-window endpoint. The common particle variables and effective-gradient equations are given
in Section~\ref{sec:particle-structure}. The dissipation equation is

\begin{equation}
\dot\varepsilon=-C_0\frac{\varepsilon^2}{T}
-C_s\mathsf S_{ij}r_{ij}\varepsilon
-C_\Omega\sqrt{\bm\omega_a^\mathsf T d\bm\omega_a}\,\varepsilon,
\label{eq:iprm_eps}
\end{equation}
where $\mathsf S=(G+G^\mathsf T)/2$ and $\bm\omega_a=\nabla\times\bm U+2\bm\Omega=(\chi-1)S\bm e_3$. The constants are $C_n=2.2$, $C_v=1$, $C_0=3.6$, $C_s=3$, and $C_\Omega=0.01$.

For the secondary 2006-benchmark comparison we set $S=1$, $R(0)=\mathsf I$, $\mathsf C(0)=\tfrac32(\mathsf I-\bm n\bm n^\mathsf T)$ and $\varepsilon_0=1/15.2$, giving $\Theta=22.8$. This matches the published initial stress and dissipation timescale; the Fourier realization of the simulation is unavailable. The model has no radial wavenumber coordinate and no explicit molecular viscosity, so it applies as a high-Reynolds-number closure and does not define shell spectra or a finite-viscosity tail.

\subsection{Spectrum and initial projection used for the Kassinos (2026) closure}
\label{app:rc-initialization}

The accepted manuscript of Kassinos (2026) specifies four current-wavenumber bands but gives neither their numerical boundaries nor the complete initial spectrum. We therefore declare both choices for this calculation. We prescribe
\begin{equation}
E_0(K)=\mathcal N K^4\exp[-2(K/K_p)^2],
\qquad \int_0^\infty E_0(K)\,\dd K=k_0,
\label{eq:rc_spectrum}
\end{equation}
and use the fixed current-band edges $K/K_p=(0,\,0.5,\,1,\,2,\,\infty)$. The absolute value of $K_p$ only sets the unit of the spectral coordinate; the implemented high-Reynolds-number closure uses the relative spectral moments and the band memberships. These are declared initial and projection choices. They do not reconstruct an unpublished DNS spectrum or the undisclosed numerical setup of \citet{Kassinos2026}.

For the primary comparison with the Kassinos and Reynolds (1995) reconstruction, the initial conditions are $R_0=\mathsf I$, $k_0=3/2$, $S=1$ and $\varepsilon_0=k_0/2.36$, so $\omega_{L,0}=\varepsilon_0/k_0=1/2.36$. The secondary 2006-benchmark initialization instead uses $\varepsilon_0=1/15.2$ and $\omega_{L,0}=1/22.8$. In both cases the initial orientations are isotropic, $\mathsf C(0)=\mathsf I-\bm n\bm n^\mathsf T$, the angular weights sum to unity, and the radial energy weights sum to $k_0$. The radial measure thus carries the amplitude factor that the angular-only particle model places in its covariance. With
\begin{equation}
Z_\beta(0)=\int_{I_\beta}K^2E_0(K)\,\dd K,
\qquad
\omega_{L,\beta}(0)=
\frac{\varepsilon_0}{k_\beta(0)}
\frac{Z_\beta(0)}{\sum_\gamma Z_\gamma(0)},
\label{eq:rc_init}
\end{equation}
the initial raw loss shares follow the published LSE initialization rule. No coefficient is fitted to the 2006 energy history. The rapid limit, energy accounting, numerical refinement and sensitivity to the declared band partition are checked separately.

\subsection{A spectrum-independent viscous RDT bound}\label{app:viscous-bound}
The printed second moments do not determine the initial radial spectrum, but the viscous linear calculation can still be bounded. For a unit initial direction $\bm n_0$, define
\begin{equation}
I(\bm n_0,s)=\int_0^s |\bm k(\sigma)|^2\,\dd\sigma
=s-n_{10}n_{20}s^2+\tfrac13 n_{10}^2s^3.
\end{equation}
An initial dimensional wavenumber $K$ multiplies the inviscid modal energy by $\exp[-2(\nu/S)K^2 I]$. Here angular brackets without a direction subscript denote radial energy averaging, and those with $\bm n_0$ denote isotropic angular averaging. $G_{\rm RDT}$ and $G_{\nu,\rm RDT}$ are the inviscid and viscous total-energy amplification factors; $G_{\rm low}$ is the lower envelope. For an isotropic initial spectrum, the radial energy-weighted distribution is common to all directions and $2(\nu/S)\avg{K^2}=d_0\equiv\varepsilon_0/(Sk_0)$. Jensen's inequality then gives
\begin{equation}
\boxed{
G_{\rm low}(s)=\avg{g(\bm n_0,s)e^{-d_0 I(\bm n_0,s)}}_{\bm n_0}
\ \leq\ G_{\nu,\rm RDT}(s)\ \leq\ G_{\rm RDT}(s).}
\label{eq:jensen}
\end{equation}
A monochromatic radial spectrum with the specified initial dissipation attains the lower envelope. The result bounds this family of linear initial-value problems, not nonlinear DNS. Its purpose is to test whether a measured total-energy history alone can distinguish nonlinear transfer from viscous rapid distortion.

\subsection{Integration, amplitude rescaling and numerical checks}
\label{app:numerical-details}
The specified reconstruction is integrated as a reduced ODE in logarithmic energy and loss variables with DOP853; Appendix~\ref{app:1995-reconstruction} records its independent tensor audit and tolerance check. The particle calculations use the amplitude-normalized Runge--Kutta procedure described here.

In the implemented high-Reynolds-number particle models, rescaling $k_0$, all covariances and $\varepsilon_0$ together leaves the normalized dynamics unchanged. Varying $\Theta$ instead changes the initial turbulent loss time relative to the shear time: $\Theta=(k_0/\varepsilon_0)/(1/|S|)$. We use this exact amplitude symmetry to integrate long particle trajectories without an energy floor. After each complete Runge--Kutta step, all packet covariances are multiplied by a common factor that restores a fixed stored $k$. The Kassinos and Reynolds (1998) $\varepsilon$ is multiplied by the same factor, while the Kassinos (2026) frequency variables are unchanged. The removed amplitude is accumulated as $\log(k/k_0)$. This operation neither changes the modeled dynamics nor introduces a physical energy source. Independent comparisons with the unnormalized equations verify it at roundoff over short trajectories.

Late recurrences caused by inadequate angular quadrature are excluded from the quantitative comparison. For the secondary Kassinos and Reynolds (1998) calculation, halving the time step on the same angular grid changes the Keplerian energy history through $St=30$ by less than $10^{-7}$. For the Kassinos (2026) closure we also check radial refinement and crossings between current-wavenumber bands. Circulicity is evaluated from the equivalent positive packet sum $F=\langle[n]_\times\mathsf C[n]_\times^T\rangle$ rather than by subtracting nearly equal structure tensors, which avoids numerical cancellation. The exact rapid operator, the differentiated constraint $\dot{\mathsf C}\bm n+\mathsf C\dot{\bm n}=0$, the nonlinear trace budget and amplitude-normalization invariance were verified independently at roundoff. Numerical differences between energy histories are reported with the results. Appendix~\ref{app:1995-reconstruction} describes the separate ODE integration and tensor audit of the Kassinos and Reynolds (1995) reconstruction.

The angular quadrature of the particle models places Gauss nodes in panels of the initial streamwise direction cosine, with extra resolution near zero and no node exactly on the zero-cosine plane. Reflection symmetry is imposed explicitly. This resolves slowly sheared directions better than a uniform polar construction. A finite ray ensemble can nevertheless develop recurrences or concentrate energy in a small subset of directions. Tiny time-integration and energy-budget errors do not rule out this quadrature error. We therefore compare the late trend, the cutoff status and the remaining energy separately under angular refinement.

The primary Kassinos (2026) runs use $2816$ and $6336$ angular rays with $17$ radial packets per ray. The time step is $0.02$ in $St$ through $St=240$ and $0.1$ thereafter, with samples every $0.2$. Every accepted segment passes seven numerical checks: no depleted-band failure; incremental budget, prescribed-versus-actual loss and projection-log errors below $10^{-5}$; relative covariance projection below $10^{-6}$; relative covariance eigenvalues of at least $-10^{-8}$; and relative transverse residual below $10^{-9}$. The retained final states and energy budgets were verified independently. These integration checks do not establish angular convergence.

To evaluate circulicity near alignment, the simulation code accumulates the dimensional tensor \(F=\sum_p w_p[n_p]_\times C_p[n_p]_\times^{\mathsf T}\) and normalizes by the trace sum. Subtracting \(r+d\) from the identity loses relative precision there. The direct-sum replays began at checkpoint 2687 ($St=1{,}288{,}320$) for the 2,816-ray run and checkpoint 1188 ($St=568{,}800$) for the 6,336-ray run. Each replay covered 1,440 shear times, reproduced the energy and structure within the stated tolerances, and passed all seven checks. Earlier very small drain values retain their original cancellation uncertainty. For positive targets the implemented matching calculation uses a \(10^{-14}\) denominator floor. The analytical continuation in Appendix~\ref{app:late-state-review} uses the exact regular matching equations.

\subsection{Additional particle-model checks on a proposed late-time state}
\label{app:particle-late-state}
In this subsection $s=St$, primes denote $d/ds$, $p=P/(Sk)$, and $e=\varepsilon/(Sk)$; a subscript $*$ marks a proposed limiting value. The scale equations provide further checks on an inferred asymptotic regime; they do not replace the operational decay criterion. For the secondary Kassinos and Reynolds (1998) closure, combining its dissipation equation with the exact modeled energy budget gives
\begin{equation}
 \frac{\dd\log e}{\dd s}=\frac12p-\frac45e-c_{\rm rot},
 \qquad c_{\rm rot}=0.01|\chi-1|\sqrt{d_{33}}.
 \label{eq:legacy-normalized-scale}
\end{equation}
If the normalized variables approach constants with $e_*>0$, they must satisfy
\begin{equation}
 p_*=\frac85e_*+2c_{{\rm rot},*},\qquad
 (\log k)'_* =\frac35e_*+2c_{{\rm rot},*}>0.
 \label{eq:legacy-positive-loss-branch}
\end{equation}
A settled positive-loss branch of this unbounded homogeneous model therefore grows: a decaying trajectory cannot have both a strictly positive limiting $\varepsilon/(Sk)$ and a fixed normalized structure. This is a conditional identity, not a proof that a particular trajectory has reached its limit.

For the Kassinos (2026) closure, $\phi=[9\operatorname{tr}(rdf)]_+$ denotes its RC structure factor. Let $z=\omega_L/S$, $a_{\rm RC}=f_{12}$ and $b_{\rm RC}=[1.5-0.8\phi]_+$. Its global scalar subsystem is
\begin{equation}
 (\log k)'=p-\mathcal X_{\rm eff}z,\qquad
 z'=a_{\rm RC}z-b_{\rm RC}z^2.
 \label{eq:rc-normalized-scale}
\end{equation}
If \(z(0)>0\) and the normalized structure settles with $a_{{\rm RC},*}>0$ and $b_{{\rm RC},*}>0$, then $z_*=a_{{\rm RC},*}/b_{{\rm RC},*}$ and the energy growth rate is $p_*-\mathcal X_{{\rm eff},*}a_{{\rm RC},*}/b_{{\rm RC},*}$. For positive initial frequency, \(w=1/z\) obeys \(w'=-a_{\rm RC}w+b_{\rm RC}\). Eventual upper and lower constant-coefficient comparisons give \(w\to b_{{\rm RC},*}/a_{{\rm RC},*}\). The other initial condition \(z(0)=0\) gives \(z\equiv0\). The sign of the positive-frequency branch growth rate must be determined together with the structural dynamics. The modified scale law can therefore change the limiting production--loss balance, not merely rescale a transient peak.

The Rayleigh-marginal point $\chi=1$ needs separate treatment, because both the absolute mean vorticity and the squared epicyclic frequency vanish there. In the Kassinos (2026) equations, an ensemble with $n_1=0$ and $\mathsf C_{1j}=0$ for every packet has $f=\bm e_1\bm e_1^{\mathsf T}$, $\mathcal X_{\rm eff}=0$ and $P=\varepsilon=0$. Under the zero-target convention of Appendix~\ref{sec:rc-allocation-domain} the inverse timescale vanishes in each occupied band, including at zero denominator, and the rapid equations leave its orientations, covariances and radial wavenumbers fixed. The band allocation is taken as its continuous, nonnegative extension at zero total loss, which assigns zero loss to every band. The frequency variables may keep evolving without energy loss. This is an exact zero-work, zero-loss invariant set of the implemented model. Its existence does not show that our isotropic initial states approach it, or that every nearby growing trajectory has vanishing physical production. It does show why a loss-suppressed marginal branch must not automatically be identified with a self-sustaining turbulent cascade.
\FloatBarrier
\section{Benchmark and secondary-comparison records}
\label{app:secondary-records}
This section collects the earlier particle calculations at $\Theta=22.8$ and
the 2006 benchmark. They test the implementation and the later closure
formulation, and they show how finite-time energy histories should be read.
Their initial timescale differs from that of the primary $\Theta=2.36$
comparison.

\FloatBarrier
\subsection{The 2006 benchmark and its initialization}
\label{sec:benchmark}
We use the small-box Keplerian calculation of \citet{Jimenez2006}, whose reported parameters are summarized in Table~\ref{tab:initial}. The calculation starts from nominally isotropic turbulence, switches on mean shear and rotation, and removes the earlier artificial forcing. In the report's coordinates $(x_1,x_2,x_3)=(y,-x,z)$, the background is $U_1=Sx_2$ with $\chi=2\Omega/S=4/3$; the outward stress is $-R_{12}$ and the production is $P=-SR_{12}$. The report's larger negative-$\chi$ runs describe a different rotating flow and are not used as a Keplerian DNS benchmark.

In the table, $u'_0$ is the initial one-component rms speed, $L$ the
DNS integral scale, $\mathrm{Ro}$ and $\mathrm{Ek}$ the Rossby and Ekman
numbers in the stated normalization, and $S^*$ the initial shear number.
The Taylor microscale is $\lambda=(15\nu u_0'^2/\varepsilon_0)^{1/2}$,
with $\mathrm{Re}_\lambda=u'_0\lambda/\nu$; $\eta=(\nu^3/\varepsilon_0)^{1/4}$
is the Kolmogorov length, and $k_{\max}$ the largest retained Fourier
wavenumber. These lengths are distinct from the prescribed length in
our decay theorem for the Garaud and Ogilvie (2005) closure.

\begin{table}[ht]
\centering
\caption{Initial conditions of the 2006 small-box Keplerian benchmark. The quoted $u'_0$ is the one-component rms velocity. The model calculations use the reported $S^*$ directly; the other rounded quantities describe the DNS.}
\label{tab:initial}
\begin{tabular}{ll}
\toprule
Quantity & Reported value\\
\midrule
Rotation ratio $\chi=2\Omega/S$ & $4/3$\\
Fourier modes; periodic domain & $256^3$; $(2\pi)^3$\\
Integral scale $L$ & $0.35$\\
$\mathrm{Ro}=u'_0/(SL)$ & $0.11$\\
$\mathrm{Ek}=\nu/(SL^2)$ & $0.001$\\
Taylor Reynolds number $\mathrm{Re}_\lambda$ & $46$\\
Resolution $k_{\max}\eta$ & $1.82$\\
$S^*=S u_0'^2/\varepsilon_0$ & $15.2$\\
\bottomrule
\end{tabular}
\end{table}

We recover the published energy histories from the PDF vector paths, calibrating them affinely against the logarithmic axis ticks. These data represent the plotted curves, not the original time series. The author's research archive includes all extracted paths, calibration parameters and reconstruction scripts, and the data files keep the original line-style labels.

One attribution issue must be resolved before the models are compared. The caption and line-style description of the report's Figure~5a assign solid curves to DNS and dashed curves to RDT. Our independent integration of its RDT equations, however, reproduces the upper, solid Keplerian branch. This agrees with the report's physical description, in which RDT decays slowly and the viscous DNS decays faster. We therefore identify the upper solid branch as RDT and the lower dashed branch as DNS, and treat the printed style assignment as inconsistent with the equations and curves.

The initial dissipation normalization follows with no adjustable parameter:
\begin{equation}
\frac{\varepsilon_0}{S k_0}
=\frac{2}{3S^*}=\frac{1}{22.8},
\qquad k_0=\frac32u_0'^2.
\label{eq:initialdiss}
\end{equation}
The Ekman number is coarsely rounded and should not be used as an exact independent constraint. As a check, the marker locus labeled $\mathrm{Re}_k=100$ in Figure~4b, where $\mathrm{Re}_k$ is the report's wavenumber-dependent Reynolds number, gives $u_0'^2/(\nu S)\simeq9.24$, which with the quoted $S^*$ yields $\mathrm{Re}_\lambda\simeq45.9$. The first spectral wavenumber gives $u'_0/S\simeq0.0384$. Together these imply $\mathrm{Ek}\simeq0.00130$ and $k_{\max}\eta\simeq1.82$, reconciling the printed values. This reconstruction is a consistency check, not a fit of the closure.

\FloatBarrier
\subsection{Comparison with the 2006 energy history}
\label{sec:results}
\subsubsection{Recovered DNS and reproduced rapid distortion}
The independently integrated inviscid RDT agrees with the recovered upper Keplerian curve to within a maximum relative difference of $0.21\%$ and an rms difference of $0.05\%$ over $0.6\leq St\leq20$. Its peak is approximately $k/k_0=1.254$. This agreement identifies the RDT branch independently of the inconsistent printed line styles. The report does not specify its RDT discretization in enough detail to identify the cause of the small remaining difference. Viscosity and nonlinear interactions are absent from both inviscid RDT calculations, so they cannot explain it. The reconstructed DNS curve reaches $k/k_0\simeq1.143$ near $St=2.04$ and then decreases.

\begin{table}[ht]
\centering
\caption{Normalized turbulent energy for the Keplerian benchmark. DNS values are reconstructed from the published curve and rounded to three decimal places, comparable to the curve-recovery precision; these are not independent simulation data. Both nonlinear models and inviscid RDT are newly computed, with initial energy unity.}
\label{tab:comparison}
\begin{tabular}{rrrrr}
\toprule
$St$ & Published DNS & Kassinos and Reynolds (1998) & Kassinos (2026) & Inviscid RDT\\
\midrule
1 & 1.059 & 1.061 & 1.062 & 1.109\\
2 & 1.143 & 1.139 & 1.139 & 1.245\\
3 & 1.075 & 1.062 & 1.058 & 1.208\\
5 & 0.769 & 0.758 & 0.735 & 0.896\\
10 & 0.365 & 0.528 & 0.496 & 0.725\\
15 & 0.207 & 0.401 & 0.371 & 0.616\\
\bottomrule
\end{tabular}
\end{table}

\begin{figure}[!htb]
\centering
\includegraphics[page=3,width=\linewidth]{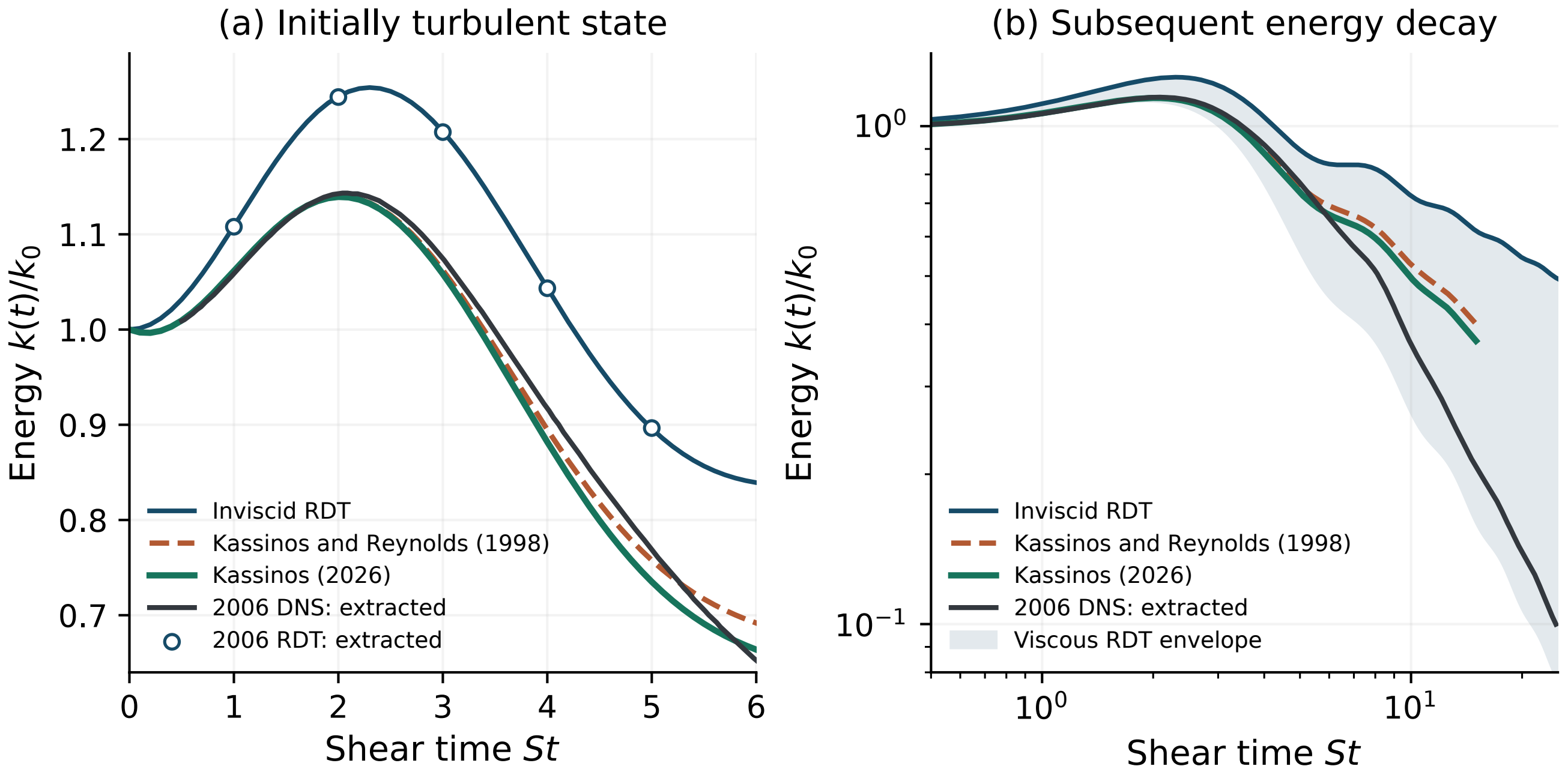}
\caption{Energy of an already turbulent initial state after the external forcing is removed. (a) Both nonlinear closures predict approximately $14\%$ initial amplification; inviscid RDT has a larger peak. Open symbols show the reconstructed published RDT. (b) At later times both closures decay more slowly than the finite-Reynolds-number DNS; the Kassinos (2026) closure reduces the late energy excess but leaves a substantial discrepancy. Shading shows the pointwise, spectrum-independent viscous RDT envelope of equation~\eqref{eq:jensen}. Nonlinear curves end at the numerically checked comparison time $St=15$.}
\label{fig:benchmark}
\end{figure}

\subsubsection{Comparison of the two nonlinear closures}
The Kassinos and Reynolds (1998) closure reaches $k/k_0=1.1394$ near $St=2.033$, and the Kassinos (2026) closure reaches $1.1393$ near $St=2.022$. These maxima differ from the reconstructed DNS maximum by approximately $-0.34\%$ and $-0.35\%$, so the Kassinos (2026) closure leaves the early amplification nearly unchanged. At $St=5$ its energy is $0.735$, compared with $0.758$ for the Kassinos and Reynolds (1998) closure and $0.769$ for DNS; at this time its agreement is slightly worse.

During later decay the Kassinos (2026) closure retains less energy. At $St=10$ and 15 its normalized energies are $0.496$ and $0.371$, compared with $0.528$ and $0.401$ for the Kassinos and Reynolds (1998) closure and $0.365$ and $0.207$ for DNS. The change reduces the late discrepancy without removing it: at $St=15$ the Kassinos (2026) energy exceeds DNS by approximately $79\%$, compared with $94\%$ for the Kassinos and Reynolds (1998) closure. Agreement near the peak is a finite-time success, not validation of the complete decay history.

Both models use published coefficients, with the initial dissipation fixed by the reported $S^*$, and both keep their nonlinear interactions active. Appendix~\ref{app:rc-initialization} states the additional spectrum and projection choices for our implementation of the Kassinos (2026) closure; they are not fitted to the DNS curve. Because this comparison changes the spectral conditioning and the scale equation together, it does not isolate the effect of either modification.

\subsubsection{Where the turbulent energy goes}\label{app:benchmark-budgets}
\begin{figure}[!htb]
\centering
\includegraphics[page=10,width=\linewidth]{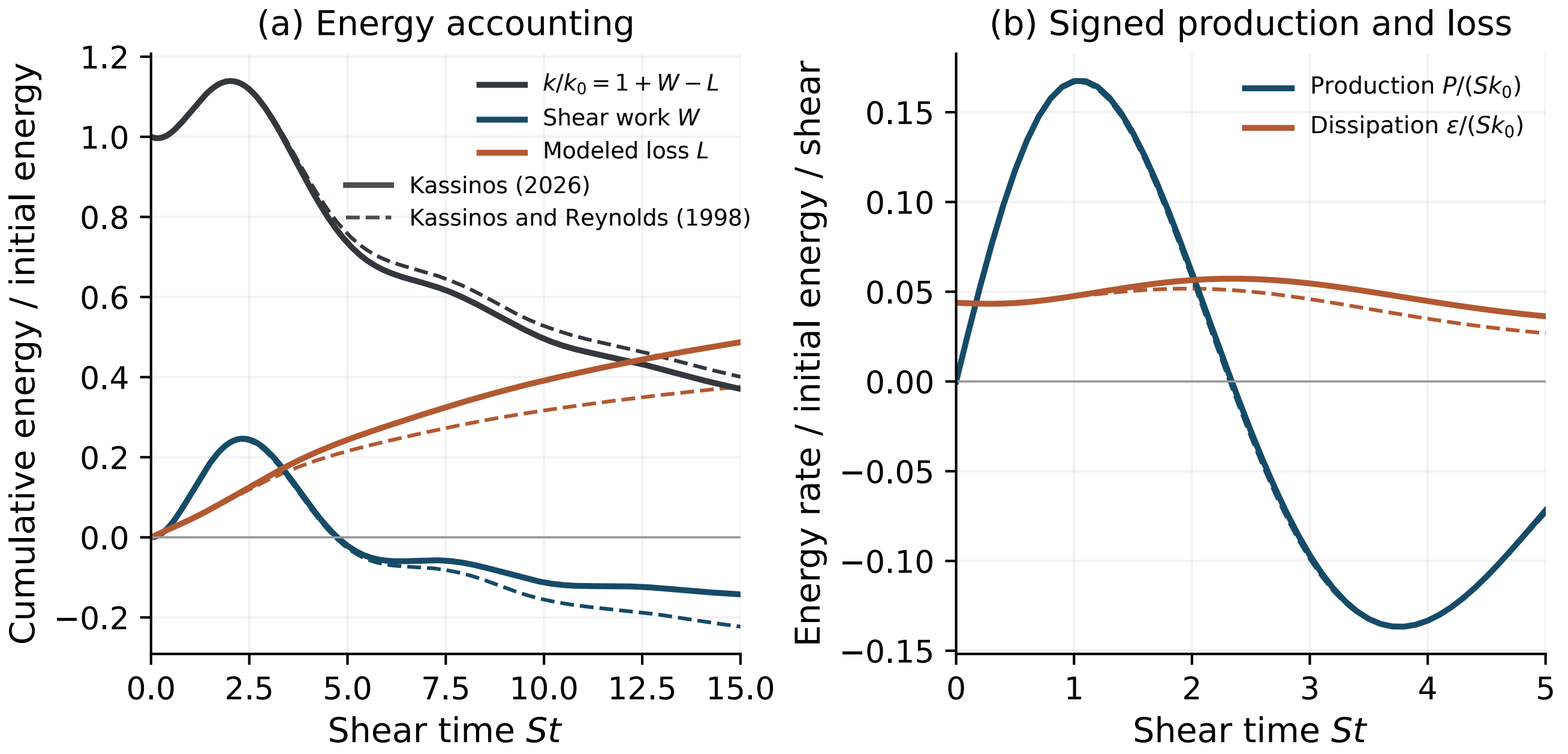}
\caption{Nonlinear energy budgets; solid curves show results for the Kassinos (2026) closure and dashed curves for the Kassinos and Reynolds (1998) closure. (a) Remaining energy, cumulative shear work and cumulative modeled loss: the Kassinos (2026) closure increases the loss while reducing the net energy returned to the mean flow. (b) Early production and loss rates, including the reversal of production. Late instantaneous oscillations are more sensitive to angular quadrature than cumulative quantities and are not used to infer a maintenance mechanism.}
\label{fig:budget}
\end{figure}

Table~\ref{tab:budget} and Figure~\ref{fig:budget} give the energetic interpretation. At the exactly isotropic start, $P(0)=0$ and $\dot k(0)=-\varepsilon_0$, so the energy first decreases slightly. In the amplification phase that follows, positive shear work exceeds the loss and the turbulent energy rises. By $St=5$ the cumulative shear work is negative in both models, so their later decline includes a net return of fluctuation energy to the maintained mean flow.

For the following table let $W(t)=k_0^{-1}\int_0^tP\,dt$ and $L(t)=k_0^{-1}\int_0^t\varepsilon\,dt$. Here $L$ denotes cumulative modeled loss (the main text's $\mathcal L$), not a length.
\begin{table}[ht]
\centering
\caption{Cumulative nonlinear-model energy budgets, normalized by $k_0$. Each model satisfies $k/k_0=1+W-L$. Negative $W$ denotes net return of turbulent energy to the mean shear. Entries are rounded separately; the identity is checked using unrounded values.}
\label{tab:budget}
\begin{tabular}{rrrrrrr}
\toprule
 & \multicolumn{3}{c}{Kassinos and Reynolds (1998)} & \multicolumn{3}{c}{Kassinos (2026)}\\
\cmidrule(lr){2-4}\cmidrule(lr){5-7}
$St$ & $W$ & $L$ & $k/k_0$ & $W$ & $L$ & $k/k_0$\\
\midrule
2 & +0.2341 & 0.0948 & 1.1393 & +0.2362 & 0.0970 & 1.1393\\
5 & -0.0270 & 0.2153 & 0.7577 & -0.0212 & 0.2437 & 0.7351\\
10 & -0.1555 & 0.3168 & 0.5276 & -0.1127 & 0.3915 & 0.4958\\
15 & -0.2230 & 0.3762 & 0.4008 & -0.1423 & 0.4871 & 0.3706\\
\bottomrule
\end{tabular}
\end{table}

At $St=15$, the Kassinos (2026) budget is
\begin{equation}
\frac{k}{k_0}=1+W-L\simeq0.37059,\qquad W\simeq-0.14235,\quad L\simeq0.48707.
\label{eq:rc_final_budget}
\end{equation}
Approximately $48.7\%$ of the initial energy has left the modeled turbulent field through terminal loss, $14.2\%$ has returned to the mean shear, and $37.1\%$ remains. The corresponding fractions for the Kassinos and Reynolds (1998) closure are $37.6\%$, $22.3\%$ and $40.1\%$. In neither account is the Coriolis force an additional sink; it changes the evolving correlations and their signed shear work.

The difference between the models is therefore not a scalar damping correction applied to an unchanged stress history. The Kassinos (2026) closure produces an additional cumulative loss of $0.11088k_0$ but returns $0.08066k_0$ less energy to the mean shear, leaving $0.03022k_0$ less turbulent energy overall. This partial compensation is exactly why total energy alone is an incomplete diagnostic of closure behavior. A nonrotating-shear control with the Kassinos and Reynolds (1998) closure produces strong energy growth, confirming that its numerical implementation does not impose decay independently of the rotation state.

\subsubsection{Numerical refinement and band sensitivity}\label{app:benchmark-refinement}
Both final angular calculations use $96\times192=18\,432$ rays, with the polar quadrature aligned to the initial shear-gradient direction. Refining the Kassinos and Reynolds (1998) calculation from $4\,608$ rays changes its energy by at most $0.054\%$ through $St=5$ and $0.74\%$ through $St=15$, with a cumulative energy residual below $10^{-9}k_0$.

The Kassinos (2026) calculation adds 33 radial packets per ray, giving $608\,256$ packets, and uses a time step of $0.02$ in $St$. Its final angular refinement changes the energy by at most $0.059\%$ through $St=5$ and $1.18\%$ through $St=15$. On the intermediate grid ($48\times96=4{,}608$ rays), increasing the number of radial packets per ray from 17 to 33 changes the energy by at most $0.70\%$ through $St=15$. On the pilot grid ($24\times48=1{,}152$ rays, 17 radial packets per ray), halving the time step changes the energy by less than $0.010\%$ over the same interval. These are observed refinement differences, not formal error bounds; the author's research archive records each grid and comparison.

A projection-sensitivity calculation raises the three interior current-band boundaries by $15\%$, from $(0.5,1,2)K_p$ to $(0.575,1.15,2.3)K_p$. The largest relative energy difference through $St=15$ is $1.76\%$ on the intermediate grid with 33 radial packets per ray, using the shifted-band energy as the denominator. Decay and negative cumulative shear work persist. This tests one local change of partition and does not establish independence from arbitrary spectra or band definitions. The effect is nevertheless much smaller than the late discrepancy with DNS.

The final Kassinos (2026) cumulative energy residual is below $1.31\times10^{-8}k_0$, and the prescribed and realized cumulative terminal losses differ by less than $1.67\times10^{-9}k_0$. The depleted-band guard is never triggered. Solenoidality and covariance positivity hold to roundoff, with no eigenvalue clipping. These checks support the reported peak, decay and sign of cumulative work over $0\leq St\leq15$. They do not justify extrapolating finite-ray trajectories or their recurrences to an asymptotic turbulent state.

\subsubsection{What the viscous envelope can and cannot distinguish}\label{app:benchmark-envelope}
With $d_0=1/22.8$, the computed lower envelope of viscous RDT is $0.266$ at $St=10$ and $0.160$ at $St=15$; the corresponding inviscid upper values are $0.725$ and $0.616$. The DNS values, $0.365$ and $0.207$, lie between them. Over the recovered interval the DNS curve stays within this pointwise range, apart from an early deviation of less than $0.1\%$, comparable to the accuracy with which the curve can be recovered from the plot.

This observation does not provide one fixed initial spectrum that reproduces the entire DNS history. It shows that the spectrum-independent bounds do not separate the DNS energy curve from viscous rapid distortion. In particular, the difference between DNS and \emph{inviscid} RDT cannot simply be attributed to nonlinear damping. The nonlinear closures compute the evolving stress and modeled loss explicitly, although the published DNS energy curve alone cannot verify that decomposition.

\subsubsection{Persistent spectral components and total-energy maintenance}\label{app:benchmark-shells}
\begin{figure}[!htb]
\centering
\includegraphics[page=11,width=0.94\linewidth]{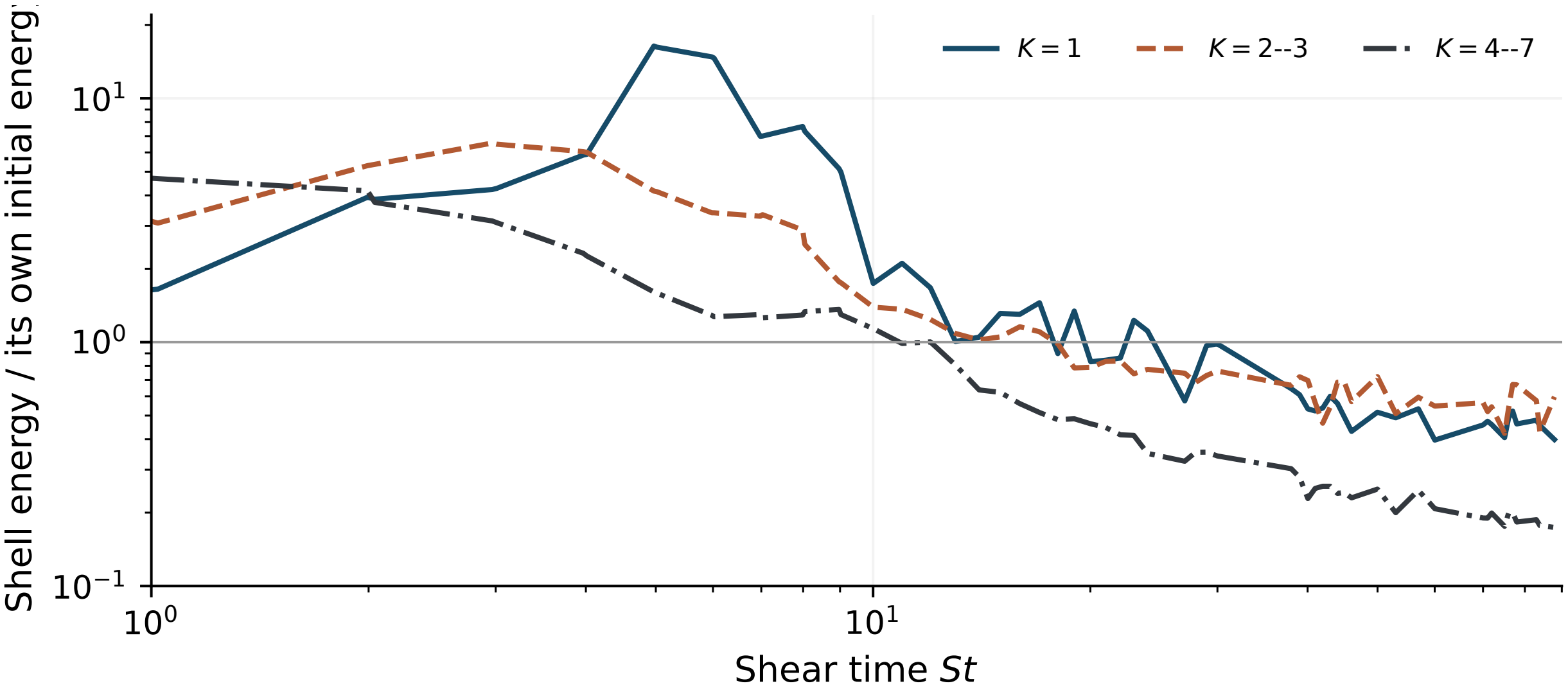}
\caption{Reconstructed Keplerian DNS shell histories from the 2006 report, each normalized by its own initial shell energy. The lingering large-scale components motivate retaining scale information but do not establish a stationary total turbulent energy. These are published DNS curves; the declared Kassinos (2026) bands do not reconstruct the unavailable initial DNS spectrum or these Fourier shells.}
\label{fig:shells}
\end{figure}

The shell histories of the same Keplerian DNS give a separate diagnostic (Figure~\ref{fig:shells}). The reconstructed peak amplification is about $16.4$ for the $K=1$ shell and $6.55$ for $K=2$--3, each relative to its own initial energy; at $St=80$ the corresponding ratios are approximately $0.47$ and $0.63$. These slowly evolving components coexist with the stronger decline of total energy at earlier times. The normalized shell curves do not give the shells' initial weights, so these ratios are not fractions of the total energy.

A persistent component, a large transient amplification and a sustained total turbulent-energy budget are different observables. Retaining scale information lets a structural closure address how they relate; a quantitative shell-by-shell comparison would require matched initial spectra and spectral projections.
\space%

\FloatBarrier
\subsection{Secondary particle comparison at \texorpdfstring{$\Theta=22.8$}{Theta = 22.8}}
\begin{figure}[!htb]
\centering
\includegraphics[page=12,width=0.62\linewidth]{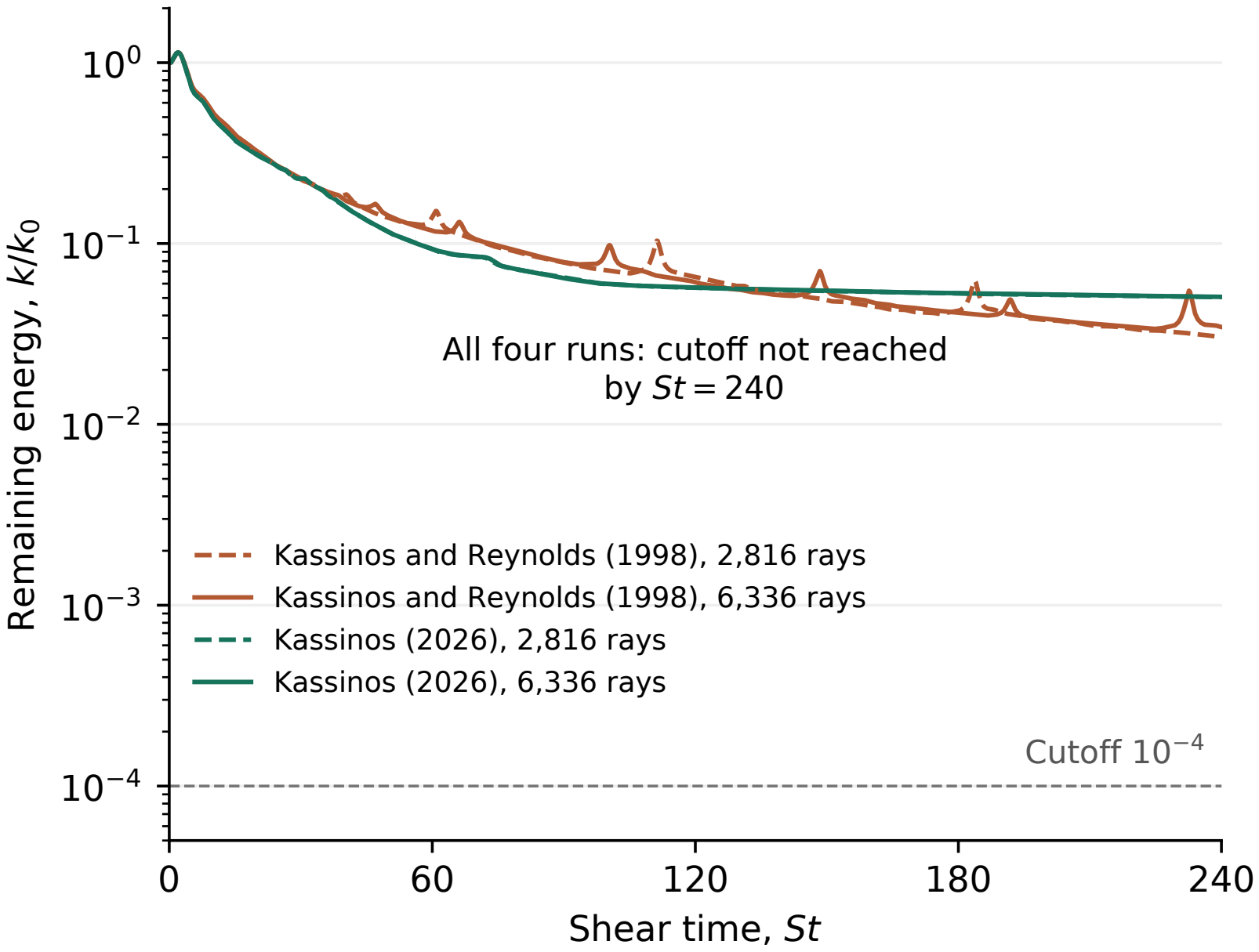}
\caption{Keplerian energy histories of the matched calculations with the closures of Kassinos and Reynolds (1998) and Kassinos (2026) at $\Theta=22.8$, with the decay level $k/k_0=10^{-4}$. Neither reaches the cutoff by $St=240$. Solid and dashed curves use 6,336 and 2,816 angular rays. The original numerical history for this figure is no longer retained. The plotted paths are retained from the saved vector figure with a revised vertical range; this preserves the displayed curves without recovering the original time series. The Kassinos and Reynolds (1995) histories at $\Theta=2.36$ are shown in Figure~\ref{fig:kr1995-sensitivity}.}
\label{fig:decay-threshold}
\end{figure}

The earlier calculations with the closures of Kassinos and Reynolds (1998) and Kassinos (2026) use $\Theta=22.8$ rather than the primary $2.36$. At the last recorded time, $St=240$, neither reaches the cutoff, or even the looser $10^{-3}$ energy level: both are \emph{declining, with the decay cutoff not yet reached} (Table~\ref{tab:decay-threshold} and Figure~\ref{fig:decay-threshold}). These secondary calculations do not replace the matched $\Theta=2.36$ comparison of Section~\ref{sec:late-results}.

\begin{table}[htbp]
\centering\small
\caption{Cutoff status of the secondary Keplerian particle calculations at $\chi=4/3$ and $\Theta=22.8$. A crossing of $k/k_0=10^{-4}$ (1\% of the initial rms velocity) counts only if the trajectory stays below it through the saved endpoint $T_{\max}=St_{\rm end}$ and for at least $20$ further units of $St$. ``Not reached'' is a finite-horizon status, not an equilibrium inference. The primary $\Theta=2.36$ results are in Table~\ref{tab:matched-kepler}.}
\label{tab:decay-threshold}
\begin{tabular}{lrrll}
\toprule
Closure & Rays & $T_{\max}$ & $k(T_{\max})/k_0$ & Cutoff time / status\\
\midrule
Kassinos and Reynolds (1998) & 2,816 & 240 & $0.03044$ & Not reached\\
Kassinos and Reynolds (1998) & 6,336 & 240 & $0.03454$ & Not reached\\
Kassinos (2026) & 2,816 & 240 & $0.05055$ & Not reached\\
Kassinos (2026) & 6,336 & 240 & $0.05072$ & Not reached\\
\bottomrule
\end{tabular}
\end{table}

\FloatBarrier
\subsection{Secondary finite-time amplitude survey versus relative shear}
\label{app:signed-shear}
\begin{figure}[!htb]
\centering
\includegraphics[page=4,width=\linewidth]{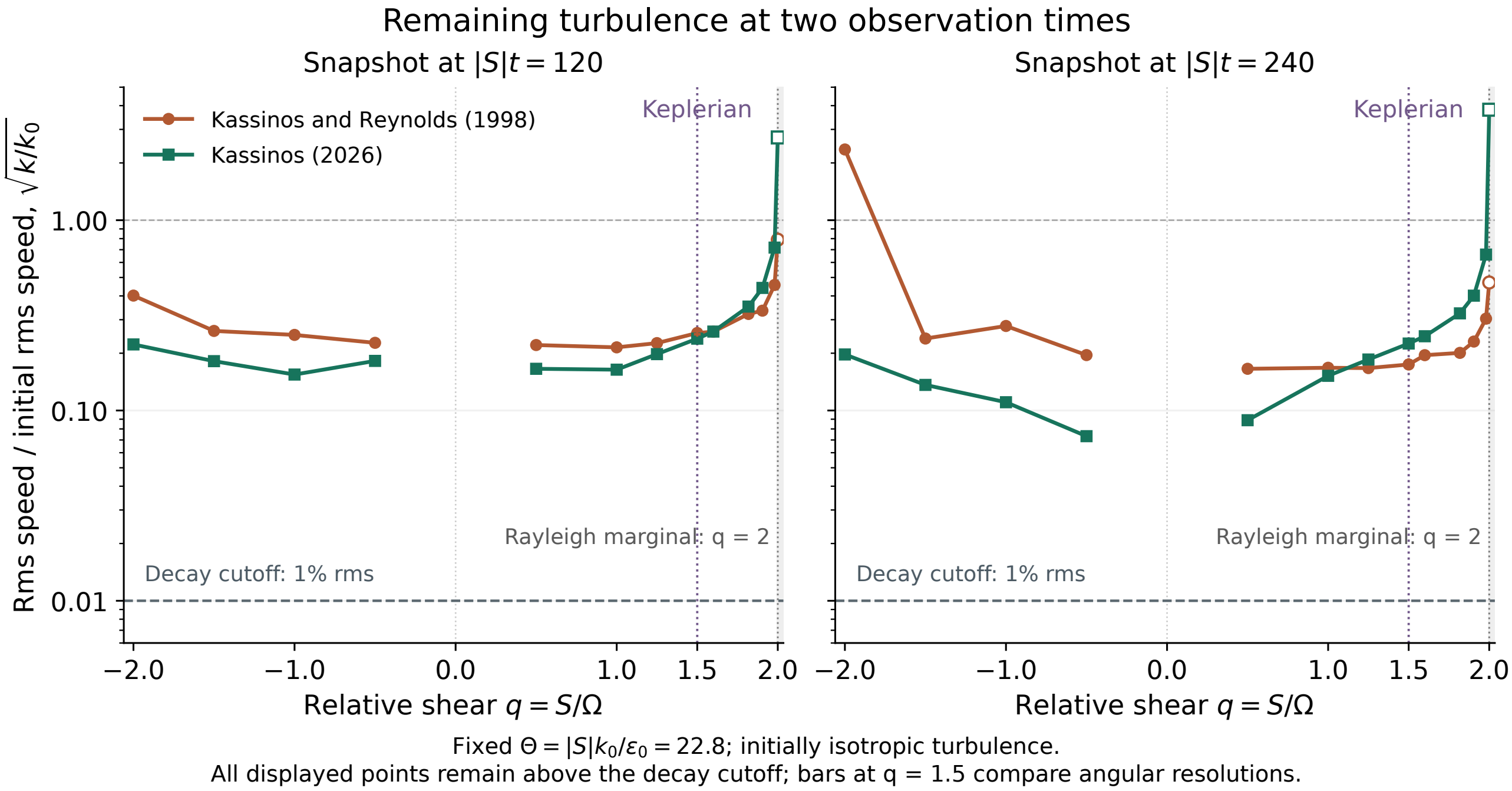}
\caption{Rms turbulent amplitude at two observation times, for positive and negative relative shear on the fixed $\Theta=22.8$ slice. The horizontal line is the cutoff $u_{\rm rms}/u_{{\rm rms},0}=0.01$, equivalent to $k/k_0=10^{-4}$; all displayed points remain above it. Keplerian shear, $q=1.5$, is separated from the Rayleigh-marginal value $q=2$. Lines connect computed points on the 2,816-ray grid, with 17 radial packets per ray in the Kassinos (2026) closure. Short bars at $q=1.5$ compare the 2,816- and 6,336-ray results. Hollow symbols identify the marginal point; the other shear samples have no matched angular refinement.}
\label{fig:amplitude-shear}
\end{figure}

We plot the normalized rms speed,
\begin{equation}
 \frac{u_{\rm rms}}{u_{{\rm rms},0}}=\sqrt{\frac{k}{k_0}},
 \qquad q=\frac{S}{\Omega}=\frac{2}{\chi},
 \label{eq:amplitude-shear}
\end{equation}
as a function of signed relative shear, holding $\Theta=|S|k_0/\varepsilon_0=22.8$ and the initially isotropic structural state fixed. Negative $q$ is the cyclonic branch; positive $q$ includes the Keplerian case. The solver fixes $S=1$ and varies the signed rotation, so all comparison times are positive. Figure~\ref{fig:amplitude-shear} shows snapshots at $|S|t=120$ and $240$ against shear relative to rotation, with the one-percent rms cutoff marked. The zero-shear point lies outside this fixed nonzero-shear normalization and is left unconnected. The snapshots are neither an equilibrium curve nor a reproduction of the Kassinos and Reynolds (1995) bifurcation diagram.

At Keplerian shear, the angular comparisons give $u_{\rm rms}(240)/u_{{\rm rms},0}=0.1745$--$0.1858$ for the Kassinos and Reynolds (1998) closure and $0.2248$--$0.2252$ for the Kassinos (2026) closure. Both are below their $St=120$ values but above the $0.01$ cutoff. The Kassinos (2026) closure retains more amplitude at this horizon and declines more slowly late in time. The choice of initial timescale matters; Appendix~\ref{app:boundary} reports additional Keplerian controls at other $\Theta$.

The cyclonic samples are not uniformly monotone in time. For example, the Kassinos and Reynolds (1998) calculation at $q=-2$ rises from $u_{\rm rms}/u_{{\rm rms},0}=0.402$ at $|S|t=120$ to $2.353$ at $240$. We keep such outcomes in the plotted comparison, but a burst on a single angular ensemble does not establish an asymptotic turbulent branch. The signed-shear scan describes only the two observation times; the separate angular-refinement check concerns the Keplerian point $q=1.5$ on this $\Theta=22.8$ slice.

\FloatBarrier
\subsection{Secondary Keplerian comparison: loss mechanisms at \texorpdfstring{$\Theta=22.8$}{Theta = 22.8}}\label{app:secondary-losses}
\begin{figure}[!htb]
\centering
\includegraphics[page=5,width=\linewidth]{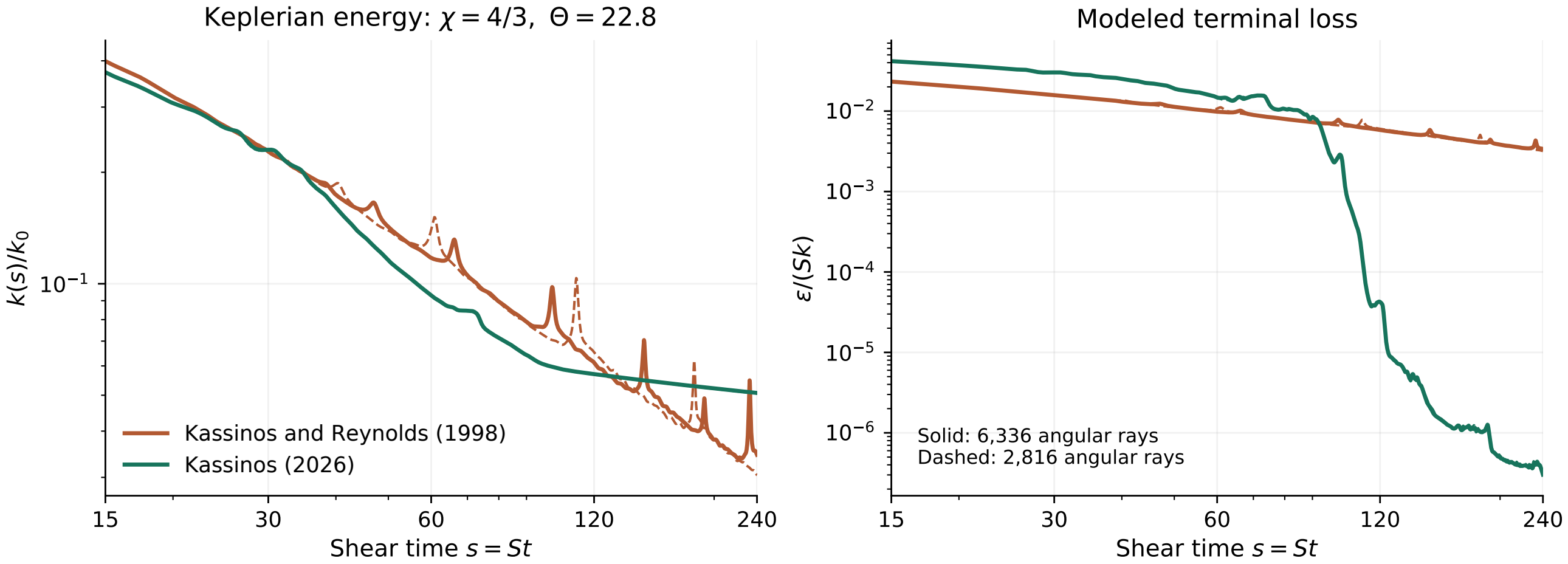}
\caption{Late-time Keplerian comparison at $\Theta=22.8$. Both closures have negative net late-window energy changes, while their normalized terminal losses differ strongly. Solid and dashed curves use 6,336 and 2,816 angular rays; each ray in the Kassinos (2026) calculation carries 17 radial packets. Small integration residuals do not certify angular convergence; in particular, the Kassinos and Reynolds (1998) energy and its oscillations are less well resolved than its cumulative loss.}
\label{fig:late-kepler}
\end{figure}

The earlier particle comparison at $\chi=4/3$ and $\Theta=22.8$ uses two angular ensembles, of 2,816 and 6,336 rays, over the recorded interval $St\leq240$. The Kassinos (2026) calculation uses 17 radial packets per ray and the declared four-band projection. Table~\ref{tab:late-kepler} and Figure~\ref{fig:late-kepler} compare these matched intervals. In both models the negative interval-integrated energy change survives angular refinement. Agreement on that trend does not imply agreement on the decay rate, the remaining energy or the time to cross the cutoff, and it does not carry over to the primary $\Theta=2.36$ calculation.

\begin{table}[htbp]
\centering\small
\caption{Late Keplerian energy and loss at $\Theta=22.8$. $\Delta$ is the logarithmic energy change over a factor-of-two window and $\mathcal E$ the integrated normalized loss, both defined in equation~\eqref{eq:late-diagnostics}. All listed trajectories remain above the decay cutoff at $St=240$. Grid differences indicate the numerical uncertainty; the effective slopes are not fitted asymptotic exponents.}
\label{tab:late-kepler}
\begin{tabular}{llrrrr}
\toprule
Closure & Rays & $k(240)/k_0$ & $\Delta(60)$ & $\Delta(120)$ & $\mathcal E(120)$\\
\midrule
Kassinos and Reynolds (1998) & 2,816 & 0.03044 & -0.7638 & -0.7622 & 0.51713\\
Kassinos and Reynolds (1998) & 6,336 & 0.03454 & -0.6507 & -0.5732 & 0.52211\\
Kassinos (2026) & 2,816 & 0.05055 & -0.4870 & -0.1181 & 0.00032\\
Kassinos (2026) & 6,336 & 0.05072 & -0.4879 & -0.1170 & 0.00032\\
\bottomrule
\end{tabular}
\end{table}

On the finer angular ensemble, the Kassinos and Reynolds (1998) closure retains $k(240)/k_0=0.03454$ and the Kassinos (2026) closure $0.05072$. Over $120\leq St\leq240$ their logarithmic energy changes are $\Delta=-0.57318$ and $-0.11701$, decreases of about $44\%$ and $11\%$. The Kassinos and Reynolds (1998) remaining energy differs by about $13\%$ between the two angular grids, so these figures define neither a converged decay exponent nor a precise percentage difference between continuum solutions. The relative ordering changes with the observation horizon: the Kassinos (2026) closure retains approximately $7.5\%$ less energy at $St=15$, but more at $St=240$.

The loss budgets show the larger structural difference. On the fine ensembles, $\mathcal E(120)$ is $0.52211$ for the Kassinos and Reynolds (1998) closure and $0.0003183$ for the Kassinos (2026) closure, a ratio of about $1.6\times10^3$. The ratio compares time integrals of $\varepsilon/(Sk)$, that is, of loss normalized by the instantaneous energy. Modeled loss dominates the energy decline in the Kassinos and Reynolds (1998) closure. For the Kassinos (2026) closure, the logarithmic production contribution on the same interval is $-0.11669$. More than $99\%$ of its logarithmic energy decrease thus comes from net return of energy to the mean shear, while the prescribed terminal loss has nearly shut down. At $St=240$ its $\mathcal X_{\rm eff}=5.58\times10^{-5}$ and $\varepsilon/(Sk)=3.03\times10^{-7}$, whereas the Kassinos and Reynolds (1998) loss remains $3.38\times10^{-3}$. These are properties of the two high-Reynolds-number closures, not measurements of the viscous DNS tail.

The weak-loss state must be interpreted through the full structural equations. A small $\varepsilon/k$ alone does not remove their nonlinear terms, because $\mathrm{tr}(rdr)$ also appears in the denominator of the inverse modeled timescale. With $A_{v,\beta}=\tau_\beta^{-1}r_\beta d_\beta$ and $A_{n,\beta}=2.2A_{v,\beta}$, direct reconstruction at $St=240$ gives band-energy-weighted Frobenius norms of about $7.9\times10^{-6}S$ and $1.7\times10^{-5}S$. This confirms that the effective-gradient corrections are weak for the energy-carrying packets at that time. At $St=120$, moreover, the finest Kassinos (2026) calculation places more than $99.9\%$ of its energy in the top band, yet that band carries only about $28\%$ of the assigned loss. At $St=240$ these shares are about $99.9999\%$ and $91\%$. A band with very little energy can therefore remain important to the loss budget. Migration into the top band is not a resolved conservative cascade, and no permanent residual energy or asymptotic power law is inferred from the present decline. The late study tests angular sampling and observation horizon. Radial and band-partition sensitivity were checked for the early benchmark but have not been established over this longer interval.

\FloatBarrier
\subsection{Keplerian decline away from the sensitive boundary region}\label{app:secondary-limits}
The application point $\chi=4/3$ lies away from the near-marginal regime around $\chi=1$. Its negative late-window energy changes survive the change of closure and the tested angular refinement, even though the loss mechanism changes substantially. This is evidence of a common declining trend on the stated section of initial states.

As a control, we also sample $\chi=0.99$, $1$ and $1.01$, with neighboring points at $0.95$ and $1.05$, and vary the initial turbulence timescale. The near-boundary trajectories are sensitive to the closure, the horizon and the angular sampling. Appendix~\ref{app:boundary} documents these tests, including the failure of a proposed Kassinos and Reynolds (1998) boundary endpoint when the run is extended to $St=960$. We therefore leave the numerical displacement of the boundary on this secondary $\Theta=22.8$ slice unresolved. The separate full-closure transition comparison at $\Theta=2.36$ is presented in Section~\ref{sec:shear-transition-comparison}, with its initial-state and finite-horizon limits. This local sensitivity does not undermine the persistent negative late-window changes at the sampled Keplerian state.

In this secondary $\Theta=22.8$ comparison, the two closures have the same status at $St=240$: both decline, and neither has reached the cutoff. The differences in rate and loss mechanism described above apply to that initialization and interval. The matched Kassinos (2026) comparison at $\Theta=2.36$ is reported separately in Table~\ref{tab:matched-kepler}.
\FloatBarrier

\section{Complete model definitions and matched numerical setup}
\label{app:closure-definitions}
\subsection{Motivation for the closure family and its modifications}
\label{sec:closure_motivation}

Reynolds stresses describe how fluctuation energy is distributed among
velocity components, but not how those fluctuations are arranged in space.
Pressure redistribution depends on that spatial organization. Two fields
can therefore have the same initial stresses and dissipation yet develop
different stresses under the same mean flow. Structural closures retain
additional information to represent part of this dependence;
Appendix~\ref{app:equal-stress} gives an exact example.

The models enter the argument in different roles
(Table~\ref{tab:technical-model-roles}). The Kassinos and Reynolds (1995) reconstruction is the primary
Keplerian sensitivity test; the later particle closure supplies a matched
comparison with independently evolving scales. The closure of Garaud and Ogilvie (2005) provides
a tractable test of a global decay argument, while the Kassinos and Reynolds (1998) particle
closure supplies the secondary benchmark comparison.

\begin{table}[htbp]
\centering\small
\caption{Roles of the closures in this study. All use their stated source
coefficients; the comparisons do not fit a desired Keplerian outcome.}
\label{tab:technical-model-roles}
\begin{tabular}{>{\raggedright\arraybackslash}p{0.28\linewidth}>{\raggedright\arraybackslash}p{0.65\linewidth}}
\toprule
Closure & Role \\
\midrule
Kassinos and Reynolds (1995) & Primary Keplerian decay calculation and slow-reorientation sensitivity \\
Kassinos (2026) & Matched long-time trajectories and analytical packet families \\
Garaud and Ogilvie (2005) & Analytical comparison permitting a global decay theorem \\
Kassinos and Reynolds (1998) & Secondary particle and 2006-benchmark comparison \\
\bottomrule
\end{tabular}
\end{table}

A rotating-shear benchmark illustrates why the stress response needs an
independent assessment. From matched isotropic starts at fixed shear,
length scale, viscosity and coefficients, the homogeneous closure of
\citet{Garaud2005} gives identical energy histories for pure shear
($\chi=0$) and cancellation of absolute vorticity ($\chi=1$).
The LES of \citet[][Section~9.2]{Bardina1983} instead show faster growth
in pure shear. The full Garaud and Ogilvie (2005) equations preserve the interchange
$\chi\mapsto1-\chi$, $R_{xx}\leftrightarrow R_{yy}$ and $R_{xz}\leftrightarrow R_{yz}$ in
Eq.~\eqref{eq:go-shear-symmetry}. Their nonlinear terms preserve this
symmetry, and they explicitly omit rapid pressure--strain modeling
\citep[][Section~3.3]{Garaud2005}. Changing common coefficients cannot
remove the equivalence. This is a limitation relative to those reference
flows, irrespective of the closure's Keplerian prediction. The structural closures
supply evolving structural information with which to model
the response; its accuracy must still be tested in separate shear and
rotation cases.

The particle model of Kassinos and Reynolds (1998) was motivated by information that conventional Reynolds-stress descriptions lack. Component energies alone do not specify the spatial organization of a turbulent field, and strong rotation introduces structural effects that stress tensors alone do not capture adequately \citep{Kassinos1998}. The particle representation retains directional states whose rapid evolution can be averaged to recover one-point statistics. Its nonlinear extension adds two ingredients: effective gradients acting on these states, which preserve the structure of the rapid equations, and rotational randomization, which leaves the conditional energy unchanged. Matching the effective-gradient time scale to a modeled dissipation rate supplies the required energy loss, and the Kassinos and Reynolds (1998) implementation obtains that rate from a rotation-corrected $\varepsilon$ equation. The model therefore already includes nonlinear structural interactions. Any extension must specify which additional information or scale dynamics it changes.

The large-scale-enstrophy (LSE) proposal of \citet{Reynolds2002} addressed the scale variable itself. It chose the enstrophy of the energy-containing motions as a second scale alongside kinetic energy, and modeled its homogeneous evolution with the structure tensors. Its high-Reynolds-number coefficients were constrained by asymptotic decay in stationary and rotating frames, with homogeneous shear as a further test, and the construction included the two- and three-dimensional limits. We read this motivation as saying that a structural closure should evolve a scale tied to the same motions whose geometry it describes. That gives a physical reason to examine an LSE-based loss rate independently of the earlier empirical dissipation equation.

The Kassinos (2026) closure retains radial bands because averaging over orientation alone removes scale-dependent structure before the slow closure is evaluated \citep{Kassinos2026}. The bands keep separately evolving structural populations and allow a filtered comparison with the LES of Bardina. This changes the retained state without prescribing an inertial-range cascade.

The particle models denote the normalized Reynolds-stress, dimensionality
and circulicity tensors by $r$, $d$ and $f$; Section~\ref{sec:particle-structure}
defines them. These tensors enter both the structural response and the
loss map. The active LSE map supplies the global loss, band-local maps set its normalized shares, and the effective-gradient time scales then realize those assigned losses \citep{Kassinos2026}. This preserves $\sum_\beta\varepsilon_\beta^*=\varepsilon$ and lets the retained bands influence the structural response, without replacing the global scale equation by the sum of the raw band losses.

The complementarity correction addresses a failure exposed by this active use. The raw factor $\mathcal X=3f:d$ could collapse in strain while the LSE variable kept evolving, artificially weakening the predicted energy loss. The invariant $\Psi$ detects complementary anisotropies, and $\mathcal X_{\rm eff}$ preserves the isotropic and ideal two-dimensional/two-component transfer limits. Comparisons in irrotational strain motivated the correction and were used to select its activation coefficient; $B_\Psi=30$ was then kept in the subsequent shear and rotation tests. Elliptic flows provide qualitative instability checks, and the Bardina comparisons test filtered observables \citep{Kassinos2026}.

These motivations concern structural response and loss-scale dynamics independently of the Keplerian outcome. The structural closures remain the focus of this study. Section~\ref{sec:go-global-decay} adds an analytical comparison with the published Garaud and Ogilvie (2005) closure, using its nominal coefficients to test what can be proved about Keplerian decay. A further change would require an identified failure, either against an exact constraint or against independent measurements of stresses, structural evolution, transfer or dissipation. The observed decay alone does not justify such a change.

For the present application, these choices form a hierarchy of modeling decisions: which structural information is retained, how that information controls the rate of energy loss, and how loss and redistribution change the stress that extracts mean-flow energy. The three decisions are distinct in the equations. The closures of Kassinos and Reynolds (1998) and Kassinos (2026) differ in both the retained state and the scale model. We compare them at common initial moments using the same exact production budget. The particle-model implementation contains no explicit molecular viscosity or conservative interband flux. The comparison therefore concerns maintenance by a nonlinear structural closure; resolved transfer through the dissipative scales lies outside its state and equations.
\paragraph{Coordinates and production signs.}
The disk coordinates use $U_y=-Sx$ and $P=SR_{xy}$; the comparison
coordinates $(x_1,x_2,x_3)=(y,-x,z)$ use $U_1=Sx_2$ and
$P=-SR_{12}$. Thus $R_{12}=-R_{xy}$, and positive production means
extraction from the mean shear in either convention.
Sections~\ref{sec:late-results}--\ref{sec:shear-transition-comparison}
use the comparison convention; Section~\ref{sec:go-global-decay} identifies the basis when
applying the same physical stress norm to each model. The symbols
$\mathsf A$ and $\phi$ have model-specific meanings, stated at their
definitions; they are not shared state variables across closures.
\subsection{The Kassinos and Reynolds (1995) eddy-axis closure and its sensitivity test}
\label{sec:kr1995-method}
The primary calculation uses a specified reconstruction of the nonlinear
eddy-axis model of \citet{Kassinos1995}. The model evolves the turbulent
energy $k$, the dissipation $\varepsilon$, a normalized eddy-axis tensor
$\mathsf A$ and two structural scalars. The tensor $\mathsf A$ is the
energy-weighted second moment of the unit eddy-axis directions, with
$\operatorname{tr}\mathsf A=1$. The jetal fraction $\phi$ measures the energy
in motion along those axes, $1-\phi$ the energy in the vortical mode normal to
them, and $\gamma$ is the jet--vortex correlation parameter. These structural
variables determine the Reynolds stress algebraically, and their evolution
equations carry the modeled nonlinear interactions.

We use the comparison coordinates $(x_1,x_2,x_3)=(y,-x,z)$, in which
$U_1=Sx_2$, $\chi=2\Omega/S$ and $s=St$. For the planar physical states,
write $b=\gamma\operatorname{sign}(\chi-1)$ away from absolute-vorticity
cancellation; Appendix~\ref{app:1995-specification} gives the declared
extension at cancellation. With $r=R/(2k)$, the stress relation is
\begin{equation}
r=\frac{1-\phi}{2}(I-\mathsf A)+\phi\mathsf A
  +\frac b2(L\mathsf A-\mathsf A L),\qquad
L=\begin{pmatrix}0&-1&0\\1&0&0\\0&0&0\end{pmatrix}.
\label{eq:kr1995-main-stress}
\end{equation}
Thus $P=-SR_{12}$ and $P/(Sk)=-2r_{12}$. The equations for
$\mathsf A$, $\phi$ and $b$ contain mean-deformation terms, structural
randomization and nonlinear relaxation. The scale equations evolve $k$
and $\varepsilon$, with $\dot k=P-\varepsilon$, and the nonlinear time scale
is $k/\varepsilon$.

The sensitivity test changes only the organizing direction in the slow
eddy-axis reorientation term of \citet[][Eq.~(32)]{Kassinos1995}:
\begin{equation}
\left.\frac{d\mathsf A}{ds}\right|_{\rm reor}
 =C_e e h[L,\mathsf A],\qquad
e=\frac{\varepsilon}{Sk},\qquad C_e=-0.35,
\label{eq:kr1995-main-reorientation}
\end{equation}
where $[L,\mathsf A]=L\mathsf A-\mathsf A L$. The absolute-vorticity
baseline uses $h=\operatorname{sign}(2\Omega-S)$. The strain-axis-relative
sensitivity instead uses the sign of the fluid vorticity measured relative
to the principal strain axes. Those axes are fixed in the calculation frame,
so this direction is $\operatorname{sign}(-S)=-1$. At Keplerian rotation the
baseline therefore has $h=+1$ and the sensitivity has $h=-1$. In this
particular frame the strain-axis definition coincides with relative
vorticity; Appendix~\ref{app:1995-reconstruction} gives its
observer-independent interpretation and the frame checks.

Both trajectories start from $\mathsf A=I/3$, $\phi=\gamma=0$ at
$\chi=4/3$ and $Sk_0/\varepsilon_0=2.36$, with no preliminary decay. The
rapid terms, scalar relaxation, scale equations and coefficients are
identical in the two treatments. The absolute angular velocity in the rapid
and rotation-dependent dissipation terms remains $(2\Omega-S)/2$. The test
therefore isolates the slow organizing direction; it neither alters the
Coriolis dynamics nor fits a decay rate.
Appendix~\ref{app:1995-specification} gives the complete specification,
including the sign of the fourth-moment term and our interpretations of the
inherited coefficients and the dissipation normalization. The comparison with
the LES of \citet{Bardina1983} uses a separate preparation protocol and reports the measured discrepancies.

\subsection{Shared particle representation and rapid dynamics}
\label{sec:particle-structure}
The closures of Kassinos and Reynolds (1998) and Kassinos (2026) retain orientation and conditional
velocity covariance. Their shared kinematics make the structural content
of the later model explicit; the Kassinos and Reynolds (1998) scale equation and its secondary
initialization are given in Appendix~\ref{app:particle-details}.

Each Lagrangian ray carries a unit orientation $\bm n$ and a conditional covariance $\mathsf C$. Angular brackets here denote the fixed quadrature-weighted packet average. In this subsection $T$ denotes the stress trace, $C_n$ and $C_v$ are effective-gradient coefficients, $c_r$ is the randomization rate, and $\epsilon_{ipq}$ is the Levi-Civita tensor. The vector $\bm\omega_*$ is the structural rotation vector. Define
\begin{equation}
R=\avg{\mathsf C},\quad T=\mathrm{tr}R=2k,\quad
r=R/T,\quad d=\avg{(\mathrm{tr}\mathsf C)\bm n\bm n^\mathsf T}/T,
\quad f=\mathsf I-r-d.
\end{equation}
Here $d$ and $f$ are the normalized dimensionality and circulicity tensors. In the rotating coordinates, with $G_{12}=S$ and $\mathsf W\bm v=\bm\Omega\times\bm v$, the effective gradients are
\begin{equation}
G_n=G+\frac{C_n}{\tau_m}rd,\qquad
G_v=G+2\mathsf W+\frac{C_v}{\tau_m}rd,\qquad
\tau_m=\frac{T}{\varepsilon}C_v\,\mathrm{tr}(rdr).
\label{eq:effectivegradients}
\end{equation}
The model timescale $\tau_m$ differs from the energy-decay time $k/\varepsilon$. With $\bm b=\mathsf C(G_n+G_v)^\mathsf T\bm n$, the ray equations are
\begin{align}
\dot{\bm n}&=-G_n^\mathsf T\bm n+(\bm n^\mathsf T G_n^\mathsf T\bm n)\bm n,\\
\dot{\mathsf C}&=-G_v\mathsf C-\mathsf C G_v^\mathsf T
+\bm n\bm b^\mathsf T+\bm b\bm n^\mathsf T
+c_r\left[(\mathrm{tr}\mathsf C)(\mathsf I-\bm n\bm n^\mathsf T)-2\mathsf C\right],\\
c_r&=\frac{8.5}{\tau_m}|\bm\omega_*|\bm n^\mathsf T f\bm n,
\qquad (\omega_*)_i=\epsilon_{ipq}r_{qj}d_{jp}.
\label{eq:iprm}
\end{align}
The last term redistributes conditional covariance while preserving each ray's trace. The constants in this shared representation are $C_n=2.2$ and
$C_v=1$. The expression for $\tau_m$ in
Eq.~\eqref{eq:effectivegradients} uses the Kassinos and Reynolds (1998) scalar loss rate.
The Kassinos (2026) closure instead assigns a loss and matched time scale to each
current-wavenumber band, as specified next.

The rotating-frame transformation matters here: gradient-vector kinematics use $G_n$, whereas velocity kinematics contain the full $2\mathsf W$ Coriolis term. With the nonlinear terms removed, equations~\eqref{eq:effectivegradients}--\eqref{eq:iprm} reproduce every entry of equation~\eqref{eq:rdtmatrix}. These identities fix the rotation convention without calibration.

\subsection{The closure of Kassinos (2026)}
\label{sec:rciprm}
We also implement the Ray--Column IPRM of \citet{Kassinos2026}. It retains a radial wavenumber coordinate alongside orientation, evaluates the nonlinear structural response on current-wavenumber bands, and replaces the modified dissipation equation with an active large-scale-enstrophy map. The published rotating-shear validation uses filtered LES data at other rotation ratios; our Keplerian calculation is a new application of these equations.

Let $K$ denote radial wavenumber, distinct from the turbulent energy $k$. Let $K_0$ denote a packet's initial wavenumber, distinct from the fixed spectral unit $K_p$. Each packet carries $\bm n$, a covariance $\mathsf C$ and $s_K=\ln(K/K_0)$; each packet's fixed quadrature measure contains its initial spectral energy. Summing the packets currently in band $\beta$ gives $R^\beta$, $D^\beta$, $F^\beta$ and $k_\beta=\mathrm{tr}R^\beta/2$, with normalized tensors $r^\beta$, $d^\beta$ and $f^\beta$. Here $D^\beta=2k_\beta d^\beta$ and $F^\beta=2k_\beta f^\beta$ are dimensionality and circulicity tensors, not molecular dissipation. Global tensors are sums of the unnormalized band tensors.

To avoid confusing the LSE structure factor with the rotation ratio $\chi$, we write
\begin{align}
\mathcal X&=[3f:d]_+,
&\phi&=[9\,\mathrm{tr}(rdf)]_+,\\
\Psi&=\frac34\left(\|\widetilde f\|_F\|\widetilde d\|_F-\widetilde f:\widetilde d\right),
&\mathcal X_{\rm eff}&=\frac{(1+B_\Psi\Psi)\mathcal X}{1+B_\Psi\Psi\mathcal X}.
\label{eq:rc_structure}
\end{align}
Here $\phi$ is the RC structure factor, not the jetal fraction of the Kassinos and Reynolds (1995) closure. Tildes subtract $\mathsf I/3$, the colon denotes tensor contraction, $\|\cdot\|_F$ is the Frobenius norm, and $[a]_+=\max(a,0)$. The global scale and energy-loss rate satisfy
\begin{equation}
\dot\omega_L=(f:\mathsf S)\omega_L-[C_T^*-C_P^*\phi]_+\omega_L^2,
\qquad
\varepsilon=\mathcal X_{\rm eff}k\omega_L.
\label{eq:rc_lse}
\end{equation}
An equation of the same form evolves $\omega_{L,\beta}$ from the tensors of each band. The raw band losses then set each band's share of the global loss:
\begin{equation}
\widetilde\varepsilon_\beta=\mathcal X_{{\rm eff},\beta}k_\beta\omega_{L,\beta},
\qquad
\varepsilon_\beta^*=\varepsilon
\frac{\widetilde\varepsilon_\beta}{\sum_\gamma\widetilde\varepsilon_\gamma}.
\label{eq:rc_shares}
\end{equation}
At zero total loss, the continuous, nonnegative extension specified in
Appendix~\ref{sec:rc-allocation-domain} assigns zero loss to every band.
Indeed, wherever the allocation is defined, nonnegative raw band losses
give $0\leq\varepsilon_\beta^*\leq\varepsilon$, so every allocated loss
tends to zero as the global loss vanishes.
The global LSE equation still determines the total loss; the raw band losses only determine its allocation. The effective-gradient and randomization equations keep the form of equations~\eqref{eq:effectivegradients}--\eqref{eq:iprm}, with the structural tensors and matched time scale evaluated in the current band:
\begin{equation}
\frac{1}{\tau_\beta}
=\frac{\varepsilon_\beta^*}{2k_\beta C_v\,\mathrm{tr}(r^\beta d^\beta r^\beta)},
\qquad
\dot s_K=-\bm n^\mathsf T G_{n,\beta}\bm n.
\label{eq:rc_tau}
\end{equation}
The radial drift includes the nonlinear effective gradient. Packet migration changes band populations without creating a separate source of global energy. As before, rotation enters the velocity operator through $2\mathsf W$, and $\mathsf S$ in equation~\eqref{eq:rc_lse} is the imposed mean strain. We use the published constants $B_\Psi=30$, $C_T^*=3/2$, $C_P^*=4/5$, $C_v=1$, $C_n/C_v=2.2$ and a randomization coefficient of 8.5. This is the high-Reynolds-number branch: it has neither an explicit molecular-viscosity term nor a modeled conservative cascade between bands.

The primary calculation uses initially isotropic structure with
$\Theta=Sk_0/\varepsilon_0=2.36$. The initial spectrum and four-band
projection are declared in Appendix~\ref{app:rc-initialization}; the
published model does not specify their numerical values for this
Keplerian application. They are fixed choices, not fitted to an energy
history. Section~\ref{sec:late-method} explains the matched comparison
and its decay criterion.

\subsubsection{Domain of the band allocation}\label{sec:rc-allocation-domain}
At zero total loss the bound \(0\le\varepsilon_\beta^*\le\varepsilon\) determines every target by continuity. The inverse matching rate in Eq.~\eqref{eq:rc_tau} uses a separate convention. A zero target sets that rate to zero even if \(\operatorname{tr}(r^\beta d^\beta r^\beta)=0\). A regular match to positive loss requires a positive denominator in its band.

There is also a singularity at positive total loss. Take two equal-energy bands. In the first, give equal weight to \((n,u)=(e_2,e_3),(e_3,e_2)\), each with covariance \(uu^{\mathsf T}\). In the second interchange \(e_1,e_2\). The two band circulicities are \(e_1e_1^{\mathsf T}\) and \(e_2e_2^{\mathsf T}\). Each band has \(f^\beta:d^\beta=0\) and \(\operatorname{tr}(r^\beta d^\beta r^\beta)=1/4\). Yet globally
\[
 r=d=\operatorname{diag}(1/4,1/4,1/2),\quad
 f=\operatorname{diag}(1/2,1/2,0),\qquad
 3f:d=3/4,\quad \Psi=1/8,\quad \mathcal X_{\rm eff}=57/61 .
\]
Thus positive frequencies give \(\varepsilon>0\) while \(\sum_\beta\widetilde\varepsilon_\beta=0\). Adding an arbitrarily small fraction of isotropic packets to either band alone gives that band the entire global target. The two approaches have different limits. The code uses energy-proportional shares and counts a safeguard in each affected band. Accepted physical runs require zero safeguard activations. This singular case is outside the regular allocation used in Appendix~\ref{app:radial-exclusion}.

An empty band stores its last frequency until occupation resumes. Entry into an empty band in an exact common-frequency paired solution requires the stored frequency to match the entering construction.
\subsection{Initial conditions and the decay criterion}
\label{sec:late-method}
The application concerns the eventual fate of an existing turbulent field.
Initial amplification shows energy extraction, but maintenance requires
that extraction to persist. We distinguish depletion below a declared
energy level from continuing decline above that level. A vanishing
exponential growth rate can accompany algebraic decay, and energy can
remain above its initial value while declining at late times. These
distinctions determine which diagnostics we report.

The primary comparison fixes the mean flow and the initial loss timescale through
\begin{equation}
 \chi=\frac{2\Omega}{S},\qquad
 \Theta=\frac{S k_0}{\varepsilon_0},
 \label{eq:phase-parameters}
\end{equation}
with $\chi=4/3$ and $\Theta=2.36$. The Kassinos and Reynolds (1995) reconstruction starts from $\mathsf A=I/3$, $\phi=\gamma=0$, which gives isotropic Reynolds stresses. The Kassinos (2026) calculation starts afresh from an isotropic packet ensemble with $r=d=f=I/3$, the same normalized energy and the same $\varepsilon_0/(Sk_0)$. Its global and band large-scale-enstrophy frequencies are initialized with the published projection, and its additional radial spectrum and dimensionless band edges are those declared in Appendix~\ref{app:rc-initialization}. Matching these quantities does not make the two closures identical descriptions of the full initial turbulent field. The comparison samples one specified section of the state space; it does not enumerate anisotropic initial structures or spectra.

\citet{Kassinos1995} specify $\Theta=2.36$ explicitly for their Figure~1, and we adopt it as the common initial timescale for this Keplerian comparison. That paper does not separately document how its bifurcation diagram or its Figure~3 were initialized. The earlier calculations with the closures of Kassinos and Reynolds (1998) and Kassinos (2026) at $\Theta=22.8$ form a secondary comparison tied to the 2006 benchmark. There, the Kassinos and Reynolds (1998) initial state is the radial marginal of the same isotropic ensemble, and the sampled points $0<\chi<1$ are controls outside the centrifugally stable regime of the application.

The Kassinos and Reynolds (1995) calculation uses the reconstruction specified in Appendix~\ref{app:1995-specification}. Absolute vorticity supplies the baseline's slow organizing direction, and the declared zero-direction extension at cancellation is reported with its one-sided limits. The strain-axis-relative sensitivity changes only that direction, holding all rapid terms and coefficients fixed. The Bardina preparation protocol in that appendix is separate from the present $\Theta=2.36$ Keplerian initialization. Each closure keeps its own source equations and constants. We assess three things separately: verification of the equations, agreement with historical model curves, and agreement with LES and DNS. Parameters are selected neither to match historical curves nor to obtain a desired Keplerian outcome.

With $s=St$, define
\begin{equation}
 p(s)=\frac{P}{S k},\qquad e(s)=\frac{\varepsilon}{S k},\qquad
 \frac{\dd\log k}{\dd s}=p-e.
 \label{eq:normalized-budget}
\end{equation}
\paragraph{Operational decay criterion.}
We classify a trajectory as decayed below a declared numerical level when
\begin{equation}
 \frac{k(s)}{k_0}\leq\delta_k,
 \qquad \delta_k=10^{-4},
 \qquad \frac{u_{\rm rms}(s)}{u_{{\rm rms},0}}\leq10^{-2}.
 \label{eq:decay-threshold}
\end{equation}
The cutoff thus corresponds to one percent of the initial rms velocity. The reported decay time $s_d$ is the first crossing after which the recorded trajectory stays below the cutoff through the final horizon $s_{\max}$. As a numerical confirmation window, we require at least 20 further shear times below the cutoff; a later recrossing resets the candidate crossing time. Crossings are interpolated linearly in $\log(k/k_0)$. We report $s_d$ together with $s_{\max}$, the initial timescale $\Theta$ and the numerical resolution. A trajectory that does not meet the criterion is recorded as ``not reached by $s_{\max}$''.

The cutoff defines the decay criterion for the primary matched comparison. The two Kassinos (2026) trajectories were deliberately stopped at verified states above this level. Their termination neither meets the criterion nor demonstrates decay to zero. No energy floor or clipping enters the evolution equations. The Kassinos and Reynolds (1995) baseline is observed through $St=300$ and the sensitivity through $600$, and both complete histories are retained. The criterion gives decay a reproducible finite-amplitude meaning without requiring a proof that $k\to0$. Recomputed post-processing checks at $\delta_k=10^{-3}$ and $10^{-5}$ are sensitivity information only; they do not change the primary $10^{-4}$ criterion. The Keplerian classification requires neither locating a marginal growth--decay boundary nor reproducing other historical trajectories.

Before a trajectory reaches the cutoff, we describe it by the change across a late interval whose endpoints differ by a factor of two,
\begin{equation}
 \Delta(T)=\log\frac{k(2T)}{k(T)},\qquad
 m(T)=-\frac{\Delta(T)}{\log 2},\qquad
 \mathcal E(T)=\int_T^{2T} e(s)\,\dd s,
 \label{eq:late-diagnostics}
\end{equation}
where the argument of $k$ is dimensionless time. For an algebraically decaying energy $k\propto s^{-m}$, $m(T)$ tends to a positive constant even though $\dd\log k/\dd s\to0$. A vanishing exponential growth rate is therefore not enough to identify maintenance. Nor is a final energy greater than the initial energy: a previously amplified field can still decay in every later interval.

We call a late trend increasing or declining when two consecutive intervals change in the same direction with $|\Delta|>0.02$. This trend diagnostic is distinct from reaching the amplitude cutoff in equation~\eqref{eq:decay-threshold}. Horizon extension and angular refinement test its reliability. When those calculations disagree, the disagreement overrides the nominal $0.02$ tie band. We also inspect production, loss, the accumulated loss clock $\mathcal E$ and the structural evolution. In an unbounded homogeneous shear model, growth can represent energy maintenance, but a positive energy change alone does not demonstrate a persistent turbulent cascade. A loss-suppressed limiting state, in particular, needs separate interpretation.


\subsection{Numerical method and energy accounting}
The Kassinos and Reynolds (1995) reconstruction is integrated as a reduced ODE with DOP853;
the particle equations use fourth-order Runge--Kutta and angular quadrature.
An exact amplitude rescaling permits long particle integrations without
an energy floor. Appendix~\ref{app:numerical-details} gives the rescaling,
grids, time steps and acceptance thresholds. We check covariance positivity, solenoidality, the exact rapid-limit matrix and the cumulative balance
\begin{equation}
\frac{k(s)}{k_0}=1+W(s)-L(s),\quad
W=\frac{1}{k_0}\int_0^t P\,\dd t',\quad
L=\frac{1}{k_0}\int_0^t\varepsilon\,\dd t'.
\label{eq:cumbudget}
\end{equation}
Integration refinement, the independent tensor checks and the
cumulative budget test whether the declared equations are solved
consistently. Angular refinement separately tests the sampling of an
evolving packet population. Small time-integration residuals do not
establish angular convergence or physical accuracy of the closure.
The results report the remaining differences explicitly.

\section{Detailed decay estimates, scale identities and counterexamples}
\label{app:analytical-details}

For the homogeneous Reynolds-stress closure of \citet{Garaud2005}, we
can prove decay along every realizable nonlinear trajectory, including
those that remain time dependent. At their nominal coefficients and
a prescribed constant length scale, we derive an explicit upper
envelope for the energy that tends to zero. The result
controls the entire nonlinear trajectory and therefore excludes
persistent nonzero oscillations as well as steady turbulence.

Our comparison tests whether Keplerian decay also follows for a fixed-length stress closure. In Section~3.1, \citet{Garaud2005} derive the fixed points and their stability. In
particular, the high-Reynolds-number nonzero equilibria require
$\chi(\chi-1)<C_2/(6C_1)$. Their nominal values give
$C_2/(6C_1)=25/103<4/9$, excluding such an equilibrium at Keplerian shear.
An absent fixed point alone would not exclude sustained time-dependent
motion. Nonlinear redistribution could, in principle,
keep the stresses extracting energy from the imposed shear through an
oscillation or a more complicated trajectory. To settle that possibility,
we first construct a weighted measure of stress that removes the reversible
epicyclic exchange from its derivative. We then show that modeled loss
exceeds the largest contribution that nonlinear redistribution can make
to this measure. Finally, we relate the decreasing measure to physical
energy and integrate the resulting inequality. Each step is needed:
a decreasing quantity alone need not tend to zero, and its decrease
would say little about turbulence unless it controlled the energy.
Together these steps supply a global dynamical proof of the decay
conclusion anticipated by the published homogeneous analysis.

We then apply the same argument to the structural closures. The comparison
separates failure of a particular stress norm from the stronger question
of whether energy must decay. For the Kassinos and Reynolds (1995) reconstruction, the same stress norm fails, but an exact
scale identity survives. On global solutions with bounded positive energy and positive dissipation, mean dissipation and mean shear work vanish. The limiting energy remains unresolved.
For the Kassinos (2026) closure, both the rapid cancellation and the fixed-length
damping bound fail, and explicit zero-loss boundary states make an
all-state decay theorem impossible.

\subsection{From epicyclic exchange to a decreasing stress norm}

The calculation assumes constant imposed shear and rotation, a prescribed
constant length $L>0$, and spatially homogeneous stresses. Within this
system, global decay means decay from every finite positive-semidefinite
initial stress, at arbitrary amplitude and anisotropy. We express
Eq.~(3.3) of \citet{Garaud2005} in the radial--azimuthal coordinates of
Eq.~\eqref{eq:mean}, with $\bm U=-Sx\bm e_y$. Their coordinates
$\bm U=Sy\bm e_x$ are related by a right-angle rotation about the
rotation axis. At $\chi=4/3$, define $Q=\operatorname{tr}R=2k$,
$h=\sqrt Q/L$ and $\gamma_\nu=C_\nu\nu/L^2$. In this subsection $\mathsf A$ denotes the rapid velocity operator $\mathsf B_{\rm K}$ of Section~\ref{sec:lyapunov}, not the Kassinos and Reynolds (1995) eddy-axis tensor. The full symmetric
stress matrix obeys
\begin{equation}
 \dot R=\mathsf A R+R\mathsf A^T
       -[(C_1+C_2)h+\gamma_\nu]R+\frac{C_2}{3}hQ\mathsf I,
 \qquad
 \mathsf A=\begin{pmatrix}0&4S/3&0\\-S/3&0&0\\0&0&0\end{pmatrix}.
 \label{eq:go-matrix-system}
\end{equation}
Here the coefficients belong to the Garaud and Ogilvie (2005) closure:
$C_1=0.412$, $C_2=0.6$ and $C_\nu=12.48$; $\nu\geq0$ is constant.
No parameter is adjusted. Taking the trace gives
$\dot Q=2SR_{xy}-C_1hQ-\gamma_\nu Q$, consistent with the production
sign in Eq.~\eqref{eq:energy}. All six independent stress components
are included, without imposing $R_{xz}=R_{yz}=0$.
Setting $\nu=0$ removes only explicit molecular damping. The closure's
modeled turbulent dissipation,
$\varepsilon_{\rm GO}=C_1\sqrt{2k}\,k/L$, remains active and is
positive whenever $k>0$. The theorem concerns this dissipative closure
with prescribed mean flow and no additional forcing.

The first difficulty is that physical energy itself need not decrease
monotonically. The trace budget allows positive shear production
temporarily to exceed loss, so the sign of $\dot k$ cannot provide a
global decay argument. We need a different measure that allows this
transient exchange while recording the eventual loss of stress amplitude.
The weighted epicyclic energy in Eq.~\eqref{eq:epienergy} suggests how to
find it. With a factor of four between the in-plane velocity weights,
the rapid shear--Coriolis operator becomes a rotation. Applying that
rescaling to both indices of the covariance gives a stress norm preserved
by the rapid exchange alone.

The required invertible change of variables is
\begin{equation}
 \mathsf T=\operatorname{diag}(1/\sqrt2,\sqrt2,1),\qquad
 \widehat R=\mathsf T R\mathsf T^T,\qquad
 \mathsf H=\mathsf T\mathsf T^T=\operatorname{diag}(1/2,2,1).
 \label{eq:go-transform}
\end{equation}
The metric satisfies $\mathsf H\mathsf A+\mathsf A^T\mathsf H=0$:
the rapid velocity system $\dot{\bm u}=\mathsf A\bm u$ conserves
$\bm u^T\mathsf H\bm u=u_x^2/2+2u_y^2+u_z^2$.
Indeed, $\mathsf J=\mathsf T\mathsf A\mathsf T^{-1}$ has entries
$J_{12}=2S/3$, $J_{21}=-2S/3$ and all others zero. Since
$\mathsf J^T=-\mathsf J$, the rapid contribution to
$\dot{\widehat R}$ is the commutator
$\mathsf J\widehat R-\widehat R\mathsf J$. It leaves the sum of
squared entries of $\widehat R$ unchanged. This motivates the positive
quadratic functional
\begin{equation}
 \mathcal V=\operatorname{tr}(\widehat R^2)
 =\frac14R_{xx}^2+4R_{yy}^2+R_{zz}^2
       +2R_{xy}^2+R_{xz}^2+4R_{yz}^2.
 \label{eq:go-lyapunov}
\end{equation}
Thus $\mathcal V$ is the ordinary squared matrix norm of a rescaled
covariance. The epicyclic exchange fixes the relative in-plane weights;
overall normalization and the positive vertical weight remain choices.
The displayed normalization is fixed before estimating nonlinear
redistribution. The rescaling changes
how we measure stress amplitude without changing the equations or
discarding any component. Differentiating this norm along the full
nonlinear equations leaves only the modeled loss and redistribution terms:
\begin{equation}
 \dot{\mathcal V}=-2[(C_1+C_2)h+\gamma_\nu]\mathcal V
 +\frac{2C_2}{3}h\,
    \operatorname{tr}(\mathsf H^{-1}\widehat R)
    \operatorname{tr}(\mathsf H\widehat R).
 \label{eq:go-vdot}
\end{equation}
The rapid exchange has now canceled exactly, but the sign of
$\dot{\mathcal V}$ is not yet settled. The $C_2$ term conserves physical
energy instantaneously, yet it can increase this weighted stress norm.
We must therefore bound its largest possible contribution over all
stress configurations. The following exact identity does so for every
real symmetric $\widehat R$:
\begin{align}
 \frac{33}{8}\mathcal V
 &-\operatorname{tr}(\mathsf H^{-1}\widehat R)
       \operatorname{tr}(\mathsf H\widehat R)\nonumber\\
 &=\frac18(2\widehat R_{xx}+2\widehat R_{yy}-5\widehat R_{zz})^2
   +\frac{21}{8}(\widehat R_{xx}-\widehat R_{yy})^2\nonumber\\
 &\quad+\frac{33}{4}(\widehat R_{xy}^2+\widehat R_{xz}^2+
                 \widehat R_{yz}^2)\geq0.
 \label{eq:go-squares}
\end{align}
Denote the nonnegative right-hand side by $\mathcal D_{\rm G}$.
Substitution into Eq.~\eqref{eq:go-vdot} gives the exact identity
\begin{equation}
 \dot{\mathcal V}
 =-2[(C_1-3C_2/8)h+\gamma_\nu]\mathcal V
       -\frac{2C_2}{3}h\mathcal D_{\rm G}.
 \label{eq:go-exact-negative-remainder}
\end{equation}
Dropping its final nonpositive term yields
\begin{equation}
 \dot{\mathcal V}\leq
 -2\left[\delta_{\rm G}\frac{\sqrt Q}{L}+\gamma_\nu\right]\mathcal V,
 \qquad
 \delta_{\rm G}=C_1-\frac38C_2=0.187>0.
 \label{eq:go-decay-inequality}
\end{equation}
Thus $\mathcal V$ decreases strictly for every nonzero realizable stress,
including at $\nu=0$. The condition $C_1>3C_2/8$ is the same strict
coefficient condition that excludes the published nonzero Keplerian
equilibria; Eq.~\eqref{eq:go-decay-inequality} supplies the dynamical
information that fixed-point exclusion alone lacks.
The factor $3/8$ is sharp for this instantaneous estimate with the
chosen functional: the positive-definite stress
$R\propto\operatorname{diag}(20,5,8)$ makes
$\mathcal D_{\rm G}=0$ in the present coordinates.
The coefficient comparison now has a physical meaning: at the nominal
values, the $C_1$ modeled loss exceeds even the largest increase in this
norm that redistribution can produce. Nonlinear redistribution remains
fully active throughout the argument. The stresses may reorganize and
extract energy transiently, but that reorganization cannot stop
$\mathcal V$ from decreasing.

\subsection{From the decreasing norm to an explicit energy envelope}

A strictly decreasing functional could still approach a positive limit.
We have therefore not yet proved that turbulence dies away. Two links
remain to be established: $\mathcal V$ must control the physical energy,
and its decay rate must remain strong enough to force its limit to zero.

\paragraph{Relating the norm to physical energy.}
The transformed covariance $\widehat R$ is positive semidefinite whenever
$R$ is. Its eigenvalues are nonnegative, so the square root of the sum
of their squares cannot exceed their sum. Also, the largest eigenvalue
of $\mathsf H$ is two. These facts give the first pair of inequalities
below. For the second, apply Frobenius Cauchy--Schwarz to
$Q=\operatorname{tr}(\mathsf H^{-1}\widehat R)$ and use
$\|\mathsf H^{-1}\|_F=\sqrt{21}/2$:
\begin{equation}
 \sqrt{\mathcal V}\leq\operatorname{tr}\widehat R\leq2Q,
 \qquad
 Q=\operatorname{tr}(\mathsf H^{-1}\widehat R)
       \leq\frac{\sqrt{21}}2\sqrt{\mathcal V}.
 \label{eq:go-norm-bounds}
\end{equation}
Equivalently,
\begin{equation}
 \frac{16}{21}k^2\leq\mathcal V\leq16k^2,\qquad
 \frac14\sqrt{\mathcal V}\leq k
       \leq\frac{\sqrt{21}}4\sqrt{\mathcal V}.
 \label{eq:go-energy-norm-equivalence}
\end{equation}
The functional is quadratic in stress and therefore bounds $k^2$;
its square root bounds the physical energy. This distinction is
essential when converting a decay estimate for $\mathcal V$ into one
for $k$. The bounds hold for arbitrary anisotropy and cross-correlations;
no final stress orientation has been assumed.

These bounds must also remain applicable along the entire trajectory.
Realizability is preserved by Eq.~\eqref{eq:go-matrix-system}: if
$R$ is positive semidefinite and $R\bm v=0$, then
$\bm v^T\dot R\bm v=(C_2/3)hQ|\bm v|^2\geq0$.
The isotropic source therefore cannot drive a zero eigenvalue negative,
including from singular initial tensors. The decreasing $\mathcal V$
bounds every stress component. The vector field is locally Lipschitz
on the realizable cone, including at zero, because $\|R\|_F\leq Q$
bounds the derivatives of $\sqrt Q R$ and $Q^{3/2}$. Solutions
consequently exist for all $t\geq0$. The norm bounds and decay inequality
thus control the whole forward evolution of every finite realizable
initial stress.

\paragraph{Integrating the decay inequality.}
The second link is supplied by the fixed length scale. If the energy
were to remain nonzero, the rate $h=\sqrt{2k}/L$ could not vanish and
switch off the modeled loss. More precisely,
$\sqrt{\mathcal V}\leq2Q$ implies
$\sqrt Q\geq\mathcal V^{1/4}/\sqrt2$. Substitution into
Eq.~\eqref{eq:go-decay-inequality} gives
\begin{equation}
 \dot{\mathcal V}\leq
 -\frac{\sqrt2\delta_{\rm G}}{L}\mathcal V^{5/4}
 -2\gamma_\nu\mathcal V.
 \label{eq:go-norm-power-inequality}
\end{equation}
It is enough to retain the turbulent loss alone. Setting $\nu=0$
removes the last term; dropping it gives the same valid bound when
$\nu>0$. For $\mathcal V>0$, the power $5/4$ suggests differentiating
$\mathcal V^{-1/4}$, whose rate then has a constant lower bound:
\begin{equation}
 \frac{\dd}{\dd t}\mathcal V^{-1/4}
 =-\frac14\mathcal V^{-5/4}\dot{\mathcal V}
 \geq\frac{\delta_{\rm G}}{2\sqrt2 L}.
 \label{eq:go-integrating-power}
\end{equation}
Integrating from $0$ to $t$ and inverting gives the explicit stress-norm
envelope, for $\mathcal V_0=\mathcal V(0)>0$:
\begin{equation}
 \mathcal V(t)\leq
 \left[\mathcal V_0^{-1/4}+
       \frac{\delta_{\rm G}t}{2\sqrt2 L}\right]^{-4}.
 \label{eq:go-stress-envelope}
\end{equation}
Finally, use $k\leq(\sqrt{21}/4)\sqrt{\mathcal V}$ to obtain the
physical energy envelope:
\begin{equation}
 k(t)\leq\frac{\sqrt{21}}4
 \left[\mathcal V_0^{-1/4}+
       \frac{\delta_{\rm G}t}{2\sqrt2 L}\right]^{-2}
 \longrightarrow0.
 \label{eq:go-energy-envelope}
\end{equation}
If the stress reaches zero at a finite time, it stays zero thereafter;
the same is true for zero initial stress. Equation~\eqref{eq:go-energy-envelope}
therefore establishes $k(t)\to0$ for every finite realizable initial
stress. This upper envelope permits transient growth. At zero viscosity the strict asymptotic coefficient follows from Appendix~\ref{sec:go-limits-review}.

For any fixed \(L>0\), \(C_1,C_2>0\), zero viscosity and nonzero realizable initial stress, the same comparison on either strict branch \(D=\chi(\chi-1)>C_2/(6C_1)\) gives positive upper and lower bounds on \(t^2k(t)\) at large time. Appendix~\ref{sec:go-boundary-extension} gives the constants for the metric at the selected \(\chi\). Appendix~\ref{sec:go-limits-review} sharpens this to \(t^2k\to 2L^2/[C_1-C_2/(6D)]^2\) and derives the \(t^{-2/3}\) energy law at equality. The upper bound can also be written using only the initial physical energy.
For $k_0>0$, define the initial turnover time
$\tau_0=L/\sqrt{2k_0}$. Since $\mathcal V_0\leq16k_0^2$,
Eq.~\eqref{eq:go-energy-envelope} implies the slightly looser estimate
\begin{equation}
 \frac{k(t)}{k_0}\leq
 \frac{\sqrt{21}}{\left[1+\delta_{\rm G}t/(2\tau_0)\right]^2}.
 \label{eq:go-initial-energy-envelope}
\end{equation}
Its prefactor exceeds one because the estimate accommodates every
initial anisotropy, including states with transient amplification.
Nevertheless, the envelope itself decreases to zero. Every prescribed
positive energy cutoff is therefore eventually reached permanently,
without an assumption about the final stress orientation. At positive
viscosity, the explicit molecular term strengthens the conclusion:
Eq.~\eqref{eq:go-decay-inequality} also gives
$\mathcal V(t)\leq\mathcal V_0\exp(-2\gamma_\nu t)$ and hence
$k(t)\leq(\sqrt{21}/4)\sqrt{\mathcal V_0}\exp(-\gamma_\nu t)$.

\paragraph{Why transient growth does not evade the envelope.}
The energy and norm bounds describe different aspects of the same
trajectory. Taking half the trace of Eq.~\eqref{eq:go-matrix-system}
gives the physical budget
\begin{equation}
 \dot k=SR_{xy}-\frac{C_1}{L}\sqrt{2k}\,k-\gamma_\nu k.
 \label{eq:go-physical-energy-budget}
\end{equation}
The redistribution term has zero trace, but it changes the stresses
and hence the production. Positive production can temporarily exceed
loss even while the weighted norm decreases. For a concrete example,
in the present radial--azimuthal coordinates take
\begin{equation}
 R(0)=k_0\begin{pmatrix}1&1&0\\1&1&0\\0&0&0\end{pmatrix},
 \qquad k_0>0.
 \label{eq:go-transient-initial-stress}
\end{equation}
This is a realizable rank-one covariance with energy $k_0$. At $\nu=0$,
its initial energy rate is
$\dot k(0)=k_0[S-C_1\sqrt{2k_0}/L]$, which is positive for sufficiently
small $k_0$ at fixed $S$ and $L$. The same initial state is covered by
Eq.~\eqref{eq:go-energy-envelope}, so its eventual decay is guaranteed.
Transient amplification and global decay are therefore compatible.

The zero stress is therefore globally asymptotically stable on the
positive-semidefinite stress cone for this homogeneous closure at the
nominal coefficients. This covers anisotropic initial stresses and
all initial amplitudes. A nonzero periodic stress trajectory would have
to return to its earlier value of $\mathcal V$, contradicting strict
decrease. More general statistically maintained motion is excluded by
the energy envelope itself. The estimate controls the entire nonlinear
trajectory, so persistent nonzero oscillations cannot evade the decay
conclusion. Decaying oscillations remain possible, and normalized
anisotropy can keep oscillating while the dimensional stresses vanish.
A persistent pattern in $R_{ij}/Q$ does not imply persistent turbulent
energy. The proof uses the published
equations without a new integration; exact symbolic substitution checks
the coordinate transformation, all six stress equations and the
sum-of-squares identity.

The conclusion also retains the distinction between molecular damping
and modeled turbulent loss. Even at $\nu=0$, the latter remains positive
at every $k>0$. Turbulence is already present, nonlinear redistribution
is active, and the imposed shear remains an available energy source;
the theorem shows that their interaction cannot maintain the stress
against that modeled loss at the stated coefficients.

This literature comparison establishes Keplerian decay in a closure
with a different modeled state and a fixed length scale. Its global
scope does not transfer to the evolving-scale structural closures: the
Kassinos and Reynolds (1995) trajectory result remains a robust finite-horizon classification,
and the ultimate Kassinos (2026) energy limit remains unresolved. Nor does the
theorem remove the Garaud and Ogilvie (2005) symmetry discrepancy with Bardina's
LES discussed in Section~\ref{sec:closure_motivation}. Agreement on
Keplerian decay and accuracy in other rotating-shear flows are separate
tests. The theorem concerns the homogeneous closed stress equations;
spatially varying stresses, evolving mean profiles and wall-bounded flows
are outside its assumptions.

\subsection{Decay at the equilibrium boundary and inviscid energy limits}
\label{sec:go-boundary-extension}
For constant shear and rotation with \(D=\chi(\chi-1)>0\), the rapid matrix in disk coordinates has entries \(B_{12}=S\chi,\ B_{21}=S(1-\chi)\) and zeros elsewhere. Put \(m=\sqrt{\chi/(\chi-1)}\), \(H=\operatorname{diag}(m^{-1},m,1)\), \(Y=H^{1/2}R H^{1/2}\) and \(V=\operatorname{tr}(Y^2)\). The identity \(HB+B^{\mathsf T}H=0\) cancels the rapid contribution. With the Frobenius inner product and \(Q=\operatorname{tr}R,\ h=\sqrt Q/L\), the remaining terms are
\[
 \dot V=-2[(C_1+C_2)h+\gamma_\nu]V+
 \frac{2C_2}{3}h\langle H,Y\rangle_F\langle H^{-1},Y\rangle_F .
\]
Polarization gives four times the product as
\(\langle H+H^{-1},Y\rangle_F^2-\langle H-H^{-1},Y\rangle_F^2\).
Cauchy--Schwarz bounds the product by
\(\|H+H^{-1}\|_F^2V/4=(3+1/(2D))V\), since
\((m+m^{-1})^2=4+1/D\). Equality is attained on the ray \(Y\propto H+H^{-1}\), which is orthogonal to \(H-H^{-1}\). Thus
\begin{equation}
 \dot V\le -2\left[\left(C_1-\frac{C_2}{6D}\right)
                 \frac{\sqrt Q}{L}+\gamma_\nu\right]V .
 \label{eq:go-general-margin}
\end{equation}
On the positive-semidefinite cone, \(V^{1/2}\le\lambda_{\max}(H)Q\) and \(Q\le\|H^{-1}\|_F V^{1/2}\). For \(D>C_2/(6C_1)\) the argument following Eq.~\eqref{eq:orig75} therefore gives decay to zero. These estimates apply on both \(\chi>1\) and \(\chi<0\), with \(C_1,C_2,L>0\) and \(\gamma_\nu\ge0\).

At \(D=C_2/(6C_1)\) and zero viscosity, the only nonzero stresses with \(\dot V=0\) are \(R\propto I+H^{-2}\). They are diagonal and satisfy \(R_{yy}/R_{xx}=(\chi-1)/\chi\), so \(BR+RB^{\mathsf T}=0\) there. The loss term is tangent to the ray. The isotropic source \(C_2hQ I/3\) is transverse to it because \(m\ne1\) for finite \(\chi\). Every nonzero point therefore leaves the ray. The positive-semidefinite cone is invariant by the same null-vector test as at Keplerian shear, and its intersections with the closed sublevel sets of \(V\) are compact and forward invariant. Solutions extend globally there. LaSalle's invariance principle gives convergence to the origin, the largest invariant subset of \(\{\dot V=0\}\). When \(\gamma_\nu>0\), Eq.~\eqref{eq:go-general-margin} gives exponential decay of \(V\) directly.

At Keplerian shear with nominal coefficients, \(V=\mathcal V\) of Eq.~\eqref{eq:orig69}. When \(\nu=0\), both traces in the redistribution product are nonnegative and \(Q\le(\sqrt{21}/2)\sqrt V\). Hence
\[
 \dot V\ge-\frac{\sqrt2\,21^{1/4}(C_1+C_2)}{L}V^{5/4},\qquad
 \frac{\dd}{\dd t}V^{-1/4}\le
 \frac{21^{1/4}(C_1+C_2)}{2\sqrt2 L}.
\]
For \(V_0>0\) integration and \(k\ge\sqrt V/4\) give the lower bound in Section~\ref{sec:lyapunov}, which also precludes finite-time extinction. Together with Eq.~\eqref{eq:go-energy-envelope} it gives \(0<\liminf_{t\to\infty}t^2k(t)\le\limsup_{t\to\infty}t^2k(t)<\infty\). For any \(D>C_2/(6C_1)\) the inequalities \(Q\le\|H^{-1}\|_F\sqrt V\), \(\sqrt V\le\lambda_{\max}(H)Q\) and \(\dot V\ge-2(C_1+C_2)hV\) give the lower comparison at zero viscosity. This last comparison also holds at equality. At a strict margin Eq.~\eqref{eq:go-general-margin} supplies the upper comparison, giving the same two-sided \(t^{-2}\) order on both rotation branches.
\subsubsection{Limiting energy, normalized stress and shear work}\label{sec:go-limits-review}
Let $S,L,C_1,C_2>0$ be constant, $\nu=0$, and let the initial stress be finite, positive semidefinite and nonzero. Write $Q=\operatorname{tr} R=2k$, $h=\sqrt Q/L$, $D=\chi(\chi-1)>0$, and $\delta=C_1-C_2/(6D)$. Use the disk coordinates of this paper. For $\delta\ge0$ put
\[
 m=\sqrt{\chi/(\chi-1)},\quad H=\operatorname{diag}(m^{-1},m,1),\quad
 \kappa=3+\frac1{2D},\quad c=C_2/3 .
\]
The normalized stress tends to $(I+H^{-2})/\operatorname{tr}(I+H^{-2})$. The energy satisfies
\begin{align*}
 \delta>0:\quad & t^2 k(t)\longrightarrow 2L^2/\delta^2,\\
 \delta=0:\quad &t^{2/3}k(t)\longrightarrow
 \tfrac12(3\Lambda/2)^{-2/3},\qquad
 \Lambda=\frac{(6D+1)^2 C_2^3}{864 S^2 D^4 L^3}.
\end{align*}
If $c\kappa>\delta/2$, including all $\delta\ge0$ at the nominal coefficients, then $R_{xy}/(hQ)\to C_2/(12SD)$ and $P/\varepsilon\to C_2/(6C_1D)$. The physical budgets are $P=SR_{xy}$ and $\varepsilon=C_1hk$. At Kepler, with $(C_1,C_2)=(0.412,0.6)$, the three limits are $57.1935\,L^2$ (rounded), $\operatorname{diag}(20,5,8)/33$ and $225/412$ for $t^2k$, normalized stress and $P/\varepsilon$, respectively. At the equality boundary these coefficients give $0.66503656\, L^2 S^{4/3}$ for $t^{2/3}k$.

\paragraph{Reduction to a scalar amplitude and a forced planar rotation}
Appendix~\ref{sec:go-boundary-extension} supplies global existence, realizability and $Q(t)\to0$ for $\delta\ge0$, including equality by LaSalle. In $Y=H^{1/2}RH^{1/2}$ the rapid term is $JY-YJ$, where $J_{12}=-J_{21}=S\chi/m$ and all other entries vanish. The dissipative terms are $-b hY+c hQH$, $b=C_1+C_2$. Put
\[
 \ell=m+m^{-1},\quad g=(m^{-1}-m)/2,\quad \Omega_{\!p}=2S\chi/m.
\]
Here $\Omega_{\!p}$ is the signed rotation frequency of the planar stress in this derivation. A prime denotes $d/dt$. For any $t_0>0$ define
\[
 \beta=Y_{zz},\quad u=\sqrt\beta/L,\quad A=(Y_{xx}+Y_{yy})/\beta,\quad
 z=\big[(Y_{xx}-Y_{yy})/2+iY_{xy}\big]/\beta .
\]
Indeed $\beta'=-bh\beta+chQ$, so $\beta>0$ for $t>0$. Nonzero stress persists at finite time since $V=\operatorname{tr}(Y^2)$ obeys $V'\ge-2bhV$ on the realizable cone. The positive source therefore also covers singular initial stresses.

\paragraph{Exact normalized equations}
Writing $q=Q/\beta=1+\ell A/2-2g\operatorname{Re} z$ gives $h=u\sqrt q$ and
\begin{align}
 A' &= u c q^{3/2}(\ell-A),&
 u'&=u^2 E(q), & E(q)&=\tfrac12\sqrt q\,(-b+cq),\label{eq:go-limit-slow}\\
 z' &=-i\Omega_{\!p} z+u c q^{3/2}(g-z).\label{eq:go-limit-spin}
\end{align}
For $v=(Y_{xz},Y_{yz})/\beta$, the rapid term rotates $v$ and
$(|v|)'=-u c q^{3/2}|v|$. The first equation confines $A$ between $A(t_0)$ and $\ell$. Positivity gives $|z|\le A/2$ and $1\le q\le 1+\max(m,m^{-1})A$. Thus $q$ stays in a compact positive interval. We have $u\to0$ and $\int_{t_0}^\infty u\,dt=\infty$. Indeed $V\to0$ and $V'\ge-2bhV$ imply $\int h\,dt=\infty$, and $u=h/\sqrt q$. Integration now gives $A\to\ell$ and $v\to0$.

\paragraph{Estimate for the forced planar component}
We give an approximate solution of (\ref{eq:go-limit-spin}) through order $u^2$, with a residual of order $u^3$. All estimates below are uniform for $A$ in its compact interval at sufficiently late times. Define the real functions
\[
 q_0=1+\ell A/2,\qquad d_0=cq_0^{3/2},\qquad
 a_0=d_0(\ell-A),\qquad E_0=E(q_0).
\]
Define the complex functions and approximation
\begin{equation}
 F(A)=\frac{d_0g}{i\Omega_{\!p}},\qquad
 B(A)=\frac{-d_0 F-E_0F-a_0 F_A}{i\Omega_{\!p}},\qquad
 Z(A,u)=u F(A)+u^2 B(A).
 \label{eq:go-limit-graph}
\end{equation}
$F$ is purely imaginary and $B$ is real. With $q_Z=q_0-2g\operatorname{Re} Z=q_0+O(u^2)$, evaluate the derivatives of $Z$ using (\ref{eq:go-limit-slow}) with $q=q_Z$. Its time derivative at this graph is $u^2(E_0 F+a_0 F_A)+O(u^3)$. The right side of (\ref{eq:go-limit-spin}) on the graph has zero order-$u$ term and order-$u^2$ term $-i\Omega_{\!p} B-d_0F$. These terms agree by (\ref{eq:go-limit-graph}).

Put $w=z-Z(A,u)$ along the actual solution. Using $q$ instead of $q_Z$ in the time derivative of $Z$ changes it by $O(u^2|w|)$, since $q-q_Z=-2g\operatorname{Re} w$. Subtraction of (\ref{eq:go-limit-spin}) on the two states gives the damping term $-ucq^{3/2}w$ and the term
\[
 uc(q^{3/2}-q_Z^{3/2})(g-Z).
\]
The part proportional to $g$ has nonpositive radial projection, since
$g\operatorname{Re} w(q^{3/2}-q_Z^{3/2})\le0$. The part proportional to $Z$ has magnitude $O(u^2|w|)$. The rapid rotation has zero radial projection. Taking an upper right derivative of the norm therefore gives
\begin{equation}
 D^+|w|\le -u\big(cq^{3/2}-C u\big)|w|+C u^3 .
 \label{eq:go-limit-err}
\end{equation}
This inequality includes $w=0$ by the upper right derivative there.

\paragraph{Stress shape, strict energy limit and shear production}
In the time variable $\sigma=\int_{t_0}^t u(s)\,ds\to\infty$, (\ref{eq:go-limit-err}) bounds $|w|$ by a scalar linear inequality with eventually positive damping bounded below and forcing $O(u^2)\to0$. Integration gives $w\to0$, hence $z\to0$. This establishes
\[
 q\to\kappa=1+\ell^2/2,\qquad
 Y/\beta\longrightarrow\operatorname{diag}(\ell/2,\ell/2,1).
\]
Transforming back gives the claimed normalized stress. Since $b-c\kappa=\delta$, (\ref{eq:go-limit-slow}) gives $(1/u)'\to \sqrt\kappa\,\delta/2$. When $\delta>0$, integration and $2k=L^2u^2q$ give $t^2 k\to2L^2/\delta^2$. This energy limit needs only $w=o(1)$.

For the production limit and the equality rate we need the first nonzero planar component. Dividing (\ref{eq:go-limit-err}) by $u$ and differentiating the denominator gives
\[
 D^+(|w|/u)\le-u\big[cq^{3/2}+E(q)-C u\big](|w|/u)+C u^2.
\]
The bracket tends to $\sqrt\kappa(c\kappa-\delta/2)$. When this is positive the same integration in $\sigma$ gives $w/u\to0$. For the nominal coefficients $c\kappa\ge C_2=0.6$ and $\delta/2\le C_1/2=0.206$. Thus
\[
 z=uF(\ell)+o(u),\qquad
 \frac{R_{xy}}{hQ}\longrightarrow-\frac{cg}{\Omega_{\!p}}
 =\frac{C_2}{12 S D}.
\]
Here $R_{xy}=Y_{xy}=\beta\operatorname{Im} z$ and $-g/\Omega_{\!p}=1/(4SD)$ on either side of the centrifugal interval. The positive $P/\varepsilon$ limit in the statement follows from the physical energy budget.

\paragraph{Equality rate from the exact remaining loss}
At $\delta=0$, $E(q)\to0$. The equations for $|A-\ell|$ and $|v|$ have the same damping coefficient $ucq^{3/2}$. After division by $u$ the damping in $\sigma$ tends to $c\kappa^{3/2}>0$. Thus $A-\ell=o(u)$ and $v=o(u)$. Also $\operatorname{Re} z=o(u)$ and $\operatorname{Im} z/u\to\operatorname{Im} F(\ell)$. Write $\mathcal D=\kappa V-\operatorname{tr}(HY)\operatorname{tr}(H^{-1}Y)$. Direct expansion gives the exact identity
\[
 \frac{\mathcal D}{\beta^2}
 =\frac{(A-\ell)^2}{2}
 +2\kappa(|z|^2+|v|^2)+4g^2(\operatorname{Re} z)^2 .
\]
As $V/\beta^2\to\kappa$, it follows that $\mathcal D/V\sim2u^2|F(\ell)|^2$, where $|F(\ell)|^2=c^2g^2\kappa^3/\Omega_{\!p}^2>0$. At equality the exact dissipation identity gives $V'/V=-2 c h\mathcal D/V$. Set $U=\sqrt{\kappa V}\sim Q$. Since $u^2\sim h^2/\kappa$, we obtain
\[
 U'/U\sim-2c^3 g^2\kappa^2 h^3/\Omega_{\!p}^2,\qquad
 (U^{-3/2})'\longrightarrow\tfrac32\Lambda .
\]
Integration gives the stated constant for $k\sim U/2$. Passing through the monotone quantity $V$ justifies the rate without differentiating an asymptotic equivalence for the physical energy.

\subsection{Normalized equilibria in the Garaud and Ogilvie (2005) closure}
\label{sec:go-normalized-comparison}

The two analyses answer different questions because the closures evolve
different scale variables. This can be seen by applying the normalized-state
calculation of Section~\ref{sec:shear-transition-comparison} to the
Garaud and Ogilvie (2005) equations themselves. For $Q>0$, set
$r=R/Q$, $\zeta=\sqrt Q/(SL)$, $p=2r_{xy}$ and use a prime for
$d/d(St)$. At a general rotation ratio,
$\overline{\mathsf A}=\mathsf A/S$ has entries
$\overline A_{12}=\chi$ and $\overline A_{21}=1-\chi$.
Normalization of the physical stress equation gives exactly
\begin{align}
 r'&=\overline{\mathsf A}r+r\overline{\mathsf A}^{T}
             -p r-C_2\zeta(r-\mathsf I/3),\nonumber\\
 \zeta'&=\tfrac12\zeta g_{\rm G},\qquad
 g_{\rm G}=\frac{d\log k}{d(St)}=p-C_1\zeta-\frac{\gamma_\nu}{S}.
 \label{eq:go-normalized-system}
\end{align}
The scale rate is tied to the energy: $Q=S^2L^2\zeta^2$.
Consequently a joint equilibrium of normalized shape and positive scale
rate requires $g_{\rm G}=0$. The normalization is valid, but it cannot
produce a growing solution with both $r$ and $\zeta$ stationary at fixed
$L$. By contrast, the Kassinos (2026) scale frequency $\omega$ is an independent
state variable. Its equilibrium can coexist with $g>0$, as in
Eq.~\eqref{eq:orig61}, while the radial population
translates in scale.

At $\nu=0$, solving Eq.~\eqref{eq:go-normalized-system} for the
nonzero equilibrium recovers the published result
\citep[][Section~3.1]{Garaud2005}. With $C_\Sigma=C_1+C_2$,
\begin{align}
 r_{xx}&=\frac{C_2/3+\chi C_1}{C_\Sigma},\qquad
 r_{yy}=\frac{C_2/3+(1-\chi)C_1}{C_\Sigma},\qquad
 r_{zz}=\frac{C_2}{3C_\Sigma},\nonumber\\
 r_{xy}&=\frac{C_1\zeta}{2},\qquad r_{xz}=r_{yz}=0,\qquad
 \zeta^2=\frac{4}{C_\Sigma^2}
       \left[\frac{C_2}{6C_1}-\chi(\chi-1)\right].
 \label{eq:go-normalized-equilibrium}
\end{align}
On the $\chi>1$ side this family reaches zero energy at
\begin{equation}
 \chi_{\rm G}=\frac{1+\sqrt{1+2C_2/(3C_1)}}{2}
       \simeq1.201939,
 \qquad \frac{S}{\Omega}=\frac{2}{\chi_{\rm G}}\simeq1.663978.
 \label{eq:go-equilibrium-endpoint}
\end{equation}
This is the nominal-coefficient, zero-viscosity fixed-point boundary
of that closure, not the $\chi=1$ endpoint of the studied Kassinos
growing families. Keplerian shear lies beyond it, where the expression
for $\zeta^2$ is negative. The explicit decay proof above supplies the
stronger conclusion that time-dependent maintenance is also impossible
at and beyond this boundary, including Keplerian shear (Appendix~\ref{sec:go-boundary-extension}). At $\zeta=0$, finite fixed $L$ forces $Q=0$; the normalized
tensor is then only a limiting shape, not a nonzero-energy state.

\subsection{What the Lyapunov argument establishes for the Kassinos and Reynolds (1995) reconstruction}
\label{sec:kr1995-lyapunov}

The Kassinos and Reynolds (1995) reconstruction provides a useful distinction between a failed
decay proof and a result that is weaker than global decay. A simple
realizable state has decreasing energy but an increasing value of the
weighted stress norm, under either slow-reorientation convention. That
rules out the same norm as a global Lyapunov function for this closure.
The scale equations nevertheless supply another monotone quantity.
Following what that quantity measures shows both the states it excludes
and why it does not force the energy to vanish. Throughout this
calculation we retain the specified equations, coefficients and source
interpretations of Appendix~\ref{app:1995-specification}.

\paragraph{Testing the same physical stress norm.}
We use the comparison coordinates $U_1=Sx_2$ of
Section~\ref{sec:kr1995-method}, related to the disk coordinates by
$(x_1,x_2,x_3)=(y,-x,z)$. In this subsection, $R$ and $r=R/(2k)$
are expressed in those comparison coordinates. The same physical
functional in Eq.~\eqref{eq:go-lyapunov} then reads
\begin{equation}
 \mathcal V=\operatorname{tr}(\mathsf H_{\rm c}R\mathsf H_{\rm c}R),
 \qquad \mathsf H_{\rm c}=\operatorname{diag}(2,1/2,1).
 \label{eq:kr1995-test-norm}
\end{equation}
Its bounds in terms of $k^2$ remain those of
Eq.~\eqref{eq:go-energy-norm-equivalence}; the coordinate change does
not alter what it measures. Let $Q=2k$, $K=k/k_0$,
$e=\varepsilon/(Sk)$, $p=P/(Sk)=-2r_{12}$, and let a prime denote
$d/ds$ with $s=St$. Here $\mathsf A$ is the Kassinos and Reynolds (1995) eddy-axis tensor,
as in Section~\ref{sec:kr1995-method}, rather than the rapid velocity
operator used above.

The stress changes because both the structural variables and the energy
amplitude evolve. Differentiating the full constitutive relation
\eqref{eq:kr1995-main-stress}, with the rotation generator $L$ and
signed correlation $b$ defined there, gives
\begin{align}
 r'&=\frac{3\phi-1}{2}\mathsf A'
       +\frac{3\mathsf A-I}{2}\phi'
       +\frac{b'}2[L,\mathsf A]+\frac b2[L,\mathsf A'],\nonumber\\
 \frac{R'}{Q}&=r'+(p-e)r,\qquad
 \frac{\dot{\mathcal V}}{S Q^2}
 =2\operatorname{tr}\!\left\{
 \mathsf H_{\rm c}r\mathsf H_{\rm c}[r'+(p-e)r]\right\}.
 \label{eq:kr1995-norm-chain-rule}
\end{align}
The $(p-e)r$ term is essential: a calculation using only normalized
structure would omit the changing physical energy and would test a
different quantity.

The failure can first be seen in a diagonal stress, for which the
calculation involves only three physical stress derivatives. At
Keplerian shear, $\chi=4/3$, use units with $S=k=1$ at the test instant:
\begin{equation}
 \mathsf A=\operatorname{diag}(1,0,0),\qquad
 \phi=\frac1{20},\quad b=0,\quad e=\frac1{100},\qquad
 R=\operatorname{diag}\!\left(\frac1{10},\frac{19}{20},\frac{19}{20}\right).
 \label{eq:kr1995-diagonal-witness}
\end{equation}
The stress is positive definite even though the eddy-axis tensor is
rank one. This example uses the specified exact rank-one fourth-moment
extension. Since $R_{12}=0$, production is zero and $k'=-1/100<0$.
The full structural equations, including the physical amplitude term
in Eq.~\eqref{eq:kr1995-norm-chain-rule}, give
\begin{equation}
 (R'_{11},R'_{22},R'_{33})=(-0.1562,\;0.0681,\;0.0681).
 \label{eq:kr1995-diagonal-stress-rates}
\end{equation}
Their sum is $-0.02$, reproducing $2k'$. For a diagonal stress,
Eq.~\eqref{eq:kr1995-test-norm} gives
$\mathcal V=4R_{11}^2+R_{22}^2/4+R_{33}^2$, so direct differentiation
at this instant yields
\begin{align}
 \mathcal V&=\frac{1869}{1600},\nonumber\\
 \mathcal V'&=8R_{11}R'_{11}+\frac12R_{22}R'_{22}+2R_{33}R'_{33}
 =\frac{14711}{400000}=0.0367775>0.
 \label{eq:kr1995-diagonal-norm-rate}
\end{align}
The two slow-reorientation directions give exactly the same result
here. Reversing the direction changes $R'_{12}$ but leaves the diagonal
derivatives unchanged. Because $R_{12}=0$, the corresponding contribution
$4R_{12}R'_{12}$ to $\mathcal V'$ vanishes. Thus energy decreases while
the weighted norm increases under either convention.

A second counterexample shows that this failure does not depend on the
rank-one extension. Its eddy-axis tensor lies in the structural interior.
At the same Keplerian shear, consider the state
\begin{equation}
 \mathsf A=\begin{pmatrix}
 2/5&-1/10&0\\-1/10&3/10&0\\0&0&3/10
 \end{pmatrix},\qquad
 \phi=\frac15,\quad b=0,\quad e=\frac1{100}.
 \label{eq:kr1995-norm-witness}
\end{equation}
The constitutive relation gives
\begin{equation}
 r=\begin{pmatrix}
 8/25&1/50&0\\1/50&17/50&0\\0&0&17/50
 \end{pmatrix},\qquad
 \frac{\mathcal V}{Q^2}=\frac{5549}{10000}.
 \label{eq:kr1995-witness-stress}
\end{equation}
Both tensors are strictly positive definite with trace one, and the
correlation bound is strict: $b^2<2\phi(1-\phi)$. Dissipation is
positive, the fourth-moment closure is evaluated in its regular interior,
and the absolute vorticity is nonzero. Thus no rank-one limit or
undefined organizing direction is involved. The physical energy is
decreasing, since $p=-1/25$ and $(\log k)'=p-e=-1/20$.
Nevertheless, substitution into the unchanged equations gives
\begin{equation}
 \frac{\dot{\mathcal V}}{S Q^2}\simeq
 \begin{cases}
 0.0215048461>0,&\text{absolute-vorticity baseline},\\
 0.0208244461>0,&\text{strain-axis-relative sensitivity}.
 \end{cases}
 \label{eq:kr1995-positive-norm-rate}
\end{equation}
Exact algebra verifies both signs; independent reduced and full-tensor
implementations agree to roundoff. The state is a pointwise test of the
vector field.

The failure is already present in the rapid structural response.
At this state, the rapid structural terms together with the amplitude
change due to production contribute $0.0325389429$ to
$\dot{\mathcal V}/(S Q^2)$. Its contribution therefore remains positive
as $e$ tends to zero. The rapid stress response does not reduce to the
epicyclic matrix operator whose contribution cancels in our proof
for the Garaud and Ogilvie (2005) closure. Reversing the slow organizing direction changes
the derivative but does not restore that cancellation. The existing
relative-sensitivity history also exhibits increases of this norm
over sampled intervals from $St=11$ to $75$; a direct evaluation at its
saved state $St=26.6$ gives $d\log\mathcal V/ds\simeq0.0135728>0$.
Thus failure of this norm is consistent with the observed transient,
without contradicting the subsequent decay. It excludes this particular
Lyapunov construction, not a different decay argument.

\paragraph{A monotone quantity supplied by the scale equations.}
Failure of the stress norm does not exhaust the information in the
closure. The Kassinos and Reynolds (1995) closure also evolves dissipation independently, so its
relation to energy can constrain the trajectory. For $k>0$ and
$\varepsilon>0$, with the specified
$C_s=3$, $C_0=11/6$ and $C_\Omega=0.01$, the full scale equations are
\begin{align}
 (\log K)'&=p-e,\nonumber\\
 (\log e)'&=\frac12p-\frac56e-C_\Omega\widehat\omega,
 \qquad
 \widehat\omega=\frac{|\chi-1|}{2}\sqrt{1-A_{33}}\geq0.
 \label{eq:kr1995-lyapunov-scales}
\end{align}
The nonnegative rotation contraction is the one declared in the
specification. It uses the normalized eddy-axis tensor:
$\mathsf A\succeq0$ and $\operatorname{tr}\mathsf A=1$ ensure
$0\leq A_{33}\leq1$.

To see which combination of scales can be monotone, write the same
equations in terms of physical dissipation. Since $\varepsilon=Ske$,
\begin{equation}
 (\log k)'=p-e,\qquad
 (\log\varepsilon)'=\frac32p-\frac{11}{6}e-C_\Omega\widehat\omega.
 \label{eq:kr1995-physical-scale-equations}
\end{equation}
The production coefficient is $C_s/2=3/2$, with the factor of two
coming from the normalization $r=R/(2k)$. Production may have either
sign, but it disappears from the following combination:
\begin{align}
 \left(\log\frac{\varepsilon}{k^{3/2}}\right)'
 &=\left(\frac32p-\frac{11}{6}e-C_\Omega\widehat\omega\right)
       -\frac32(p-e)\nonumber\\
 &=-\frac13e-C_\Omega\widehat\omega.
 \label{eq:kr1995-explicit-production-cancellation}
\end{align}
This cancellation identifies the ratio whose decrease is independent
of the instantaneous shear work. In normalized variables it gives
the positive quantity
\begin{equation}
 \mathcal J=\frac{e}{\sqrt K}
 =\frac{\sqrt{k_0}}{S}\frac{\varepsilon}{k^{3/2}},
 \qquad
 (\log\mathcal J)'=-\frac e3-C_\Omega\widehat\omega\leq0.
 \label{eq:kr1995-monotone-scale}
\end{equation}
Its decrease is strict when $k>0$ and $\varepsilon>0$. This identity
holds for both slow-reorientation treatments: changing their direction
alters the structural trajectory, but neither the cancellation of
production nor the nonnegative sign of the rotation contraction.
It also holds at other rotation ratios within the specified planar-shear
model, so it is not by itself a criterion specific to Keplerian shear.

The identity has a direct scale interpretation. Define the effective
dissipation length $\ell_\varepsilon=k^{3/2}/\varepsilon$. This
quantity has dimensions of length and is defined algebraically from
the two evolving scales. Identifying it with a separately measured
spectral integral scale would require an additional argument.
Equation~\eqref{eq:kr1995-monotone-scale} gives
\begin{equation}
 (\log\ell_\varepsilon)'=\frac e3+C_\Omega\widehat\omega\geq0.
 \label{eq:kr1995-growing-length}
\end{equation}
Returning to physical time makes the growth especially transparent:
\begin{equation}
 \dot\ell_\varepsilon
 =S\ell_\varepsilon\left(\frac e3+C_\Omega\widehat\omega\right)
 =\frac{\sqrt{k}}3+C_\Omega S\widehat\omega\,\ell_\varepsilon>0
 \quad(k,\varepsilon>0).
 \label{eq:kr1995-length-physical-rate}
\end{equation}
The identity thus records a growing effective length. Equivalently,
the coefficient $\varepsilon/k^{3/2}=1/\ell_\varepsilon$ decreases.
Neither statement fixes the energy amplitude. This is the distinction
needed to interpret the restrictions on the full dynamics.

\paragraph{Excluding steady and exactly periodic dissipative states.}
Two consequences follow without solving for the structural trajectory.
A full equilibrium with $k>0$ and $\varepsilon>0$ would require
$p=e$ from the energy budget. But then
$(\log e)'=-e/3-C_\Omega\widehat\omega<0$, so the dissipation scale
cannot be stationary. Positive production balancing positive dissipation
therefore cannot define a full steady state of this reconstruction.

An exact periodic orbit of the full state with positive dissipation is
also impossible. If its period in $s$ were $T>0$, periodicity would
return both $k$ and $\varepsilon$, and hence $\mathcal J$, to their
initial values. Integrating Eq.~\eqref{eq:kr1995-monotone-scale}
instead gives
\begin{equation}
 \log\frac{\mathcal J(s+T)}{\mathcal J(s)}
 =-\int_s^{s+T}\left[\frac{e(\sigma)}3
          +C_\Omega\widehat\omega(\sigma)\right]\dd\sigma<0.
 \label{eq:kr1995-no-dissipative-cycle}
\end{equation}
This contradicts recurrence of the full state. The result concerns
dimensional equilibria and full-state periodic orbits. It does not
contradict the growing families with equilibrated normalized structure
in Section~\ref{sec:shear-transition-comparison}. Indeed, stationarity
of $e>0$ in Eq.~\eqref{eq:kr1995-lyapunov-scales} gives
$g=p-e=2e/3+2C_\Omega\widehat\omega>0$. On those branches $k$ grows
while $e$ is stationary, so $\varepsilon=Ske$ grows with $k$ but
$\varepsilon/k^{3/2}=Se/\sqrt{k}$ and $\mathcal J=e/\sqrt K$ decrease.

\subsubsection{Bounded energy and pointwise dissipation}\label{sec:bounded-1995}
Section~\ref{sec:kr1995_partial} shows that the integrated loss is at most \(3M\log[1+\sqrt M\,T/(3\ell_0)]\) on a global solution with \(0<k\le M\), \(\varepsilon>0\) and nonnegative rotation contraction. If the stress is realizable throughout, instantaneous dissipation also tends to zero. To see this let \(F(t)=\int_0^t\sqrt{k}\,\dd t'\). If \(F(t)\to\infty\), then \(\ell_\varepsilon\ge\ell_0+F(t)/3\to\infty\), so \(\varepsilon\le M^{3/2}/\ell_\varepsilon\to0\). If \(F(\infty)<\infty\), the realizability bound \(|R_{xy}|\le k\) gives \(\dot k\le Sk\). Each excursion to \(k(t)\ge h>0\) then has \(k(u)\ge h e^{-S\Delta}\) over the preceding interval of any fixed length \(\Delta>0\). Excursions at arbitrarily late times would supply infinitely many disjoint such intervals and force \(F(\infty)=\infty\). Thus \(k\to0\) in the finite-\(F\) case, and \(\varepsilon\le k^{3/2}/\ell_0\to0\). Only this pointwise corollary uses the stress bound.

\subsubsection{Why the energy limit remains open}
The step that completed our decay argument for the Garaud and Ogilvie (2005) closure is still missing.
There, the decreasing stress norm bounds $k^2$, and fixed $L$ ties
the damping rate to the energy. Here $\mathcal J$ can be arbitrarily
small at any fixed nonzero energy if dissipation is small. Its
continuous extension is zero for $\varepsilon=0$ at every $k>0$.
Consequently its decrease, even if continued to zero, supplies no
upper envelope forcing $k\to0$.

An explicit scalar example shows the missing implication. For this
illustration only, prescribe $k(t)=k_\ast>0$, $P(t)=\varepsilon(t)$
and constant $\widehat\omega\geq0$. These are prescribed histories
for testing the scale equations, not a constructed solution of the
complete structural system. The energy budget is satisfied exactly,
and the physical dissipation equation becomes
\begin{equation}
 \dot\varepsilon=-\frac{\varepsilon^2}{3k_\ast}-c\varepsilon,
 \qquad c=C_\Omega S\widehat\omega\geq0.
 \label{eq:kr1995-constant-energy-scale-ode}
\end{equation}
For $\varepsilon(0)=\varepsilon_0>0$, its exact solutions are
\begin{equation}
 \varepsilon(t)=
 \begin{cases}
 \displaystyle
 \frac{\varepsilon_0\exp(-ct)}
 {1+\dfrac{\varepsilon_0}{3k_\ast c}[1-\exp(-ct)]},&c>0,\\[1.2em]
 \displaystyle
 \frac{\varepsilon_0}{1+\varepsilon_0t/(3k_\ast)},&c=0.
 \end{cases}
 \label{eq:kr1995-constant-energy-scale-solutions}
\end{equation}
Both tend to zero while the prescribed energy stays at $k_\ast$.
Thus the monotone ratio can approach zero through decreasing
dissipation alone. The structural equations must still determine
whether the required production history $P(t)=\varepsilon(t)$ is
possible; these scalar solutions do not establish such a trajectory.

The comparison with the Garaud and Ogilvie (2005) closure identifies the extra ingredient
that closed its proof. At zero explicit molecular viscosity, its
modeled turbulent dissipation obeys
\begin{equation}
 \varepsilon_{\rm GO}=\frac{\sqrt2 C_1}{L}k^{3/2},
 \qquad
 \frac{\varepsilon_{\rm GO}}{k^{3/2}}
 =\frac{\sqrt2 C_1}{L}>0.
 \label{eq:kr1995-go-fixed-loss-coefficient}
\end{equation}
That coefficient is fixed. If $k\geq k_{\min}>0$, then
$\varepsilon_{\rm GO}/k\geq\sqrt2 C_1\sqrt{k_{\min}}/L>0$.
Together with the sum-of-squares estimate, this link between damping
and energy supplies the explicit decay envelope in
Eq.~\eqref{eq:go-energy-envelope}.

In the Kassinos and Reynolds (1995) reconstruction, growth of $\ell_\varepsilon$ instead allows
the loss rate
$\varepsilon/k=\sqrt{k}/\ell_\varepsilon$ to become small without
requiring small energy. The scale identity supplies no fixed-length
lower bound on damping. An energy signal could therefore retain
motion while the dissipation and $\mathcal J$ drift toward zero,
without being an exact periodic orbit of the full state. Such behavior
is not established here; it is simply not excluded by this identity.
Nor does the failed stress-norm test establish a nondecaying solution
of the Kassinos and Reynolds (1995) closure.

\subsection{Why the global proof does not transfer to the Kassinos (2026) closure}
\label{sec:go-rc-proof-obstruction}

We also apply the stress functional in Eq.~\eqref{eq:go-lyapunov} to
the unchanged Kassinos (2026) equations. Two separate obstructions must be
distinguished: a counterexample to that particular decreasing norm,
and a counterexample to an all-states decay theorem on the closed
Kassinos (2026) state space.

First, the Kassinos (2026) rapid pressure response depends on packet structure.
Its total-stress evolution is not simply the matrix product
$\mathsf A R+R\mathsf A^T$ that the epicyclic transformation cancels
in the Garaud and Ogilvie (2005) norm. An explicit test uses the paired family
of Section~\ref{sec:shear-transition-comparison}, at $\chi=4/3$.
At an instant with trace $Q_0$, its stress in the radial--azimuthal
coordinates used here is
\begin{equation}
 R=Q_0\begin{pmatrix}b/2&c/\sqrt2&0\\
                     c/\sqrt2&a&0\\0&0&b/2\end{pmatrix},
 \qquad b=1-a.
 \label{eq:rc-go-test-stress}
\end{equation}
This is the right-angle rotation of the paired construction in
Appendix~\ref{app:shear-positive-control}. Differentiating the
\emph{physical} stress, including its changing amplitude, gives at
$\omega=0$
\begin{equation}
 \frac{1}{S Q_0^2}\frac{d\mathcal V}{dt}
       =\frac{c}{\sqrt2}\left(1-\frac{11a}{3}\right).
 \label{eq:rc-go-test-rapid}
\end{equation}
The right-hand side is positive, for example, at $a=1/5$, $c=1/10$.
This failure persists at positive frequency: with the same shape and
scale frequency $\omega=1/100$, the full nonlinear equations give
$\dot{\mathcal V}/(S Q_0^2)\simeq0.0148261521>0$.
The transverse covariance is positive definite,
$ab-c^2=3/20$, and all rapid and nonlinear terms are retained.
Exact algebra and a pointwise evaluation of the full packet equations
agree to roundoff. This is a test state, not an additional trajectory
or a new equilibrium. It disproves monotonicity of this functional;
it does not disprove decay after transient amplification or exclude
a different Lyapunov function.

Second, the Kassinos (2026) equations allow the modeled loss frequency to vanish
while the energy stays nonzero. The neutral family already found in
Section~\ref{sec:shear-transition-comparison} gives, at Keplerian shear,
\begin{equation}
 a=\frac15,\qquad b=\frac45,\qquad c=\omega=0,
 \qquad R=Q_0\operatorname{diag}(2/5,1/5,2/5),\quad Q_0>0.
 \label{eq:rc-nonzero-neutral-obstruction}
\end{equation}
Set every occupied band to this paired shape and every scale frequency
to zero. The zero-total-loss allocation uses the continuous extension
specified in Appendix~\ref{sec:rc-allocation-domain}, assigning zero loss
to every band when the global loss vanishes.
Direct substitution makes the packet orientations,
covariances, frequencies and radial scales stationary, with
$P=\varepsilon=0$. Any positive amplitude $Q_0$ is allowed.
These are boundary states of the closure with zero modeled loss, not
states with sustained positive production balancing dissipation.
Appendix~\ref{app:radial-exclusion} excludes ordinary dissipative packet equilibria throughout the regular domain. Whether the initially dissipating isotropic populations lose all their energy remains open. Their computed declines remain finite-horizon evidence.
\section{Supporting checks for the analytical branches}
\label{app:branch-details}

Section~\ref{sec:shear-transition-comparison} gives the endpoint derivations,
the rescaling of the Kassinos (2026) equations, and the comparison in
Table~\ref{tab:orig2}. The following guide identifies the supporting
calculations used to check those results.

\paragraph{The Kassinos and Reynolds (1995) reconstruction.}
The direction and scale balances are Eqs.~\eqref{eq:orig54}
and~\eqref{eq:orig55}. Appendix~\ref{app:shear-transition}
records their connection to the continued growing family, the exploratory
coefficient check, and the unresolved historical endpoint discrepancy.
Appendix~\ref{app:1995-local-realizability} supplies the stationary
Jacobian blocks and the covariance expansion used to establish local existence
and realizability. Its jetal fraction $\phi$ is the $\varphi$ of the main
text. These calculations concern the specified absolute-vorticity family;
they do not assign an endpoint to the strain-axis-relative sensitivity.

\paragraph{The Kassinos (2026) paired reduction.}
Appendix~\ref{app:shear-positive-control} specifies the packet directions,
conditional covariances and exact reduced evolution, including the absolute
value in the randomization rate. Setting its tilt to $\delta=\pi/4$ and
evaluating the structural maps in Appendix~\ref{sec:rciprm} yields
Eq.~\eqref{eq:orig59}. The frequency balance and covariance
elimination give Eqs.~\eqref{eq:orig60}
and~\eqref{eq:orig61}; Section~\ref{sec:branches}
reports the substitution residuals for the saved branch states.
Table~\ref{tab:app-shear-similarity} and its following stability analysis
provide the finite-amplitude controls and distinguish stability within
the reduction from saddle behavior in full packet space.
The zero-frequency construction uses the zero-loss allocation in
Appendix~\ref{sec:rc-allocation-domain}; its implications for global decay
are treated in Appendix~\ref{sec:go-rc-proof-obstruction}.

\paragraph{The full-population comparison.}
Appendix~\ref{app:full-shear-threshold} gives the initial states, angular
and radial grids, energy-averaging windows, refinement tests and stopping
rules for the independent numerical bracket. The segment acceptance checks
are in Appendix~\ref{app:numerical-details}. These integrations do not
impose the paired-family restriction. Their finite-horizon scope and
comparison with the analytical endpoint are stated in
Section~\ref{sec:shear-transition-comparison}; no additional asymptotic
threshold is inferred here.
\section{Energy budgets and the late state of the initially isotropic populations in the Kassinos (2026) closure}
\label{app:late-state-review}

\subsection{Physical work and dissipation before the slow tail}
Write \(s=St\), \(E=k/k_0\) (recovered from the saved \(\log(k/k_0)\)), \(p=P/(Sk)\) and \(e=\varepsilon/(Sk)\).
The physical budget is \(E(s)-1=W(s)-\mathcal L(s)\), with
\(W=\int_0^s E p\,\dd s'\) and \(\mathcal L=\int_0^s E e\,\dd s'\), where the integrands are evaluated at \(s'\).
We applied the trapezoidal rule to the saved samples, multiplying by the energy at each sample before integration. Positive and negative work use the positive and negative parts of the sampled \(E p\).
\begin{center}\small
\begin{tabular}{@{}lrr@{}}\toprule
Quantity & 2,816 rays & 6,336 rays\\\midrule
\(E(20)\) & 0.040906 & 0.040998\\
\(E(400)\) & 0.001398 & 0.001822\\
Modeled dissipation \(\mathcal L(400)\) & 1.1041 & 1.1023\\
Net shear work \(W(400)\) & \(+0.1036\) & \(+0.1022\)\\
Positive shear work & \(+0.20052\) & \(+0.19746\)\\
Negative shear work & \(-0.09692\) & \(-0.09525\)\\
\(1+W(400)-\mathcal L(400)-E(400)\) & \(-0.001918\) & \(-0.001916\)\\\bottomrule
\end{tabular}
\end{center}
Net shear work supplies the energy dissipated in excess of the initial \(k_0\). By \(St=20\) the runs had already returned \(93.8\%\) and \(95.1\%\) of the negative work accumulated through \(St=400\). The small residuals in the table are for trapezoidal integration of physical energy. Section~\ref{sec:primary2026} also reports the integration checks in logarithmic energy.

\subsection{A rapid-distortion comparison over the measured late windows}\label{sec:rapid-window-comparison}
For \(D=\chi(\chi-1)>0\), the slow linear energy exponent at small wavevector ratio \(\rho=q_3/q_1\) is
\(-1+\sqrt{1-4D\rho^2}=-2D\rho^2+O(\rho^4)\). For a continuum of directions with smooth nonzero slow-mode weight near \(\rho=0\), integration of \(\exp[-2D\rho^2\log s]\) there gives a contribution proportional to \((\log s)^{-1/2}\). Compare the form \(E=B[\log(s/s_{\rm ref})]^{-1/2}\) with each history by setting its logarithmic derivative equal to the endpoint production \(p_{\rm end}\), where loss is negligible. This fixes \(\log(s_{\rm end}/s_{\rm ref})=-1/(2s_{\rm end}p_{\rm end})\). The four predicted and measured values of \(\Delta(T)=\log[k(2T)/k(T)]\) are
\begin{center}\small
\begin{tabular}{@{}lrrr@{}}\toprule
Rays & \(T\) & Rapid comparison & Saved history\\\midrule
2,816 & 379,680 & \(-0.02925182\) & \(-0.02929602\)\\
2,816 & 759,360 & \(-0.02763466\) & \(-0.02764693\)\\
6,336 & 167,400 & \(-0.02957303\) & \(-0.02966391\)\\
6,336 & 334,800 & \(-0.02792115\) & \(-0.02794458\)\\\bottomrule
\end{tabular}
\end{center}
The four relative errors are below \(0.31\%\). Both grids are finite and contain no ray with exactly \(q_3=0\). An all-time conclusion would require control of nonlinear evolution and band transfers beyond the final saved states.

\subsection{Finite-time continuation from the final saved state of the 2,816-ray run}
\label{sec:third-transfer-review}
This subsection continues the 2,816-ray run beyond its final saved state at \(s_0=1{,}518{,}720\), called the checkpoint, using the exact four-band equations. The four bands are separated at \(K/K_p=0.5,\,1,\,2\), where \(K\) is the current wavenumber magnitude and \(K_p\) is the fixed spectral scale. A packet exactly at an edge belongs to the higher band, so the top band is \(K/K_p\ge 2\). At the checkpoint the top band holds 10,064 packets and all but \(3.5\times10^{-7}\) of the energy. Packets occur in pairs related by reflection of the third wavevector component. A transfer is the passage of a pair across a band edge, a contact is the instant at which one member reaches the edge, and a split is a transfer whose two members arrive at different times. Throughout, \(q=(q_1,q_2,q_3)\) is a packet's wavevector in the comparison coordinates, \(n=q/|q|\), and \(C\) is its velocity covariance.

To start, normalize each saved direction and reconstruct the magnitude from the saved logarithmic radius. Keep \(C_{11},C_{13},C_{33}\), impose symmetry and recover component 2 by transversality. The estimates cover the saved partners separately and also the exactly reflected reconstruction. The third pair to leave the lowest band after the checkpoint (zero-based indices 41258 and 41275) crosses the band edge \(K/K_p=0.5\) outward within
\[
 25{,}281{,}661{,}000<s<25{,}281{,}843{,}000.
\]
Both contacts lie in the interval under either split order or simultaneous entry. Rates and deflections are bounded for the exact regular allocation in Appendix~\ref{sec:rc-allocation-domain}. At one-member occupancy the receiving target is zero. For unequal positive weights, centering the vertical component of \(rn\) bounds \(h=\operatorname{tr}(rdr)\) from below by \((r_{33}-\gamma/2)^2\sigma_3^2\), where \(\sigma_3\) is the energy-weighted standard deviation of \(n_3\), and \(\gamma=\sigma_H/\sigma_3<10^{-4}\) is the ratio of horizontal to vertical spread among the arrivals. This controls the receiving denominator through a split. The six transferred packets each retain meridional fraction above \(0.99989\). The four-, five- and six-member estimates, outward velocities and event-order checks are in the companion proof (ancillary file \nolinkurl{Keplerian_2026_coarse_third_crossing.pdf}).

\paragraph{Energy comparison over the entire contact window.}
The top band's 10,064 packets retain their membership. Put \(P_i=s+q_{2i}/q_{1i}\), \(\rho_i=q_{3i}/q_{1i}\), and \(H_i=4C_{11,i}+C_{33,i}\). The symbol \(P_i\) here is a wavevector coordinate. A continuity (bootstrap) argument in the companion proof bounds \(s\eta_4<810\), where \(\eta_4=1/(S\tau_4)\) and \(\tau_4\) is the nonlinear time scale assigned to the top band by the loss allocation, and bounds the shear-coordinate deformation by
\(\exp[2.2(11)(810)/(2s_0^2)]-1<4.26\times10^{-9}\). This gives
\(|P_i-P_{i0}|<6\times10^{-8}\) and \(|\rho_i-\rho_{i0}|<1.3\times10^{-8}\).

In the velocity coordinates \((2u_1,u_3)\), the reference covariance is \(M_i\widehat C_{i0}M_i^{\mathsf T}\), where \(\widehat C_{i0}\) is the corresponding initial covariance and
\[
 M_i=\exp[t_i A(\rho_{i0})],\qquad
 t_i=\log\frac{s-P_{i0}}{s_0-P_{i0}},\qquad
 A(\rho)=\begin{pmatrix}-1&2\rho/3\\-2\rho/3&0\end{pmatrix}.
\]
Since the symmetric part of \(A\) is negative semidefinite, its forward propagator is a contraction. In \(y=\log(s/s_0)\), the change of labels contributes at most \(1.5\times10^{-7}/s+9\times10^{-9}\) to the velocity generator norm. The other covariance forcing is bounded in nuclear norm by \(6000H_i/s^2\). The companion proof derives this coefficient from the matched rate and the bounds on packet tilt and energy-weighted angular spread. With \(H_i\le1.04H_{i0}\) and \(y<10.42\), variation of constants gives a per-packet covariance error bounded by
\[
 1.04 H_{i0}\!\left[2(1.5\times10^{-7}/s_0+
 9\times10^{-9}\cdot10.42)+3000/s_0^2\right].
\]
Contract the covariance with \(\operatorname{diag}(1/4,1)\) to recover the first and third components of the physical trace. The omitted second component costs less than \(4.124\times10^{-21}H_{i0}\) at contact. The initial top-band \(H\)-sum is below \(1.016\) times its initial trace. After normalization by the full checkpoint trace, the total top-band error is below \(1.995580\times10^{-7}\). For the entire population outside the top band at the checkpoint, retaining its weights through every transfer gives an upper energy contribution of \(1.04(1.009)(3.51113\times10^{-7})<3.684440\times10^{-7}\). Adding the unrounded bounds gives less than \(5.680019\times10^{-7}\), inside the \(6\times10^{-7}\) allowance.

Outward-rounded evaluation of the top reference matrices over the full time window, followed by this allowance on both sides, gives, for every contact time \(s_{\rm contact}\) in the window,
\[
 \boxed{\quad 0.7555146<\frac{k(s_{\rm contact})}{k(s_0)}<0.7555165 .\quad}
\]
A second calculation evaluates the matrices by the Cayley--Hamilton identity at the midpoint and bounds the second derivative across the window. With the same allowance it gives \((0.75551490,0.75551624)\), inside the displayed interval for both reconstructions. Over the same interval the continuum logarithmic comparison of Appendix~\ref{sec:rapid-window-comparison} gives an energy ratio of \(0.7551\), compared with the midpoint of the enclosure, \(0.75552\). The enclosure starts at the reconstructed checkpoint. It excludes integration error accumulated in the run before \(s_0\), and it uses exact matching where the simulation code applies its \(10^{-14}\) denominator floor. It gives no infinite-time conclusion for either grid.

The ancillary material includes \nolinkurl{Keplerian_2026_coarse_third_crossing.pdf} and \nolinkurl{Keplerian_2026_coarse_third_crossing_checks.zip}. The ZIP includes the first- and second-transfer dependencies. The ancillary material also includes an independent check of the energy enclosure, \nolinkurl{Keplerian_2026_third_crossing_energy_audit.txt}, with its checker in the ZIP of the same name. The checkers evaluate the saved checkpoint directly.
\FloatBarrier
\begingroup\raggedright

\endgroup
\end{document}